\documentclass[amssymb,amsmath,nofootinbib,twocolumn]{revtex4-2}
\usepackage{bm}
\usepackage{multirow}
\usepackage[colorlinks=true,linkcolor=blue,urlcolor=blue,citecolor=blue]{hyperref}
\usepackage[figuresright]{rotating}
\usepackage[T1]{fontenc}

\allowdisplaybreaks

\newcommand{\ket}[1]{\ensuremath{\,|{#1}\rangle}}

\newcommand{\braket}[1]{\ensuremath{\langle{#1}\rangle}}

\newcommand{\rmatrixe}[3]{\ensuremath{\langle{#1}|\!|\,{#2}\,|\!|{#3}\rangle}}

\newcommand{\rhoY}[1]{\ensuremath{\rho Y_e={#1}\,\text{g\,cm}^{-3}}}

\newcommand{\ex}{\ensuremath{\,\mathrm{e}}}
\newcommand{\wt}{\widetilde}

\begin{document}
\graphicspath{{figures/}}

\title{Superoperator Approach to the Theory of Hot Nuclei and Astrophysical Applications:  II. Electron Capture in Stars}\,
\thanks{Published in Physics of Particles and Nuclei  {\bf 53}, 939--999 (2022) (\href{https://link.springer.com/article/10.1134/S1063779622050045}{English}, \href{https://www1.jinr.ru/Pepan/v-53-5/02_Dzhioev_2_rus.pdf}{Russian}).\\[1mm]
\emph{The authors prepared the English translation for this \textsf{arXiv} version. The journal's editorial staff prepared the published English translation, which may therefore differ from the text presented here.}}

\author{Alan A. Dzhioev}%
\email{dzhioev@theor.jinr.ru}
\affiliation{Bogoliubov Laboratory of Theoretical Physics, JINR, 141980 Dubna, Russia}%

\author{A. I. Vdovin}%
\email{vdovin@theor.jinr.ru}
\affiliation{Bogoliubov Laboratory of Theoretical Physics, JINR, 141980 Dubna, Russia}%

\begin{abstract}
Electron capture on nuclei plays an essential role in the core-collapse dynamics of massive stars that explode as supernovae. We propose a new, thermodynamically consistent method for calculating rates and cross sections for electron capture on hot nuclei in stellar environments. The method is based on the quasiparticle random-phase approximation extended to finite temperature within the superoperator formalism. Using $^{54,56}$Fe as examples of iron-group nuclei, we show that our treatment of thermal effects yields a stronger temperature dependence of both rates and cross sections than shell-model calculations predict. For neutron-rich nuclei with $N\approx50$, we examine the combined effects of temperature and pairing correlations on the unblocking of Gamow--Teller transitions in the GT$_+$ channel. We show that thermal effects unblock low-energy GT$_+$ transitions. This thermal unblocking, together with contributions from forbidden transitions, allows electron capture on neutron-rich nuclei to continue during the late stages of collapse.
\end{abstract}

\maketitle
\newpage

\tableofcontents

\section{Introduction}

This paper is the second in a three-part series on the superoperator approach to hot nuclei and its application to weak lepton–nucleus processes in stellar environments. In Part~I~\cite{Dzhioev_PEPAN53_1}, we used the superoperator formalism to formulate a statistical approach for calculating cross sections and rates for semileptonic weak reactions on hot nuclei. These reactions play an important role in the late stages of massive-star evolution~\cite{Bethe_RevModPhys62,Langanke_RevModPhys75,Janka_PhysRep442}. Their rates and cross sections provide nuclear input for core-collapse supernova simulations~\cite{MartinezPinedo_NPA777}.

Supernova explosions govern the chemical evolution of the Universe by ejecting heavy elements synthesized in stellar interiors into the interstellar medium. The resulting shock waves compress interstellar gas and trigger the formation of new stars and planets. Supernovae are also closely linked to the formation of neutron stars and black holes, the synthesis of heavy $r$-process nuclei, the origin of cosmic rays, and the nature of cosmic gamma-ray bursts\,\cite{Alsabti2017}. The diverse composition of supernova matter and remnants makes it possible to study processes involving elementary particles and atomic nuclei under extreme conditions that are difficult to reproduce in terrestrial laboratories~\cite{Raffelt1996}.\,\footnote{These conditions are characterized primarily by extremely high densities, temperatures, and magnetic field strengths.} Discoveries in particle and nuclear physics have, in turn, helped clarify the mechanism of supernova explosions. The discovery of weak neutral currents in neutrino interactions, for example, played a decisive role in the development of supernova explosion theory\,\cite{Bethe_RevModPhys62}. The properties of the nuclear Gamow–Teller resonance largely determine the rates and cross sections of weak-interaction processes relevant to the late stages of massive-star evolution\,\cite{Langanke_RevModPhys75,Langanke_EPJA55}.

Supernovae are classified by explosion mechanism as thermonuclear or core-collapse events. Thermonuclear supernova models yield quantitative results broadly consistent with observations~\cite{Hillebrandt_ARAA38}. After more than half a century of intensive research, the mechanism by which stellar core collapse drives the explosion of the outer envelope remains incompletely understood. Simple estimates give a gravitational energy release of order $10^{53}$\,erg, far exceeding the explosion energy of $\sim 10^{51}$\,erg. Neutrinos carry away most of the released energy, making it difficult to estimate how much is deposited in the outer layers to power the explosion. Current core-collapse models still rely on simplifying assumptions and capture only part of the range of supernova phenomena. Their accuracy has improved over the past two decades with the transition from simple one-dimensional collapse models to multidimensional models that account for rotation, explosion asymmetries, and complex hydrodynamic phenomena such as convection and turbulence\,\cite{Fryer_APJL574,Janka_ARNPS66}. A comprehensive description requires three-dimensional magnetohydrodynamic simulations with Boltzmann neutrino transport, which pose a major computational challenge. Advances in computing power and numerical methods have largely driven progress in this field.

Three-dimensional collapse models that include complex hydrodynamic phenomena require a more accurate description of the microphysics of hot, dense supernova matter to reduce the effects of microphysical uncertainties on simulation results. Research in this area has three main aims~\cite{Langanke_NPA690}. The first is to characterize hot asymmetric nuclear matter at densities near and above nuclear saturation density and thereby obtain a reliable equation of state. The second is to study the interactions of neutrinos of all three flavors with nuclear matter. The third is to obtain reliable rates and cross sections for weak reactions on nuclei under the extreme conditions of presupernova evolution and subsequent core collapse.

The equation of state relates the thermodynamic quantities that characterize supernova matter and provides the basis for hydrodynamic calculations. It has been the subject of extensive theoretical work (see the reviews~\cite{Oertel_RMPh89,Burgio2018} and references therein). The NICA (Russia) and FAIR (Germany) accelerator complexes, currently under construction, offer opportunities for experimental studies of nuclear matter under extreme conditions. Neutrino scattering, emission, and absorption govern the neutrino opacity of stellar matter. These processes are crucial for modeling energy transport and deposition behind the shock, predicting supernova neutrino signals, and investigating possible nucleosynthesis scenarios (see references [1-5] in~\cite{Roberts_PRC95}). Three-dimensional simulations also show sensitivity to small changes in opacity (see references [6-9] in~\cite{Roberts_PRC95}). A realistic description of neutrino interactions with stellar matter must account for both many-body correlations and relativistic effects~\cite{Roberts_PRC95,Oertel_PRC102}. The rates and cross sections of neutrino processes also depend strongly on the equation of state\,\cite{MartinezPinedo_PRL109,Fischer_PRC101}.

This paper and its companion address the third of these topics, weak reactions on nuclei, which play an important role in core-collapse supernova physics\,\cite{Bethe_RevModPhys62,Langanke_RevModPhys75,Janka_PhysRep442}. We focus on electron capture (EC) on nuclei and neutrino–nucleus reactions. The collapsing core contains neutron-rich nuclei far from stability whose properties are poorly constrained. A further challenge is to describe nuclear structure and excited-state properties under the extreme conditions of stellar interiors. Because these conditions cannot be reproduced in the laboratory, stellar weak-interaction rates and cross sections are calculated with theoretical models. Experimental data are used to test these models and constrain their parameters.

In this paper, we investigate how temperature affects electron-capture cross sections and rates for hot nuclei under conditions relevant to core-collapse supernovae. To place EC in the context of stellar collapse, we outline the current understanding of the late stages of massive-star evolution in Sec.~\ref{sect:core_collapse}\,\footnote{For more detailed discussions of supernova physics, see the reviews~\cite{Bethe_NPA324,Brown_NPA375,Bethe_RevModPhys62,Woosley_RMPh74,Kotake_RPPh69,Janka_PhysRep442,PhTrRSA375_Couch} and the collection~\cite{Alsabti2017}, which provides a comprehensive overview of the field.} and summarize the effects of electron capture on stellar collapse in Sec.~\ref{sect:el_capture}.
Section~\ref{sect:shell-model} reviews the development of shell-model methods for calculating stellar EC rates on nuclei and discusses two approximations used in these calculations, the Brink–Axel hypothesis and the back-resonance method.
Section~\ref{sect:stat} presents a general expression for the EC rate within the statistical approach and gives the corresponding expression in the long-wavelength approximation.
Section~\ref{section_parameters} demonstrates the applicability of the nuclear models used to calculate cross sections and rates for semileptonic weak reactions on iron-group nuclei and neutron-rich nuclei with $N\approx50$.
In Sec.~\ref{sect:ec_iron}, we use the thermal quasiparticle random-phase approximation (TQRPA) with the quasiparticle–phonon nuclear model (QPM) Hamiltonian and various Skyrme parameterizations to study how the Gamow–Teller $p\to n$ strength distributions in $^{54,56}$Fe change with temperature. These GT$_+$ transitions dominate electron capture on iron-group nuclei. We also compare the calculated electron-capture rates and cross sections with those obtained using other approaches and identify the reasons for the discrepancies.
Section~\ref{sect_EC_neutron_rich} examines pairing-induced configuration mixing and thermal excitations as mechanisms for unblocking GT$_+$ transitions in neutron-rich nuclei with $N\approx50$. We investigate how the energies and strengths of these transitions depend on which mechanism dominates. We also examine whether neutron-rich nuclei with $N=50$ impede electron capture during the late stages of collapse.

\section{Core-collapse supernovae} \label{sect:core_collapse}

In the current picture, a core-collapse supernova explosion marks the final stage in the evolution of stars with masses above $10M_\odot$~\cite{Alsabti2017}.
By the end of their hydrostatic evolution, these stars have passed through all nuclear-burning stages and developed an onion-shell structure in which hydrogen burns to helium, helium to carbon, and so on in successive shells.
Silicon burning at the center produces an iron core composed of iron-group nuclei with $A\approx56$ and $N\approx Z$.
Because iron-group nuclei have the highest binding energies per nucleon, fusion to heavier elements in the core can no longer release energy.
Initially, the iron core remains in hydrostatic equilibrium, supported against gravity by the pressure of a relativistic degenerate electron gas, $P_e \propto (\rho Y_e)^{4/3}$, where $Y_e$ is the electron fraction and $\rho$ is the matter density.\,\footnote{\label{rhoYe}
The electron fraction $Y_e$ is the dimensionless ratio of the electron number density $n_e$ to the nucleon number density $n_N$, both expressed in cm$^{-3}$.
\begin{equation*}
Y_e = \frac{n_e}{n_N}.
\end{equation*}
Writing the matter density as $\rho = n_N m_u$, where $m_u$ is the atomic mass unit, and using the CGS relation $m_u N_A = 1\,\mathrm{g\,mol}^{-1}$, where $N_A$ is Avogadro's constant, gives
\begin{equation*}
\frac{n_e}{\rho N_A}
= \frac{Y_e}{m_u N_A}
= Y_e\,[\mathrm{mol\,g}^{-1}].
\end{equation*}
Thus, $Y_e$ is numerically equal to the number of moles of electrons per gram of matter.
In this convention, $Y_e$ is also called the electron mole number~\cite{Woosley_RMPh74}.
Similarly, the product $\rho Y_e$ in g\,cm$^{-3}$ is numerically equal to the electron molar density in mol\,cm$^{-3}$.}
Charge neutrality implies that $Y_e$ equals the proton fraction, so $Y_e \approx 0.5$ when the iron core forms.
A decrease in the electron fraction $Y_e$, or neutronization, can occur only through weak interactions.

The maximum iron-core mass that electron degeneracy pressure can support against gravity is the Chandrasekhar limit~\cite{Woosley_RMPh74},
\begin{equation}\label{M_ch}
  M_\mathrm{Ch} \approx 5.83\, Y_e^2 M_\odot \bigg(1 + \frac{\pi^2 T^2}{\mu_e^2}\bigg),
\end{equation}
where the electron Fermi energy (chemical potential) $\mu_e$ is given by
\begin{equation}\label{el_gas_Fermi_en}
  \mu_e \approx 1.11\,\text{MeV} \bigg(\frac{\rho Y_e}{10^7\,\text{g\,cm}^{-3}}\bigg)^{1/3}.
\end{equation}
As silicon burning proceeds, the iron-core mass approaches $M_\mathrm{Ch}$, and the core contracts and becomes denser.
At densities of order $10^{9}\,\text{g\,cm}^{-3}$, the electron Fermi energy $\mu_e$ reaches several MeV, allowing electron capture on iron-group nuclei for which capture is energetically forbidden under terrestrial conditions.\,\footnote{For ground-state $^{56}$Fe, the electron-capture threshold is $Q = M(^{56}\text{Mn})-M(^{56}\text{Fe}) \approx 4.21$\,MeV. An increase in density or temperature increases the number of high-energy electrons, favoring electron capture on nuclei.}
The reaction is
\begin{equation}\label{EC_reactions}
  (A,Z) +e^-\to\,\, (A,Z-1)+\nu_e.
\end{equation}
As electron capture removes electrons, the electron-gas pressure rises too slowly to balance gravity.
The reduced pressure support leads to further contraction, which raises the density and hence the electron Fermi energy.
More electrons can then participate in capture.
The electron neutrinos produced in reaction~\eqref{EC_reactions} are the main carriers of the gravitational energy released during collapse.
They escape freely from the star while $\rho \lesssim 10^{11}\,\text{g\,cm}^{-3}$.
Once the iron core becomes unstable, it collapses in nearly free fall.\,\footnote{In stars with $M \gtrsim 20 M_\odot$, higher temperatures cause nuclear photodisintegration to trigger collapse. At still higher masses, $M \gtrsim 60 M_\odot$, electron–positron pair production also contributes to the loss of stability~\cite{Blinnikov2013_ru}.}
Following Refs.~\cite{Woosley_ApJS101,Heger_APJ560}, we define the onset of the presupernova stage as the point at which the infall velocity reaches 1000 km\,s$^{-1}$.
At this point, the iron core has a radius of about $3000$\,km~\cite{Janka_PhysRep442} and a mass close to the Chandrasekhar limit~\eqref{M_ch}.
For a $15\,M_\odot$ star with an average $Y^{(i)}_e \approx 0.45$, this limit is $M^{(i)}_\mathrm{Ch} \approx 1.34\,M_\odot$~\cite{Woosley_RMPh74}.
The central temperature and density are typically $T \approx 10^{10}$\,K (0.86\,MeV) and $\rho \approx 10^{10}\,\text{g\,cm}^{-3}$, respectively.

At the high temperatures and densities in the collapsing core, reactions mediated by the strong and electromagnetic interactions are in equilibrium with their inverse reactions.
In this state, known as nuclear statistical equilibrium (NSE), the nuclear composition is independent of these reaction rates.
Weak reactions remain out of equilibrium as long as the core is transparent to neutrinos.
In NSE, nuclei are in equilibrium with the gas of free nucleons, and the abundance $Y(A,Z)$ of each nuclear species is determined by the temperature $T$, the density $\rho$, and the electron fraction $Y_e$~\cite{Imshennik_SovAst9,Epstein_ApJ201}.
At fixed $(T,\rho,Y_e)$, the Saha equation relates $Y(A,Z)$ to the abundances of free protons and neutrons, subject to charge and baryon-number conservation~\cite{Imshennik_SovAst9,Janka_PhysRep442} (see also~\cite[Sec. 18.3]{Shapiro1985_ru}).
Nuclear binding energies influence these abundances, favoring the most tightly bound nuclei satisfying $Z/A \sim Y_e$.
Early in collapse, at densities $\rho \lesssim 10^{10}\,\text{g\,cm}^{-3}$, iron-group nuclei with $A = 45-65$ dominate the core composition.
As collapse proceeds, continued electron capture lowers $Y_e$ and neutronizes the core, shifting the composition toward heavier, more neutron-rich nuclei.
As the temperature rises and the relative differences in binding energies among neutron-rich nuclei decrease, more nuclear species attain appreciable abundances.

The low entropy of the stellar core allows nuclei to survive throughout collapse without completely dissociating into alpha particles, protons, and neutrons.\,\footnote{A low entropy per nucleon ($s \sim 1$) corresponds to a small fraction of free nucleons. In qualitative terms, a heavy nucleus has fewer degrees of freedom than a collection of free nucleons or light nuclei containing the same number of nucleons.}
Bethe et al.~\cite{Bethe_NPA324} used the equation of state of hot, dense stellar matter to estimate the entropy per nucleon at the onset of collapse.
They obtained $s \approx 0.93$ in units of the Boltzmann constant for matter assumed to consist of degenerate electrons and $^{56}$Fe nuclei.
Because matter is in equilibrium with respect to the strong and electromagnetic interactions, only weak interactions can change its entropy.
Electron capture increases the entropy, whereas neutrino losses decrease it\,\cite{Epstein_ApJ243,Datta_ApSS90} (see also~\cite[Sec. 18.6]{Shapiro1985_ru}).
Bethe et al.~\cite{Bethe_NPA324} found that the entropy changes associated with these two processes nearly cancel before neutrinos become trapped.
The entropy thus rises while remaining low ($s \approx 1-1.5$) throughout the collapsing core.

Because nuclei persist during collapse, part of the released energy goes into nuclear excitation.
Consequently, as shown in Ref.~\cite{Bethe_NPA324}, the temperature during collapse stays at or below 10\,MeV (see also Fig.~18.1 in Ref.~\cite{Shapiro1985_ru}), well below the Fermi energy of nucleons in a nucleus ($\sim 40$\,MeV).
With nucleons largely bound in nuclei, relativistic degenerate electrons dominate the pressure in the early stages of collapse.
Matter remains highly compressible as the core contracts toward nuclear densities ($\rho_0\approx10^{14}\,\text{g\,cm}^{-3}$)~\cite{Bonche_NPA372}.
At densities of $10^{11}-10^{12}\,\text{g\,cm}^{-3}$, coherent elastic neutrino scattering on nuclei via weak neutral currents becomes the dominant source of neutrino opacity because its cross section is proportional to the square of the nuclear neutron number\,\cite{Freedman_PRD9}.\,\footnote{In the low-energy limit, the cross section for coherent elastic neutrino–nucleus scattering obeys $\sigma \sim N^2 \varepsilon_\nu^2$.}

In the neutrino-trapping region, at densities of $\sim 10^{11}$--$10^{12}\,\text{g\,cm}^{-3}$, the neutrino diffusion time is about two orders of magnitude longer than the characteristic collapse time of a few milliseconds\,\cite{Bethe_RevModPhys62,Kotake_RPPh69}.
Neutrino trapping conserves the total lepton fraction per nucleon, $Y_\text{lep} = Y_e + Y_\nu$\,\cite{Bethe_NPA324}.
Inelastic scattering on degenerate electrons thermalizes the trapped neutrinos, bringing their distribution into the equilibrium Fermi–Dirac form\,\cite{Bethe_RevModPhys62}.
The resulting neutrino Fermi gas partially blocks electron capture on nuclei and enables the inverse reaction, neutrino capture.
Neutrinos and matter thus reach thermodynamic equilibrium in the trapping region, slowing further neutronization and deleptonization.
The electron and proton fractions therefore remain high up to nuclear densities.
According to the estimates in Ref.~\cite{Brown_NPA375}, an electron fraction of $Y_e^\text{(tr)}=0.36$ at the onset of neutrino trapping yields $Y_e^{(f)}=0.32$ when the core reaches nuclear density and collapse halts.
The inner core collapses nearly adiabatically, so the entropy in the trapping region remains low ($s \approx 1-2$).
The low entropy and high proton fraction allow most nucleons to remain bound in nuclei up to nuclear densities, where the nuclei begin to touch.

The earliest collapse simulations that included neutrino trapping (see, e.g., Refs.~\cite{Nadyozhin_ASS51,Arnett_APJ218}) identified two regions in the collapsing core.
The inner core collapses homologously\,\footnote{In homologous collapse, the infall velocity is proportional to the distance from the center.} at speeds no greater than the local sound speed.
The outer core collapses supersonically.
To first approximation, the inner-core mass is the Chandrasekhar mass corresponding to the electron fraction $Y_e$ during neutrino trapping\,\cite{Goldreich_ApJ238,Yahil_ApJ265},
\begin{equation}\label{HC_mass}
  M_\text{hc}\sim 1.45 (2Y_e)^2M_\odot.
\end{equation}
Using $Y_e^{(f)}=0.32$ from Ref.~\cite{Brown_NPA375} gives an inner-core mass of $M_\mathrm{hc}^{(f)} \approx 0.6\,M_\odot$ at nuclear density.
Detailed hydrodynamic calculations~\cite{Arnett_APJ218} indicate that relation~\eqref{HC_mass} is accurate to better than 20\%.

Once the inner core reaches several times nuclear density, matter becomes much more resistant to compression, and the homologous core rebounds before reaching equilibrium.
The outer core continues to fall freely at supersonic speeds.
The collision between the oppositely moving regions heats the matter intensely and dissociates nuclei into nucleons.
The sharp pressure rise at their interface launches an outward-propagating shock wave.
The shock energy depends on the size of the inner homologous core and the properties of strongly compressed nuclear matter, particularly the incompressibility modulus $K_0$.
A typical shock carries a few times $10^{51}$\,erg~\cite{vanRiper_APJ257}, enough to unbind the outer stellar layers if it reaches them.
The ejection of the outer envelope is observed as a supernova explosion.

An explosion driven by inner-core bounce is known as a \emph{prompt explosion} and was proposed in one of the earliest supernova models~\cite{Colgate_PRL5}.
Simulations reviewed in Refs.~\cite{Bethe_RevModPhys62,Woosley_RMPh74,Janka_PhysRep442} showed that a prompt explosion requires an iron-core mass as low as $1.1\,M_\odot$ or a very soft equation of state ($K_0 < 150$\,MeV).
For more massive iron cores and a realistic equation of state, energy losses on the way to the outer stellar layers prevent the shock from driving an explosion.
As the shock traverses the outer core, it spends energy dissociating nuclei.
Dissociating iron-group nuclei requires about $8$\,MeV per nucleon, or approximately $10^{51}$\,erg per $0.1\,M_\odot$ of matter, comparable to the initial shock energy.
Neutrino emission causes additional losses.
Nuclear dissociation leaves a hot gas of neutrons, protons, and electrons behind the shock front.
Electron capture on the free protons produces large numbers of neutrinos, which can escape from the star and carry away energy once the shock reaches layers with a density of $10^{11}\,\text{g\,cm}^{-3}$.

Spherically symmetric core-collapse simulations show that the shock stalls after traveling about 100--200\,km through the outer iron core\,\cite{Bethe_RevModPhys62}.
Continued infall produces an accretion shock and a proto-neutron star with radius $R_\mathrm{ns} \sim 10$\,km and mass $M_\mathrm{ns} \sim 1.0\,M_\odot$.\,\cite{Blinnikov1986_ru,Foglizzo2017}\,\footnote{Depending on its mass, the proto-neutron star subsequently evolves into a neutron star or collapses to a black hole.}
How the stalled shock is revived has been a central question in core-collapse supernova theory for more than half a century (for reviews of proposed explosion mechanisms, see Refs.~\cite{Mezzacappa_ARNPS55,Janka_PhysRep442,Janka_ARNPS62,Janka_PTEP2112,Foglizzo2015}).

{\bf Neutrino heating behind the shock.}
Most of the gravitational potential energy released during collapse is converted to thermal energy in the proto-neutron star.
A simple estimate gives $E_\mathrm{gr} = G M_\mathrm{ns}^2 / R_\mathrm{ns} \sim 10^{53}$\,erg.
The proto-neutron star cools as previously trapped neutrinos diffuse outward and newly produced neutrinos and antineutrinos are emitted.
Production processes include electron capture on free protons, $p+e^-\to n+\nu_e$, and electron–positron pair annihilation, $e^-+e^+\to\nu_k+\bar{\nu}_k$ ($k=e,\,\mu,\,\tau$).
The outgoing neutrino and antineutrino fluxes carry away most of the released gravitational energy.
For an explosion energy of order $10^{51}$\,erg, depositing only about 1\% of the released gravitational energy in the outer stellar layers would suffice to drive a core-collapse supernova explosion.

In the neutrino-driven mechanism proposed by Bethe and Wilson~\cite{Wilson1985,Bethe_APJ295,Wilson_AnnNY470}, neutrino absorption deposits energy in the nucleon gas behind the stalled shock through the reactions
\begin{align}
  &\nu_e + n \to e^- + p,\notag\\[-2mm] \\[-2mm]
  &\bar{\nu}_e + p \to e^+ + n,\notag
\end{align}
If the heating is sufficiently efficient, the resulting pressure increase causes the matter to expand, reviving the shock and driving it outward.
This mechanism is also known as the delayed-explosion mechanism.

The efficiency of neutrino heating can depend strongly on the dimensionality of the simulation.
For example, one-dimensional, spherically symmetric models with accurate neutrino transport typically fail to produce explosions because neutrino heating falls short of offsetting energy losses (see references in~\cite{Rampp2002}).
Multidimensional models can develop large-scale convective flows that transport high-energy neutrinos and antineutrinos from the inner regions and enhance heating behind the shock~\cite{Chechetkin1997_ru,Rampp2002}.
Pioneering two-dimensional simulations with simplified neutrino transport appeared to confirm this picture (see, e.g., Refs.~[64,65,69--71] in Ref.~\cite{Janka_PhysRep442}).
Later studies that treated the neutrino energy spectrum more accurately showed that this conclusion was premature~\cite{Buras_PRL90}.
The development of three-dimensional collapse models renewed interest in neutrino heating behind the shock as a possible driver of supernova explosions~\cite{Fryer_APJL574}.
Establishing this mechanism conclusively requires further improvements to the models (see Ref.~\cite{Janka_ARNPS66} for a discussion of the remaining challenges).

{\bf Magnetorotational explosion mechanism.}
In 1970, G.~S.~Bisnovatyi-Kogan proposed that models of supernova explosions must account for stellar rotation and the initial magnetic field~\cite{BesnKogan1970_ru}.
During collapse, a significant fraction of the gravitational potential energy is converted to rotational energy.
Nonuniform contraction of the iron core produces differential rotation, with different regions rotating about a common axis at different angular velocities.
In the presence of a poloidal magnetic field, differential rotation generates a toroidal field that grows with time.
Once the field reaches a critical strength, a magnetohydrodynamic shock forms and drives the explosion.

{\bf Explosion following core fragmentation.}
The increase in rotation rate during core contraction can cause the core to fragment into two components.
Gravitational-wave emission drives their subsequent inspiral, leading to mass transfer from the lighter component to the heavier one.
If the lighter component loses enough mass to reach the minimum neutron-star mass, beta decay of neutrons and nuclei within it may drive an explosion.
The mechanism proposed by Imshennik~\cite{Imshennik1992_ru,Imshennik_SpScRev74} requires sufficiently rapid rotation before collapse.
Its connection to features of the neutrino spectrum from SN~1987A is discussed in Ref.~\cite{Imshennik2004_ru}.

Later proposals include an acoustic mechanism in which sound waves generated by asymmetric accretion onto the forming proto-neutron star drive the explosion~\cite{Burrows_APJ640}.
A quark--hadron phase transition has been proposed as a source of a secondary shock~\cite{Sagert_PRL102}.
Another proposal invokes deformation of the stalled shock by the standing accretion shock instability (SASI), which can enable the shock to propagate into the outer stellar layers and produce an explosion~\cite{Blondin_APJ584}.
Several mechanisms can also act together to produce a core-collapse supernova explosion.
Multidimensional collapse models show that the growth of hydrodynamic instability in the stalled shock increases the time matter spends in the neutrino-irradiated region, enhancing the efficiency of neutrino heating~\cite{Janka_PhysRep442,Janka_ARNPS62}.
Another scenario combines the neutrino-driven and magnetorotational explosion mechanisms\,\cite{Thompson_APJ620}.

\section{The role of electron capture in core-collapse supernovae}\label{sect:el_capture}

Electron capture on nuclei influences the evolution of a massive-star core before collapse, the collapse dynamics, and the subsequent propagation of the shock:
\begin{enumerate}
    \item Before collapse, electron capture on iron-group nuclei lowers the electron fraction $Y_e$, which determines the mass $M^{(i)}_\mathrm{Ch}$ of the collapsing iron core through the Chandrasekhar relation~\eqref{M_ch}.

    \item At a given density, electron capture lowers the electron pressure by reducing $Y_e$. This weakens pressure support against gravity and accelerates collapse.\,\footnote{Nuclei can also undergo $\beta^-$ decay, which is rapidly blocked as the electron Fermi energy rises~\cite{MartinezPinedo_ApJS126,Langanke_RevModPhys75}.} The capture rate determines how rapidly $Y_e$ decreases and thus influences the collapse dynamics.

    \item Early in collapse, while $\rho\lesssim 10^{11}\,\text{g\,cm}^{-3}$, neutrinos produced by electron capture escape freely from the star and carry away energy. The temperature and entropy of the matter consequently remain low, so most nucleons remain bound in nuclei and contribute little to the pressure. Some of the gravitational energy released during collapse can then go into nuclear excitation, which limits the rise in temperature. Electron capture thus affects both the composition and the thermodynamic state of the matter.

    \item During collapse, the electron-capture rate affects the lepton number and entropy of the inner homologous core. These quantities in turn determine its composition and the strength of the shock generated at bounce. At low entropy, increasing density and neutronization favor heavy, neutron-rich nuclei in the inner core. The shock energy depends on the properties of nuclear matter at and above saturation density and on the mass of the homologous core. According to Eq.~\eqref{HC_mass}, the electron fraction $Y_e^{(f)}$ at the end of collapse determines this mass.\,\footnote{By analogy, a larger spring can store more energy under compression.} The estimates in Ref.~\cite{Brown_NPA375} give the scaling $E_{\mathrm{shock}} \propto (Y_e^{(f)})^{10/3}$.

    \item The shock loses energy as it traverses the outer iron core. The mass of this region is the difference between the iron-core mass at the onset of collapse and the final mass of the inner homologous core, $M_\mathrm{Ch}^{(i)} - M_\mathrm{hc}^{(f)} \propto (Y_e^{(i)})^2 - (Y_e^{(f)})^2$. The shock can propagate farthest through the outer core when this mass difference is minimized, with $Y_e^{(i)}$ as small as possible and $Y_e^{(f)}$ as large as possible. The energy required to revive the shock and drive it beyond the outer core therefore depends on the electron-capture rates.

    \item The composition, temperature, and entropy of the matter depend strongly on electron capture and in turn affect shock propagation through the outer core and the development of hydrodynamic instabilities and convective flows.

    \item The Boltzmann equations for neutrino transport must account for all relevant neutrino production channels, including electron capture on nuclei.
\end{enumerate}

These effects make electron capture one of the most important weak nuclear processes governing collapse dynamics and explosion energetics. Electron capture has therefore received considerable attention in the literature on core-collapse supernovae (see the review in Ref.~\cite{Langanke_RepPrPh84}). As emphasized in Ref.~\cite{Mezzacappa_ARNPS55}, ``$\ldots$ \textit{it is no longer a question of whether or not more accurate rates for electron capture on nuclei are necessary. The question is: What is the path forward in light of the fact we must contend with heavy nuclei and finite temperatures? The rates clearly must be computed with greater accuracy than in the past.}''

\begin{figure}[t]
 \begin{centering}
 \includegraphics[width=0.6\columnwidth]{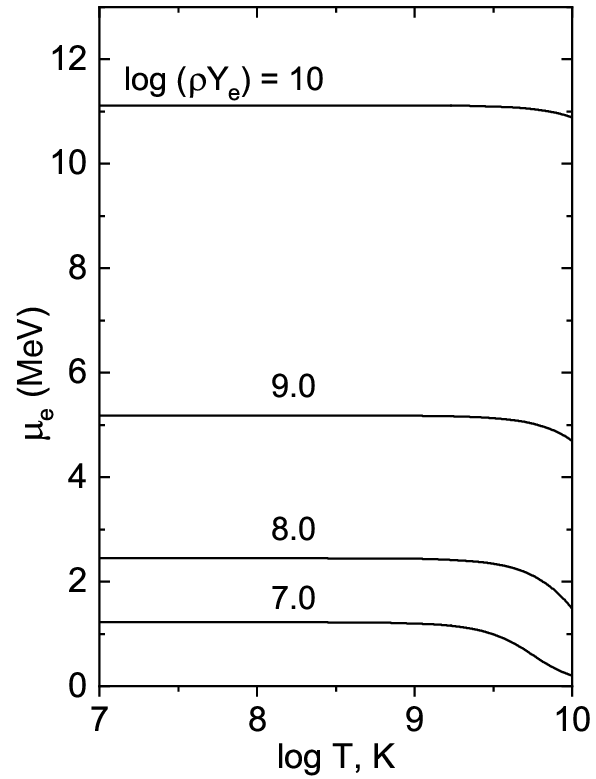}
\caption{Temperature dependence of the electron chemical potential $\mu_e$ for several values of $\rho Y_e$ (in mol\,cm$^{-3}$). At each density, $\mu_e$ approaches the nondegenerate limit $\mu_e=0$ at sufficiently high temperatures. At low temperatures and densities $\rho Y_e<10^5$, $\mu_e\approx 0.511$\,MeV (see Fig.~1 in~\cite{Fuller_APJS42}).}
 \label{chem_pot}
 \end{centering}
\end{figure}

The conditions for electron capture on nuclei in stellar matter differ from those in the laboratory. At stellar temperatures $T \gtrsim 10^8 - 10^9$\,K, atoms are fully ionized, and nuclei capture continuum electrons from the surrounding degenerate electron gas~\cite{Bahcal_APJ139}. In thermodynamic equilibrium, these electrons follow the Fermi–Dirac distribution\:
\begin{equation}\label{FD_electron}
  f_e(\varepsilon_e) = \frac{1}{1+\exp[(\varepsilon_e-\mu_e)/T]},
\end{equation}
where $\varepsilon_e = (p_e^2 c^2 + m_e^2 c^4)^{1/2}$ is the electron energy.
The density and temperature enter the relation for the electron chemical potential $\mu_e$~\cite{Fuller_APJS42,Langanke_NPA673}\,\footnote{As in Ref.~\cite{Langanke_NPA673}, we include the electron rest energy $m_e c^2$ in the definition of $\mu_e$.}
\begin{equation}\label{el_chem_pot}
  \rho Y_e = \frac{1}{\pi^2\hbar^3 N_A}\int^\infty_0 (f_e - f_p) p^2_e \, dp_e,
\end{equation}
where $N_A$ is the Avogadro constant.\footnote{On the left-hand side of Eq.~\eqref{el_chem_pot}, $\rho Y_e$ is expressed in mol\,cm$^{-3}$ (see footnote~\ref{rhoYe}).}
The difference between the electron and positron distribution functions, $f_e - f_p$, accounts for electron–positron pair production.\,\footnote{In hot stellar plasma, electrons are released by ionization and also produced in pairs ($\gamma \to e^- + e^+$) by $\gamma$ quanta with energies $\ge 2m_e c^2$ (see Ref.~\cite{Cox1968}, p.~854). Because the photon chemical potential vanishes, thermodynamic equilibrium requires $\mu_e + \mu_p = 0$~\cite{Imshennik_SovAst9}. The positron distribution therefore has the form of Eq.~\eqref{FD_electron}, with chemical potential $\mu_p = -\mu_e$.}
At sufficiently high densities and low temperatures, the electron gas is strongly degenerate, and its large Fermi energy suppresses electron–positron pair production. In this regime, $\mu_e-m_ec^2$ is approximately given by Eq.~\eqref{el_gas_Fermi_en}~\cite{Fuller_APJS42}.
Figure~\ref{chem_pot} shows how $\mu_e$ varies with temperature for several values of $\rho Y_e$. For any nuclear species, including stable nuclei, electron capture becomes energetically possible when the electron energy exceeds the mass difference between the daughter and parent nuclei. The capture rate depends on $\rho Y_e$ and $T$.

The interaction of nuclei with electromagnetic radiation introduces a further difference between electron capture under laboratory and stellar conditions. In stellar matter in thermodynamic equilibrium, nuclear states are populated according to the Boltzmann probabilities
\begin{align}
   p_i(T) &= \frac{(2J_i+1)e^{-E_i/T}}{Z(T)}, \notag \\[-2mm] \\[-2mm]
   Z(T) &= \sum_i (2J_i+1)e^{-E_i/T}. \notag
\end{align}
We refer to thermally excited nuclei as \emph{hot} nuclei.
The importance of thermal effects for electron capture and $\beta$ decay in stellar matter was first pointed out in Ref.~\cite{Cameron_APJ1959}. When energetics or selection rules forbid or strongly suppress ground-state charge-exchange transitions ($p\to n$ or $n\to p$), transitions from excited states can substantially increase the reaction rates.
For example, excited states of stable nuclei can undergo $\beta^\pm$ decay. A degenerate electron gas can partially or completely suppress $\beta^-$ decay. Thermal excitation of the parent nucleus can lower or eliminate the electron-capture threshold associated with the mass difference between the daughter and parent nuclei. Both electron capture and $\beta^\pm$ decay can deexcite a hot nucleus. In these exoergic processes, the emitted neutrinos or antineutrinos carry away nuclear thermal energy, reducing the temperature and entropy of the stellar matter.

At a given temperature and density, weighting the capture rate for each nuclear species by its abundance $Y(A,Z)$ and summing over species gives the total electron-capture rate
\begin{equation}\label{EC_Lambda_tot}
  \Lambda^\mathrm{ec}(T,\rho Y_e) = \sum_{A,Z} Y(A,Z)\lambda^\mathrm{ec}_{A,Z}(T,\rho Y_e).
\end{equation}
For a hot nucleus with mass number $A$ and proton number $Z$, the electron-capture rate is obtained by averaging over its thermally populated initial states,
\begin{equation}\label{EC_rate_gen}
  \lambda^\mathrm{ec}_{A,Z}(T,\rho Y_e) = \sum_i p_i(T)\sum_f \lambda^\mathrm{ec}_{if}(T,\rho Y_e).
\end{equation}
Here, $\lambda^\mathrm{ec}_i(T,\rho Y_e)=\sum_f \lambda^\mathrm{ec}_{if}(T,\rho Y_e)$ is the capture rate from the $i$-th initial state of the nucleus $(A,Z)$, summed over all final states. The state-to-state rate $\lambda^\mathrm{ec}_{if}(T,\rho Y_e)$ describes capture from the $i$-th state of the parent nucleus to the $f$-th state of the daughter nucleus $(A,Z-1)$. This rate depends on the properties of the nuclear states $i$ and $f$ and on the characteristics of the electron gas.

As the temperature rises, more thermally populated states~$i$ contribute appreciably to $\lambda^\mathrm{ec}_{A,Z}(T,\rho Y_e)$. Higher temperatures and densities also increase the availability of energetic electrons, allowing capture to populate more daughter states $f$. Thus, as $T$ and $\rho Y_e$ increase, more state-to-state rates $\lambda^\mathrm{ec}_{if}$ contribute to the thermal average $\lambda^\mathrm{ec}_{A,Z}$. In principle, $\lambda^\mathrm{ec}_{if}$ can receive contributions from $p\to n $ transitions of all multipolarities $J^\pi$ permitted by the spin, parity, and isospin selection rules. For iron-group nuclei ($A = 45$--$65$), which dominate the core composition before collapse, electron capture proceeds primarily through allowed Fermi ($J^\pi = 0^+$) and Gamow–Teller ($J^\pi = 1^+$) transitions.\footnote{In nuclei with $N>Z$, $p\to n$ Fermi transitions from the ground state are forbidden by the isospin selection rule ($\Delta T=0$). Such transitions can occur from excited states.} During collapse, forbidden transitions become increasingly important for EC on neutron-rich nuclei (see Sec.~\ref{sect_EC_neutron_rich} for further discussion).

\section{Shell-model calculations of electron-capture rates}\label{sect:shell-model}

The earliest calculations of nuclear weak-interaction rates for astrophysical applications date to the 1960s and 1970s~\cite{Fowler_APJS9,Hansen_ApSS1,Mazurek_ApSS27,Takahashi_AAP67}. They used the experimental matrix elements available at the time for allowed $\beta$ transitions between low-lying discrete levels of neighboring nuclei. These transitions play a decisive role in weak-interaction processes at the temperatures and densities of the pre-collapse phase. As the temperature and density rise during collapse, electrons become energetic enough to excite the Gamow–Teller resonance in the daughter nucleus.

Bethe et al.~\cite{Bethe_NPA324} first identified the importance of GT$_+$ resonances for stellar electron capture. In the independent-particle model, the simplest version of the shell model, they estimated the contribution of the GT$_+$ resonance to capture on $^{56}$Fe from the single-particle $p\to n$ transition $1f^p_{7/2}\to 1f^n_{5/2}$~\cite{Bethe_NPA324}. They found that this \emph{resonance} transition raises the estimated electron-capture rates on iron-group nuclei by a factor of 100--300, keeping the temperature and entropy of stellar matter low and protons bound in nuclei.\footnote{Earlier estimates assumed that electron capture during collapse occurred mainly on free protons produced by nuclear dissociation. The enhanced capture rates on nuclei due to the GT$_+$ resonance keep the temperature and entropy low, preventing dissociation. The capture rate per free proton is higher than the rate per nucleus. Free protons contribute negligibly because of their low abundance.}

Fuller, Fowler, and Newman~\cite{Fuller_APJS42,Fuller_APJ252,Fuller_APJS48} performed the first comprehensive, systematic calculations of stellar weak-interaction rates in the early 1980s. For 226 nuclei with mass numbers $A = 21-60$, they calculated and tabulated rates for the capture and emission of continuum electrons and positrons, along with the associated neutrino energy-loss rates. The tables cover the ranges $10^7 \le T \le 10^{11}$\,K and $10 \le \rho Y_e \le 10^{11}\,\text{g\,cm}^{-3}$. The calculations incorporated all available experimental data on charge-exchange transitions between ground and low-lying nuclear states. A single collective state represented the GT$_+$ resonance, with its energy and strength calculated in the independent-particle model. The resulting electron-capture rates substantially improved the estimates of Bethe et al.~\cite{Bethe_NPA324} and advanced the modeling of stellar core collapse. In simulations of the late evolutionary stages of stars with masses of $20$ and $25\,M_\odot$, these rates yielded a smaller iron-core mass and lower entropy at the onset of collapse than previously estimated~\cite{Weaver1985}. Both changes favor an explosion.

The results of Fuller et al. served as the standard reference for stellar weak-interaction rates for more than 15 years. Their method and its underlying approximations~\cite{Fuller_APJS42,Fuller_APJ252,Fuller_APJS48} established a general framework for subsequent shell-model calculations of these rates.

Shell-model calculations start from Eq.~\eqref{EC_rate_gen}. If allowed transitions dominate electron capture, the state-to-state rate is the product of a constant, the transition strength (transition probability) $B^{(+)}_{if}$, and the phase-space integral $\Phi^\mathrm{ec}_{if}$,
\begin{equation}\label{lambda_if}
  \lambda^\mathrm{ec}_{if}(T,\rho Y_e) = \frac{\ln 2}{K} \Phi^\mathrm{ec}_{if}(T,\rho Y_e) B^{(+)}_{if},~~K = 6146~\text{s}.
\end{equation}

For an allowed transition $i\to f$, the strength is the sum of the contributions from the Fermi operator $\mathrm{F}_+=g_V \sum_j t^{(j)}_+$ and the Gamow–Teller operator $\mathrm{GT}_+=g_A\sum_j \pmb\sigma^{(j)} t^{(j)}_+$,
\begin{equation}
   B^{(+)}_{if} = B_{if}(\mathrm{F}_+) + B_{if}(\mathrm{GT}_+),
\end{equation}
where the individual strengths are given by the reduced matrix elements
\begin{align}
  B_{if}(\mathrm{F}_+) &= \frac{|\langle f\|\mathrm{F}_+\|i\rangle|^2}{2J_i+1}\,,\notag \\[-2mm] \\[-2mm]
  B_{if}(\mathrm{GT}_+) &= \frac{|\langle f\|\mathrm{GT}_+\|i\rangle|^2}{2J_i+1}\,,\notag
\end{align}
and $g_V=1$ and $g_A=-1.27$ are the vector and axial-vector coupling constants, respectively.

The phase-space integral in Eq.~\eqref{lambda_if} is evaluated over the electron energy,
\begin{multline}\label{phase_space_integral}
  \Phi^\mathrm{ec}_{if}(T,\rho Y_e)= \frac{1}{(m_ec^2)^5} \\ \times \int^\infty_{\varepsilon_\mathrm{min}} F(Z,\varepsilon_e)(\varepsilon_e-E_{if})^2 \varepsilon_e p_ecf_e(\varepsilon_e)d\varepsilon_e.
\end{multline}
Here, $E_{if}$ is the transition energy from state $i$ of the parent nucleus to state $f$ of the daughter nucleus. For charge-exchange transitions, $E_{if}=E_f-E_i+Q$, where $E_i$ and $E_f$ are the excitation energies in the parent and daughter nuclei, respectively, and $Q=M_f-M_i$ is their mass difference. The $Q$ value sets the ground-state threshold for electron capture.
The emitted neutrino carries the difference between the electron energy and the transition energy, $\varepsilon_\nu = \varepsilon_e - E_{if}$. Capture from excited states can proceed through positive-energy ($\uparrow$-transitions) or negative-energy ($\downarrow$-transitions) transitions. The neutrino then carries less or more energy than the incident electron, respectively. Negative transition energies correspond to exoergic capture, in which nuclear excitation energy is transferred to the neutrino and the electron rest energy sets the lower limit on the incident electron energy.
The factor $(\varepsilon_e-E_{if})^2$ in the integrand of Eq.~\eqref{phase_space_integral} comes from the density of states of the emitted neutrino. The factor $\varepsilon_e p_e f_e(\varepsilon_e)$ accounts for the electron phase space and occupation.\,\footnote{Equation~\eqref{phase_space_integral} omits Pauli blocking of emitted neutrinos. Blocking occurs at densities of order a few $10^{11}\,\text{g/cm}^3$, once trapped neutrinos thermalize and form a degenerate gas with distribution function $f_\nu(\varepsilon_\nu)$. It can be included by multiplying the integrand by $(1-f_\nu(\varepsilon_\nu))$. At lower densities, neutrinos escape freely from the star, and $f_\nu(\varepsilon_\nu)=0$ can be used.} The function $F(Z,\varepsilon_e)$ accounts for the electron–nucleus Coulomb interaction [Eq.~295, Part~I]. The lower integration limit in Eq.~\eqref{phase_space_integral} is set by the transition energy. For $E_{if} < m_e c^2$, the limit is $\varepsilon_\mathrm{min} = m_e c^2$. Otherwise, it is $\varepsilon_\mathrm{min} = E_{if}$.

\begin{figure*}[t]
 \begin{centering}
 \includegraphics[width=0.8\textwidth]{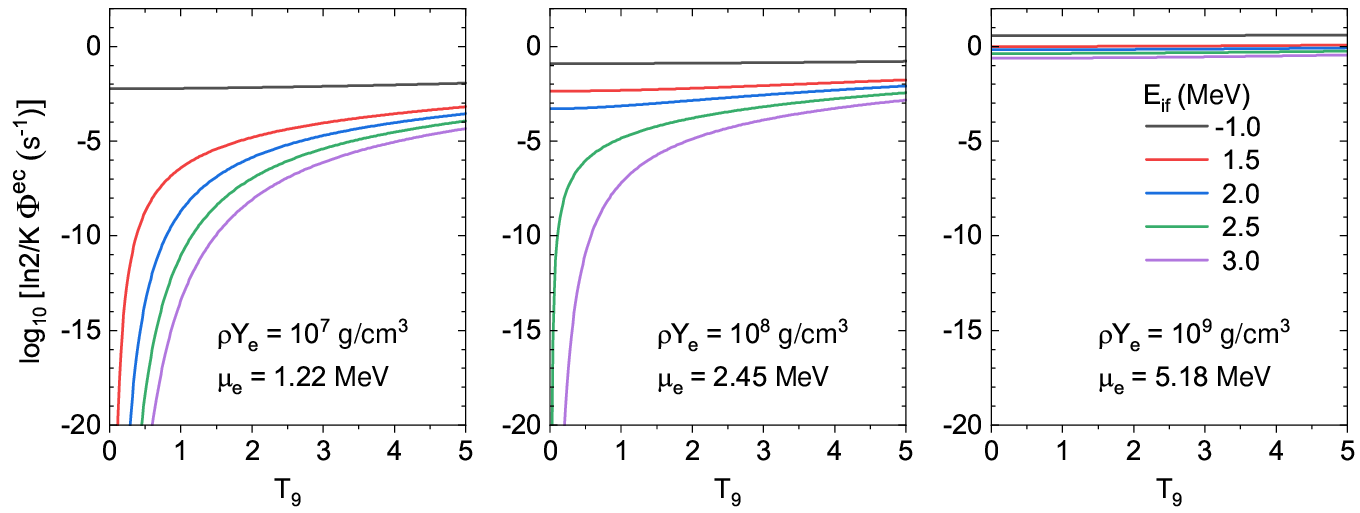}
\caption{Temperature dependence of $\ln 2/K\cdot\Phi^\mathrm{ec}_{if}$ for several transition energies $E_{if}$ and values of $\rho Y_e$. Temperature is expressed as $T_9=T/(10^9\,\text{K})$. The Fermi energy $\mu_e(T=0)$ is indicated for each density.}
 \label{phase_factor}
 \end{centering}
\end{figure*}

\begin{figure}[t]
 \begin{centering}
 \includegraphics[width=0.9\columnwidth]{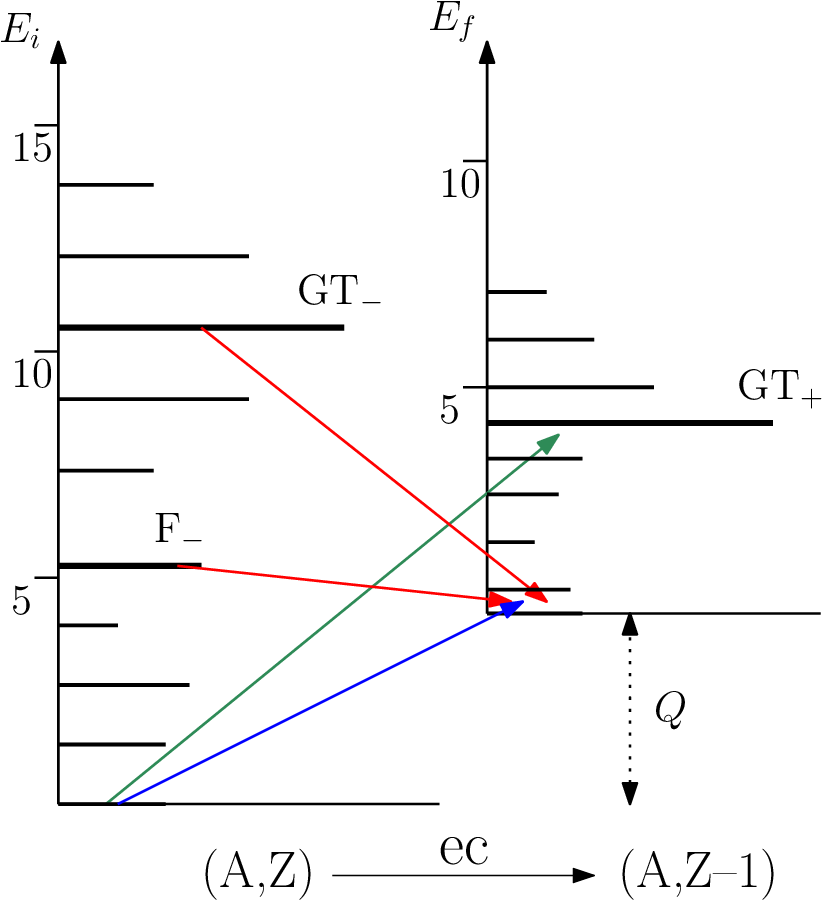}
\caption{Schematic representation of electron capture on the nucleus $(A,Z)$. The arrows show three types of $p\to n$ transitions involving the ground state of either the parent or the daughter nucleus. At low temperatures and densities, transitions from the parent ground state to low-lying daughter states dominate capture (blue arrow). As $T$ and $\rho Y_e$ increase, transitions to the GT$_+$ resonance become accessible (green arrow). The red arrows show transitions from back-resonance states in the parent nucleus to the daughter ground state (see text). For both nuclei, Fuller et al. assume that transitions built on excited states have the same energies and strengths as those built on the corresponding ground states (Brink–Axel hypothesis).}
 \label{EC_schematic}
 \end{centering}
\end{figure}

Figure~\ref{phase_factor} shows the temperature dependence of $\frac{\ln 2}{K}\,\Phi^\mathrm{ec}_{if}$ for several values of $\rho Y_e$ and $E_{if}$.\footnote{The product of the matter density $\rho$ [$\text{g\,cm}^{-3}$] and the electron fraction $Y_e$ is numerically equal to the electron molar density [$\text{mol\,cm}^{-3}$] (see footnote~\ref{rhoYe}).}\footnote{For simplicity, we omit the Coulomb correction by setting $F(Z,\varepsilon_e) = 1$.}
The phase-space integral depends only weakly on temperature for transitions that are already accessible at zero temperature, which satisfy $E_{if} < \mu_e(T=0)$ at a given $\rho Y_e$. At low densities, only negative-energy transitions and transitions with small positive energies satisfy this condition. As the density rises, the electron Fermi energy increases and higher-energy transitions become accessible. More of the transitions in Fig.~\ref{phase_factor} therefore have appreciable phase-space integrals at low temperatures.

Higher temperatures increase the population of energetic electrons in the tail of $f_e(\varepsilon_e)$. The phase-space integral then grows rapidly for transitions that are energetically suppressed at low temperatures ($E_{if}>\mu_e(T=0)$). Even at high temperatures, the integrals for transitions below and above $\mu_e(T=0)$ may differ by orders of magnitude. Over the range shown, the phase-space integral is most sensitive to the transition energy at low temperatures and densities. Its sensitivity decreases as $T$ and $\rho Y_e$ increase.

The phase-space dependence helps explain the relative contributions of the allowed $p\to n$ transitions shown in Fig.~\ref{EC_schematic}. At low temperatures and densities, GT$_+$ transitions from the parent ground state to low-lying daughter states dominate electron capture. At higher densities, the transition to the GT$_+$ resonance becomes energetically accessible and dominates the rate because of its large strength. Higher temperatures can enhance the GT$_+$ resonance contribution, particularly when the transition is energetically suppressed at low temperatures. They also populate excited states of the parent nucleus, opening additional capture channels.
At a given density and temperature, the phase-space integral grows as the transition energy decreases, as shown in Fig.~\ref{phase_factor}. Low-energy and negative-energy transitions from excited states therefore have larger phase-space integrals. These larger integrals can partly offset the Boltzmann suppression of their contributions to the capture rate by the factor $e^{-E_i/T}$. At densities where excitation of the GT$_+$ resonance is energetically suppressed, allowed transitions from thermally excited states can consequently dominate at certain temperatures.

Experimental data can provide ground-state $p\to n$ strength distributions for stable nuclei. Contributions to electron capture from excited nuclear states must be calculated theoretically. For unstable neutron-rich nuclei, only theoretical electron-capture rates are available. A state-by-state treatment of all transitions from excited states of the parent nucleus is computationally demanding.

In the Fermi-gas model, the average excitation energy of a hot nucleus is related to its temperature by $U \approx aT^2$, where $a = A/(8\,\text{MeV})$ is the level-density parameter~\cite{Bohr1971_ru}. At the onset of the presupernova stage, electron capture on nuclei occurs at $T \approx 10^{10}$\,K (0.86\,MeV), corresponding to $U \approx 5.2$\,MeV for iron-group nuclei $(A \approx 56)$.
The nuclear level density $\omega(U)$ can be estimated from~\cite{Bethe_RMPh69,Gilbert_CJPh43}
\begin{equation}
 \omega(U) = \frac{\sqrt{\pi}}{12} \frac{\exp(2\sqrt{aU})}{a^{1/4} U^{5/4}},
\end{equation}
with $U$ replaced by $U - 2\Delta$ to account for pairing, where $\Delta = 12/\sqrt{A}$\,MeV~\cite[Eqs.\,2-94,\,2-124]{Bohr1971_ru}. At $U \approx 5.2$\,MeV, this expression gives an average nuclear level density of order 100\,MeV$^{-1}$.

As the temperature rises during collapse, $U$ increases and the number of thermally excited states that contribute to electron capture grows exponentially. A state-by-state treatment of all $i\to f$ transitions would require detailed knowledge of a very large number of parent states and a separate $p\to n$ strength distribution for each. Such calculations remain computationally prohibitive and were even less tractable when Fuller et al. performed their study.

Fuller et al. addressed this limitation with two assumptions that were later adopted in other shell-model calculations of stellar weak-interaction rates for hot nuclei.
\begin{enumerate}
    \item Each excited state $i$ of the parent nucleus is assumed to have a corresponding collective Gamow–Teller resonance state GT$_i$ in the daughter nucleus. The transition energy and strength are independent of $i$ and equal to those of the transition from the parent ground state to the GT$_+$ resonance, i.e., $B^{(+)}_{i\to\text{GT}_i} = B^{(+)}_{gs\to\text{GT}_+}$ and $E_{i\to\text{GT}_i} = E_{gs\to\text{GT}_+}$. As noted in the Introduction of Part~I, this assumption is analogous to the Brink–Axel hypothesis (BAH) for the giant electric dipole resonance (GDR)~\cite{Brink_PhD}.

    Under the BAH, the contribution of the GT$_+$ resonance to the capture rate reduces to that of a single transition from the parent ground state to the resonance (see the derivation of Eq.~(44) in~\cite{Fuller_APJ252}),
\begin{equation}\label{R_contr}
    \lambda^\mathrm{ec}_{res} (T,\rho Y_e) = \frac{\ln 2}{K}\,\Phi^\mathrm{ec}_{gs\to\text{GT}_+} B^{(+)}_{gs\to\text{GT}_+}.
\end{equation}

    \item Transitions from excited parent states to lower-lying daughter states are included by reversing the transitions that excite Fermi (F$_-$) and Gamow–Teller (GT$_-$) resonances built on daughter states. The corresponding resonant states of the parent nucleus were subsequently termed back resonances~\cite{Aufder_APJS91}. Back resonances are assumed to exist for each daughter state $f$. Their contributions to electron capture can be large because the reverse transitions have large strengths and phase-space integrals.

    The BAH simplifies the calculation of the back-resonance contribution. The detailed-balance relation for transition probabilities, $(2J_i+1)B^{(+)}_{if} = (2J_f+1)B^{(-)}_{fi}$\,\cite[1A-68]{Bohr1971_ru}, gives the GT back-resonance contribution (see the derivation of Eq.~(53) in~\cite{Fuller_APJ252}),
\begin{align}\label{BR_contr}
     \lambda^\mathrm{ec}_{bres}(T,&\rho Y_e) =  \frac{\ln 2}{K}\,\Phi^\mathrm{ec}_{\text{GT}_-\to gs}\notag\\
      &\times e^{-E_{\text{GT}_-}/T}\,\frac{Z^d(T)}{Z^p(T)}B^{(-)}_{gs\to\text{GT}_-}.
\end{align}
    Here, $Z^{p(d)}(T)$ denotes the partition function of the parent (daughter) nucleus, and $E_{\text{GT}_-}$ is the GT$_-$ resonance energy measured from the parent ground state. The exponential factor accounts for the fact that only parent states with excitation energies above $E_{\text{GT}_-}$ contribute to back resonances. Equation\,\eqref{BR_contr} contains the strength $B^{(-)}_{gs\to\text{GT}_-}$ for excitation from the daughter ground state to the GT$_-$ resonance in the parent nucleus. The phase-space integral is evaluated at the negative of this transition energy. An analogous expression gives the Fermi back-resonance contribution.\,\footnote{The Fermi transition strength is assumed to be concentrated in the isobaric analog state. The strength of the transition to this state is $B_{if}(\text{F}) = T(T+1) - T_{zi}T_{zf}$.}
\end{enumerate}
The total electron-capture rate calculated by Fuller et al. is thus the sum of contributions from (i) discrete transitions between ground and low-lying nuclear states,\,\footnote{Most of the experimental matrix elements for discrete Fermi and Gamow–Teller transitions and the corresponding nuclear level data were taken from Ref.~\cite{Lederer1978}. For allowed transitions without experimental data, average matrix elements corresponding to $\log(ft)=5.0$ were used.} (ii) the transition to the GT$_+$ resonance, and (iii) Gamow–Teller and Fermi back resonances [Fig.~\ref{EC_schematic}].

Recognition of the astrophysical importance of GT$_+$ resonances prompted further theoretical and experimental studies. The first shell-model calculations of the GT$_+$ strength function in iron-group nuclei beyond the independent-particle model confirmed the assumption of Refs.~\cite{Bethe_NPA324,Fuller_APJS42,Fuller_APJ252,Fuller_APJS48} that most of the GT$_+$ strength is concentrated at daughter-nucleus excitation energies of several MeV~\cite{Bloom_NPA440,NPA451_Muto}. Charge-exchange reactions such as $(n,p)$ and $(d,^2\!\mathrm{He})$ provided experimental access to the strength distribution of GT$_+$ transitions that are energetically inaccessible in $\beta^+$ decay (see Refs.~\cite{Osterfeld_RevModPhys64,Fujita_PPNP66} and references therein). At forward angles, where the momentum transfer is small, the charge-exchange cross section is proportional to the GT transition strength\,\cite{Taddeucci_NPA69}. This proportionality allows the $B(\text{GT}_+)$ strength distribution to be extracted over a wide range of excitation energies. The first such experiments used the $(n,p)$ reaction at neutron energies of~$\sim 60$\,MeV. The neutron energy spread limited the resolution and prevented individual transitions from being resolved~\cite{Brady_PRL48}.

At TRIUMF, a narrower neutron energy spread and an increase in beam energy to $\sim 300$\,MeV enabled systematic measurements of $B(\text{GT}_+)$ for a series of iron-group nuclei with an energy resolution of $\sim 1$\,MeV (see references [3-7] in~\cite{Caurier_NPA653}). Comparisons with independent-particle-model predictions revealed quenching of the total GT$_+$ strength (see, for example, Ref.~\cite{Vetterli_PRC40}). Similar quenching had previously been found for the total GT$_-$ strength in comparisons of experiment with theory~\cite{Gaarde_NPA396,Bertsch_RPPh50}. The measurements also showed that the GT$_+$ strength is fragmented over many daughter states. The independent-particle-model parameterization used by Fuller et al. failed to reproduce the measured centroid of the GT$_+$ distribution. These discrepancies, together with the strong dependence of the phase-space integral on the GT$_+$ transition energy, pointed to the need to revise stellar weak-interaction rates. The independent-particle model can accommodate GT-strength quenching relatively easily~\cite{Fuller_APJ293}. Reproducing both the fragmentation and the centroid requires a model that includes residual nucleon correlations.

Advances in computation and theory made large-scale shell-model (LSSM) calculations feasible for $sd$-shell nuclei by the end of the 1980s. These calculations diagonalize the Hamiltonian in the complete $0\hbar\omega$ configuration space,\,\footnote{All configurations of the valence nucleons within the $sd$ shell are included, and the $sp$ shell is treated as the core.} which can have a dimension of order $10^6$~\cite{Brown_ARNPS38}. With a suitably chosen universal effective nucleon–nucleon interaction, they accurately reproduce many nuclear properties, including spectra and GT strength functions~\cite{Brown_ARNPS38}. On the basis of these calculations and experimental data, Ref.~\cite{Oda_ADNDT56} tabulated stellar weak-interaction rates for nuclei with $17\le A\le 39$. In some cases, these rates differ from the independent-particle-model results by two or more orders of magnitude.

For iron-group nuclei in the middle of the $pf$ shell, the complete $0\hbar\omega$ configuration space is several orders of magnitude larger than for $sd$-shell nuclei. For $^{59}$Co, for example, the dimension is $6.75\times 10^8$\,\cite{Aufderheide_PRC47}. Calculations in spaces of this size were computationally infeasible until the end of the 1990s. Calculations for $pf$-shell nuclei in truncated spaces with dimensions of $\sim 10^5$ confirmed the strong influence of GT$_+$ strength fragmentation on stellar weak-interaction rates~\cite{Aufderheide_NPA526,Aufderheide_PRC47,Aufderheide_PRC48,Aufderheide_PRC53}. Their predictive power remained limited because the model parameters, particularly the single-particle spectrum, were determined from experimental data and the effective nucleon–nucleon interaction reproduced the GT resonance energy poorly.

\begin{figure}[t]
 \begin{centering}
 \includegraphics[ width=0.9\columnwidth,clip]{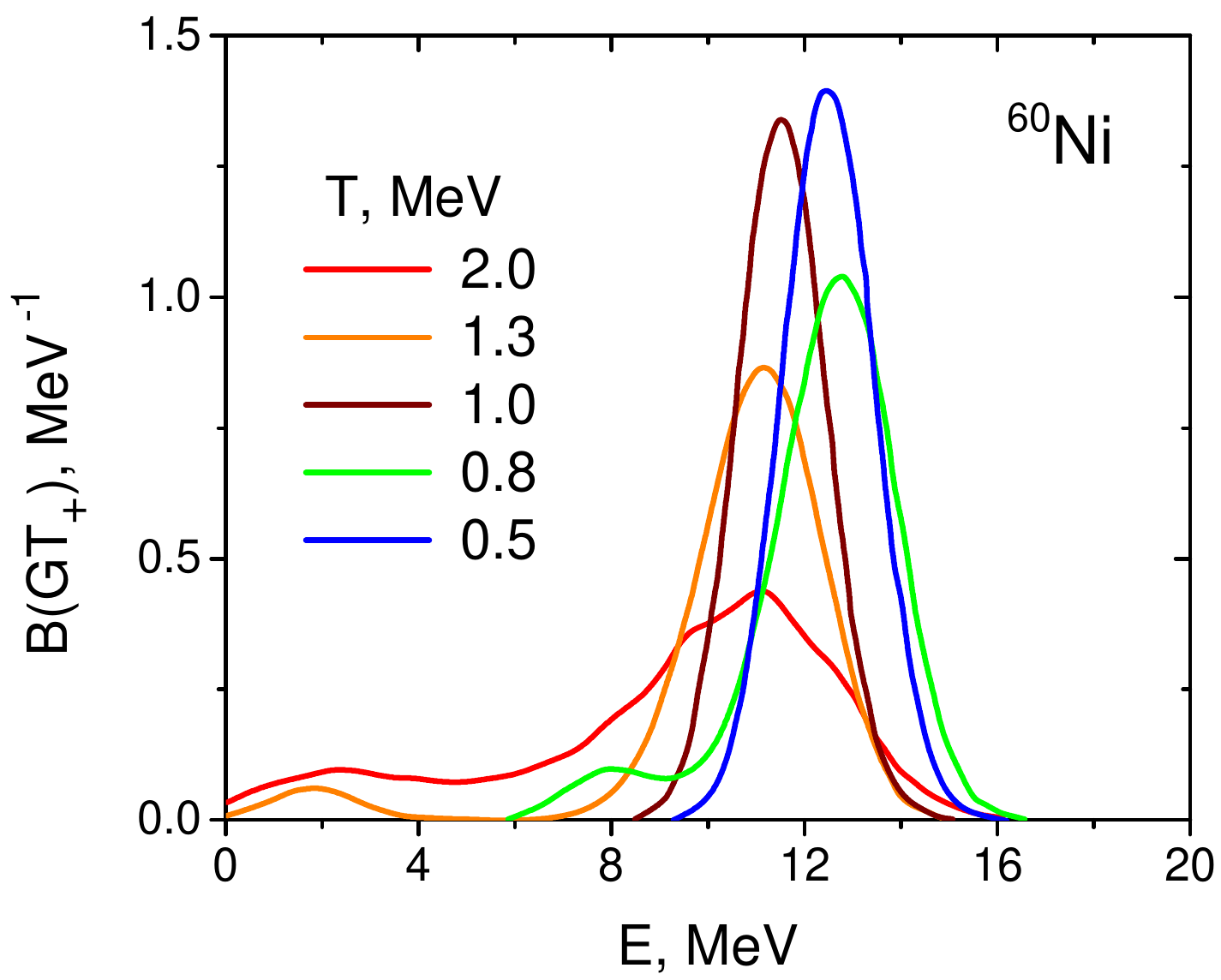}
\caption{SMMC calculations of the GT$_+$ strength distribution for $^{60}$Ni as a function of transition energy at different temperatures. Adapted from~\cite{Radha_PRC56}.}
 \label{60Ni_SMMC}
 \end{centering}
\end{figure}

The shell-model Monte Carlo (SMMC) method made it possible to calculate GT$_+$ strength distributions in $pf$-shell nuclei using the complete $0\hbar\omega$ basis~\cite{Koonin_PhysRep278}. With the KB3 residual interaction~\cite{Poves_PhysRep70}, the SMMC calculations reproduced the position and width of the experimental GT$_+$ strength distribution in $pf$-shell nuclei reasonably well\,\cite{Radha_PRC56}. For electron capture on hot nuclei, SMMC directly accounts for the temperature dependence of the GT$_+$ strength function within a statistical approach and thereby avoids invoking the BAH. Shell-model calculations in truncated configuration spaces~\cite{Aufderheide_PRC47,Aufderheide_PRC48} supported the approximate validity of the BAH. In the complete $0\hbar\omega$ basis, the SMMC results showed clear changes in the GT$_+$ strength function with temperature [Fig.~\ref{60Ni_SMMC}].

Monte Carlo sampling and numerical inversion of the Laplace transform introduce uncertainties into the strength function extracted from SMMC calculations.\,\footnote{In the SMMC method, the strength function $S_\Omega(E)$ of the operator $\Omega$ is obtained by numerically inverting the relation
  \begin{equation}\label{Lapl_tr}
  R_\Omega(\tau) = \int\nolimits^\infty_{-\infty} e^{-E\tau}S_\Omega(E)dE,
  \end{equation}
  which connects it to the response function $R_\Omega(\tau)$~~\cite{Koonin_PhysRep278}. Uncertainties arise both in computing the response function and in numerically inverting the Laplace transform~\eqref{Lapl_tr}.} The uncertainty in the centroid of the GT$_+$ strength distribution is $\pm0.5$\,MeV and propagates into the calculated electron-capture rates (see Fig.\,2 in~\cite{Dean_PRC58}). For the same reason, SMMC calculations retain only positive-energy transitions in the strength function and omit exoergic processes that deexcite a hot nucleus. The electron-capture threshold consequently persists at $T\ne 0$ (see Fig.\,4 in~\cite{Dean_PRC58}). The ``sign problem'' in SMMC calculations with a realistic nucleon–nucleon interaction restricts calculations for odd-$A$ and odd–odd nuclei to temperatures $T>0.8$\,MeV~\cite{Dean_PRC58}, corresponding to the core temperature during the presupernova stage. This restriction precludes SMMC calculations of stellar electron-capture rates at the lower temperatures encountered before collapse, when electron capture determines the initial mass of the collapsing core.

The ANTOINE and NATHAN codes~\cite{Caurier_AcPhPolB30,Caurier_RMPh77} made LSSM calculations feasible for $pf$-shell nuclei by using the Lanczos algorithm to partially diagonalize large matrices. With a modified KB3 effective interaction, Ref.~\cite{Caurier_NPA653} calculated GT$_+$ strength functions for $pf$-shell nuclei with available $(n,p)$ data. The nuclei were the even–even isotopes $^{54,56}$Fe and $^{58,60,62,64}$Ni and the odd-$A$ nuclei $^{51}$V, $^{55}$Mn, and $^{59}$Co. The calculations showed that a suitable effective residual interaction accurately reproduces both the centroid and the fragmentation of the GT$_+$ strength distribution for these nuclei. Reference~\cite{Caurier_NPA653} used the same interaction to calculate GT$_-$ strength functions for $^{54,56}$Fe and $^{58,60}$Ni. The $(p,n)$ measurements show a more complex structure of the GT$_-$ strength functions because all three isospin branches are excited. The calculations also agree satisfactorily with these data~\cite[Fig.\,2]{Caurier_NPA653}. Reference~\cite{Caurier_NPA653} also showed that LSSM calculations with the modified KB3 interaction simultaneously reproduce nuclear $\beta$-decay lifetimes and the spectroscopic properties of low-lying levels. For calculations restricted to the $0\hbar\omega$ configuration space, agreement with experiment for the total GT strength is obtained by applying a quenching factor of $(0.74)^2$\,\cite{MartinezPinedo_PRC53}.

\begin{figure}[t]
 \begin{centering}
  \includegraphics[width=0.8\columnwidth,clip]{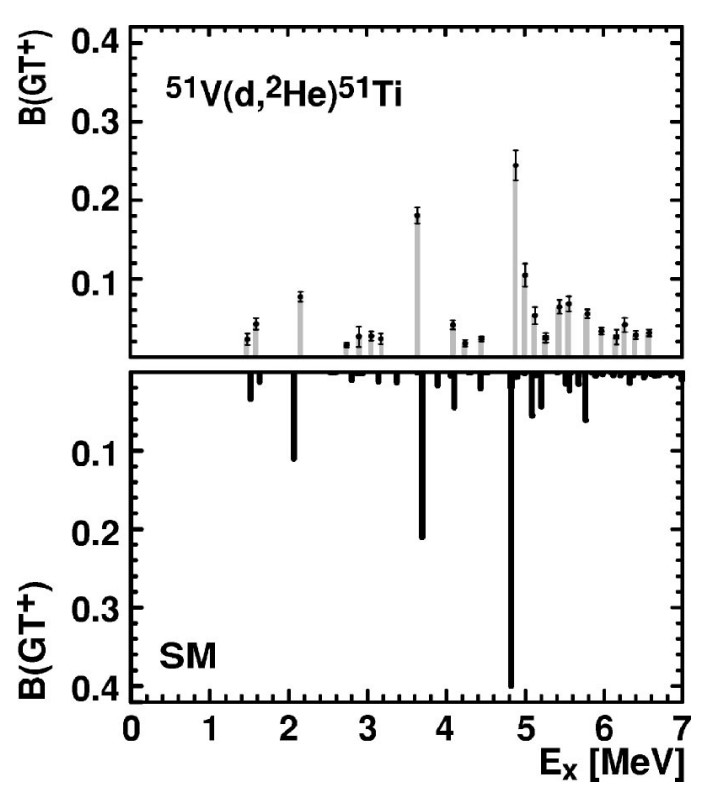}
\caption{Comparison of the shell-model GT$_+$ strength distribution for $^{51}$V with high-resolution $(d,{}^2\text{He})$ data~\cite{Baumer_PRC68}. The calculated strength is multiplied by a quenching factor of $(0.74)^2$. Reprinted from~\cite{Caurier_RMPh77}.}
 \label{51V_GT}
 \end{centering}
\end{figure}

The energy resolution of $(n,p)$ and $(p,n)$ experiments limits the detail with which GT strength fragmentation can be studied. High-resolution measurements using the $(^3\text{He},t)$ and $(d,{}^2\text{He})$ reactions yielded GT$_-$\,\cite{Fujita_EPJA13} and GT$_+$\,\cite{Frekers_PPNP57} strength distributions with energy resolutions of 30~keV and 150~keV, respectively. Figure~\ref{51V_GT} shows close agreement between the LSSM prediction for the GT$_+$ strength distribution and the $(d,{}^2\text{He})$ measurements for $^{51}$V.

The successful description of GT strength distributions in even–even and odd-$A$ nuclei provided a basis for extending the LSSM calculations to odd–odd nuclei~\cite{Langanke_PLB453}, for which experimental data are unavailable, and to low-lying excited states\,\cite{Langanke_PLB436,Langanke_PLB453}. In total, the LSSM calculations yielded GT$_-$ and GT$_+$ strength distributions for more than 100 nuclei with $45\le A\le 65$~\cite{Langanke_NPA673}. These distributions and the available experimental data were used to tabulate stellar weak-interaction rates ($e^\pm$ capture and $\beta^\pm$ decay) and neutrino energy-loss rates~\cite{Langanke_ADNDT79}, following the method of Fuller et al. and using the same temperature and density grid as in Refs.\,\cite{Fuller_APJS42,Fuller_APJ252,Fuller_APJS48}. The rates in Ref.\,\cite{Langanke_ADNDT79} are known as the LMP rates, after the authors' surnames. The earlier rates of Fuller et al. are known as the FFN rates. At present, the LMP rates are generally regarded as the most reliable for astrophysical applications.

At the same temperature and density, LMP electron-capture rates are almost always lower than FFN rates (see Fig.\,10 of Ref.~\cite{Janka_PhysRep442}). This difference persists after averaging over the nuclear composition of the core. Reference~\cite{Langanke_NPA673} attributed most of the discrepancy to the higher GT$_+$ strength centroids in the LSSM calculations relative to the independent-particle-model predictions. The centroid energies differ most for odd-$A$ and odd–odd nuclei because of the different treatment of the pairing energy, for which the independent-particle model used an empirical value. The LSSM calculations also account for GT$_+$ strength fragmentation and incorporate experimental data unavailable when Fuller et al. performed their calculations. Both effects contribute to the difference between the LMP and FFN capture rates.

    \begin{figure*}[t]
 \begin{centering}
 \includegraphics[trim={0 0 00 0}, width=0.8\textwidth,clip]{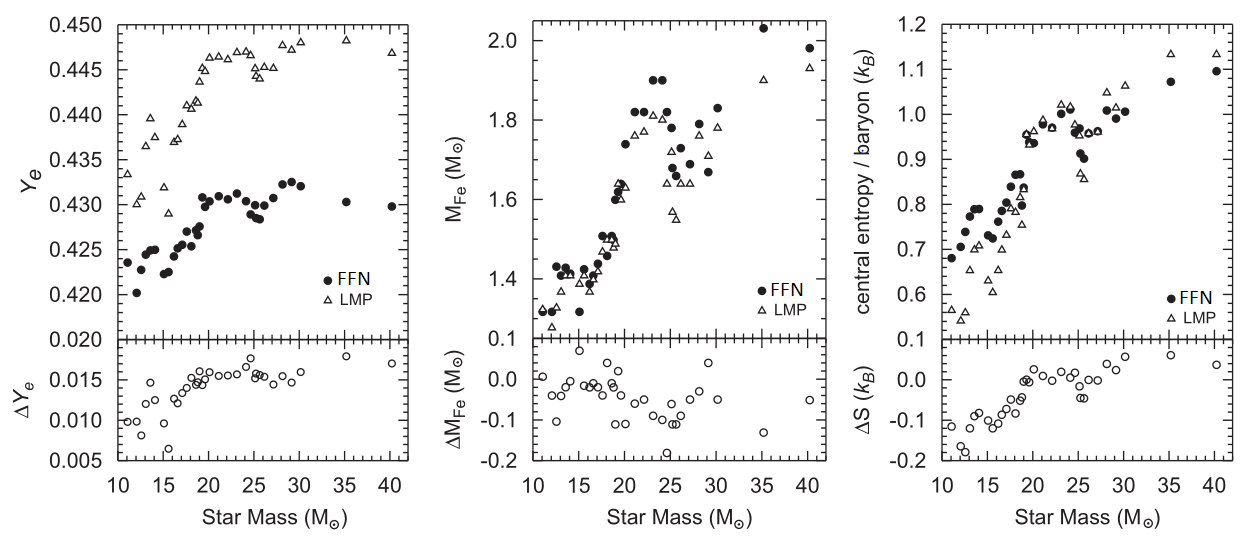}
\caption{Comparison of the central electron fraction $Y_e$, iron-core mass, and central entropy in presupernova models using FFN and LMP weak-interaction rates. Reprinted from~\cite{Janka_PhysRep442}.}
 \label{LMP_vs_FFN}
 \end{centering}
\end{figure*}

To assess how the LMP rates affect presupernova evolution, Refs.~\cite{Heger_PRL86,Heger_APJ560} repeated earlier simulations~\cite{Woosley_ApJS101}, replacing the FFN rates for $pf$-shell nuclei with LMP rates and retaining the other physical inputs wherever possible. Figure~\ref{LMP_vs_FFN} shows the effects on three quantities important for collapse dynamics, the central electron fraction $Y_e$ at the onset of collapse, the entropy, and the iron-core mass. The LMP rates yield a higher $Y_e$ for every stellar mass considered. The authors attributed this increase to reduced electron-capture rates and to $\beta^-$ decay, which the LSSM calculations showed can compete with electron capture during silicon burning. The same calculations showed that increasing matter density during collapse blocks $\beta^-$ decay.\,\footnote{The electron-gas Fermi energy ($\mu_e\sim \rho^{1/3}$) increases faster than the average $ Q $ value for $\beta^-$ decay, leading to blocking.}

The LMP rates generally yield a smaller iron-core mass. The reduction is largest for stars with $M> 20M_\odot$. For the more common supernova progenitors with $M< 20M_\odot$, it is about $0.05M_\odot$. The LMP rates also decrease the iron-core entropy in stars with $M< 20M_\odot$ and increase it in more massive stars. A lower (higher) entropy corresponds to a smaller (larger) fraction of free nucleons. Simulations with either set of weak-interaction rates predict $s\approx 1$ just before collapse, indicating a low abundance of free nucleons in the iron core.

Like the FFN calculations, LSSM-based calculations of stellar electron-capture rates use the Brink–Axel hypothesis to avoid explicit calculations of GT$_+$ strength functions for thermally excited nuclear states. The BAH alone omits nuclear deexcitation and therefore gives an incomplete description of the GT$_+$ strength function at finite temperature. The observed broadening of the GDR with increasing nuclear excitation energy provides evidence for a violation of the BAH in charge-neutral excitations~\cite{Santonocito_EPJA30}. A violation was also found in studies of the pygmy dipole resonance~\cite{Angell_PRC86}. LSSM calculations~\cite{Langanke_PLB436,Langanke_PLB453} tested the BAH for GT$_+$ transitions by calculating GT$_+$ strength distributions from the ground state and low-lying ($E_\text{exc}\lesssim 2$\,MeV) excited states of several iron-group nuclei. Comparison of these distributions showed that the BAH describes the global properties of the GT$_+$ strength function with good accuracy, including the resonance position, width, and total strength. It fails for individual low-energy transitions. Its use is therefore unjustified at low temperatures and densities when individual transitions contribute significantly. At high temperatures, the statistical ensemble includes excited nuclear states whose structure differs substantially from that of the ground state. In this regime, SMMC calculations show that violations of the BAH extend to global properties of the strength function [Fig.~\ref{60Ni_SMMC}]. LSSM calculations of GT$_+$ strength distributions from highly excited states of $sd$-shell nuclei in Ref.~\cite{Misch_PRC90} likewise show changes in global properties as the excitation energy increases.

LSSM-based stellar electron-capture rates also use the back-resonance method to include exoergic $\downarrow$-transitions from excited states. Together with the BAH, this method assumes that each highly excited parent state decays to a single daughter state connected to it by a resonance transition. This assumption restricts the number of negative-energy transitions included in the capture rate and underestimates their contribution. The Ikeda sum rule is therefore generally violated in this approximate treatment.

The need for reliable stellar electron-capture rates motivates the use of the thermal quasiparticle random-phase approximation (TQRPA), developed in Part I~\cite[Sec.~XI]{Dzhioev_PEPAN53_1} for charge-exchange excitations of hot nuclei. TQRPA calculates the temperature-dependent GT$_+$ strength function at both positive and negative transition energies, eliminating the need for the BAH. The statistical treatment of the nuclear many-body problem at finite temperature avoids an explicit sum over many thermally excited states. This substantially simplifies the calculations and facilitates their extension to heavy neutron-rich nuclei. The grand-canonical formulation yields strength distributions for hot nuclei that satisfy detailed balance. This treatment preserves the GT strength that is lost in the approximate LSSM treatment using back resonances.

\section{Electron-capture rates and cross sections for hot nuclei within the statistical approach}\label{sect:stat}

The preceding discussion identifies two approaches to calculating stellar weak-interaction rates for hot nuclei (see also the Introduction to Part~I). The first uses a Boltzmann-weighted average of the contributions from the ground and excited states of the parent nucleus. LSSM calculations provide the most complete implementation of this approach to date. The statistical approach, exemplified by the shell-model Monte Carlo technique, obtains the rates and cross sections from the temperature-dependent response function of a hot nucleus to an external perturbation operator.

For GT$_+$ transitions, the sum in Eq.~\eqref{EC_rate_gen}, with the state-to-state rates $\lambda^\mathrm{ec}_{if}$ given by Eq.~\eqref{lambda_if}, can be written in terms of the strength function,
\begin{multline}\label{EC_rate_St}
  \lambda^\mathrm{ec}(T,\rho Y_e)=\frac{\ln 2}{K}\sum_{if} p_i(T)  B_{if}(\mathrm{GT}_+)\Phi^\mathrm{ec}_{if}
  \\
  =\frac{\ln 2}{K}\int^{+\infty}_{-\infty} S_{\text{GT}_+}(E,T)\Phi^\text{ec}(E)dE.
\end{multline}
The temperature-dependent strength function for Gamow–Teller $p\to n$ transitions is defined by
\begin{equation}
   S_\mathrm{GT_+}(E,T) = \sum_{if} p_i(T)\frac{\bigl|\langle J_f\|\mathrm{GT_+}\| J_i\rangle\bigr|^2}{2J_i+1}\delta(E- E_{if}).
\end{equation}
Electron capture on a hot nucleus can proceed through transitions with positive or negative energy. The integral over the transition energy $E$ in Eq.~\eqref{EC_rate_St} therefore extends over the entire real axis. The phase-space integral $\Phi^\text{ec}(E)$ follows from Eq.~\eqref{phase_space_integral} by replacing the state-to-state transition energy $E_{if}$ with $E$.

In nuclear statistical equilibrium, all reactions mediated by the electromagnetic and strong interactions are in equilibrium with their inverse reactions. We therefore treat nuclei in stellar matter as open quantum systems in thermodynamic equilibrium with a thermal reservoir of photons and a particle reservoir of free protons and neutrons. The grand canonical ensemble describes these nuclei at temperature $T$, with proton and neutron chemical potentials $\mu_{p,n}$.

Substituting the TQRPA strength function for Gamow–Teller $p\to n$ transitions~[Eq.~131,  Part~I] into Eq.~\eqref{EC_rate_St} gives the electron-capture rate as a single sum,
\begin{multline}\label{EC_rate_TQRPA1}
  \lambda^{ec}(T,\rho Y_e) = \frac{\ln 2}{K}\,\sum_k\bigl[B_k(\text{GT}_+) \Phi^\mathrm{ec}(E^{(+)}_k)  \\ + \wt B_k(\text{GT}_+) \Phi^\mathrm{ec}(\wt E^{(+)}_k)\bigr],
\end{multline}
where $B_k$ ($\wt B_k$) and $E^{(+)}_k$ ($\wt E^{(+)}_k$) are the strength and energy, respectively, of the GT$_+$ transition to the nontilde (tilde) one-phonon state with $J^\pi=1^+$ [Eqs.~274 and 276, Part~I]. As in the ground-state rate, the sum runs only over final states. In the thermal case, both the transition strengths and the one-phonon spectrum depend on temperature. Applying detailed balance~[Eq.~275, Part~I] to Eq.~\eqref{EC_rate_TQRPA1} eliminates the tilde quantities and gives
\begin{multline}\label{EC_rate_TQRPA2}
  \lambda^{ec}(T,\rho Y_e) =  \frac{\ln 2}{K} \sum_k\bigl[B_k(\text{GT}_+) \Phi^\mathrm{ec}(E^{(+)}_k) \\
  + B_k(\text{GT}_-)\ex^{-\omega_k/T} \Phi^\mathrm{ec}(-E^{(-)}_k)\bigr].
\end{multline}
The second term expresses the deexcitation contribution in terms of GT$_-$ transitions and is analogous to the back-resonance contribution in shell-model calculations [Eq.\,\eqref{BR_contr}]. The phase-space integral in this term is evaluated at the negative of the GT$_-$ transition energy. The larger phase space available to the emitted neutrino can partly offset the suppression due to the Boltzmann factor $\ex^{-\omega_k/T}$.

The corresponding TQRPA cross section follows from Eq.~306 in Part~I by substituting the GT$_+$ strength function~[Eq.~131, Part~I] and applying detailed balance~[Eq.~275, Part~I],
\begin{multline}\label{EC_CrSect_TQRPA}
  \sigma(\varepsilon_e,T)=\frac{(G_\text{F}V_\text{ud})^2}{2\pi(\hbar c)^4}\left(\frac{\varepsilon_e}{p_ec}\right)F(Z,\varepsilon_e)
  \\
  \times\sum_k\Bigl[ B_k(\text{GT}_+)(\varepsilon_e - E^{(+)}_k)^2  \\ +  B_k(\text{GT}_-)\ex^{-\omega_k/T} (\varepsilon_e + E^{(-)}_k)^2\Bigr].
\end{multline}
For a given incident electron energy $\varepsilon_e$, each contribution is restricted to states with a nonnegative outgoing-neutrino energy. The electron-capture rate in Eq.~\eqref{EC_rate_TQRPA2} follows by integrating the cross section in Eq.~\eqref{EC_CrSect_TQRPA}, weighted by the electron flux determined by the distribution function $f(\varepsilon_e)$ [Eq.\,\eqref{rate_CrSect_T}].

Equations\,\eqref{EC_rate_TQRPA1} and \eqref{EC_CrSect_TQRPA}, together with the corresponding expressions for Fermi transitions, give the allowed contributions to the electron-capture rate and cross section in the long-wavelength approximation. In neutron-rich nuclei, partial or complete blocking of allowed $p\to n$ transitions makes it necessary to include forbidden transitions. Capture on these nuclei also occurs at electron energies high enough for the dependence of the $p\to n$ transition operators on the momentum transfer $q$ to become significant. To account for both forbidden transitions and the $q$ dependence of the operators, we express the rate in terms of the capture cross section for a hot nucleus,
\begin{align}\label{rate_CrSect_T}
  \lambda^\text{ec}(T,\rho Y_e) & = 2 \int\frac{d^3\bm p_e}{(2\pi\hbar)^3}\sigma(\varepsilon_e,T)v_ef(\varepsilon_e)
  \notag\\
  & =\frac{1}{\pi^2\hbar^3}\int_{m_ec^2}^\infty \sigma(\varepsilon_e,T)p^2_e f(\varepsilon_e)d \varepsilon_e,
\end{align}
where $v_e = p_ec^2/\varepsilon_e$ is the electron velocity and $d\varepsilon_e = v_e dp_e$. The temperature-dependent cross section $\sigma(\varepsilon_e,T)$ is the thermal average of the cross sections for individual initial nuclear states. It is expressed in terms of the spectral densities of the multipole operators of the nucleon current~[Eq.~297, Part~I]. In TQRPA, these spectral densities are determined by the reduced matrix elements of the multipole operators between the thermal vacuum and thermal one-phonon states~[Eq.~309, Part~I].

Other RPA-based formulations of the statistical approach have also been used to calculate stellar electron-capture rates, including rates for iron-group nuclei~\cite{Paar_PRC80,Fantina_PRC86,Niu_PRC83}. The finite-temperature (relativistic) random-phase approximation (FT(R)RPA) used in Refs.~\cite{Paar_PRC80,Fantina_PRC86,Niu_PRC83} neglects pairing correlations. In our view, the substantial effect of pairing correlations on the GT$_+$ strength distribution in both iron-group and heavier neutron-rich nuclei makes this approximation unsuitable for open-shell nuclei at low temperatures.

The FT(R)RPA calculations in Refs.~\cite{Paar_PRC80,Fantina_PRC86,Niu_PRC83} also omit the negative-energy states associated with nuclear deexcitation. In TQRPA, these states contribute to both the electron-capture cross section\,\eqref{EC_CrSect_TQRPA} and the rate\,\eqref{EC_rate_TQRPA2}. At finite temperature, detailed balance relates excitation and deexcitation strengths in inverse charge-exchange channels. Omitting the deexcitation strength violates this relation and makes the description thermodynamically inconsistent.\label{FTRPA_property}

\section{Parameters of nuclear models}\label{section_parameters}

In this paper and the next in the series, we use the TQRPA method presented in Part~I to obtain spectral densities and strength functions for hot nuclei. From these quantities, we calculate rates and cross sections for weak reactions on iron-group and neutron-rich nuclei under astrophysical conditions. We consider even–even nuclei, which dominate the nuclear composition of the stellar core because of their higher binding energies~\cite{Balasi_PPNP85}. The isotopes $^{54,56}$Fe are abundant early in collapse. Neutron-rich nuclei near the neutron shell closure at $N=50$ dominate at densities above $10^{10}\,\text{g\,cm}^{-3}$. We use two nuclear structure models. The first is based on the Hamiltonian of the quasiparticle–phonon nuclear model (QPM), whose parameters we fit separately for each nucleus to the available experimental data. In the second model, we derive the mean field and residual interaction self-consistently from a Skyrme interaction.

We describe how the QPM Hamiltonian parameters are chosen to accurately reproduce the positions of the GT$_+$ and GT$_-$ branches of the charge-exchange Gamow–Teller resonance built on the ground states of spherical nuclei. We also present quasiparticle random-phase approximation (QRPA) calculations of the GT$_+$ strength function in $^{56}$Fe using several Skyrme parameterizations. Agreement with experimental data and large-scale shell-model (LSSM) calculations supports the use of both models to describe the finite-temperature GT strength distributions  needed to calculate weak-reaction rates and cross sections.

\subsection{Parameters of the QPM Hamiltonian}\label{sect:QPM_int}

Separable multipole and spin-multipole forces are a characteristic feature of the quasiparticle–phonon nuclear model~\cite{Soloviev1989_ru,Voronov_PEPAN14,Vdovin_PEPAN16}. In QRPA calculations, these forces have proved effective for describing both charge-neutral multipole excitations~\cite{Vdovin_PEPAN14} and charge-exchange giant resonances~\cite{Kuzmin_YAF35_ru,Kuzmin_YAF58_ru}. We determined the QPM Hamiltonian parameters using the standard procedure~\cite{Vdovin_PEPAN14}. Protons and neutrons were assumed to move in a spherically symmetric Woods–Saxon single-particle potential. The diffuseness and radius of the potential followed the Chepurnov parameterization~\cite{Chepurnov_YadPhys6}. Charge-exchange transition energies depend on the differences between proton and neutron single-particle energies. We therefore paid particular attention to the depth parameter of the central potential, $V_0^\tau~(\tau=n,\,p)$. For each nucleus, we adjusted $V_0^\tau$ to reproduce the experimental nucleon separation energy $S^\mathrm{exp}_\tau$ using the relation~\cite{Pomorski_NPA624}
\begin{equation}
  S^\mathrm{th}_\tau = \Delta_\tau - \mu_\tau.
\end{equation}
We determined the pairing interaction strengths $G_{\tau}$~[Eq.~147, Part~I] by matching the pairing gap inferred from the binding energies of neighboring even and odd nuclei\,\footnote{We used the four-point formula for the pairing gap~\cite{Pomorski_NPA624}.} to the gap $\Delta_\tau$ obtained by solving the BCS equations at zero temperature [Eqs.~176, 182, and 183,  Part~I]. Nuclear binding energies and separation energies $S^\mathrm{exp}_\tau$ were taken from Ref.~\cite{Audi_NPA729}.

We determined the potential depth and pairing strength iteratively to reproduce $S_\tau$ and $\Delta_\tau$ simultaneously. The initial value of $V_0^\tau$ came from the Chepurnov parameterization. At each iteration, we calculated the Woods–Saxon single-particle energies using the program of Ref.~\cite{Gizzatkulov_1976}. We then adjusted the pairing interaction strength $G_\tau$ by solving the BCS equations to match the pairing gap $\Delta_\tau$ inferred from nuclear binding energies. We used the resulting chemical potential $\mu_\tau$ and pairing gap $\Delta_\tau$ to calculate $S^\mathrm{th}_\tau$ and compared it with $S^\mathrm{exp}_\tau$. We then shifted the potential depth $V_0^\tau$ by $S^\mathrm{th}_\tau - S^\mathrm{exp}_\tau$ and repeated the procedure. Convergence typically takes three or four iterations. Table~\ref{VO_gap} lists the resulting values of $V_0^\tau$ and $\Delta_\tau$ for the nuclei studied with the QPM.

With the fitted potential depths, we calculated the single-particle energies $E_{nlj}$ and wave functions using the program of Ref.~\cite{Gizzatkulov_1976}. The single-particle spectrum includes all discrete bound states and quasidiscrete states with high total angular momentum $j$. The quasidiscrete states are associated with the centrifugal barrier and, for protons, with the Coulomb barrier. For $^{54,56}$Fe, the calculated proton and neutron single-particle energies in the $pf$ shell are close to those inferred from stripping and pickup data in Refs.~\cite{Bespalova_IZV69_1,Bespalova_IZV69_5}.

\begin{table}
\caption{Depths of the central Woods–Saxon potential and pairing gaps for the nuclei studied with the QPM Hamiltonian.}
  \centering
  \begin{tabular}{ccccccc}
    \hline
    % after \\: \hline or \cline{col1-col2} \cline{col3-col4} ...
  \rule[-3mm]{0mm}{10mm}  & $^{54}$Fe&$^{56}$Fe & $^{76}$Ge & $^{78}$Ge & $^{80}$Ge & $^{82}$Ge \\ \hline\hline
  \rule[0mm]{0mm}{7mm}  $V^n_0$ (MeV)     & $-54.46$  &  $-51.90$ & $-48.49$ & $-47.50$ & $-46.85$  & $-45.90$  \\
  \rule[0mm]{0mm}{7mm}  $\Delta_n$ (MeV)  &  0             &  1.36        & 1.57        & $1.42$    &  1.35        &  0            \\
  \rule[0mm]{0mm}{7mm}  $V^p_0$  (MeV)    &  $-56.54$ &  $-57.19$ & $-59.81$  & $-59.85$& $-61.55$  &  $-63.42$ \\
  \rule[0mm]{0mm}{7mm}  $\Delta_p$ (MeV)  &  1.52        &  1.57        & 1.50        & 1.59        &  1.39       &  1.22       \\
    \hline
  \end{tabular}
 \label{VO_gap}
\end{table}

All calculations with the QPM Hamiltonian used separable residual forces~[Eq.~159, Part~I] with radial dependence $R_\lambda(r)=r^\lambda$. We determined the isoscalar and isovector coupling constants of the multipole and spin-multipole forces from qualitative estimates and experimental data. The initial estimates for $\chi^{(L\lambda)}_{0,1}$ and $\chi^{(\lambda)}_{0,1}$ followed the expressions in Refs.~\cite{Castel_PLB65} and \cite{Bes_PhRep16}, respectively. We refined these estimates where experimental data were available. For $^{54,56}$Fe, we adjusted the isovector coupling constant $\chi^{(01)}_1$ to reproduce the experimental centroid energies of the charge-exchange Gamow–Teller resonances~\cite{Ronnqvist_NPA563,ElKateb_PRC49,Rapaport_NPA410}. The fitted values of $\chi^{(01)}_1$ differ only slightly from the initial estimates and reproduce the centroid energies of both the GT$_+$ and GT$_-$ resonances in $^{54,56}$Fe simultaneously. This simultaneous agreement follows from the determination of the Woods–Saxon potential depths for protons and neutrons.

We used the measured giant dipole resonance energies in $^{54,56}$Fe~\cite{Norbury_AJPh31,Bowles_PRC24} to determine $\chi^{(1)}_1$. The resulting values were again close to the qualitative estimates. In all QPM calculations, we chose $\chi^{(1)}_0$ to eliminate admixtures of the spurious $1^-$ state associated with the violation of translational invariance~\cite{Petersen_PLB24}. The values of $\chi^{(01)}_1$, $\chi^{(1)}_1$, and $\chi^{(1)}_0$ obtained in this way for $^{54,56}$Fe agree well with the qualitative estimates. This agreement supports the use of the estimates for $\chi^{(L\lambda)}_{0,1}$ and $\chi^{(\lambda)}_{0,1}$ when experimental data are unavailable.

The QPM-QRPA calculations of GT$_\pm$ strength functions in $^{54,56}$Fe reported in Refs.~\cite{Dzhioev_BRAS72_ru,Dzhioev_PRC81} give total strengths of $S_-=12.7$ and $S_+=6.6$ for $^{54}$Fe and $S_-=17.0$ and $S_+=5.1$ for $^{56}$Fe. These values approximately satisfy the Ikeda sum rule $S_--S_+=3(N-Z)$, with small deviations due to the incomplete single-particle basis. The experimental strengths extracted from $(p,n)$ and $(n,p)$ charge-exchange data are substantially smaller. They are $S_-=7.5\pm0.7$~\cite{Anderson_PRC41} and $S_+=3.5\pm0.7$~\cite{Ronnqvist_NPA563} for $^{54}$Fe, and $S_-=9.9\pm2.4$~\cite{Rapaport_NPA410} and $S_+=2.9\pm0.3$~\cite{ElKateb_PRC49} for $^{56}$Fe. This overestimation is also found in other RPA calculations (see, for example, Refs.~\cite{Kuzmin_NPA486,Sarriguren_NPA716,Niu_PRC85,Bender_PRC65,Paar_PRC69}) and in shell-model calculations~\cite{Auerbach_NPA556,Caurier&Zuker_PRC50}, including those using the Monte Carlo method~\cite{Langanke&Dean_PRC52}.
%%%%%%%%%%%%%%%%%%%%%%%%%%%%%%%
\!\!\footnote{Within the resonance region, the difference between the measured charge-exchange GT strengths accounts for approximately half of the sum-rule value $S_--S_+=3(N-Z)$~\cite{Gaarde_NPA396,Bertsch_RPPh50}. Three possible mechanisms of GT-strength quenching have been discussed~\cite{Suhonen_FrPh5,Osterfeld_RevModPhys64}. (i) Mixing of particle–hole ($1p1h$) configurations with more complex configurations ($2p2h$, $3p3h$, and so on)~\cite{Bertch_PRC26} fragments the GT strength over a wide energy interval, including energies above the GT resonance, where the strength is difficult to detect. (ii) Coupling of $1p1h$ configurations to configurations involving excitation of the $\Delta(1232)$ isobar can shift part of the strength to the $\Delta$-excitation region ($\approx 300$~MeV)~\cite{Grotz_PLB132}. (iii) Meson-exchange currents can renormalize the axial-vector coupling constant $g_A$ in the nuclear medium~\cite{Rho_AnRNPPh34}.
Measurements of $(p,n)$~\cite{Wakasa_PRC55} and $(n,p)$~\cite{Yako_PLB615} reactions on $^{90}$Zr support the conclusion that configuration mixing is the main mechanism of GT-strength quenching (see also the review~\cite{Osterfeld_RevModPhys64}). Second-RPA calculations~\cite{Drozdz_PLB166} that include coupling between $1p1h$ and $2p2h$ configurations support this conclusion. QPM calculations~\cite{Kuzmin_JPhG10} show that quasiparticle–phonon coupling cannot shift GT strength to excitation energies above 30~MeV for central separable forces. Self-consistent RPA calculations with Skyrme interactions that include tensor terms show that coupling between GT states and spin-quadrupole $1^+$ states can also contribute to GT-strength quenching (see the review~\cite{Sagawa_PPNP76} and references therein). The size of this contribution depends on the tensor-interaction parameters~\cite{Cao_PRC100}, which vary over a wide range~\cite{Lesinski_PRC76}. The relative importance of the different quenching mechanisms remains unresolved~\cite{Suhonen_FrPh5}.}
%%%%%%%%%%%%%%%%%%%%%%%%%%%%%
We brought the calculated GT strengths into agreement with experiment using the universal quenching factor $q=0.74$ introduced in LSSM calculations\,\cite{MartinezPinedo_PRC53}. After multiplication by $q^2$, the QPM-QRPA values of $S_\pm$ given above agree well with the experimental data and the LSSM results~\cite{Caurier_NPA653}.\,\footnote{In Table~1 of Ref.~\cite{Caurier_NPA653}, the LSSM values of $S_+$ for $^{54,56}$Fe, multiplied by $(0.74)^2$, are 3.6 and 2.7, respectively. These values are close to the corresponding QPM-QRPA results quenched by the same factor.}
Following LSSM calculations\,\cite{Langanke_NPA673,Juodagalvis_NPA747,Sampaio_PLB511}, we account for quenching through the effective axial-vector coupling constant $g^*_{A}=0.74g_A$. This coupling enters the definition of the nucleon form factor $F_A$~[Eq.~292, Part~I] used in the calculations of stellar weak-interaction cross sections and rates. The coupling constant $g_A$ can also be included in the definition of the GT$_{\pm,0}$ operators~[Eqs.~303, 305, Part~I].

\begin{figure*}[t]
 \begin{centering}
 \includegraphics[width=0.6\textwidth]{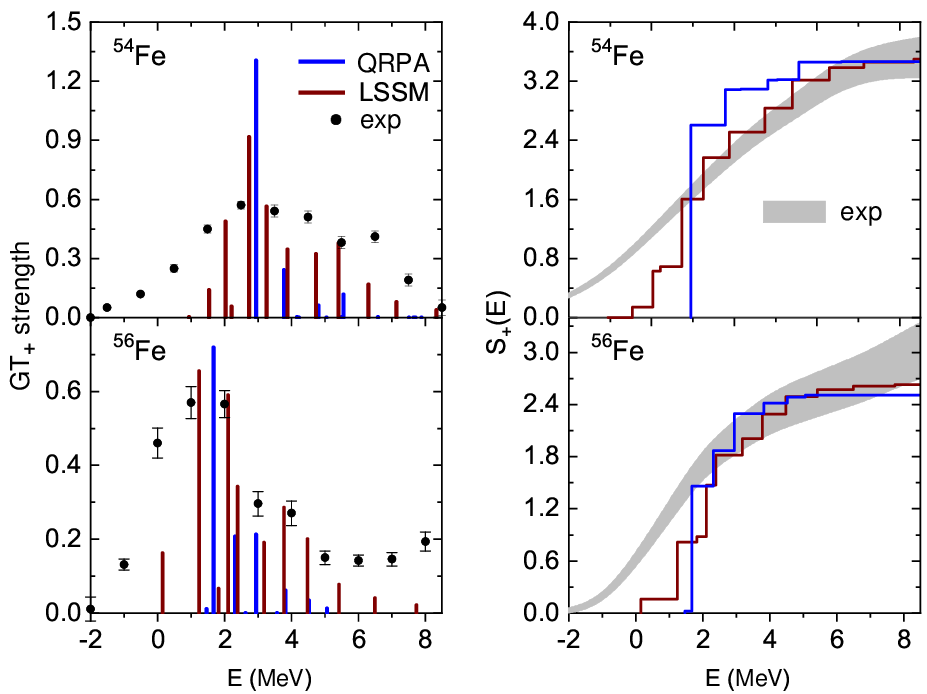}
\caption{On the left, experimental GT$_+$ strength distributions in $^{54,56}$Fe~\cite{Ronnqvist_NPA563,ElKateb_PRC49} are compared with QPM-QRPA and LSSM results. The horizontal axis gives the excitation energy of the daughter nucleus. For comparison, the QPM-QRPA distributions are scaled by a factor of 0.5. On the right, the running sums of the GT$_+$ strength are shown. The shaded region indicates the experimental uncertainty.}
 \label{GT_54Fe_56Fe_GrSt_QPM}
 \end{centering}
\end{figure*}

Figure~\ref{GT_54Fe_56Fe_GrSt_QPM} compares the QPM-QRPA~\cite{Dzhioev_PRC81} and LSSM~\cite{Caurier_NPA653} GT$_+$ strength distributions in $^{54,56}$Fe with experimental data~\cite{Ronnqvist_NPA563,ElKateb_PRC49}. Both calculations use the renormalized operator $\mathrm{GT}_+=q\bm\sigma t_+$ ($q=0.74$). The figure also shows the running sums $S_+(E)=\sum\limits_{i,\,E_i<E}B_i(\mathrm{GT}_+)$ for the theoretical and experimental distributions. The QPM-QRPA and LSSM calculations give very similar quenched total GT$_+$ strengths, in good agreement with experiment. The same conclusion holds for the total GT$_-$ strength. The QRPA treatment used here includes only Landau damping, which accounts for a relatively small part of the width of GT resonances. The QPM-QRPA calculations reproduce the resonance position. They miss the strength fragmentation, including the near-threshold GT$_+$ strength from transitions to low-lying $1^+$ states in the daughter nuclei $^{54,56}$Mn. LSSM calculations describe the fragmentation of the ground-state GT$_+$ strength more accurately.

\subsection{Skyrme interaction}\label{sect:Skyrme_int}

The QPM Hamiltonian requires a separate fit for each nucleus to reproduce the available experimental data, including nucleon separation energies and resonance energies, as accurately as possible. Predictions for neutron-rich nuclei without experimental data therefore remain uncertain. Such nucleus-by-nucleus fits also make the QPM unsuitable for global calculations of astrophysical rates and cross sections, which require averaging over tens to hundreds of nuclei. Self-consistent microscopic calculations are better suited to these applications because they derive both the mean-field potential and the residual interaction from the same effective nucleon–nucleon interaction.

To improve the predictive power of TQRPA for stellar weak-interaction rates, Refs.~\cite{Dzhioev_PRC94, Dzhioev_PhAN79, Dzhioev_PRC100} combined it with the Skyrme energy density functional approach to develop the Skyrme-TQRPA method. In self-consistent Skyrme calculations, the residual particle–hole interaction introduces no additional fit parameters. These calculations are therefore often used for global applications and are well suited to predictions for nuclei far from the valley of stability~\cite{Goriely_PRC88,Mustonen_PRC93, Ney_PRC102}. Skyrme calculations have successfully described the structure of charge-neutral~\cite{Vesely_PRC80,Gambacurta_EPJA52,Tselyaev_PRC94} and charge-exchange~\cite{Niu_PRC85,RocaMaza_PRC86,Wen_PRC89} resonances. They have also been used to study collective multipole excitations in hot nuclei~\cite{Sagawa_PLB146,Khan_NPA2004,Yuksel_PRC96,Yuksel_EPJA55}.

The Skyrme interaction is a phenomenological nucleon–nucleon interaction with parameters fitted to the properties of nuclear matter and the ground states of spherical nuclei. Skyrme-type interactions were introduced in the second half of the 1950s~\cite{Skyrme_PhylMag1,Skyrme_NuclPhys9}. They came into widespread use after Vautherin and Brink~\cite{Vautherin_PLB32,Vautherin_PRC5} first derived and solved the corresponding Hartree–Fock equations for spherical nuclei. The interaction is written as~\cite{Vautherin_PRC5,Bender_RevModPhys75}
\begin{align}\label{V_Skyrme}
v_\text{Sk}(\bm r_{12}) &= t_0(1+x_0\hat P_\sigma)\delta(\bm r_{12})
\notag\\
&+\frac12 t_1(1+x_1\hat P_\sigma)\bigl[\bm{ k'}^2\delta(\bm r_{12})+\delta(\bm r_{12})\bm{ k}^2\bigr]\notag\\&+
 t_2(1+x_2\hat P_\sigma)\bm{ k'}\cdot\delta(\bm r_{12})\bm{k}
 \notag\\
 &+\frac16 t_3(1+x_3\hat P_\sigma)\rho^\alpha\Bigl(\frac{\bm r_1+\bm r_2}{2}\Bigr)\delta(\bm r_{12})
 \notag\\
 &+iW_0(\bm{\sigma}_1+\bm{\sigma}_2)\cdot\bm{k'}\times\delta(\bm r_{12})\bm{k},
\end{align}
where $t_0$, $t_1$, $t_2$, $t_3$, $x_0$, $x_1$, $x_2$, $x_3$, $\alpha$, and $W_0$ are the interaction parameters. The spin-exchange operator is $\hat P_\sigma =\frac12(1+\bm{\sigma_1}\!\cdot\!\bm{\sigma_2})$. The operator $\bm{ k} = (\bm\nabla_1-\bm\nabla_2)/2i$ acts to the right, and $\bm{ k'} = -(\bm\nabla_1-\bm\nabla_2)/2i$ acts to the left. The first term in Eq.~\eqref{V_Skyrme} gives the momentum-independent central interaction. The second and third terms give its momentum-dependent part. The fourth term accounts for the influence of surrounding nucleons through its density dependence, and the fifth gives the spin–orbit interaction. The zero range of the Skyrme interaction substantially simplifies its use. Additional terms in Eq.~\eqref{V_Skyrme} extend its applicability from nuclei and nuclear matter to neutron stars~\cite{Stone_PPNP58}. Ambiguities in fitting the parameters have led to hundreds of Skyrme parameterizations~\cite{Dutra_PRC85}.

To assess sensitivity to the choice of interaction, we performed Skyrme-TQRPA calculations with four parameterizations (SLy4, SGII, SkM$^*$, and SkO'). SLy4~\cite{Chabanat_NPA635} is widely used to describe properties such as binding energies and radii in stable and exotic medium-mass and heavy nuclei. SGII~\cite{Giai_PLB379} has successfully described spin and spin–isospin excitations in spherical and deformed nuclei. SkM$^*$~\cite{Bartel_NPA386} is an early Skyrme parameterization. In some calculations, we use SkO'~\cite{Reinhard_PRC60}, which gives an effective nucleon mass $m^*\approx m$.

For the Skyrme calculations, we obtained the single-particle energies and wave functions using the spherical Hartree–Fock module of the Fortran code in Ref.~\cite{Colo_CPhC184}. We discretized the single-particle continuum by diagonalizing the Hamiltonian in a harmonic-oscillator basis with 12 shells and truncated the resulting spectrum at 50~MeV. As in the QPM-QRPA calculations, we treated pairing in Skyrme-TQRPA using the BCS Hamiltonian. We determined the pairing interaction strengths $G_{p,n}$ from the binding energies of neighboring even and odd nuclei, obtaining the same gaps $\Delta_{p,n}$ as in the QPM calculations. The BCS equations included single-particle levels up to 15~MeV above the Fermi level.

For open-shell nuclei and calculations that couple simple and complex configurations, the computational cost of self-consistent Skyrme calculations rises rapidly with the size of the configuration space. In hot nuclei, thermal smearing of the Fermi surface further increases the number of configurations of two thermal quasiparticles that contribute to one-phonon states. With separable forces in the QPM, the dimension of the reduced system of equations is independent of the size of the configuration space. References~\cite{Giai_PRC57,Sever_PRC66} combined this advantage with self-consistent Skyrme calculations by expanding the residual Landau–Migdal interaction derived from Skyrme interactions in separable terms~\cite{Bertsch_PhRep18,Krewald_NPA281}. This approach makes calculations in large configuration spaces tractable because the dimension of the reduced system is set by the number of terms in the separable expansion.

Following Ref.~\cite{Giai_PRC57}, we approximate the Skyrme residual particle–hole interaction by a Landau–Migdal interaction~[Eq.~148, Part~I]. Reference~\cite{Giai_PLB379} gives the density-dependent Landau parameters in terms of the Skyrme interaction parameters. The accuracy of this approximation to the full Skyrme residual interaction was assessed in Refs.~\cite{Giai_PRC57,Sever_PRC66}. These studies found that the simplified Landau–Migdal interaction~[Eq.~148, Part~I] reproduces self-consistent Skyrme-RPA results for isoscalar and isovector excitation modes with good accuracy. Reference~\cite{Sever_JPhConf267} reached similar conclusions for charge-exchange Gamow–Teller and spin-dipole excitations.

\begin{table*}
\caption{Landau parameters in infinite symmetric nuclear matter at $\rho=0.16\,\text{fm}^{-3}$ for the Skyrme parameterizations used here.}
\centering
\label{Landau_param}
\begin{tabular}{ccccccc}
\hline\noalign{\smallskip}
 &  $N^{-1}_0~(\text{MeV\,fm}^3)$ & $m^*/m$ & $F_0$ & $F'_0$ & $G_0$ &  $G'_0$  \\

\noalign{\smallskip}\hline\hline\noalign{\smallskip}
SkM$^*$~\cite{Bartel_NPA386} &  194.6  & ~0.789~  & ~$-0.232$~  & ~0.927~  & ~$-0.296$~  & ~0.316~ \\
SLy4~\cite{Chabanat_NPA635}  &  221.2  & 0.694  & $-0.271$  & 0.811  & 1.110     & $-0.137$  \\
SGII~\cite{Giai_PLB379}      &  195.9  & 0.784  &  $-0.212$ & 0.721    & 0.006   & 0.499 \\
SkO'~\cite{Reinhard_PRC60}   &  171.3  & 0.896  &  $-0.102$  &  1.329  & $-1.609$ &  0.793   \\
\noalign{\smallskip}\hline
\end{tabular}
\end{table*}

Table~\ref{Landau_param} lists the Landau parameters for the selected Skyrme parameterizations in infinite symmetric nuclear matter at the reference saturation density $\rho=0.16\,\text{fm}^{-3}$. The parameter $G'_0$ largely determines the properties of spin–isospin excitations in nuclei. Existing Skyrme parameterizations give a wide range of values for $G'_0$ (see, for example, Fig.~2 in~\cite{Niu_PRC85}). The parameterizations used here span a substantial part of this range, allowing us to estimate the uncertainty associated with the choice of Skyrme parameterization.

As shown in Ref.~\cite{Giai_PRC57} (see also Sec.~VI in Part~I), Gaussian quadrature represents the matrix elements of the Landau–Migdal interaction~[Eq.~148, Part~I] as a sum of $N$ separable terms~[Eq.~149, Part~I]. The resulting Hamiltonian generalizes the single-term separable form of the QPM Hamiltonian to $N$ terms ($N=40$ in all numerical calculations). With this interaction, the TQRPA equations reduce to a secular equation with a matrix dimension of $\sim N$. This reduction simplifies calculations in large configuration spaces and makes it possible to treat many nuclei. Appendices~B and~C of Part~I derive the Skyrme-TQRPA equations for charge-neutral and charge-exchange excitations in a hot nucleus using a separable Landau–Migdal residual interaction.

\begin{figure}[t]
 \begin{centering}
 \includegraphics[width=0.99\columnwidth]{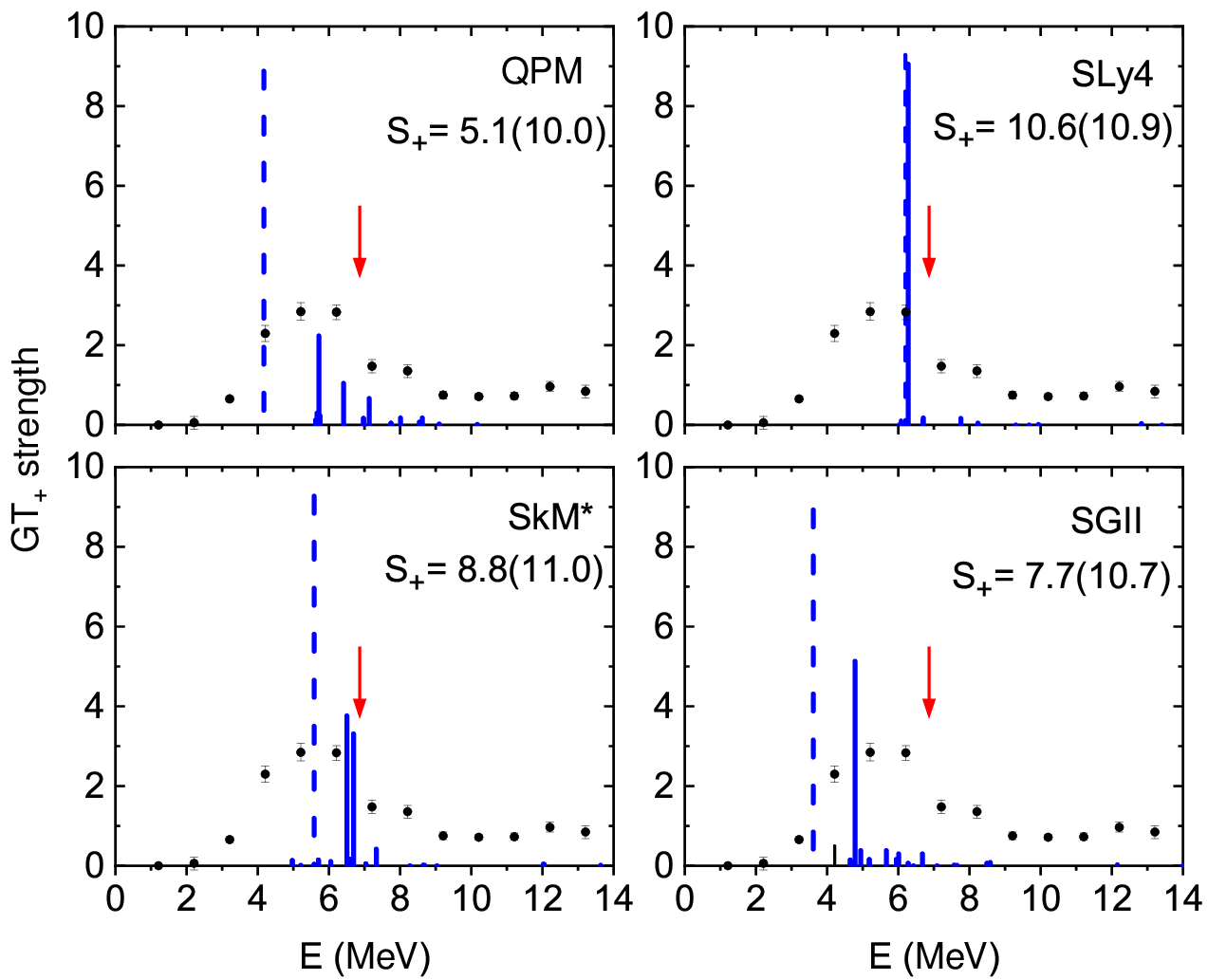}
\caption{Comparison of experimental GT$_+$ strength distributions in $^{56}$Fe~\cite{ElKateb_PRC49} with QPM-QRPA~\cite{Dzhioev_PRC81} and Skyrme-QRPA~\cite{Dzhioev_PhAN79} results. Transition energies are measured relative to the ground state of the parent nucleus $^{56}$Fe. Solid (dashed) peaks show the QRPA (BCS) results. The total strength $S_+$ is given without quenching, with the BCS value in parentheses. For comparison, the experimental distributions are multiplied by a factor of 5. The arrow marks the LSSM centroid of the GT$_+$ strength distribution~\cite{Caurier_NPA653}.}
 \label{GT_56Fe_GrSt_QPM_Skyrme}
 \end{centering}
\end{figure}

Figure~\ref{GT_56Fe_GrSt_QPM_Skyrme} shows QRPA GT$_+$ strength distributions from the ground state of $^{56}$Fe obtained with the QPM Hamiltonian and several Skyrme parameterizations with separable residual interactions. Figure~\ref{GT_54Fe_56Fe_GrSt_QPM} uses the daughter-nucleus excitation energy. Figure~\ref{GT_56Fe_GrSt_QPM_Skyrme} uses the transition energy measured relative to the parent ground state. We calculated the strength functions with the unquenched operator $\mathrm{GT}_+=\bm\sigma t_+$.
For comparison with theory, the experimental data are multiplied by a factor of~5. The arrow marks the centroid energy of the LSSM GT$_+$ distribution.\,\footnote{We obtained the GT$_+$ centroid energy (6.81~MeV) from Table~1 of Ref.~\cite{Caurier_NPA653} by adding the daughter–parent mass difference $M(^{56}\mathrm{Mn}) - M(^{56}\mathrm{Fe})=4.21$~MeV.} The QRPA calculations with different Skyrme parameterizations yield GT$_+$ strength distributions with similar structures. Most of the strength is concentrated in a resonance peak associated with the particle–hole transition $1f^p_{7/2}\to 1f^n_{5/2}$. The peak position varies with the parameterization, with deviations of at most 1~MeV from the experimental maximum. The SLy4 and SkM$^*$ calculations reproduce the LSSM centroid energy well. Both QPM-QRPA and Skyrme-QRPA miss the GT$_+$ strength fragmentation observed in experiment.

The total GT$_+$ strength $S_+$ varies by about a factor of two among the QRPA calculations. The QPM Hamiltonian gives the lowest value, $S_+=5.1$. We obtain the highest value, $S_+=10.6$, with SLy4. To investigate this difference, Ref.~\cite{Dzhioev_PhAN79} also calculated GT$_+$ distributions in the BCS approximation, omitting the residual particle–hole interaction. Figure~\ref{GT_56Fe_GrSt_QPM_Skyrme} also shows these results. The BCS values of $S_+$ vary little across the models, and the strength is concentrated in a single peak whose energy is set primarily by the difference between the single-particle energies of the $1f^p_{7/2}$ and $1f^n_{5/2}$ levels. The BCS and QRPA distributions show that the particle–hole interaction shifts the GT$_+$ strength to higher energies and reduces its total value. Larger shifts are accompanied by stronger reductions. In the QPM calculations, the residual interaction gives the largest reduction in GT$_+$ strength, by nearly a factor of two, together with the largest energy shift and fragmentation. The shift and reduction are smallest for SLy4, which also gives the smallest Landau parameter $G'_0$ among the Skyrme parameterizations considered [Table~\ref{Landau_param}]. We use the same quenching factor, $q=0.74$, for all Skyrme parameterizations in the subsequent calculations of weak-reaction cross sections and rates. This choice allows a consistent comparison with LSSM results and an assessment of the spread in TQRPA predictions associated with the choice of nuclear Hamiltonian parameters.

\begin{figure}[t]
 \begin{centering}
 \includegraphics[width=0.99\columnwidth]{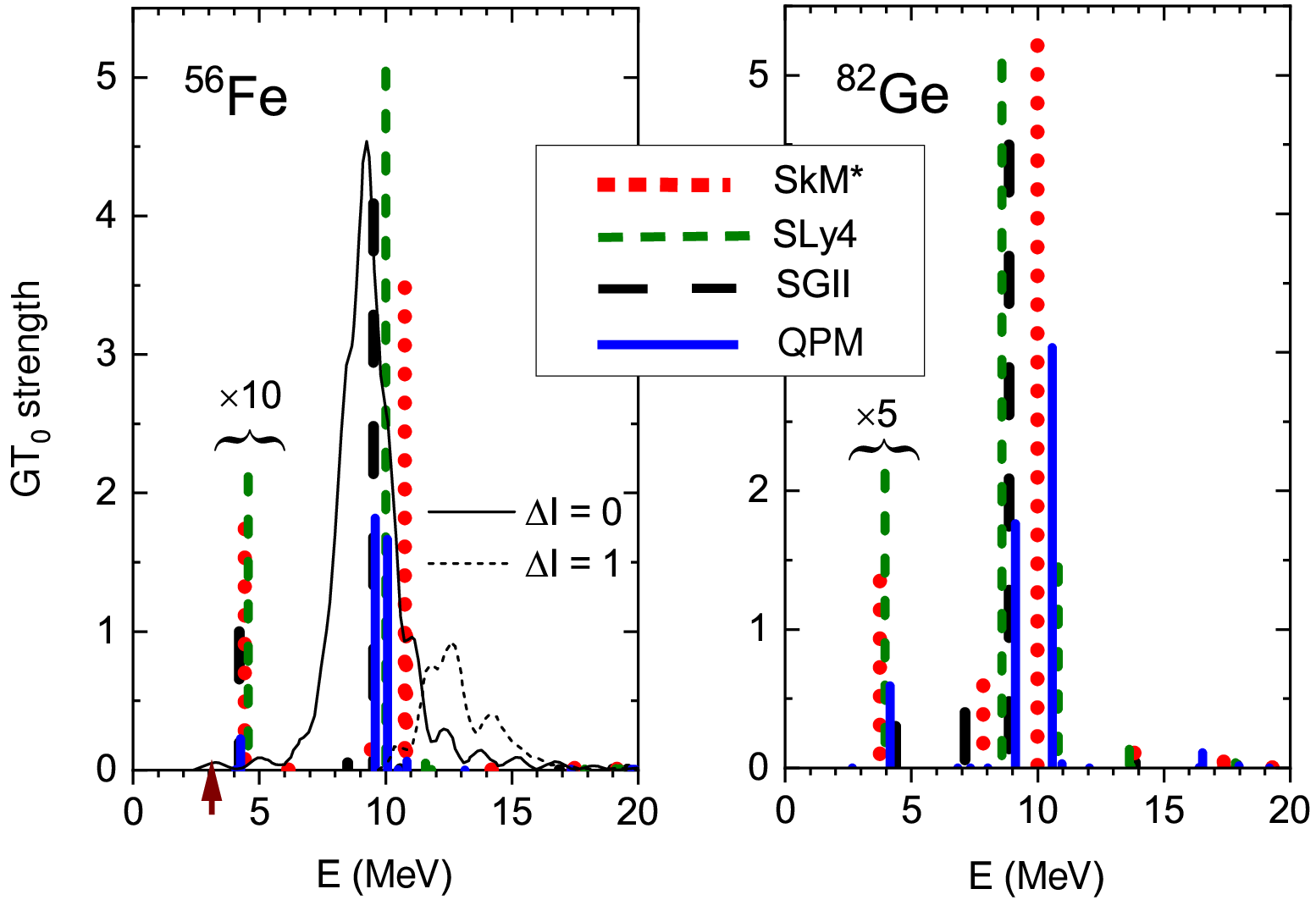}
\caption{GT$_0$ strength distributions from the ground states of $^{56}$Fe and $^{82}$Ge, calculated within QRPA using different Skyrme parameterizations and the QPM Hamiltonian. The operator $\mathrm{GT}_0=g^*_A\bm\sigma t_0$ includes the renormalized axial-vector coupling $g_A^*=0.74 g_A$. For $^{56}$Fe, the QRPA results are compared with LSSM results~\cite{Sampaio_PLB529} that include the $I=0$ and $I=1$ isospin components. For comparison, the low-lying QRPA peaks are multiplied by the factors indicated in the figure, and the LSSM results for $^{56}$Fe are multiplied by a factor of~3.5. The arrow for $^{56}$Fe marks the observed energy of the lowest $1^+$ state ($E_\mathrm{exp}(1^+_1)=3.12\,\text{MeV}$)~\cite{Junde_NDSh112}, which sets the threshold for the GT$_0$ contribution to inelastic neutrino scattering.}
 \label{GT0_GrSt}
 \end{centering}
\end{figure}

The choice of Hamiltonian parameters also affects the strength distribution of charge-neutral Gamow–Teller (GT$_0$) transitions, which dominate inelastic scattering of low-energy neutrinos. Figure~\ref{GT0_GrSt} shows QRPA results for $^{56}$Fe and $^{82}$Ge obtained with three Skyrme parameterizations and the QPM Hamiltonian. All the calculations give similar GT$_0$ distributions. In both nuclei, most of the strength lies near the resonance at $E\approx10$~MeV, and a small fraction lies at lower energies, $E\approx 4$~MeV. The QRPA calculations identify the GT$_0$ resonance in $^{56}$Fe as a superposition of neutron and proton spin-flip transitions $1f_{7/2}\to1f_{5/2}$. The low-lying peak corresponds to the neutron transition $2p_{3/2}\to2p_{1/2}$. In $^{82}$Ge, the neutron subshells $2p_{3/2,1/2}$, $1f_{7/2,5/2}$, and $1g_{9/2}$ are filled. The proton transition $1f_{7/2}\to1f_{5/2}$ and the neutron transition $1g_{9/2}\to1g_{7/2}$ therefore dominate the resonance, and the proton transition $2p_{3/2}\to2p_{1/2}$ produces the low-lying peak. In $^{56}$Fe, the QRPA calculations reproduce the GT$_0$ resonance position obtained in LSSM calculations~\cite{Sampaio_PLB529}. Reference~\cite{Dzhioev_PhAN74_ru} found similarly good agreement for $^{54}$Fe. The large LSSM configuration space also yields appreciable GT$_0$ strength fragmentation and broadening that these QRPA calculations miss. The QRPA calculations predict similar energies for the lowest $1^+$ state in $^{56}$Fe, all somewhat above both the LSSM and experimental energies.

\begin{table}[t!]
\begin{center}
    \caption{Total GT$_0$ strength in $^{56}$Fe and $^{82}$Ge, $S_0 =\sum_i S_i(\mathrm{GT}_0)$, from QRPA calculations. Values obtained without the residual interaction are given in parentheses.}
  \begin{tabular}{ccccc}
    \hline\noalign{\smallskip}
      & SGII~~ & SkM*~~ & SLy4~~ & QPM \\
    \noalign{\smallskip}\hline\hline\noalign{\smallskip}
    $^{56}$Fe~~~  & 4.3 (5.1)~~~  & 4.9 (5.5)~~~ & 5.4 (5.5)~~~ & 3.6 (5.0)   \\
   \noalign{\smallskip}\noalign{\smallskip}
    $^{82}$Ge~~~  & 5.1 (5.9)~~~  & 6.3 (7.1)~~~ & 7.2 (7.3)~~~ & 5.2 (7.0)   \\
     \hline
  \end{tabular}
 \label{total_GT0_strength}
 \end{center}
\end{table}

Table~\ref{total_GT0_strength} lists the total GT$_0$ strength in $^{56}$Fe and $^{82}$Ge with and without the residual particle–hole interaction. As for GT$_+$ transitions, the residual interaction reduces the total GT$_0$ strength, and the reduction increases with the strength of the spin–isospin interaction. In QPM-QRPA, strong particle–hole correlations reduce the total GT$_0$ strength by about 25\%. Among the Skyrme parameterizations, SGII gives the largest reduction. The residual interaction has an even greater effect on the strength of the low-lying peak at $E\approx 4$~MeV. In our calculations without particle–hole correlations, the strength of this peak is nearly independent of the Hamiltonian parameters. A strong residual interaction substantially reduces it, so the QPM-QRPA and SGII calculations give a weaker peak than the SLy4 and SkM$^*$ calculations.

QRPA calculations accurately reproduce GT resonance positions using either the separable forces of the QPM Hamiltonian or Landau–Migdal interactions whose parameters are derived from the Skyrme interaction. The QRPA treatment used here misses the GT strength fragmentation in cold nuclei found in LSSM calculations. This limitation is of secondary importance for the stellar lepton–nucleus cross sections and rates. As shown below, at lepton energies below the GT resonance, weak reactions on hot nuclei are dominated by thermally unblocked low-energy and negative-energy transitions from excited nuclear states. The thermodynamically consistent TQRPA treatment predicts greater strength for these transitions than LSSM calculations based on the Brink–Axel hypothesis and the back-resonance method.

\section{Electron capture on iron-group nuclei}\label{sect:ec_iron}

\begin{figure*}[t]
 \begin{centering}
 \includegraphics[width=0.7\textwidth]{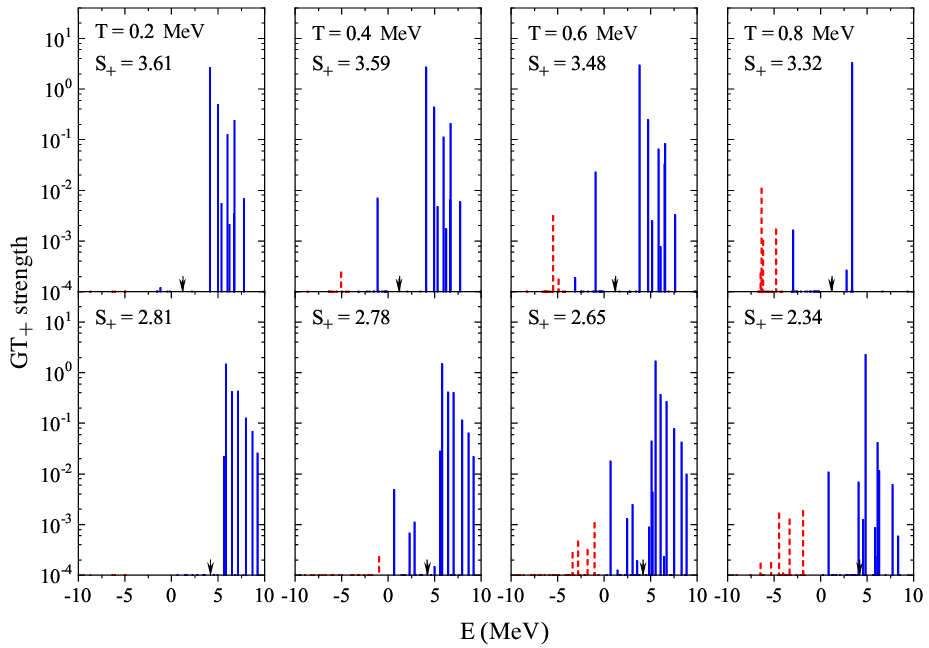}
\caption{GT$_+$ strength distributions for $^{54}$Fe (upper panels) and $^{56}$Fe (lower panels) as functions of transition energy at several temperatures. Solid (dashed)  peaks show transitions to nontilde (tilde) thermal one-phonon states. $S_+$ denotes the total GT$_+$ strength. The arrows mark the zero-temperature threshold $Q=M_f-M_i$, where $M_{i,f}$ are the masses of the parent and daughter nuclei. The values are $Q(^{54}\mathrm{Fe})=1.21~\text{MeV}$ and $Q(^{56}\mathrm{Fe})=4.21~\text{MeV}$.}
 \label{GT_54Fe_56Fe_Temp_QPM}
 \end{centering}
\end{figure*}

Temperature modifies the GT$_+$ strength distribution relevant to stellar electron capture on iron-group nuclei. For $^{54,56}$Fe, several TQRPA implementations have been used to calculate the GT$_+$ strength function at different temperatures~\cite{Dzhioev_AYSS2008,Dzhioev_BRAS72_ru,Dzhioev_PRC81,Dzhioev_PrSc100,Dzhioev_PhAN79,Dzhioev_PRC100}. Figure~\ref{GT_54Fe_56Fe_Temp_QPM} shows the QPM-TQRPA results~\cite{Dzhioev_PRC81}. TQRPA satisfies the Ikeda sum rule [Sec.~XI, Part~I]. The total GT$_+$ strength varies with temperature. This variation is weak for iron-group nuclei and can be substantial for neutron-rich nuclei, as shown in Sec.~\ref{unblocking_mechanisms}.

Three effects drive the evolution of the GT$_+$ strength function with temperature in TQRPA.
\begin{enumerate}
  \item At low temperatures, a GT$_+$ transition requires breaking a proton Cooper pair, which costs additional energy. This energy decreases as the temperature rises and vanishes for $T>T_\mathrm{cr}$ ($T_\mathrm{cr}\approx 0.8~\text{MeV}$).

  \item Thermal smearing of the neutron and proton Fermi surfaces reduces the magnitudes of the particle–hole matrix elements of the residual interaction.\,\footnote{In the secular equation (Eq.~C9 in Part~I), the particle–hole matrix elements contain the factor $1-y_{j_p}^2-y_{j_n}^2$, which decreases with temperature.} For a repulsive proton–neutron interaction, this reduction lowers the energies of particle–hole $p\to n$ transitions.

  \item Thermal smearing creates vacancies in closed neutron subshells and thereby unblocks GT$_+$ transitions that are Pauli blocked in the ground state. Thermal excitation of protons to higher-lying single-particle levels also opens GT$_+$ transitions from those levels.
\end{enumerate}

\begin{figure}[t]
 \begin{centering}
 \includegraphics[width=0.99\columnwidth]{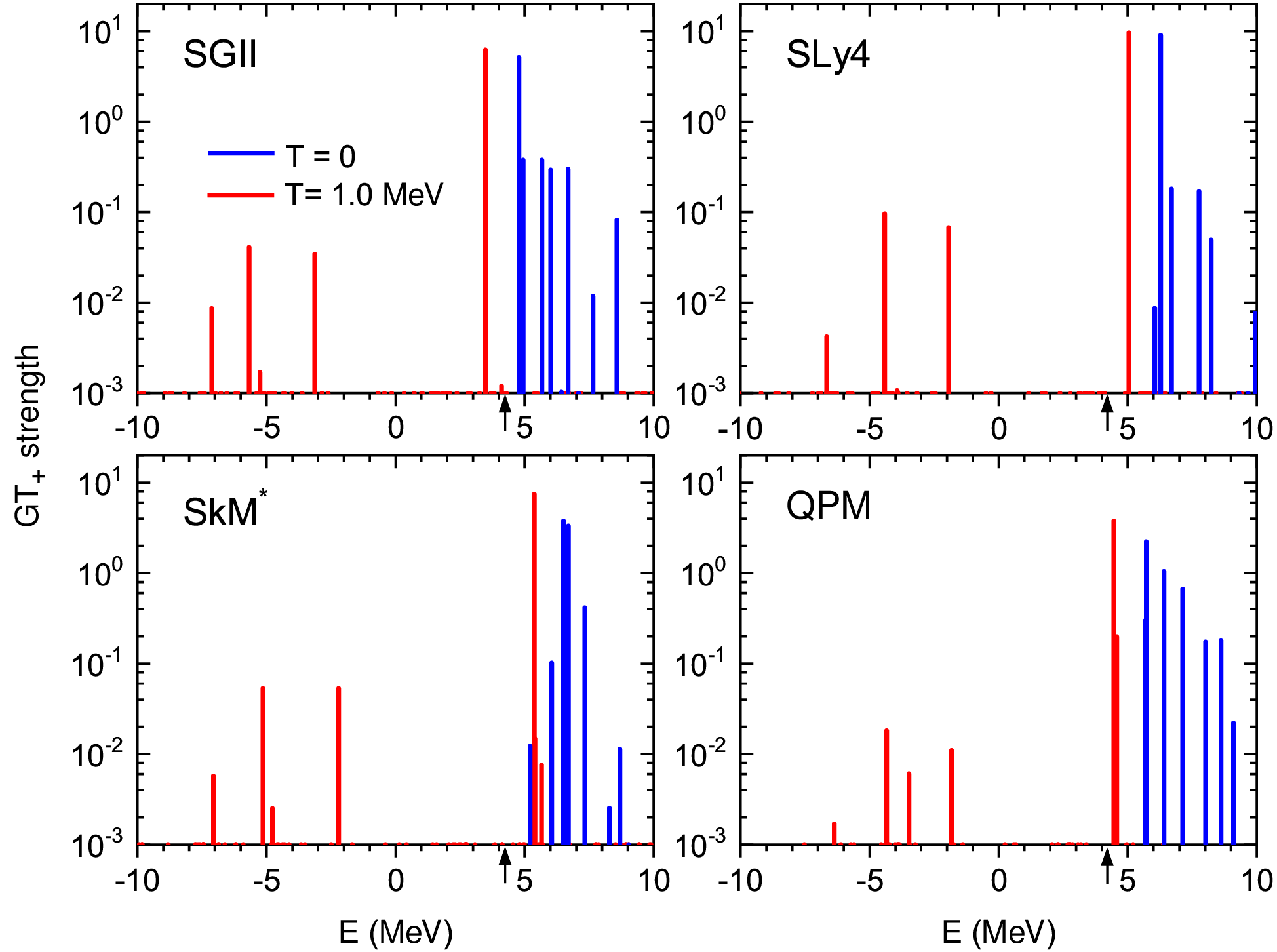}
\caption{GT$_+$ strength distributions in $^{56}$Fe from different (T)QRPA calculations for the ground state ($T=0$) and at $T=1.0$\,MeV. As in Fig.~\ref{GT_54Fe_56Fe_Temp_QPM}, the distributions are plotted against the transition energy. The arrows mark the ground-state mass difference ($Q=4.21$~MeV).}
 \label{GT_56Fe_QPM_Skyrme}
 \end{centering}
\end{figure}

In the strength function for $\uparrow$-transitions (positive-energy transitions), the first two effects lower the GT$_+$ resonance energy, indicating a violation of the Brink–Axel hypothesis in TQRPA. Figure~\ref{GT_56Fe_QPM_Skyrme} illustrates this violation by comparing the ground-state GT$_+$ strength function of $^{56}$Fe with that at $T=1.0$~MeV, calculated with the QPM Hamiltonian and several Skyrme parameterizations~\cite{Dzhioev_PhAN79}. All TQRPA variants predict a decrease in the resonance energy.
As the temperature approaches $T_\text{cr}$, the decrease is governed primarily by the ground-state proton pairing gap $\Delta_p$ [Table~\ref{VO_gap}]. In all TQRPA calculations, raising the temperature to 1.0~MeV lowers the GT$_+$ resonance energy by 1.5~MeV in $^{56}$Fe and by 1.1~MeV in $^{54}$Fe. For some Skyrme parameterizations, the disappearance of pairing correlations shifts the resonance below the ground-state capture threshold. This occurs for $^{56}$Fe with SGII.
Other approaches that do not explicitly use the BAH also predict a decrease in GT$_+$ resonance energy with temperature. These include shell-model Monte Carlo calculations~\cite{Radha_PRC56} [Fig.~\ref{60Ni_SMMC}] and relativistic TRPA calculations~\cite{Niu_PRC83}.

Figures~\ref{GT_54Fe_56Fe_Temp_QPM} and~\ref{GT_56Fe_QPM_Skyrme} show that the GT$_+$ strength function also develops new components as the temperature rises. The third thermal effect unblocks $p\to n$ transitions from excited nuclear states.\,\footnote{In the superoperator formalism, transitions from thermally excited nuclear states arise from configurations of two thermal quasiparticles that contain at least one tilde quasiparticle. These configurations are
$\beta^\dag_{j_p}\widetilde\beta^\dag_{\bar{\jmath}_n}$, $\widetilde\beta^\dag_{\bar{\jmath}_p}\beta^\dag_{j_n}$, and $\widetilde\beta^\dag_{\bar{\jmath}_p}\widetilde\beta^\dag_{\bar{\jmath}_n}$ [Sec.~VII, Part~I].}
Some of these transitions have positive energies and contribute strength below the ground-state reaction threshold $Q$. Their appearance and increasing strength with temperature also indicate a violation of the BAH. A similar thermal enhancement of the low-energy GT$_+$ strength is found in SMMC calculations~\cite{Radha_PRC56} [Fig.~\ref{60Ni_SMMC}] and relativistic TRPA calculations~\cite{Niu_PRC83}.

Another group of thermally unblocked GT$_+$ transitions contributes to the negative-energy region ($E<0$) of the strength function. These $\downarrow$-transitions originate from excited states of the parent nucleus. In iron-group nuclei, the increase in strength at negative energies comes mainly from the particle–particle transitions $2p^p_{3/2}\to 2p^n_{3/2,1/2}$ and the hole–hole transition $1f^p_{7/2}\to 1f^n_{7/2}$. For $^{54,56}$Fe, these transition energies lie below the effective threshold $\Delta_{np}=\Delta\mu_{np} + \Delta M_{np}$ and correspond to excitations of negative-energy (tilde) thermal phonons.\,\footnote{The effective charge-exchange threshold $\Delta_{np}$ shifts the transition energies, so nontilde and tilde states do not necessarily correspond to $\uparrow$- and $\downarrow$-transitions, respectively [Eq.~135 in Part~I].} Detailed balance [Eq.~275, Part~I] relates the strength of these negative-energy $p\to n$ transitions to that of the inverse positive-energy $n\to p$ transitions through the Boltzmann factor. The strength thus increases with temperature, as shown in Fig.~\ref{GT_54Fe_56Fe_Temp_QPM}.

\begin{figure*}[t]
 \begin{centering}
 \includegraphics[width=0.7\textwidth]{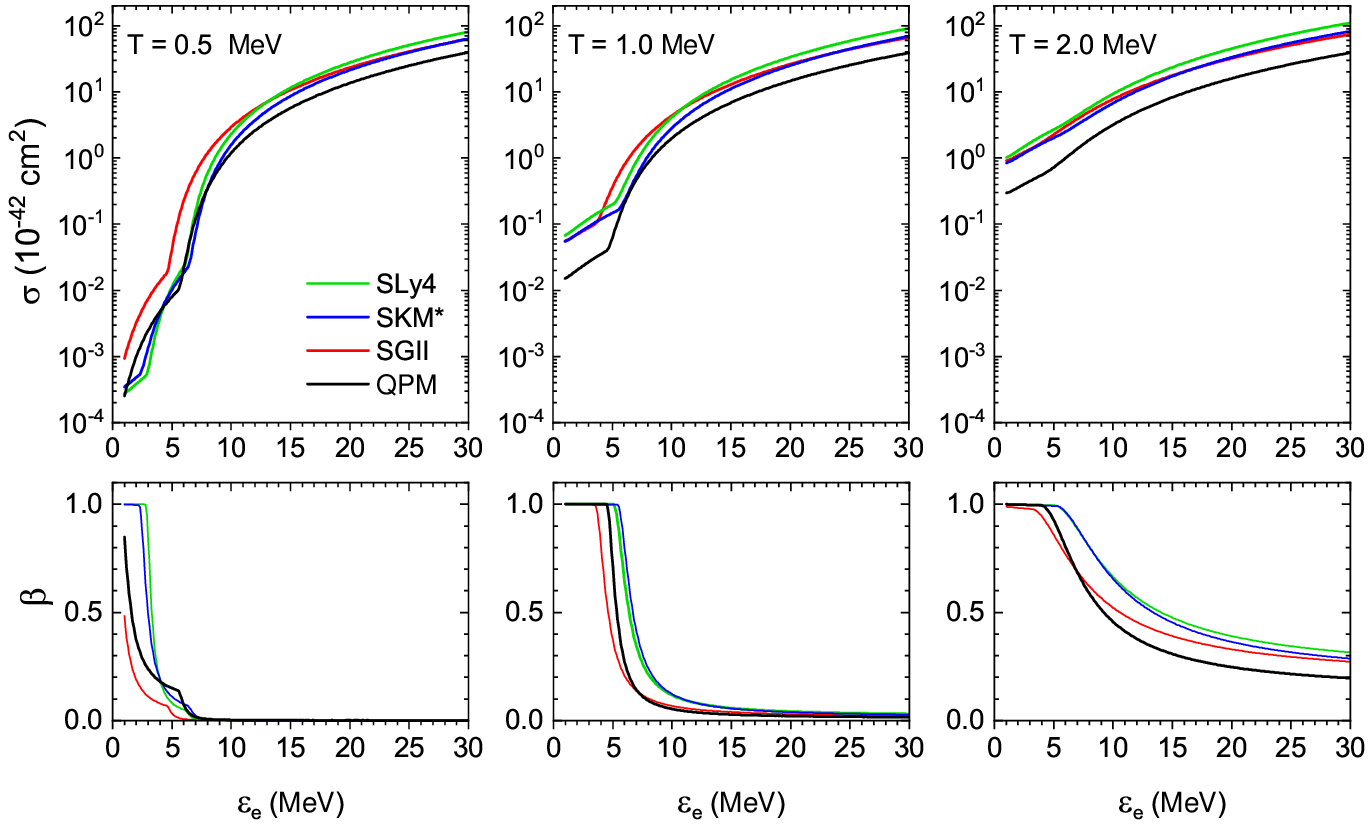}
\caption{The upper panels show the $^{56}\mathrm{Fe}(e^-,\nu_e)$ cross section at three temperatures as a function of electron energy ($\varepsilon_e\ge m_ec^2$). The lower panel shows the relative contribution~\eqref{beta_exo} of exoergic capture to the total cross section.}
 \label{56Fe_EC_CrSect_Skyrme_QPM}
 \end{centering}
\end{figure*}

Thermally unblocked $\downarrow$-transitions remove the  reaction threshold for electron capture and allow exoergic capture. In this process, the hot nucleus transfers energy to the emitted neutrino, so that $\varepsilon_\nu>\varepsilon_e$. The reaction cross section shows the effect of these transitions most clearly.
Figure~\ref{56Fe_EC_CrSect_Skyrme_QPM} shows the $^{56}\mathrm{Fe}(e^-,\nu_e)$ cross section at three nuclear temperatures~\cite{Dzhioev_PhAN79}. We calculated it using Eq.~\eqref{EC_CrSect_TQRPA} and included only GT$_+$ transitions. The figure also shows the relative contribution of exoergic capture to the total cross section,
\begin{equation}\label{beta_exo}
  \beta(\varepsilon_e,T) = \frac{\sigma_\mathrm{ex}(\varepsilon_e,T)}{\sigma(\varepsilon_e,T)},
\end{equation}
where the numerator is the exoergic cross section.\,\footnote{We calculated the exoergic cross section $\sigma_\mathrm{ex}(\varepsilon_e,T)$ from Eq.~\eqref{EC_CrSect_TQRPA} by including only $\downarrow$-transitions.}
The QPM-TQRPA and Skyrme-TQRPA calculations in Fig.~\ref{56Fe_EC_CrSect_Skyrme_QPM} show that the nuclear threshold disappears at finite temperature. At low electron energies, $\varepsilon_e\lesssim 5$\,MeV, the cross section increases substantially with temperature. The cross sections obtained with different Skyrme parameterizations differ by less than an order of magnitude at low temperatures and electron energies. The spread decreases as $T$ and $\varepsilon_e$ increase. QPM-TQRPA gives systematically lower cross sections than Skyrme-TQRPA because of the difference in total GT$_+$ strength [Fig.~\ref{GT_56Fe_GrSt_QPM_Skyrme}].
Across the models, $\beta(\varepsilon_e,T)$ follows the same dependence on temperature and electron energy. It is close to unity at low electron energies ($\beta\approx 1$) and decreases monotonically as $\varepsilon_e$ increases. As the nucleus heats up, the electron-energy interval in which exoergic capture dominates ($\beta > 0.5$) broadens.
The increasing contribution of $\downarrow$-transitions  thus accounts for the disappearance of the nuclear threshold and the substantial thermal enhancement of the cross section at low electron energies.

\begin{figure*}[t]
 \begin{centering}
 \includegraphics[width=0.7\textwidth]{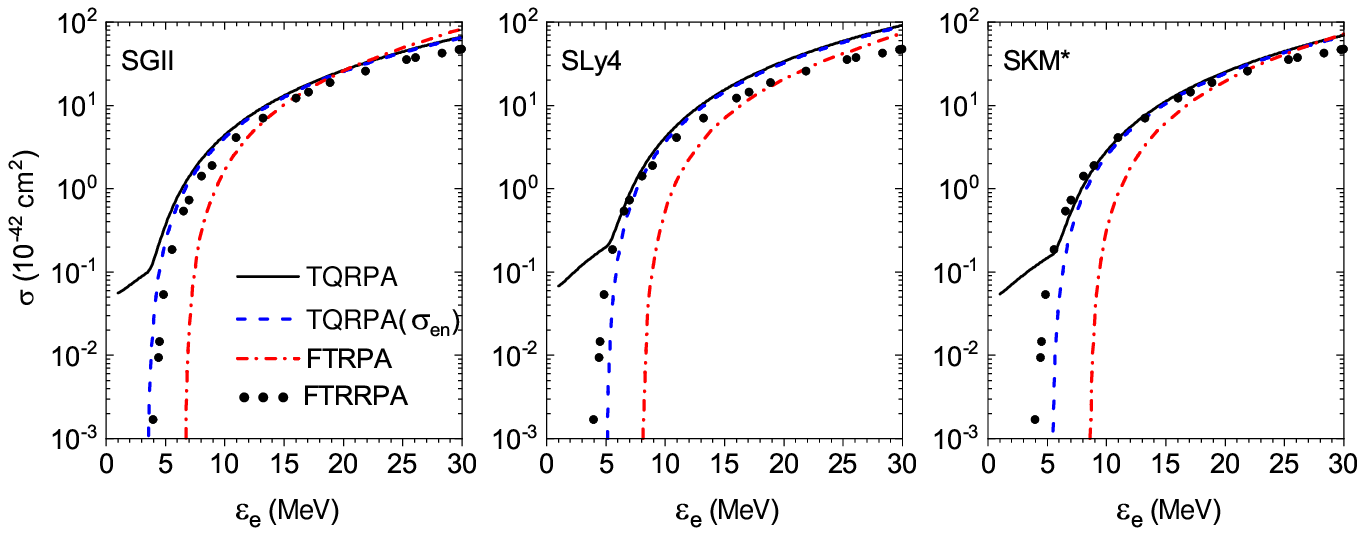}
\caption{Electron-capture cross section for $^{56}$Fe at $T=1.0$\,MeV. The Skyrme-TQRPA results are compared with FTRPA results using the same Skyrme parameterizations~\cite{Fantina_PRC86} and FTRRPA results using relativistic interactions~\cite{Niu_PRC83}. Only GT$_+$ transitions are included.}
 \label{56Fe_EC_CrSect_comparison}
 \end{centering}
\end{figure*}

Figure~\ref{56Fe_EC_CrSect_comparison} compares the $^{56}\mathrm{Fe}(e^-,\nu_e)$ cross sections at $T=1.0$\,MeV from Skyrme-TQRPA~\cite{Dzhioev_PhAN79} and two self-consistent finite-temperature RPA implementations, FTRPA~\cite{Fantina_PRC86} and FTRRPA~\cite{Niu_PRC83}. In FT(R)RPA, the cross section vanishes below a threshold electron energy even at $T\ne 0$. TQRPA yields no nuclear threshold. The threshold in these FT(R)RPA calculations arises from the omission of negative-energy one-phonon states (see discussion on page~\pageref{FTRPA_property}).\,\footnote{The SMMC calculations of Ref.~\cite{Dean_PRC58} also predict a threshold for hot nuclei because the $E<0$ component of the GT$_+$ strength function is omitted.} Figure~\ref{56Fe_EC_CrSect_comparison} also shows the endoergic component of the TQRPA cross section, $\sigma_\mathrm{en}(\varepsilon_e,T)$, obtained by retaining only positive-energy one-phonon states. Its dependence on electron energy agrees closely with the FT(R)RPA predictions.\label{TQRPAvsFTRPA}

The endoergic component $\sigma_\mathrm{en}(\varepsilon_e,T)$ agrees more closely with the relativistic FTRRPA results than with the FTRPA results obtained with the same Skyrme parameterizations as in TQRPA. In Fig.~\ref{56Fe_EC_CrSect_comparison}, the FTRPA curves are shifted to higher electron energies relative to $\sigma_\mathrm{en}(\varepsilon_e,T)$ by approximately 3~MeV for every Skyrme parameterization considered.

We attribute this shift to the identification of the phonon energy with the excitation energy of the daughter nucleus in the FTRPA calculations.\,\footnote{This conclusion follows from Eq.~(4) and the accompanying discussion in Ref.~\cite{Fantina_PRC86}.}
With this definition, the energy of the particle–hole GT$_+$ transition $j_p\to j_n$ in the absence of pairing correlations is
\begin{equation}
  E_\text{FTRPA} = E_{j_n} - E_{j_p} + \Delta H_{ph} +Q,
\end{equation}
where $Q=M(^{56}\textrm{Mn}) - M(^{56}\textrm{Fe})=4.21$~MeV, $E_{j_\tau}$ is the energy of the neutron ($\tau=n$) or proton ($\tau=p$) single-particle level $j\equiv nlj$, and $\Delta H_{ph}$ is the residual-interaction correction. For the same transition, TQRPA gives
\begin{align}
  E_\text{TQRPA} = & \varepsilon_{j_n} + \varepsilon_{j_p} + \Delta H_{ph} +\Delta_{np}
  \notag\\
  &= E_{j_n} - E_{j_p}  + \Delta H_{ph}  + \Delta M_{np}.
\end{align}
In the absence of pairing correlations, the quasiparticle and single-particle energies are related by $\varepsilon_{j_\tau} = \pm(E_{j_\tau}-\mu_\tau)$, with the upper (lower) sign for particle (hole) levels.

Using the same single-particle energies and residual-interaction correction in both expressions gives $E_\text{FTRPA} - E_\text{TQRPA} = 2.92$~MeV, close to the observed shift of the FTRPA curves relative to $\sigma_\mathrm{en}(\varepsilon_e,T)$. The FTRRPA calculations with relativistic interactions use a transition-energy definition analogous to that in TQRPA (see Eq.~(14) in Ref.~\cite{Niu_PRC83}). This accounts for their good agreement with the endoergic TQRPA cross section $\sigma_\mathrm{en}(\varepsilon_e,T)$.

\begin{figure*}[t]
 \begin{centering}
 \includegraphics[width=0.7\textwidth]{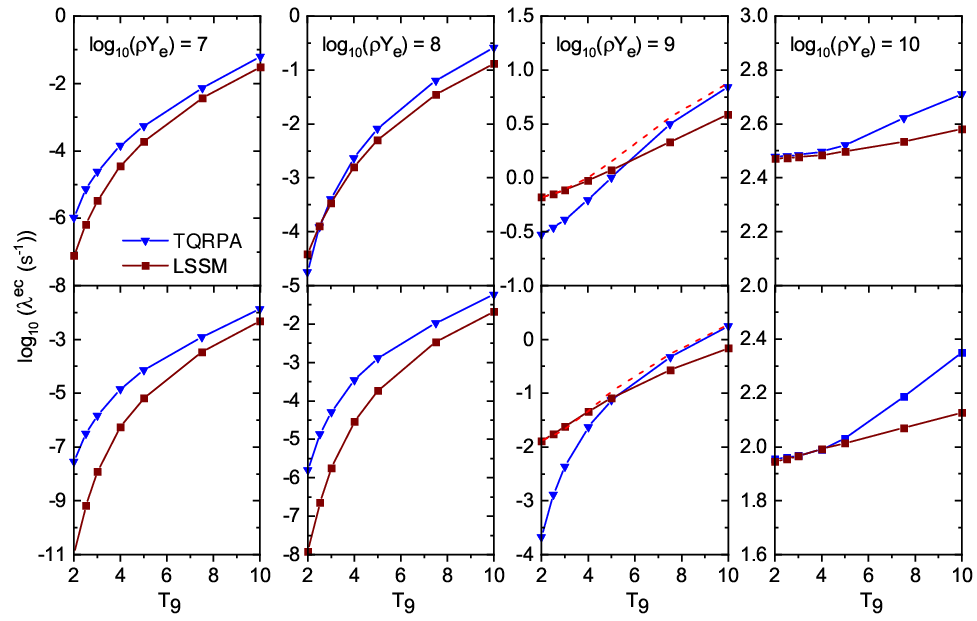}
\caption{QPM-TQRPA electron-capture rates for $^{54}$Fe (upper panels) and $^{56}$Fe (lower panels) as functions of temperature, $T_9=T/(10^9\,\text{K})$, at selected values of $\rho Y_e$ (in g\,cm$^{-3}$). LSSM rates~\cite{Langanke_ADNDT79} are shown for comparison. The dashed lines at $\log_{10}(\rho Y_e)=9$ show the TQRPA rates obtained by assigning near-threshold GT$_+$ strength (see text).}
 \label{Fe_rates_QPM}
 \end{centering}
\end{figure*}

References~\cite{Dzhioev_BRAS72_ru,Dzhioev_PRC81} used QPM-TQRPA GT$_+$ strength functions to calculate stellar electron-capture rates on $^{54,56}$Fe from Eq.\,\eqref{EC_rate_TQRPA1}. The calculations covered densities from $\rhoY{10^{7}}$ to $\rhoY{10^{10}}$ and temperatures in the range $2\le T_9\le10$. These conditions span the range of stellar densities and temperatures at which iron-group nuclei contribute significantly to electron capture. Figure~\ref{Fe_rates_QPM} compares the QPM-TQRPA rates with the LSSM rates~\cite{Langanke_ADNDT79}.
Electron-capture rates increase with temperature and density. Their temperature dependence follows the overall behavior of the phase-space integral, with the steepest increase at low densities. Both approaches predict a higher capture rate for $^{54}$Fe than for $^{56}$Fe, consistent with the larger zero-temperature threshold $Q$ for $^{56}$Fe. They give similar strengths and energies for the GT$_+$ resonance in $^{54,56}$Fe at $T=0$. The resulting rates agree closely at $\log_{10}(\rho Y_e)=10$ and low temperatures. Under these conditions, the electron chemical potential ($\mu_e\approx 11$~MeV) exceeds the resonance transition energies, and the resonance dominates the rates.

\begin{figure}[t]
 \begin{centering}
 \includegraphics[width=0.99\columnwidth]{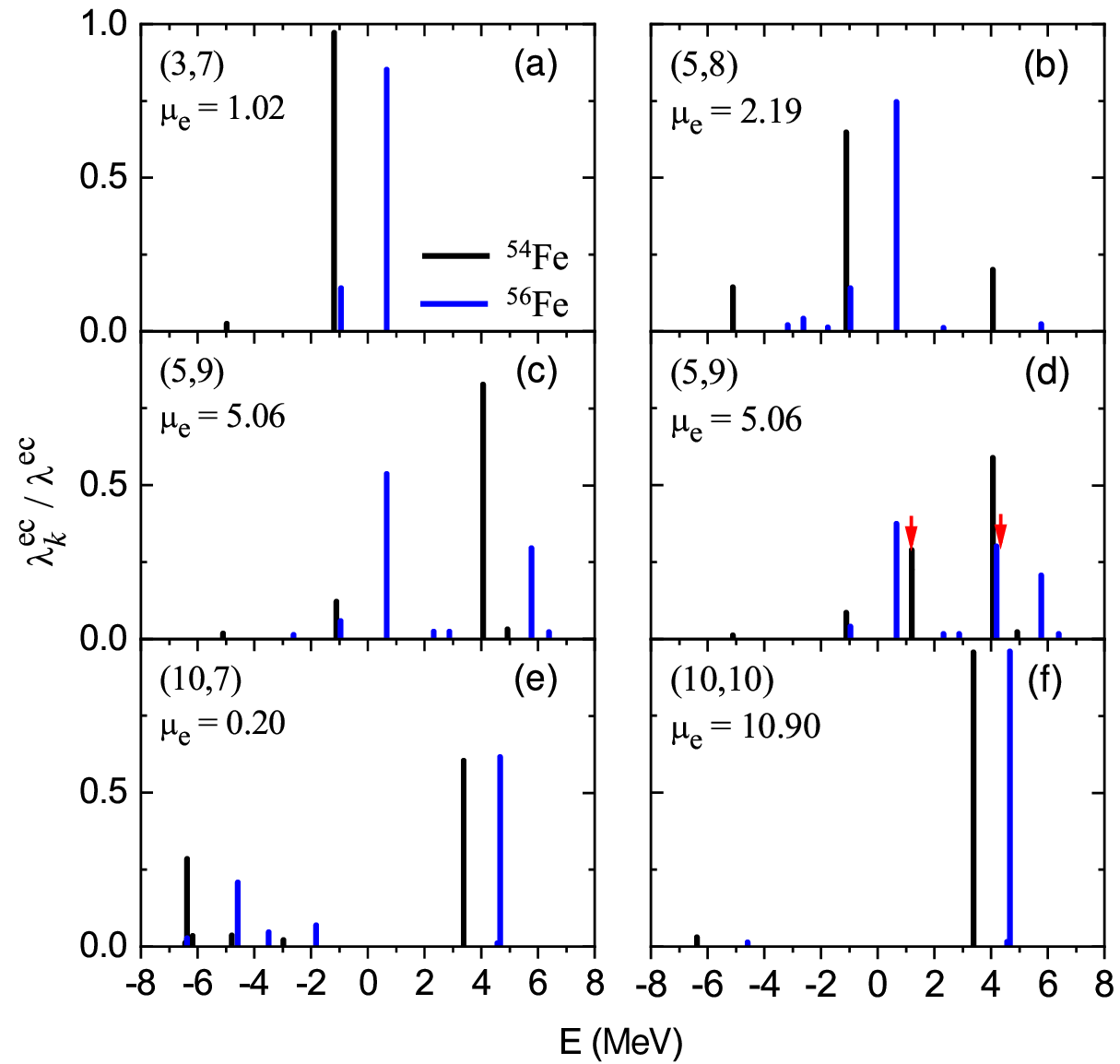}
\caption{Relative contributions $\lambda^{\rm ec}_{k}/\lambda^{\rm ec}$ of individual thermal one-phonon states to the electron-capture rate on $^{54,56}$Fe at selected temperatures and densities $(T_9,\log_{10}(\rho Y_e))$. The electron chemical potential $\mu_e$ is given in MeV, and $E$ is the transition energy to the $k$th thermal one-phonon state. The arrows in panel (d) mark the relative contributions from near-threshold GT$_+$ transitions with assigned strengths (see text).}
 \label{Fe_EC_partial}
 \end{centering}
\end{figure}

At all other temperatures and densities considered, the QPM-TQRPA and LSSM rates differ. To determine which part of the TQRPA GT$_+$ strength accounts for these differences, we calculated the relative contributions $\lambda^{\rm ec}_{k}/\lambda^{\rm ec}$ of individual thermal one-phonon states at selected values of $(T_9,\log_{10}(\rho Y_e))$. Figure~\ref{Fe_EC_partial} illustrates three regimes in which the rates differ.

1) At high temperatures ($T_9\approx10$), strong transitions to the GT$_+$ resonance dominate the rates at both low [Fig.~\ref{Fe_EC_partial}(e)] and high [Fig.~\ref{Fe_EC_partial}(f)] densities.\,\footnote{At $(T_9,\log_{10}(\rho Y_e))=(10,7)$, the electron chemical potential is much smaller than the resonance transition energy. Energetic electrons in the tail of the Fermi–Dirac distribution~\eqref{FD_electron} make the resonance contribution dominant. Negative-energy transitions also contribute owing to their large phase-space integrals.} TQRPA predicts that the GT$_+$ resonance shifts to lower transition energies as the temperature rises. The Brink–Axel hypothesis used to obtain the LSSM rates fixes the resonance transition energy. This downward shift explains the higher TQRPA rates at high temperatures throughout the density range considered.

2) At low temperatures and densities [Fig.~\ref{Fe_EC_partial}(a) and Fig.~\ref{Fe_EC_partial}(b)], the electron chemical potential $\mu_e$ is small, and too few electrons in the Fermi–Dirac tail have enough energy for efficient capture through the GT$_+$ resonance. The TQRPA rate is then dominated by negative-energy GT$_+$ strength in $^{54}$Fe and by low positive-energy transitions in $^{56}$Fe. Both contributions arise from thermally unblocked $p\to n$ transitions. In the LSSM calculations, the back-resonance method combined with the BAH restricts the available deexcitation channels and underestimates the negative-energy contribution. The omission of the temperature dependence of the GT$_+$ strength also reduces the contribution of thermally unblocked transitions at low positive energies. Both effects contribute to the higher TQRPA rates.

3) At low temperatures and a density of \rhoY{10^9}, near-threshold GT$_+$ strength dominates the capture rates. The TQRPA calculations miss this strength, which may explain why they give lower rates than LSSM. We tested this interpretation by recalculating the rates at $\log_{10}(\rho Y_e)=9$, using the shell-model GT$_+$ distributions as a guide~\cite{Caurier_NPA653}. We assigned GT$_+$ strengths of 0.1 and 0.2 to transitions at the zero-temperature threshold in $^{54}$Fe and $^{56}$Fe, respectively.\,\footnote{Fuller et al.~\cite{Fuller_APJS42,Fuller_APJS48,Fuller_APJ252} used a similar procedure to include low-energy GT$_+$ transitions in electron capture.}
This assignment brings the TQRPA rates into much closer agreement with the LSSM rates [Fig.~\ref{Fe_rates_QPM}]. Reliable EC rates at intermediate densities (i.e., when $\mu_e\approx Q$) and low temperatures therefore require accounting for GT$_+$ resonance fragmentation to reproduce the near-threshold strength. Its contribution declines at higher temperatures. Figure~\ref{Fe_EC_partial}(c) and Fig.~\ref{Fe_EC_partial}(d) show the relative contributions $\lambda^{\rm ec}_{k}/\lambda^{\rm ec}$ at $(T_9,\log_{10}(\rho Y_e))=(5,9)$ with and without the assigned near-threshold strength. Under these conditions, the assigned strength makes a subdominant contribution.

\begin{figure}[t]
 \begin{centering}
 \includegraphics[width=0.99\columnwidth]{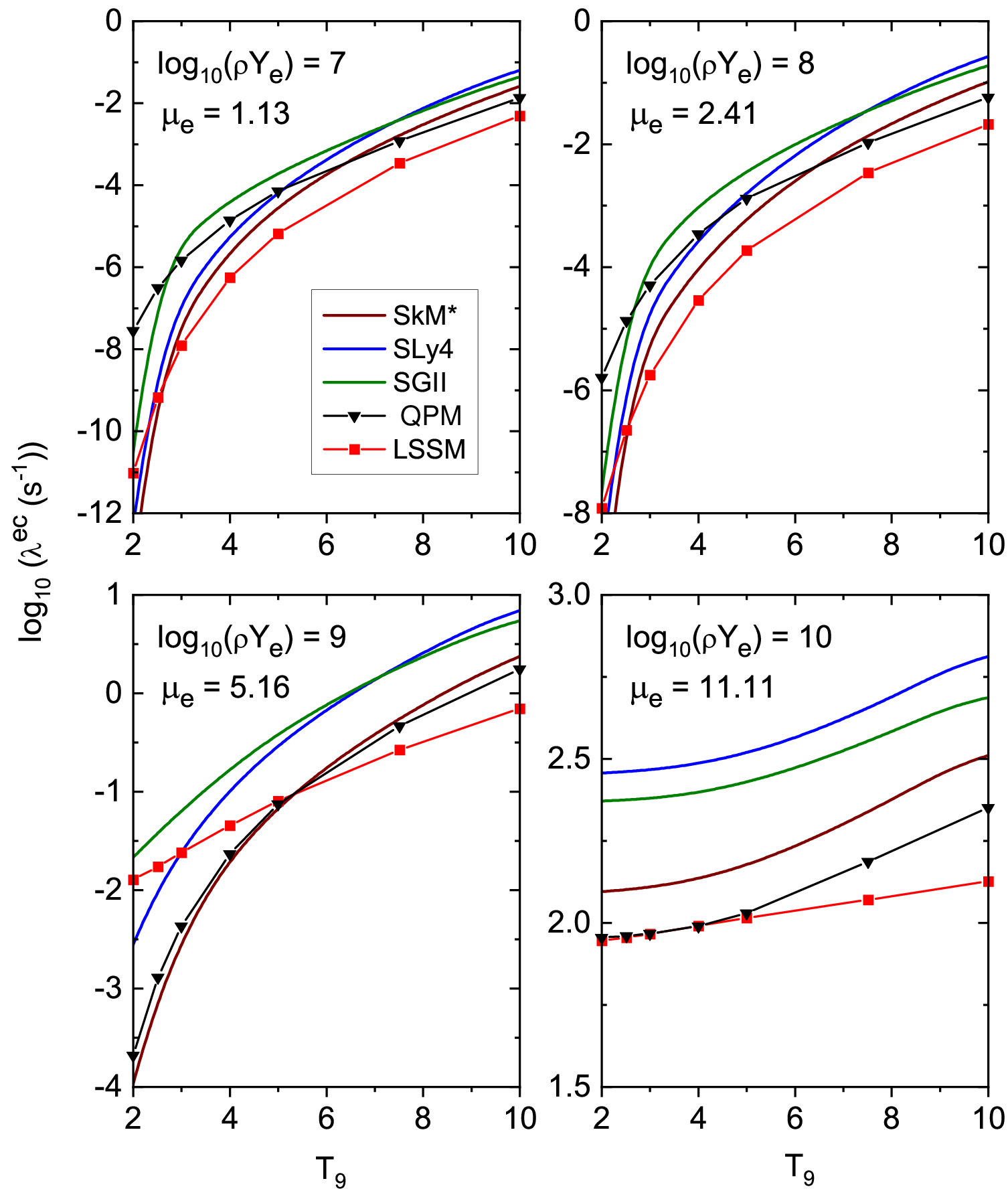}
\caption{Electron-capture rates for $^{56}$Fe as functions of temperature $T_9$ at selected densities $\rho Y_e$ (in g\,cm$^{-3}$). The electron chemical potential $\mu_e$ includes the electron rest energy and is given in MeV for each density at $T_9 = 2$. Each panel compares Skyrme-TQRPA with QPM-TQRPA~\cite{Dzhioev_PRC81} and LSSM rates~\cite{Langanke_ADNDT79}.
}
 \label{56Fe_EC_rates_Skyrme}
 \end{centering}
\end{figure}

Reference~\cite{Dzhioev_PRC100} calculated electron-capture rates on $^{56}$Fe using Skyrme-TQRPA. Figure~\ref{56Fe_EC_rates_Skyrme} compares the rates obtained with several Skyrme parameterizations with the QPM-TQRPA and LSSM results. The rates show similar trends with temperature and density. Their magnitudes can differ by up to two orders of magnitude across the Skyrme parameterizations. The largest differences occur at low temperatures and densities, where the rates are sensitive to the details of the GT$_+$ strength distribution. Among the Skyrme parameterizations considered, SkM$^*$ shifts the GT$_+$ strength slightly toward higher transition energies [Fig.~\ref{GT_56Fe_QPM_Skyrme}]. The SkM$^*$ rates are consequently lower than the SLy4 or SGII rates in most cases. Overall, the SkM$^*$ rates agree more closely with the QPM-TQRPA results.

Skyrme-TQRPA generally gives higher rates than LSSM, with exceptions near $\mu_e\approx Q$. The factors identified in the comparison of the QPM-TQRPA and LSSM rates also apply here. In addition, after quenching by $q=0.74$, the total GT$_+$ strength obtained with SkM$^*$, SGII, and SLy4 still exceeds the LSSM value. This larger strength contributes to the higher Skyrme-TQRPA rates.

At $\rhoY{10^{10}}$, different TQRPA implementations give rates with very similar temperature dependences. This suggests that the differences in the rates arise mainly from the total GT$_+$ strength, with less sensitivity to the details of the distribution.

At the intermediate density of \rhoY{10^{9}}, $\mu_e\approx Q$, and near-threshold GT$_+$ strength dominates the rates at low temperatures. TQRPA calculations with SkM$^*$, SLy4, and the QPM Hamiltonian miss this strength and therefore give lower rates than LSSM. With SGII, the GT$_+$ resonance transition energy is low enough [Fig.~\ref{GT_56Fe_QPM_Skyrme}] for the rates to exceed the LSSM values.

\begin{figure}[t]
 \begin{centering}
 \includegraphics[width=0.99\columnwidth]{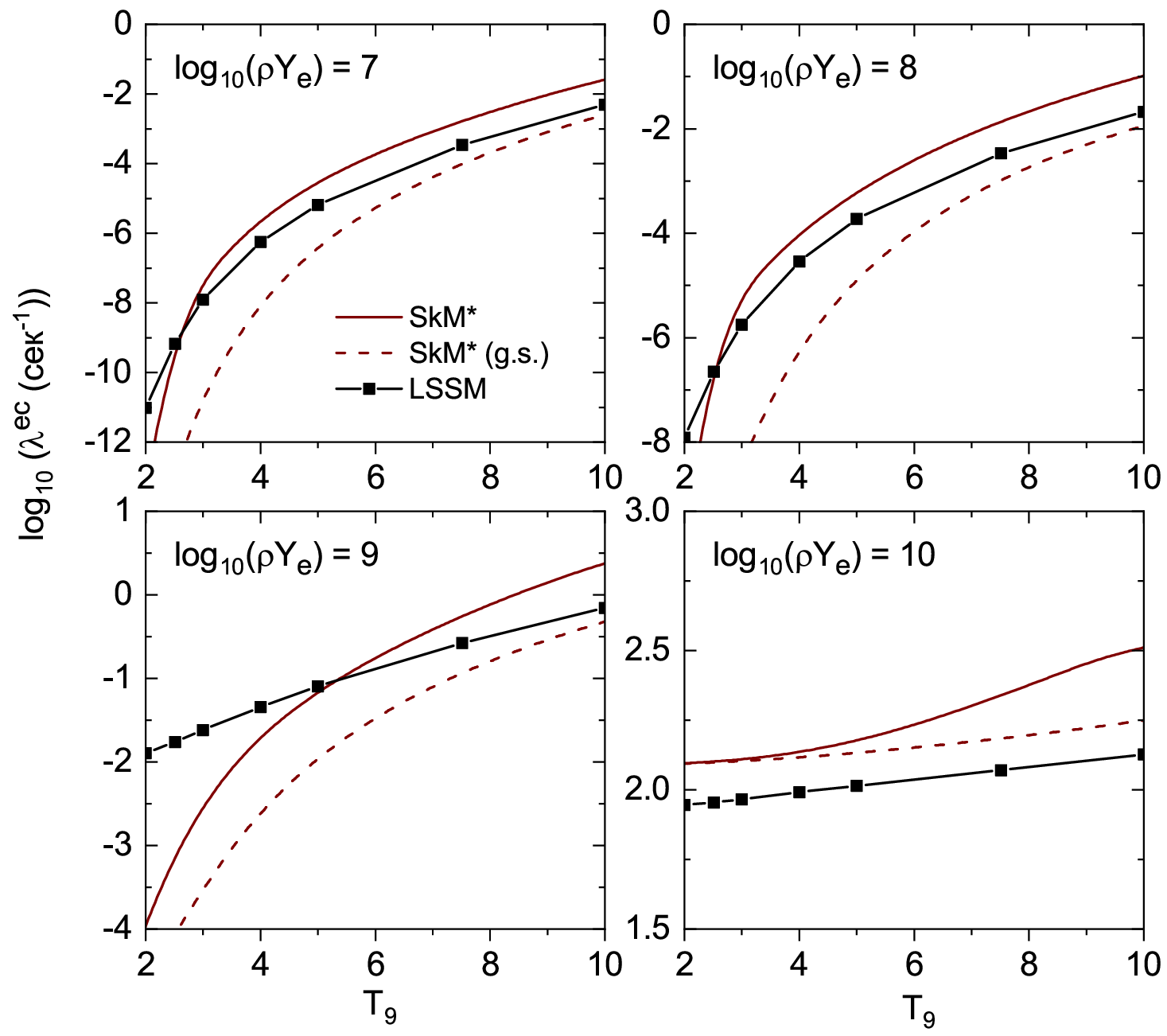}
\caption{Electron-capture rates for $^{56}$Fe calculated with a temperature-dependent GT$_+$ strength function or with the ground-state GT$_+$ distribution. The TQRPA results with SkM* are compared with LSSM rates~\cite{Langanke_ADNDT79}.}
 \label{56Fe_EC_rates_Temp_GS}
 \end{centering}
\end{figure}

To isolate the effect of nuclear heating, we examined how thermal modifications of the GT$_+$ strength distribution affect electron-capture rates~\cite{Dzhioev_PRC100}. Figure~\ref{56Fe_EC_rates_Temp_GS} compares the rates for $^{56}$Fe obtained with the temperature-dependent GT$_+$ distribution and with its zero-temperature form. At low densities, thermal unblocking of low- and negative-energy GT$_+$ transitions increases the capture rate by two orders of magnitude. At high densities, enough electrons can excite the GT$_+$ resonance efficiently, and its energy and strength determine the rate. The resonance energy decreases with temperature in TQRPA, causing the rate to rise faster than when the strength distribution is held at its zero-temperature form.
At \rhoY{10^{10}}, the rate calculated with the zero-temperature strength distribution agrees closely with the LSSM rate. The remaining difference arises mainly from the total GT$_+$ strength.

We conclude this section with a few remarks:

1) The lowering of the resonance energy and the unblocking of low- and negative-energy transitions found in the GT$_+$ strength functions for $^{54,56}$Fe are also expected in other iron-group nuclei. SMMC calculations~\cite{Radha_PRC56} without the Brink–Axel hypothesis give similar resonance shifts and unblocking at low positive energies in $^{60}$Ni [Fig.~\ref{60Ni_SMMC}] and $^{59}$Co. These calculations omit the unblocking of $\downarrow$-transitions.

2) Using the TQRPA electron-capture rates for iron-group nuclei in supernova simulations would require calculations for tens to hundreds of nuclei. The present results allow a qualitative prediction. By accounting for thermal effects in a thermodynamically consistent manner without invoking the BAH, TQRPA yields higher rates than LSSM for most of the conditions $(T,\rho Y_e)$ considered. All else being equal, these higher rates should lower the electron fraction $Y_e$ and, consequently, the initial Chandrasekhar mass $M^{(i)}_{Ch}$ of the collapsing core [Eq.~\eqref{M_ch}].

3) The thermal effects considered here should also influence the competing process of $\beta^-$ decay. A degenerate electron gas strongly blocks $\beta^-$ decay in stellar matter, and thermal effects can partly lift this blocking. In Refs.~\cite{Vdovin_NuclTheor26,Dzhioev_BRAS72_ru,Vdovin2009,Dzhioev_BgNSTr13}, we studied stellar $\beta^-$ decay of hot nuclei using $^{54,56}$Fe as examples. The QPM-TQRPA calculations showed that thermal unblocking of negative-energy GT$_-$ transitions gives rates substantially higher than the LSSM predictions. The $\beta^-$ decay rates are highly sensitive to the transition energies. In the relativistic limit, the allowed-decay phase-space factor scales approximately as $|E|^5$ when Coulomb corrections and final-state blocking are neglected. Thus, GT$_-$ strength fragmentation can significantly affect the TQRPA rates.

4) The quantitative impact on supernova modeling of a thermodynamically consistent statistical treatment of electron capture and $\beta^-$ decay in iron-group nuclei remains an open question. Assessing this impact requires going beyond the one-phonon TQRPA approximation.\,\footnote{Before neutrino trapping, both processes emit (anti)neutrinos that escape the star and contribute to cooling. Changes in their rates can therefore affect the entropy evolution. The net effect depends on the balance between heating and neutrino energy losses.} Section~X of Part~I shows that the superoperator method allows this extension through techniques analogous to those of the quasiparticle–phonon nuclear model\,\cite{Kuzmin_JPhG10,Soloviev1989_ru}. A finite-rank separable expansion of the Landau–Migdal interaction also allows strength fragmentation to be included in self-consistent Skyrme calculations\,\cite{Severyukhin_NPA722}.

\section{Electron capture on neutron-rich nuclei}\label{sect_EC_neutron_rich}

\begin{figure*}[t]
 \begin{centering}
 \includegraphics[width=0.7\textwidth]{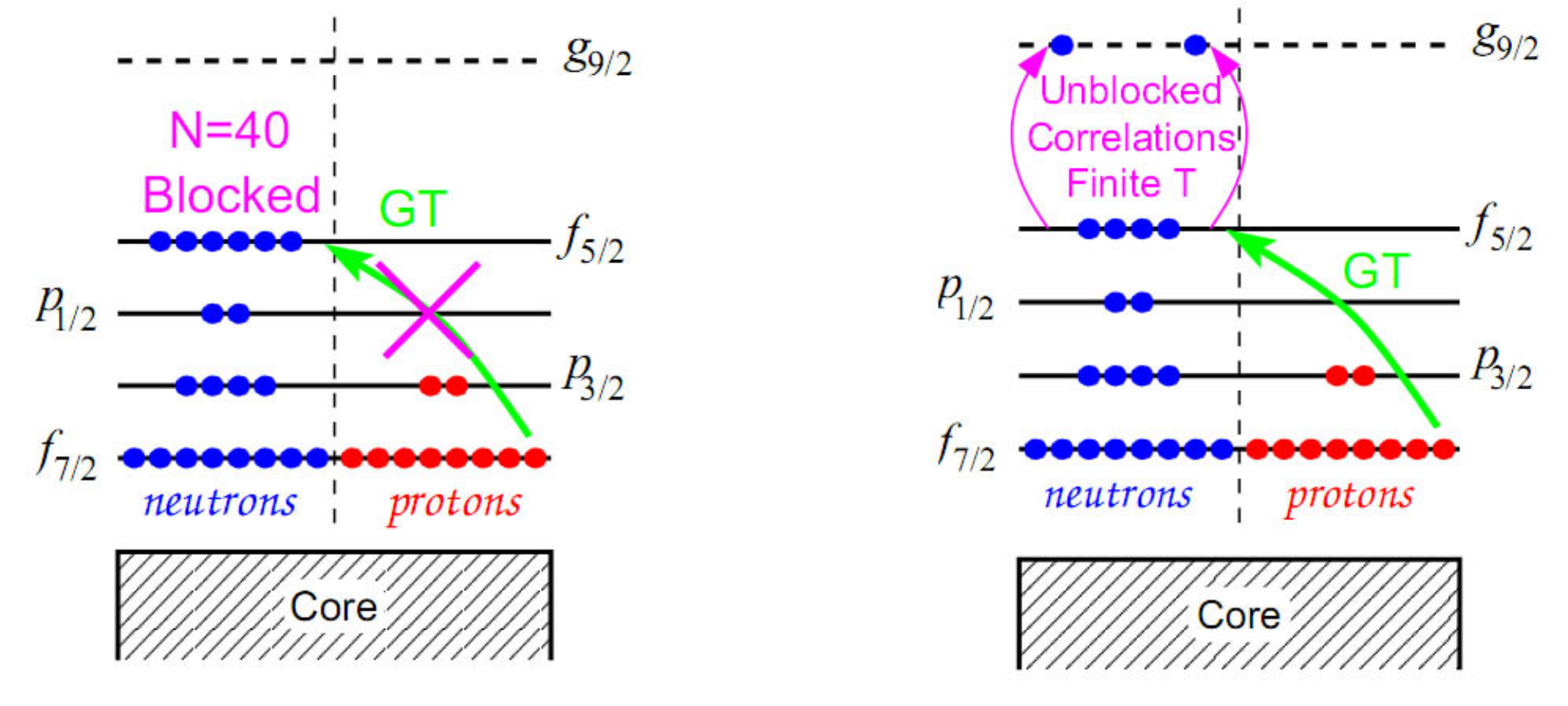}
\caption{The left panel shows Pauli blocking of GT$_+$ transitions in the independent-particle model for nuclei with protons in the $pf$ shell and a filled neutron $pf$ shell ($N\ge40$). The right panel shows how thermal excitations and many-body correlations unblock GT$_+$ transitions. Reprinted from~\cite{MartinezPinedo_EPJST156}.}
 \label{unblocking}
 \end{centering}
\end{figure*}

During collapse, electron capture on nuclei reduces the electron fraction $Y_e$ and shifts the core composition from iron-group nuclei toward heavier, more neutron-rich nuclei. Fuller predicted a substantial decrease in electron-capture rates once nuclei with neutron numbers $N\ge 40$ dominate the core composition\,\cite{Fuller_APJ252_2}. His argument relied on the independent-particle model, in which single-particle Gamow–Teller transitions connect states in the same shell with the same orbital angular momentum. In neutron-rich nuclei with a filled neutron $pf$ shell ($N\ge40$) and protons in the $pf$ shell ($Z<40$), the Pauli principle therefore blocks all GT$_+$ transitions (see the left panel of Fig.~\ref{unblocking}).

On this basis, Bruenn proposed a parameterization that sets the electron-capture rate to zero for nuclei with $N\ge40$~\cite{Bruenn_ApJS58}.\,\footnote{For electron capture on iron-group nuclei, Bruenn used a parameterization based on the estimate by Fuller et al. of the strength and energy of the single-particle GT$_+$ transition $1f^p_{7/2}\to1f^n_{5/2}$~\cite{Fuller_APJ252}.} Supernova simulations used this prescription until the early 2000s. They predicted that electron capture would proceed only on free protons once the matter density reached several $10^{10}\,\text{g\,cm}^{-3}$~\cite{Bethe_RevModPhys62}. In these simulations, the low abundance of free protons strongly suppresses electron capture and the associated neutrino cooling of the core.

Fuller also identified two mechanisms that can unblock GT$_+$ transitions in neutron-rich nuclei~\cite{Fuller_APJ252_2} (see the right panel of Fig.~\ref{unblocking}). Thermal excitations promote protons and neutrons from the $pf$ shell to the $gds$ shell. Many-body correlations mix configurations from the $pf$ and $gds$ shells.

Cooperstein and Wambach studied thermal unblocking within thermal RPA~\cite{Cooperstein_NPA420}. For $^{82}$Ge ($N=50,~Z=32$), they found that GT$_+$ transitions become unblocked at $T\ge 1.5$\,MeV, allowing electron capture on nuclei to resume.\,\footnote{The single-particle level scheme for $^{82}$Ge, shown in Fig.~1 of Ref.~\cite{Cooperstein_NPA420}, is broadly similar to that of $^{76}$Ge in Fig.~\ref{76Ge_sp_levels}. In the independent-particle model, protons occupy the $1f_{7/2}$ and $2p_{3/2}$ levels, and neutrons fill all levels up to and including $1g_{9/2}$. GT$_+$ transitions are unblocked by both proton excitation to higher levels and the formation of neutron vacancies in the $pf$ shell.} They also found that, at densities above $10^{11}\,\text{g\,cm}^{-3}$, where the electron Fermi energy exceeds 20\,MeV,  capture can proceed through forbidden $0^-$, $1^-$, and $2^-$ transitions.

The role of configuration mixing in unblocking GT$_+$ transitions was confirmed by measurements of the $(d,^2\text{He})$ reaction on $^{76}$Se ($N=42,~Z=34$), which revealed a small but nonzero GT$_+$ strength~\cite{Grewe_PRC78}.\,\footnote{$\sum B(\text{GT}_+)=0.7\pm0.2$ for daughter-nucleus excitation energies below 5~MeV.} LSSM calculations reproduce these data~\cite{Zhi_NPA859}, but convergence is slow as the cross-shell configuration space is enlarged. Accurately describing the GT$_+$ strength distribution in $^{76}$Se requires $6p6h$ or more complex particle–hole configurations.

\begin{figure}[t]
 \begin{centering}
 \includegraphics[width=0.99\columnwidth]{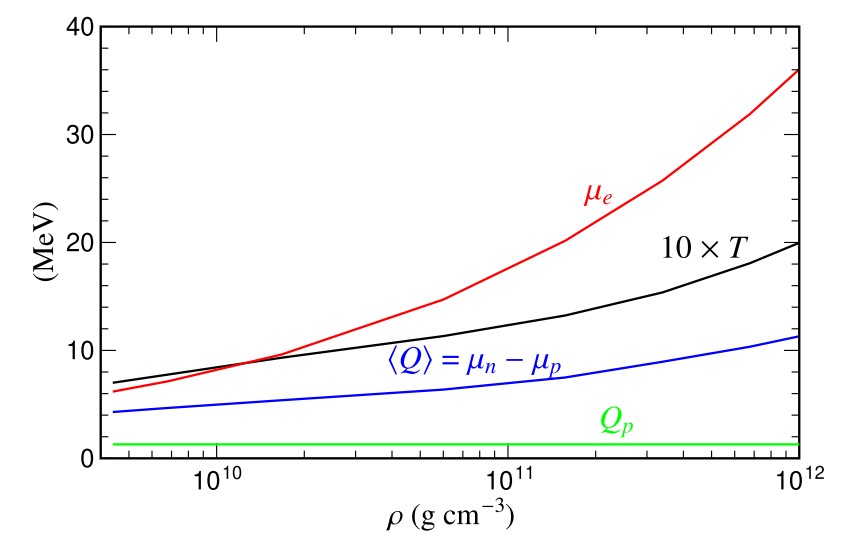}
\caption{Energy scales relevant to electron capture on nuclei and free protons as functions of density during collapse. The curves show the temperature $T$, the electron chemical potential $\mu_e$, the constant $Q$ value for capture on protons, and the average $Q$ value for capture on nuclei, estimated from the difference between the neutron and proton chemical potentials. Reprinted from~\cite{Langanke_RepPrPh84}.}
 \label{energy_scales}
 \end{centering}
\end{figure}

For neutron-rich nuclei with $A\gtrsim 80$, the Hamiltonian matrix for the complete $pf+gds$ configuration space is too large to diagonalize in LSSM calculations of electron-capture rates. Calculating rates at high electron energies with the shell-model Monte Carlo (SMMC) method is also technically challenging. Such calculations must include forbidden transitions and the momentum-transfer dependence of the multipole operators for $p\to n$ transitions [Eq.~286, Part~I].

Stellar electron capture rates on neutron-rich nuclei are relatively insensitive to the fragmentation of the $p\to n$ strength when these nuclei dominate the core composition at $\rho\gtrsim 10^{10}\,\text{g\,cm}^{-3}$. The sum of the electron Fermi energy $\mu_e$ and the average nuclear excitation energy\,\footnote{\label{UAT}$U=AT^2/8\approx10$\,MeV at $T\approx 1$\,MeV and $A\approx80$.} exceeds the average reaction threshold, estimated as $\langle Q\rangle=\mu_n-\mu_p$ [Fig.~\ref{energy_scales}]. The total transition strength and the centroid of its distribution then largely determine the capture rate.

The hybrid SMMC/RPA model of Ref.~\cite{Langanke_PRC63} calculates electron-capture rates and cross sections for neutron-rich nuclei. It uses RPA to reproduce the strength-distribution centroids accurately and SMMC to calculate statistically averaged nuclear properties in the complete $pf+gds$ configuration space. SMMC calculations with pairing and quadrupole residual interactions first give the single-particle occupation numbers, which reflect both nucleon correlations and temperature. These occupation numbers then enter the RPA calculations of the strength functions for allowed and forbidden transitions.\,\footnote{Reference~\cite{Kolbe_NPA652} describes the RPA treatment of partially occupied single-particle levels.} The resulting strength functions are then used to calculate the  electron-capture cross sections and rates.

\begin{figure*}[t]
 \begin{centering}
 \includegraphics[width=0.7\textwidth]{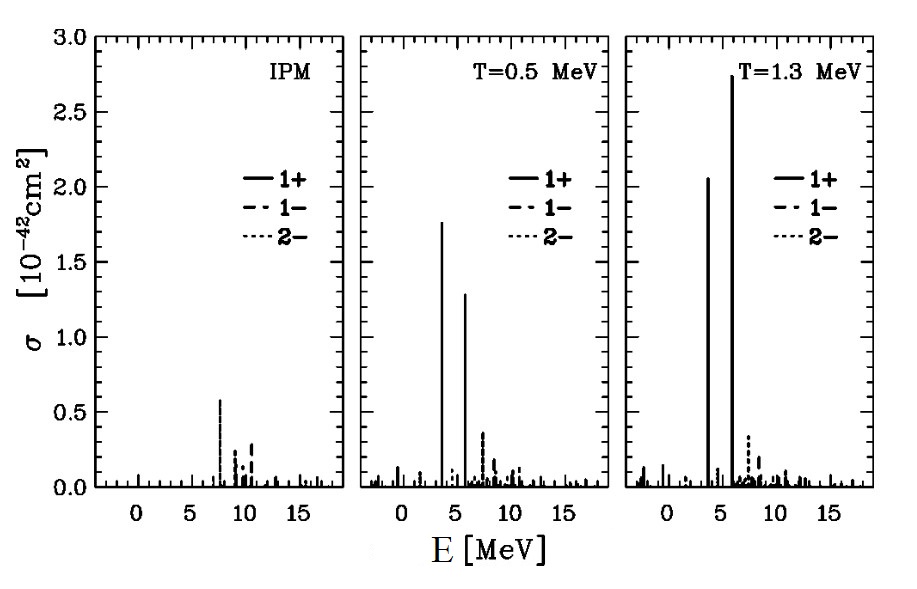}
\caption{Dominant $1^+$, $1^-$, and $2^-$ multipole contributions to the differential cross section for capture of 20~MeV electrons on $^{74}$Ge. The independent-particle-model results are compared with hybrid SMMC/RPA results at $T=0.5$\,MeV and 1.3\,MeV. Reprinted from~\cite{Langanke_PRC63}.}
 \label{74Ge_unblocking}
 \end{centering}
\end{figure*}

Figure~\ref{74Ge_unblocking} shows the differential cross section for electron capture on $^{74}$Ge at $\varepsilon_e=20$\,MeV in the hybrid SMMC/RPA model. In the independent-particle model, forbidden $1^-$ and $2^-$ transitions dominate the cross section. Nucleon correlations and thermal excitations unblock GT$_+$ ($1^+$) transitions. The two main $1^+$ peaks arise from the unblocked single-particle transitions $1f^p_{7/2}\to1f^n_{5/2}$ and $1g^p_{9/2}\to1g^n_{7/2}$. The energies of the unblocked GT$_+$ transitions in the SMMC/RPA results are nearly independent of temperature. Configuration mixing is the dominant unblocking mechanism in this model, so SMMC/RPA predicts that allowed transitions contribute to capture on neutron-rich nuclei even at relatively low temperatures ($T=0.5$\,MeV).

\begin{figure*}[t]
 \begin{centering}
 \includegraphics[width=0.8\textwidth]{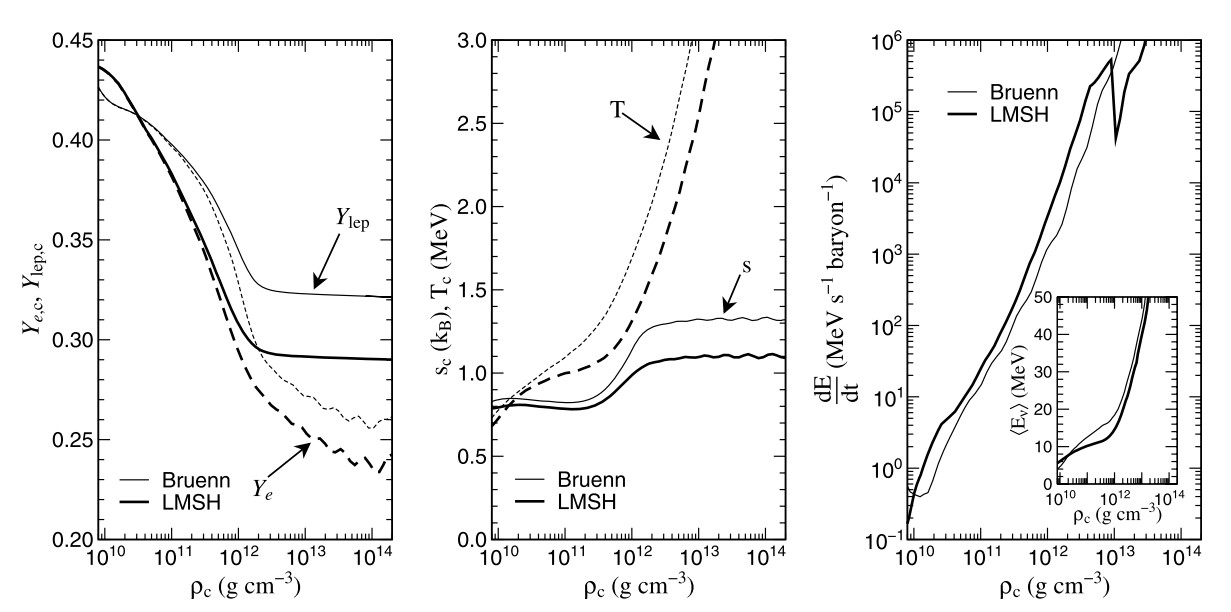}
\caption{Evolution of central quantities in a $15\,M_\odot$ star. The quantities $Y_e$ and $Y_\text{lep}$ are the electron and lepton numbers per baryon, respectively. The entropy per baryon and temperature are denoted by $s$ and $T$, respectively. The neutrino energy emission rate per baryon is $dE/dt$, and $E_\nu$ is the mean energy of the emitted neutrinos. Thin lines show results obtained with the Bruenn parameterization of stellar weak-interaction rates (the ``old'' model)\,\cite{Bruenn_ApJS58}. Thick lines show results obtained with LMP+SMMC/RPA rates (the ``new'' model). Reprinted from~\cite{MartinezPinedo_EPJST156}.}
 \label{15M_comparison}
 \end{centering}
\end{figure*}

References~\cite{Langanke_PRL90,Juodagalvis_JPG35} used SMMC/RPA to calculate electron-capture rates for about 250 nuclei with $A=66-120$ and $Z=28-45$. With the improved weak-interaction rates, the ``new'' simulations~\cite{Langanke_PRL90,Hix_PRL91} found that neutron-rich nuclei dominate electron capture late in collapse. The earlier ``old'' simulations based on the Bruenn prescription~\cite{Bruenn_ApJS58} assigned this role to free protons. The increased contribution from nuclear capture substantially changes the core properties and collapse dynamics.
Figure~\ref{15M_comparison} compares spherically symmetric collapse simulations for a $15\,M_\odot$ progenitor using the two rate sets. At $\rho\gtrsim 10^{11}\,\text{g/cm}^3$, electron capture on neutron-rich nuclei lowers $Y_e$ in the new model relative to the old model. The higher capture rates in the new model increase neutrino energy losses and lower the core entropy and temperature. The resulting reduction in the free-proton abundance further increases the contribution of neutron-rich nuclei to electron capture.
Nuclear capture also changes the neutrino spectrum. In nuclear capture, the larger $Q$ value [Fig.~\ref{energy_scales}] leaves less energy for the outgoing neutrino than in capture on a free proton. Accordingly, the right panel of Fig.~\ref{15M_comparison} shows that enhanced capture on heavy nuclei increases the neutrino luminosity and lowers the mean neutrino energy, making the core more transparent to neutrinos.

The decrease in $Y_e$ reduces the mass of the inner homologous core by about 20\% relative to the old model~\cite{Hix_PRL91,Janka_PhysRep442}. At bounce, the density and entropy in the inner core are lower by about 15\% and 5\%, respectively. The new model therefore produces a weaker shock that must traverse more material in the outer iron core, making an explosion more difficult.
The LMP+SMMC/RPA rates also alter the outer iron core. Slower deleptonization slows the collapse of this region and leads to a lower density ahead of the shock and a lower shock velocity relative to the infalling matter than in the old model (see Fig.~1 of Ref.~\cite{Hix_PRL91}). The shock encounters less ram pressure and propagates farther even though it has less energy. The spherically symmetric simulation still yields no explosion.
Reference~\cite{Hix_PRL91} noted that the new model gives steeper entropy and lepton-fraction ($Y_\text{lep}$) gradients in the inner core. In multidimensional simulations, these gradients can substantially affect the strength, extent, and location of convection and other hydrodynamic instabilities.

Electron capture on heavy neutron-rich nuclei remains incompletely understood under conditions relevant to stellar collapse, and the remaining uncertainties affect collapse simulations~\cite{Sullivan_APJ816,Raduta_PRC93,Furasawa_PRC95,Raduta_PRC95,Yudin_MNRAS483,Nagakura_APJS240,Pascal_PRC101}. The contribution of a nuclear species to the decrease in electron number depends on both its abundance $Y(A,Z)$ and its capture rate $\lambda^\mathrm{ec}_{A,Z}$. Uncertainties in either quantity affect the total nuclear electron-capture rate $\Lambda^\text{ec}$~\eqref{EC_Lambda_tot} and thereby the simulation results.

Nuclear abundances depend on the equation of state and the properties of nuclei far from the valley of stability, for which experimental and theoretical information is limited. References~\cite{Raduta_PRC93,Furasawa_PRC95,Yudin_MNRAS483} examined how these properties affect stellar electron capture. Raduta et al. found that uncertainties in nuclear binding energies and possible shell quenching alter $Y(A,Z)$ and can change the total capture rate by up to 30\%~\cite{Raduta_PRC93}.

\begin{figure}[t]
 \begin{centering}
 \includegraphics[width=0.99\columnwidth]{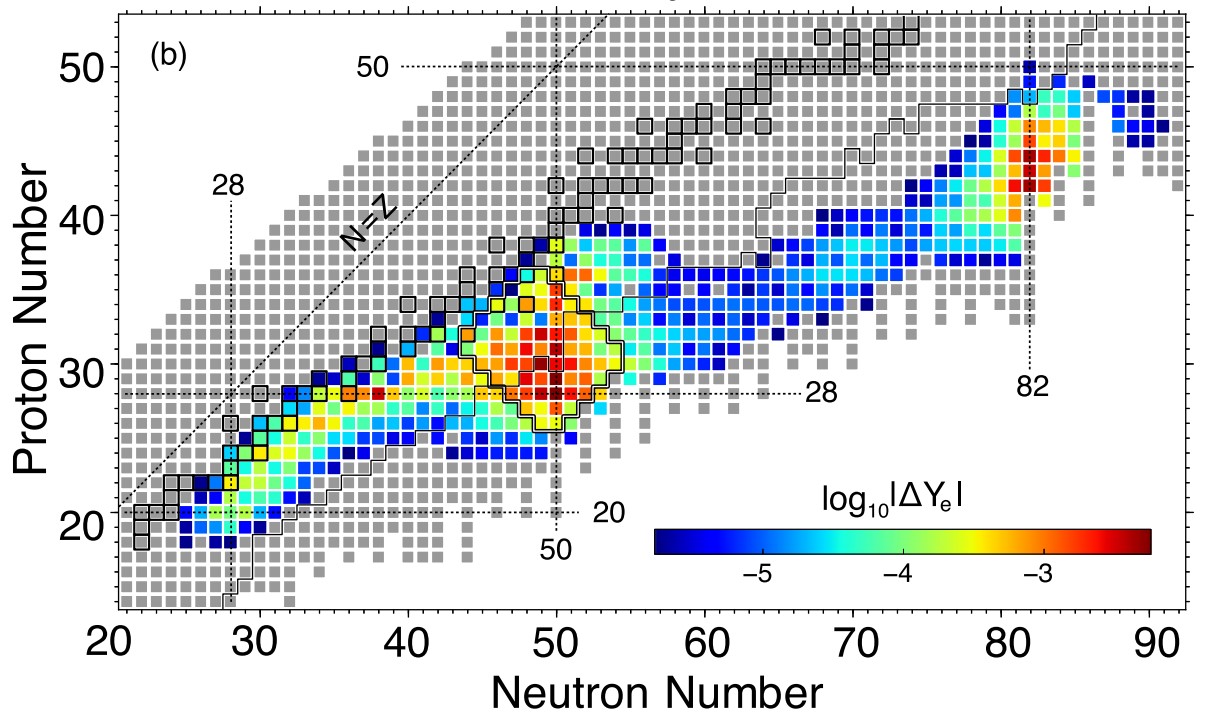}
\caption{The 500 nuclei with the largest absolute contributions $|\Delta Y_e|$ to the change in the electron fraction due to electron capture up to neutrino trapping. Reprinted from~\cite{Sullivan_APJ816}.}
 \label{sullivan2}
 \end{centering}
\end{figure}

Sullivan et al. showed that uncertainties in nuclear capture rates $\lambda^\mathrm{ec}_{A,Z}$ have a greater effect on the inner-core mass before bounce and the peak neutrino luminosity than the choice of progenitor or equation of state~\cite{Sullivan_APJ816}. Reference~\cite{Pascal_PRC101} reached the same conclusion. Both Ref.~\cite{Sullivan_APJ816} and a later, more detailed study~\cite{Titus_JPhG45} found the greatest sensitivity to the rates for neutron-rich nuclei near the shell closures at $N=50$ and $N=82$ [Fig.~\ref{sullivan2}]. Their closed neutron shells make these nuclei the most abundant species in the core. The simulations included several thousand nuclei. The analysis attributed about 50\% of the spread in key collapse quantities, including the lepton and electron fractions, entropy, density, and infall velocity, to uncertainties in the capture rates for 74 nuclei with $N\approx50$ between $^{78}$Ni and $^{88}$Sr~\cite{Titus_JPhG45}.\,\footnote{Nuclei with $N\approx82$ contribute significantly to electron capture at high densities before core bounce\,\cite{Titus_JPhG45}.}

The authors of Refs.~\cite{Sullivan_APJ816,Titus_JPhG45} argued that the $N=50$ shell gap above the filled neutron $1g_{9/2}$ subshell could strongly suppress stellar electron capture, particularly on nuclei with $Z<40$. These nuclei are abundant before neutrino trapping, at densities of a few $10^{11}\,\text{g\,cm}^{-3}$. The gap suppresses Pauli unblocking by inhibiting the formation of neutron holes in the $pf$ shell. Exciting protons into the $1g_{9/2}$ orbital would mainly unblock GT$_+$ transitions to the neutron $1g_{7/2}$ orbital. These transitions populate relatively high-lying daughter states and would therefore contribute negligibly to the capture rate.

Measurements confirmed strong blocking of GT$_+$ transitions from the ground states of $N=50$ nuclei. The ($t,\,^3\text{He}\!+\!\gamma$) experiments on $^{86}$Kr\,\cite{Titus_PRC100} and $^{88}$Sr\,\cite{Zamora_PRC100} detected no GT$_+$ strength at daughter-nucleus excitation energies below 7\,MeV. Electron-capture rates calculated from the measured ground-state GT$_+$ distributions were substantially suppressed for $N=50$ nuclei.

Thus, the SMMC/RPA prediction that configuration mixing dominates the unblocking of GT$_+$ transitions in neutron-rich nuclei is inconsistent with these experimental results. The hybrid model implicitly places GT$_+$ transitions unblocked by configuration mixing and thermal effects at the same energy. Once the SMMC occupation numbers enter the RPA equations, the model no longer distinguishes the two mechanisms. The unperturbed configuration energies depend on the differences between the initial and final single-particle energies. An analogous approximation for pairing correlations in open-shell nuclei would use BCS occupation numbers in the RPA equations in place of the QRPA treatment.\,\footnote{In this approximation, a Slater determinant would represent the unperturbed nuclear ground state in place of the BCS vacuum.} The unperturbed configurations would have energies given by single-particle energy differences in place of the corresponding two-quasiparticle energies. This approximation can underestimate the energies of particle–particle and hole–hole configurations associated with transitions unblocked by pairing. Similarly, taking the SMMC occupation numbers as input to RPA can underestimate the energies of transitions unblocked by nucleon correlations and overestimate the role of configuration mixing in producing low-energy GT$_+$ strength.

Using measured ground-state GT$_+$ strength distributions to calculate stellar electron-capture rates would be justified under the Brink–Axel hypothesis, which assumes that distributions built on excited states are identical to the ground-state distribution. In the stellar core, capture occurs at temperatures of about $T = 1$\,MeV. In the Fermi-gas model, the average excitation energy ($U\approx AT^2/8$) at this temperature is about 10\,MeV for nuclei with $A\approx80$, above the shell gaps at $N = 50$ and $Z = 40$ [Fig.~\ref{76Ge_sp_levels}]. The thermal ensemble relevant to electron capture on neutron-rich nuclei thus includes excited states with protons in the $1g_{9/2}$ orbital and neutron holes in the $pf$ shell and the $1g_{9/2}$ orbital. As shown in the previous section, TQRPA predicts that thermal excitations substantially change the GT$_+$ strength distributions in iron-group nuclei and affect their electron-capture rates and cross sections. The TQRPA calculations below predict even stronger thermal changes in the GT$_+$ distributions of neutron-rich nuclei, making the ground-state strength function inadequate for calculating rates under high-temperature stellar conditions.

\subsection{Mechanisms for unblocking GT$_+$ transitions}\label{unblocking_mechanisms}

A simple toy model illustrates the unblocking of GT$_+$ transitions in hot neutron-rich nuclei. The model has two parent basis states (configurations), $\ket{0}$ and $\ket{1}$, with energies $E_0$ and $E_1$, and one daughter state $\ket{f}$ with energy $E_f$. We assume that the GT$_+$ transition from the lowest-energy state $\ket{0}$ to $\ket{f}$ is blocked, for example by the Pauli principle. The transition from $\ket{1}$ to $\ket{f}$ is allowed and has strength $B_{1f}=|\braket{f|\mathrm{GT}_+|1}|^2$. The model shows how thermal populations and configuration mixing affect the energies of unblocked GT$_+$ transitions and the centroid of the strength distribution.

\begin{figure*}[t]
 \begin{centering}
 \includegraphics[width=0.7\textwidth]{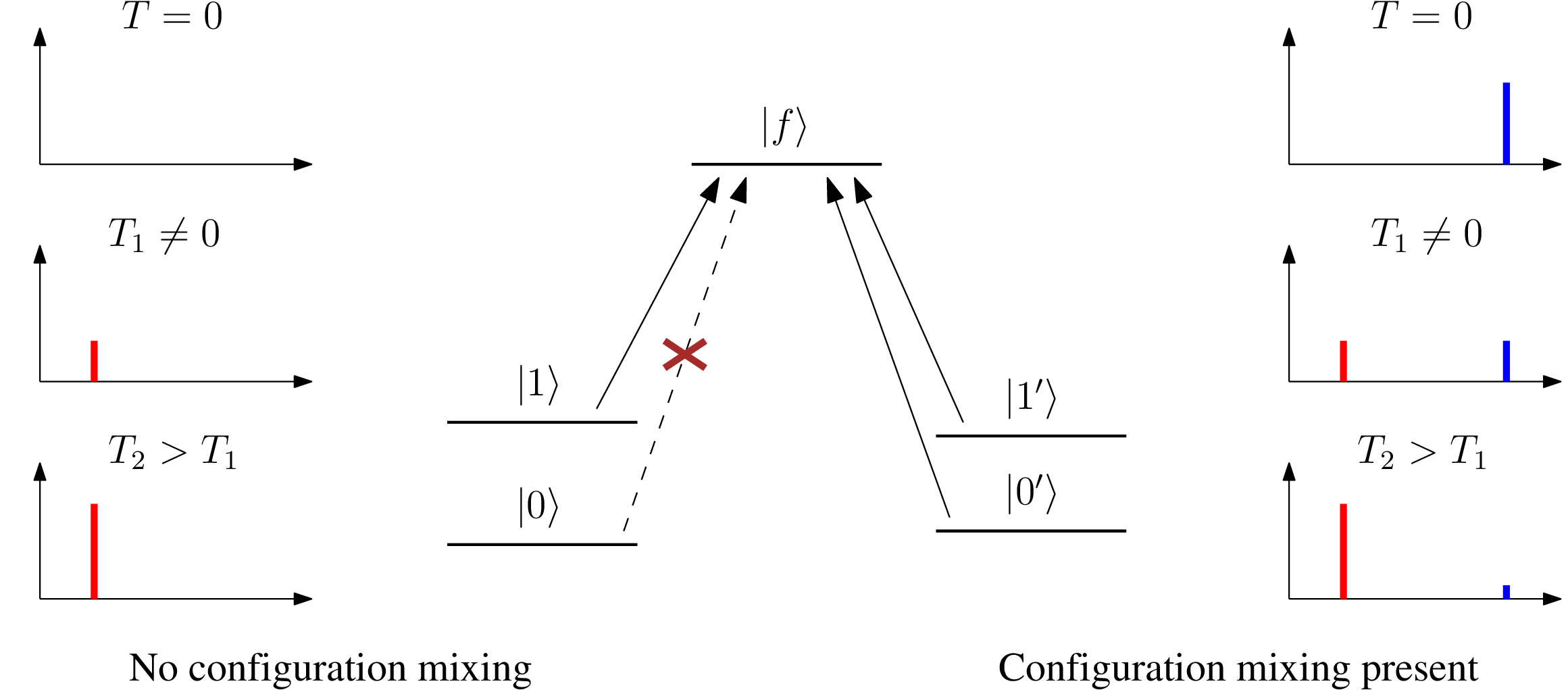}%
\caption{Temperature dependence of the GT$_+$ strength function in the toy model described in the text.}
 \label{simple_model}
 \end{centering}
\end{figure*}

In the absence of configuration mixing, the GT$_+$ strength function follows the evolution shown in the left panel of Fig.~\ref{simple_model}. At $T=0$, the GT$_+$ transition is blocked. Thermal population of $\ket{1}$ unblock the transition, whose contribution to the strength function grows with temperature at a fixed energy $E_{1f}=E_f-E_1$.

With configuration mixing, the GT$_+$ transition is unblocked at $T=0$ because the state $\ket{1}$ contributes to the ground state $\ket{0^\prime}=\alpha_0\ket{0} + \beta_0\ket{1}$ ($|\alpha_0|^2+|\beta_0|^2=1$). At $T\ne 0$, the transition from the excited state $\ket{1^\prime}=\alpha_1\ket{0} + \beta_1\ket{1}$ ($|\alpha_1|^2+|\beta_1|^2=1$) also contributes. With the mixed ground state as the energy origin for the Boltzmann weights, the thermally averaged strength function is
\begin{multline}
   S_{\text{GT}_+}(E,T) = \sum_{i'}p_{i'}(T)B_{i'f}\delta(E-E_{i'f})
   \\
   =\frac{1}{Z(T)}\Big\{|\braket{f|\mathrm{GT}_+|0^\prime}|^2\delta(E-E_{0^\prime f})  \\ + \mathrm{e}^{-E_{1^\prime}/T}|\braket{f|\mathrm{GT}_+|1^\prime}|^2\delta(E-  E_{1^\prime f})\Big\}
   \\
  =\frac{B_{1f}}{1+\mathrm{e}^{-E_{1^\prime}/T}}\Big\{|\beta_0|^2 \delta(E -  E_{0^\prime f}) \\ + \mathrm{e}^{-E_{1^\prime}/T}|\beta_1|^2\delta(E -  E_{1^\prime f})\Big\}.
\end{multline}
The strength function has two peaks at finite temperature (see the right panel of Fig.~\ref{simple_model}). The higher-energy peak comes from the ground state $\ket{0^\prime}$, and the lower-energy peak comes from the excited state $\ket{1^\prime}$. For weak configuration mixing ($|\alpha_0|\gg|\beta_0|$ and $|\beta_1|\gg|\alpha_1|$), the peak energies are approximately
\begin{align}\label{model_splitting}
   E_{1^\prime f}&\approx E_{1f},\notag\\
   E_{0^\prime f}&\approx E_{1f} + (E_1 - E_0),
\end{align}
and their separation is close to the energy difference between the basis configurations $\ket{0}$ and $\ket{1}$.  Because $|\beta_1|\gg|\beta_0|$, the ground-state transition contributes relatively little at sufficiently high temperatures. The lower-energy peak therefore gains relative strength and eventually dominates as thermal unblocking takes over (see the right panel of Fig.~\ref{simple_model}). Configuration mixing and thermal population thus unblock the same underlying GT$_+$ transition $\ket{1}\to\ket{f}$ at different transition energies. The total GT$_+$ strength is also temperature dependent,
\begin{equation}
    S_+(T) =\frac{1 +  \mathrm{e}^{-E_{1^\prime}/T}|\beta_1/\beta_0|^2}{1+\mathrm{e}^{-E_{1^\prime}/T}}\,B_{1f}|\beta_0|^2.
\end{equation}
For weak mixing, the high-temperature limit of $S_+(T)/S_+(0)$ is approximately $|\beta_1/\beta_0|^2/2$.

When both mechanisms operate, temperature changes the total GT$_+$ strength and the centroid of its distribution. The relative contribution of transitions unblocked by configuration mixing decreases as transitions from thermally populated excited states gain weight. All else being equal, lower GT$_+$ transition energies favor electron capture, so thermal unblocking is more effective in this model. A similar temperature dependence may occur in the GT$_+$ strength functions of neutron-rich nuclei if their configuration mixing is sufficiently weak.

\begin{figure}[t]
 \begin{centering}
 \includegraphics[width=0.8\columnwidth]{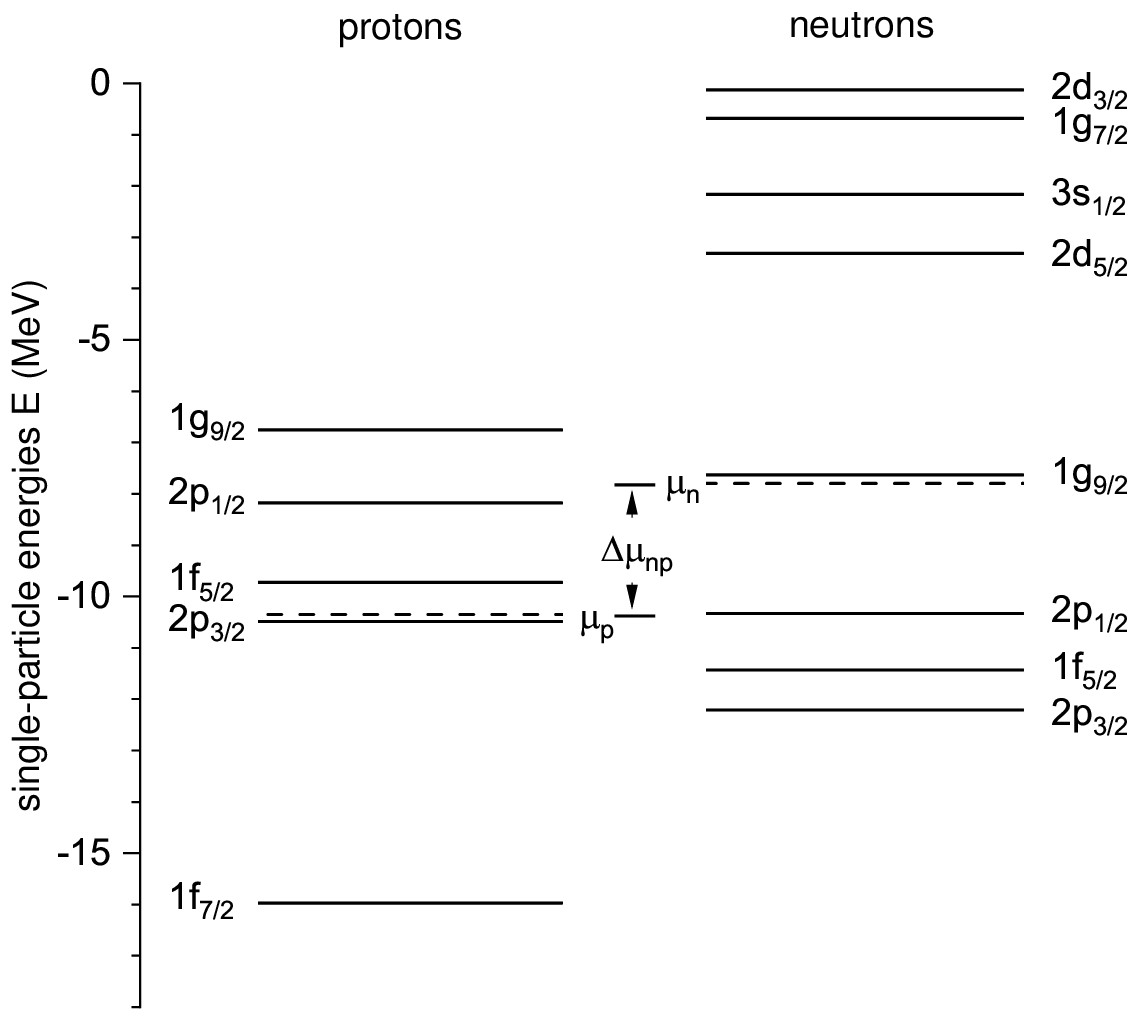}%
\caption{Proton and neutron single-particle levels in the Woods–Saxon potential for $^{76}$Ge. The chemical potentials $\mu_p$ and $\mu_n$ are obtained from the BCS equations at zero temperature.}
 \label{76Ge_sp_levels}
 \end{centering}
\end{figure}

TQRPA calculations predict a decrease in GT$_+$ transition energies with increasing temperature in neutron-rich nuclei where pairing correlations produce configuration mixing~\cite{Dzhioev_BRAS73_ru,Dzhioev_PhAN72_ru,Dzhioev_PRC81}. We examine this effect for allowed transitions in $^{76}$Ge. Figure~\ref{76Ge_sp_levels} shows the neutron and proton single-particle levels in $^{76}$Ge obtained with the Woods–Saxon potential using the parameters in Table~\ref{VO_gap}.\,\footnote{The single-particle level scheme in Fig.~\ref{76Ge_sp_levels} is similar to that used in Ref.~\cite{Cooperstein_NPA420} to calculate electron-capture rates on $^{82}$Ge.}
In the independent-particle approximation, the ground state of $^{76}$Ge has a filled proton $2p_{3/2}$ subshell and four neutrons in the $1g_{9/2}$ level. The Pauli principle therefore blocks all allowed $p\to n$ transitions from the ground state. Pairing correlations and thermal excitations both redistribute single-particle occupations, smear the neutron and proton Fermi surfaces, and unblock these transitions. Our calculations and those of Refs.~\cite{Cooperstein_NPA420,Langanke_PRC63} indicate that, in neutron-rich nuclei with $Z < 40$ and $N > 40$, two $p \to n$ Gamow–Teller transitions dominate the allowed strength. They are the particle–particle ($pp$) transition $1g^p_{9/2} \to 1g^n_{7/2}$ and the hole–hole ($hh$) transition $1f^p_{7/2} \to 1f^n_{5/2}$. The $pp$ transition opens when protons occupy the $1g^p_{9/2}$ level, and the $hh$ transition opens when vacancies form in the neutron $1f^n_{5/2}$ level. Other transitions contribute less because their matrix elements are small (as for $2p^p_{3/2} \to 2p^n_{1/2,3/2}$) or because both the initial and final levels must be unblocked (as for $1g^p_{9/2} \to 1g^n_{9/2}$). We refer to these two dominant single-particle GT$_+$ transitions as resonant transitions.

\begin{figure*}[t]
 \begin{centering}
 \includegraphics[width=0.8\textwidth]{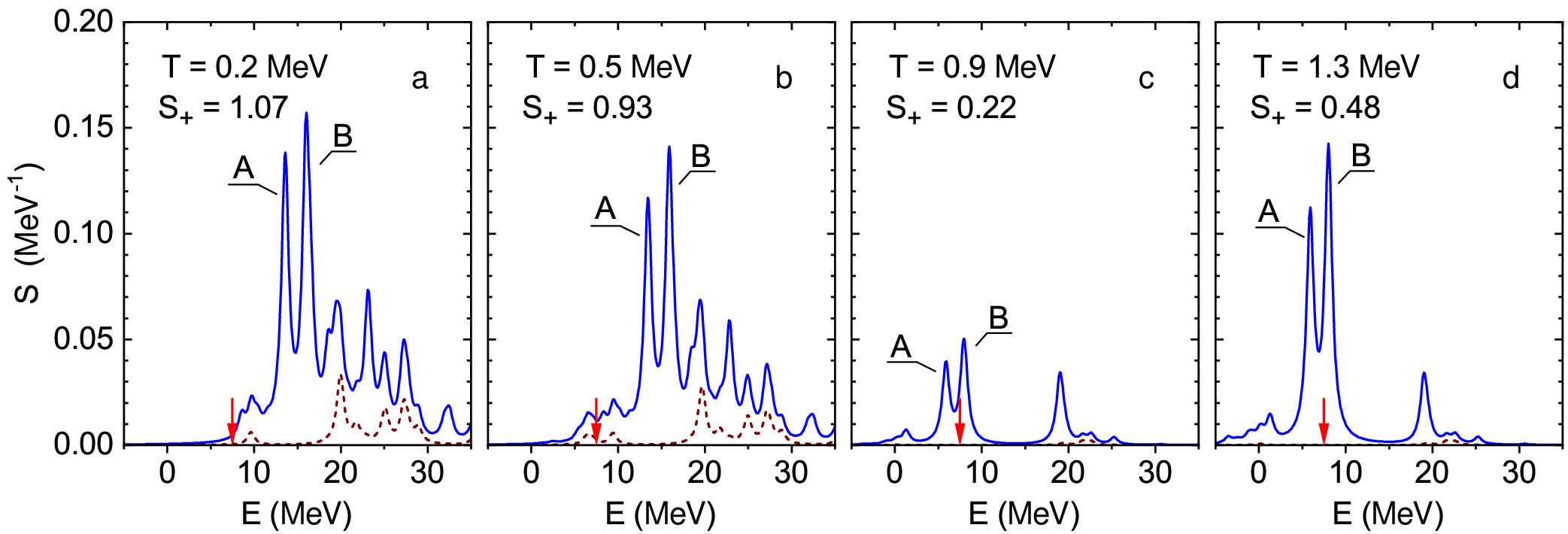}%
\caption{Strength distributions for allowed ($0^+$ and $1^+$) $p\to n$ transitions in $^{76}$Ge as functions of transition energy at several temperatures. The distributions are folded with a Breit–Wigner function of width 1\,MeV. The dashed line shows the $0^+$ contribution. The arrows mark the zero-temperature electron-capture threshold $Q = M_f - M_i = 7.52$~MeV. The resonant GT$_+$ transitions $1f^p_{7/2}\to 1f^n_{5/2}$ and $1g^p_{9/2}\to 1g^n_{7/2}$ are labeled $A$ and $B$, respectively.}
 \label{76Ge_GT_QPM}
 \end{centering}
\end{figure*}

Figure~\ref{76Ge_GT_QPM} shows the QPM-TQRPA strength distributions for allowed $p\to n$ transitions in $^{76}$Ge at several temperatures~\cite{Dzhioev_BRAS73_ru,Dzhioev_PRC81}. Fermi ($0^+$) transitions contribute little to the strength, so the discussion of allowed transitions below refers to GT$_+$ transitions. As the temperature rises, the main peaks shift from $E \approx 14-17$~MeV to energies near and below the threshold $Q$. The total allowed strength decreases near the critical temperature $T_\mathrm{cr}\approx 0.8$~MeV.\footnote{The same effects were found for $^{80}$Ge in Ref.~\cite{Dzhioev_PhAN72_ru}.} The loss of the energy required to break a proton Cooper pair largely accounts for the shift in iron-group nuclei and explains only part of the shift of about 8~MeV here.

To explain this shift, we neglect the residual interaction between thermal quasiparticles and approximate each charge-exchange thermal one-phonon state excited by a GT$_+$ transition in hot $^{76}$Ge as a pure two-thermal-quasiparticle state.\,\footnote{The residual particle–hole interaction has small matrix elements among the particle–particle and hole–hole configurations considered here. TQRPA correlations therefore mix the configurations of two thermal quasiparticles only weakly and have little effect on the GT$_+$ peaks in neutron-rich nuclei.} In this limit, TQRPA reduces to TQBCS [Sec.~VII, Part~I]. As shown in Sec.~VIII of Part~I, the GT$_+$ operator excites four configurations from the thermal TQBCS vacuum. Each consists of two thermal quasiparticles,
$[\beta^\dag_{j_p}\beta^\dag_{j_n}]^1_\mu$,
$[\widetilde\beta^\dag_{\bar\jmath_p}\widetilde\beta^\dag_{\bar\jmath_n}]^1_\mu$,
$[\beta^\dag_{j_p}\widetilde\beta^\dag_{\bar\jmath_n}]^1_\mu$, and
$[\widetilde\beta^\dag_{\bar\jmath_p}\beta^\dag_{j_n}]^1_\mu$.
The corresponding transition energies and strengths are [Eqs.~201,\,276, Part~I]
\begin{widetext}
\begin{align}\label{unblocked_conf}
  &E_1(j_p\to j_n) = \varepsilon_{j_p} + \varepsilon_{j_n} + \Delta_{np}, &B_1 (j_p\to j_n) = |f_{j_pj_n}|^2v^2_{j_p}u^2_{j_n}x^2_{j_p}x^2_{j_n};
  \notag\\
  &E_2(j_p\to j_n) = -(\varepsilon_{j_p} + \varepsilon_{j_n}) + \Delta_{np}, &B_2 (j_p\to j_n) = |f_{j_pj_n}|^2u^2_{j_p}v^2_{j_n}y^2_{j_p}y^2_{j_n};
  \notag\\
  &E_3(j_p\to j_n) = \varepsilon_{j_p} - \varepsilon_{j_n} + \Delta_{np}, &B_3 (j_p\to j_n) = |f_{j_pj_n}|^2v^2_{j_p}v^2_{j_n}x^2_{j_p}y^2_{j_n};
  \notag\\
  &E_4(j_p\to j_n) = -(\varepsilon_{j_p} - \varepsilon_{j_n}) + \Delta_{np}, &B_4 (j_p\to j_n) = |f_{j_pj_n}|^2u^2_{j_p}u^2_{j_n}y^2_{j_p}x^2_{j_n},
\end{align}
\end{widetext}
where $f_{j_pj_n}=\rmatrixe{j_n}{\bm\sigma t_+}{j_p}$ is the reduced single-particle matrix element. Here, $j_p\to j_n$ denotes either the $1f^p_{7/2}\to 1f^n_{5/2}$ or the $1g^p_{9/2}\to 1g^n_{7/2}$ resonant transition.

The total strength of the $j_p\to j_n$ transition is
\begin{equation}\label{S_t_unbl}
  S_+(j_p\to j_n) = \sum_i B_i(j_p\to j_n) = |f_{j_pj_n}|^2 n_{j_p}(1-n_{j_n}),
\end{equation}
where $n_j=u^2_jy^2_j + v^2_jx^2_j$ is the occupation number of the single-particle level $j$ and depends on both pairing correlations and thermal effects [Eq.~185, Part~I]. The product $n_{j_p}(1-n_{j_n})$ gives the probability of unblocking the transition $j_p\to j_n$. Its temperature dependence enters through the Bogoliubov coefficients $(u,v)$ and the thermal transformation coefficients $(x,y)$.

Equation~\eqref{unblocked_conf} shows that at low temperatures, when $y_j^2 \approx 0$, the GT$_+$ operator predominantly excites the configurations $[\beta^\dag_{1f^p_{7/2}}\beta^\dag_{1f^n_{5/2}}]^1_\mu$ and $[\beta^\dag_{1g^p_{9/2}}\beta^\dag_{1g^n_{7/2}}]^1_\mu$. These configurations produce the resonance peaks at $E_1(1f^p_{7/2} \to 1f^n_{5/2}) \approx 14$~MeV and $E_1(1g^p_{9/2} \to 1g^n_{7/2}) \approx 17$~MeV [Figs.~\ref{76Ge_GT_QPM}(a) and~\ref{76Ge_GT_QPM}(b)]. The strengths $B_1(1f^p_{7/2} \to 1f^n_{5/2})$ and $B_1(1g^p_{9/2} \to 1g^n_{7/2})$ are nonzero because pairing correlations produce, on average, $(2\cdot 9/2+1)v^2_{1g^p_{9/2}}$ protons in the $1g^p_{9/2}$ level and $(2\cdot 5/2+1)u^2_{1f^n_{5/2}}$ neutron holes in the $1f^n_{5/2}$ level. As the temperature rises, excited states with configurations different from that of the ground state gain statistical weight. Pairing correlations weaken in the thermal ensemble, reducing $u^2_{1f^n_{5/2}}$ and $v^2_{1g^p_{9/2}}$. The resonance peaks at $E \approx 14$--$17$~MeV therefore lose strength. At $T \approx T_\mathrm{cr}$, both $u^2_{1f^n_{5/2}}$ and $v^2_{1g^p_{9/2}}$ vanish, and the peaks disappear from the GT$_+$ distribution [Fig.~\ref{76Ge_GT_QPM}(c)].

As these peaks weaken, GT$_+$ strength accumulates near the reaction threshold at $E \approx 6-9$~MeV [Figs.~\ref{76Ge_GT_QPM}(c) and~\ref{76Ge_GT_QPM}(d)]. The downward redistribution reflects an increasing contribution from GT$_+$ transitions originating in thermally excited states with protons in the $1g^p_{9/2}$ level or neutron holes in the $1f^n_{5/2}$ level, or both. These states gain statistical weight with increasing temperature, and the thermal quasiparticle occupation numbers $y^2_{1g^p_{9/2}}$ and $y^2_{1f^n_{5/2}}$ increase. The resonant transitions thus reopen through processes that annihilate thermally excited quasiparticles. The two unblocking mechanisms together give a temperature-dependent total allowed strength $S_+$. This strength reaches a minimum at $T\approx T_\mathrm{cr}$, where pairing has weakened and thermal unblocking is still weak.

The annihilation of a thermally excited quasiparticle is represented by the creation of a tilde thermal quasiparticle with negative energy. Thermal unblocking of the resonant transitions therefore excites the configurations $[\beta^\dag_{1f^p_{7/2}}\widetilde{\beta}^\dag_{\overline{1f^n_{5/2}}}]^1_\mu$ and $[\widetilde{\beta}^\dag_{\overline{1g^p_{9/2}}}\beta^\dag_{1g^n_{7/2}}]^1_\mu$. The corresponding transition energies, $E_3(1f^p_{7/2} \to 1f^n_{5/2})$ and $E_4(1g^p_{9/2} \to 1g^n_{7/2})$, involve differences between quasiparticle energies. The peaks therefore lie far below those of the resonant transitions at $T < T_\mathrm{cr}$, where pairing correlations dominate unblocking. Neglecting $\Delta M_{np}$ gives $\Delta_{np}=\mu_n-\mu_p$. Once pairing has vanished, the energies of the thermally unblocked transitions approximately equal the differences between the final and initial single-particle energies, $E_3(1f^p_{7/2} \to 1f^n_{5/2}) \approx E_{1f^n_{5/2}} - E_{1f^p_{7/2}}$ and $E_4(1g^p_{9/2} \to 1g^n_{7/2}) \approx E_{1g^n_{7/2}} - E_{1g^p_{9/2}}$.

The $^{76}$Ge results thus illustrate how weakening pairing correlations with increasing temperature shift GT$_+$ strength downward in neutron-rich nuclei. The same mechanism also applies beyond $^{76}$Ge. At $T=0$, pairing mixes independent-particle configurations in the ground-state wave function. The unperturbed ground-state configuration $\ket{0p0h}$ and excited $\ket{2p2h}$ configurations give the largest contributions. GT$_+$ transitions from $\ket{0p0h}$ are blocked. Transitions from $\ket{2p2h}$ configurations with protons in the $1g_{9/2}$ level or neutron holes in the $1f_{5/2}$ level, or both, are allowed. As in the toy model, increasing temperature gives greater statistical weight to excited states with a small $\ket{0p0h}$ component. Transitions from these states come to dominate the GT$_+$ strength distribution. Pairing correlations weaken, and the GT$_+$ peaks shift to lower energies.
Neglecting the temperature dependence of the quasiparticle energies, Eq.~\eqref{unblocked_conf} gives an energy lowering of $2\varepsilon_{1g^p_{9/2}}$ for $1g^p_{9/2} \to 1g^n_{7/2}$ and $2\varepsilon_{1f^n_{5/2}}$ for $1f^p_{7/2} \to 1f^n_{5/2}$. With the approximation $2\varepsilon_j \approx 2|E_j-\mu|$, the lowering is set by the excitation energy of the relevant $\ket{2p2h}$ configuration relative to $\ket{0p0h}$. This is the same dependence found in the toy model [Eq.~\eqref{model_splitting}].

The hybrid SMMC/RPA model incorporates both mechanisms through the single-particle occupation numbers and assigns the same unperturbed energy to an unblocked GT$_+$ transition whichever mechanism opens it. Using SMMC occupations in the RPA equations gives a reasonably accurate estimate of particle–hole transition energies. For $pp$ and $hh$ transitions unblocked by pairing, however, the single-particle energy difference $E(j_p \to j_n) = E_{j_n} - E_{j_p}$ underestimates the unperturbed energy. In TQRPA, this dependence applies only to thermally unblocked $pp$ and $hh$ transitions. As a result, the hybrid SMMC/RPA model overestimates the role of configuration mixing in producing low-energy GT$_+$ transitions. Thermal unblocking changes their strengths while leaving the unperturbed energies fixed (see Fig.~\ref{74Ge_unblocking} and the accompanying discussion).

\begin{figure}[t]
 \begin{centering}
 \includegraphics[width=0.99\columnwidth]{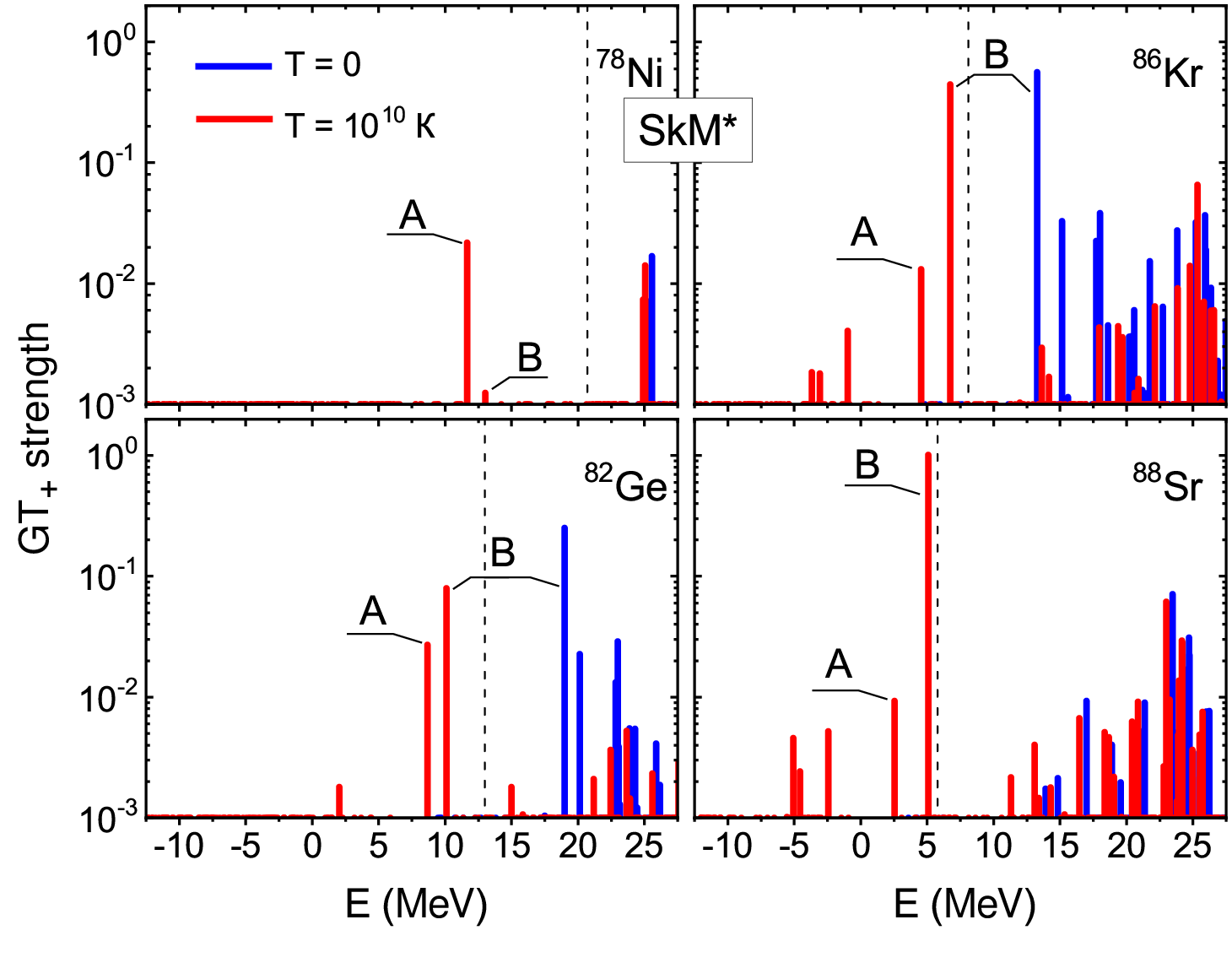}
%%%%
 \includegraphics[width=0.99\columnwidth]{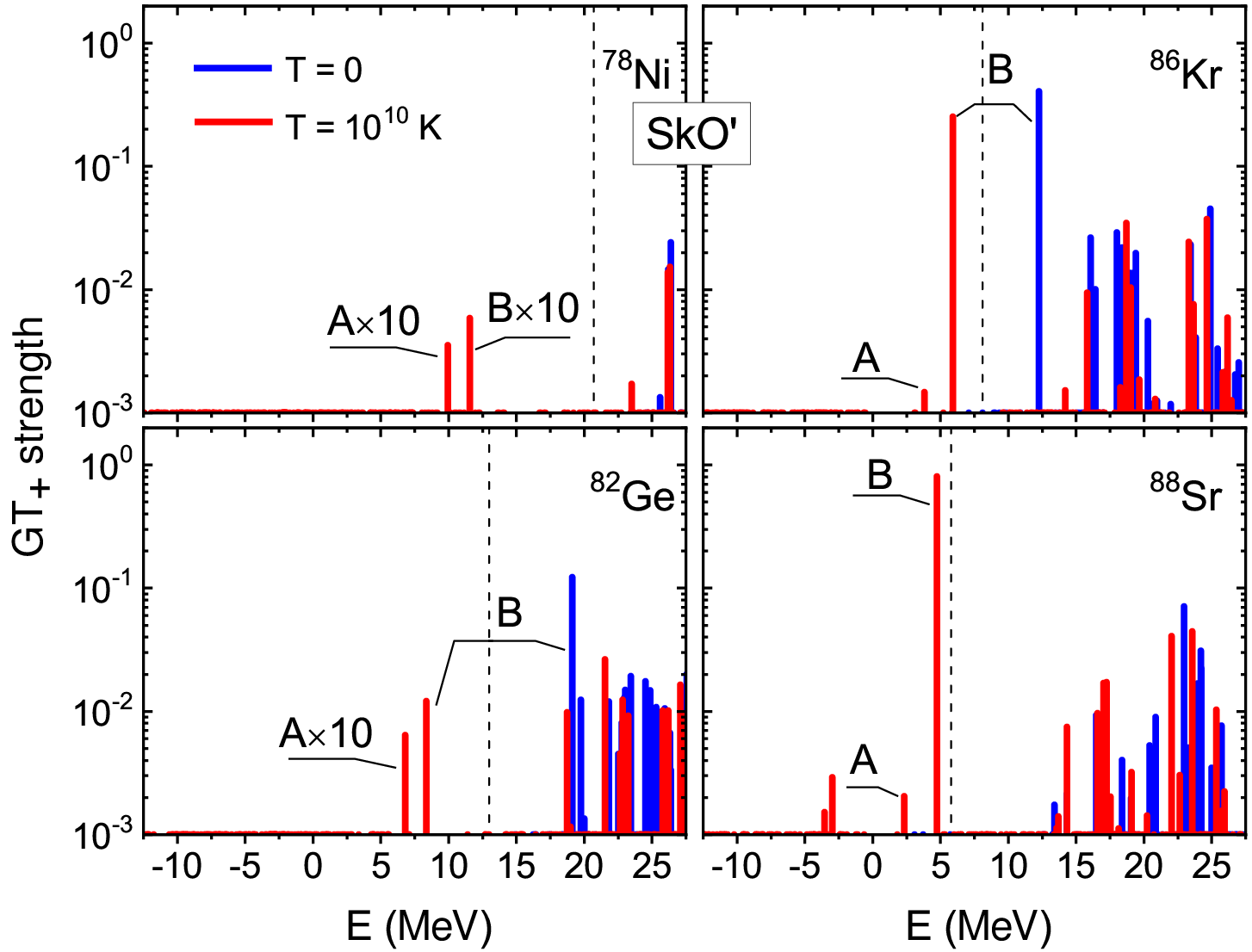}
\caption{GT$_+$ strength distributions for $^{78}$Ni, $^{82}$Ge, $^{86}$Kr, and $^{88}$Sr at $T=0$ and $T=10^{10}$\,K (0.86~MeV). The vertical dashed lines mark the ground-state reaction thresholds $Q=M_f-M_i$. The values are
$Q(^{78}\mathrm{Ni})=20.7$~MeV, $Q(^{82}\mathrm{Ge})=13.0$~MeV, $Q(^{86}\mathrm{Kr})=8.1$~MeV, and $Q(^{88}\mathrm{Sr})=5.8$~MeV~\cite{Moller_ADNDT109}.
The labels $A$ and $B$ denote the resonant GT$_+$ transitions $A\equiv 1f^p_{7/2}\to 1f^n_{5/2}$ and $B\equiv 1g^p_{9/2}\to 1g^n_{7/2}$. Peaks labeled $A\times10$ and $B\times10$ are multiplied by a factor of 10 for clarity.}
 \label{GT_strength_SkM&SkO}
 \end{centering}
\end{figure}

References~\cite{Sullivan_APJ816,Titus_JPhG45} identify neutron-rich nuclei with the closed neutron shell $N=50$ as some of the most abundant species in the collapsing core and hence important contributors to electron capture. Reference~\cite{Dzhioev_PRC101} examined GT$_+$ unblocking in these nuclei within Skyrme-TQRPA. Figure~\ref{GT_strength_SkM&SkO} compares the GT$_+$ strength distributions for $^{78}$Ni, $^{82}$Ge, $^{86}$Kr, and $^{88}$Sr obtained with the SkM$^*$~\cite{Bartel_NPA386} and SkO$^\prime$~\cite{Reinhard_PRC60} parameterizations at $T=0$ and $T=10^{10}$\,K. The Skyrme–Hartree–Fock calculations give the same ordering of the single-particle levels as in Fig.~\ref{76Ge_sp_levels}. The level energies depend on the nucleus and the Skyrme parameterization. All four nuclei have vanishing neutron pairing in these calculations because of the $N=50$ shell closure. Proton pairing also vanishes in $^{78}$Ni and $^{88}$Sr, which have closed proton $1f_{7/2}$ and $1f_{5/2}$ subshells, respectively. For $^{82}$Ge and $^{86}$Kr, the proton gaps at $T=0$ are $\Delta_p=1.22$~MeV and $\Delta_p=1.28$~MeV, respectively.

The absence of pairing in $^{78}$Ni and $^{88}$Sr leaves the ground-state ($T=0$) distributions without peaks from resonant GT$_+$ transitions. The remaining GT$_+$ strength comes from high-energy $2\hbar\omega$ transitions. In $^{82}$Ge and $^{86}$Kr, proton pairing partly fills the $1g^p_{9/2}$ level\,\footnote{The BCS occupations of the $1g^p_{9/2}$ level in $^{82}$Ge and $^{86}$Kr are 0.2 and 0.4, respectively.} and unblocks the resonant $pp$ transition $1g^p_{9/2}\to 1g^n_{7/2}$. The ground-state GT$_+$ distributions calculated for $^{88}$Sr and $^{86}$Kr agree with the experimental finding~\cite{Titus_PRC100,Zamora_PRC100} that no GT$_+$ strength was detected below 7~MeV in daughter-nucleus excitation energy.

\begin{figure}[t]
 \begin{centering}
 \includegraphics[width=0.99\columnwidth]{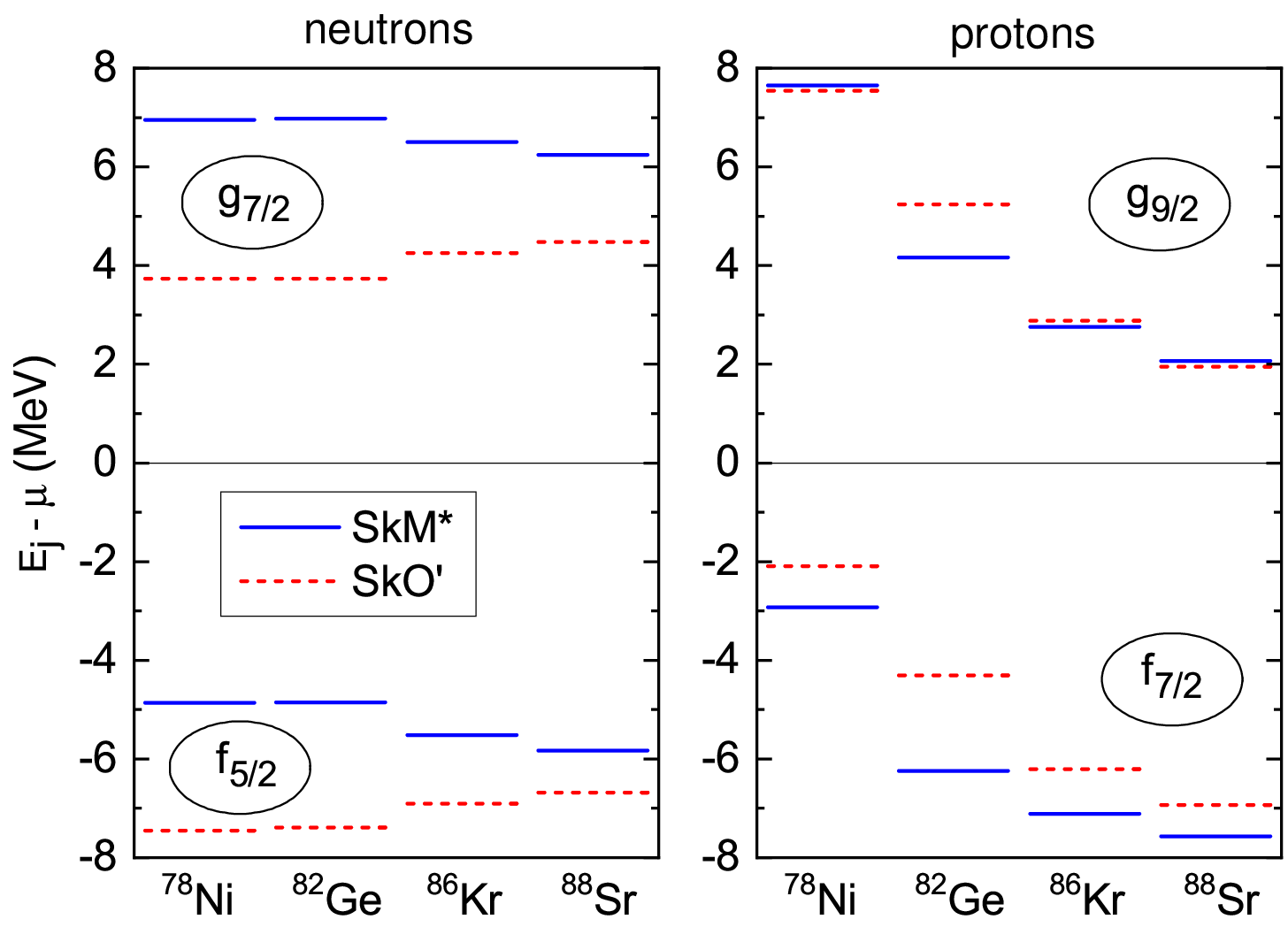}
\caption{Neutron ($1f_{5/2}$, $1g_{7/2}$) and proton ($1f_{7/2}$, $1g_{9/2}$) single-particle energies $E_j$ relative to their chemical potentials $\mu_{n,p}$ at $T=10^{10}$~K. The quasiparticle energies are $\varepsilon_j=|E_j-\mu|$.}
 \label{sp_levels_SkM&SkO}
 \end{centering}
\end{figure}

As in $^{76}$Ge [Fig.~\ref{76Ge_GT_QPM}], raising the temperature to $T=10^{10}$\,K unblocks resonant transitions below the ground-state reaction threshold $Q = M_f - M_i$.\label{disc_res_trans} Figure~\ref{GT_strength_SkM&SkO} shows that the strength of the thermally unblocked $hh$ transition $1f^p_{7/2} \to 1f^n_{5/2}$ is sensitive to the Skyrme parameterization and varies only moderately among the nuclei. The $pp$ transition $1g^p_{9/2} \to 1g^n_{7/2}$ gains three orders of magnitude in strength as the proton number rises from $Z=28$ to $Z=38$ and is relatively insensitive to the parameterization. To explain this, Fig.~\ref{sp_levels_SkM&SkO} shows the single-particle energies $E_j$ for the particle ($1g^p_{9/2}$, $1g^n_{7/2}$) and hole ($1f^p_{7/2}$, $1f^n_{5/2}$) orbitals relative to the corresponding chemical potentials $\mu_{n,p}$ at $T=10^{10}$~K. For $T>T_\mathrm{cr}$, the quasiparticle energy is $\varepsilon_j = |E_j-\mu|$. The separation $|E_j-\mu|$ therefore determines the thermal quasiparticle occupation probabilities $y^2_j$ [Eq.~184, Part~I].
At $T=10^{10}$~K, the proton orbital $f^p_{7/2}$ remains almost fully occupied ($x^2_{f^p_{7/2}}\approx 1$). With pairing absent, the total strength in Eq.~\eqref{S_t_unbl} for $1f^p_{7/2} \to 1f^n_{5/2}$ transition reduces to $B_3(1f^p_{7/2}\to 1f^n_{5/2})$, which depends mainly on the thermal vacancy probability $y^2_{1f^n_{5/2}}$ in the neutron orbital $f^n_{5/2}$. Figure~\ref{sp_levels_SkM&SkO} shows that SkO$^\prime$ gives a larger quasiparticle energy $\varepsilon_{f^n_{5/2}}=|E_{f^n_{5/2}}-\mu_n|$ than SkM$^*$. The separation $|E_{f^n_{5/2}}-\mu_n|$ changes little with proton number. Consequently, the values of $B_3(1f^p_{7/2}\to 1f^n_{5/2})$ obtained with SkM$^*$ are larger than those with SkO$^\prime$ and vary little among the nuclei considered.
For the $1g^p_{9/2}\to 1g^n_{7/2}$ transition, the strength $B_4(1g^p_{9/2}\to 1g^n_{7/2})$ depends mainly on the occupation of the proton orbital $1g^p_{9/2}$. As shown in Fig.~\ref{sp_levels_SkM&SkO}, the quasiparticle energy $\varepsilon_{g^p_{9/2}}=E_{g^p_{9/2}}-\mu_p$ decreases by a factor of four from $^{78}$Ni to $^{88}$Sr. The occupation factor $y^2_{g^p_{9/2}}$ and hence the transition strength increase by almost three orders of magnitude. The two parameterizations yield similar values of $E_{1g^p_{9/2}} - \mu_p$ and therefore similar strengths.

\begin{figure*}[t]
 \begin{centering}
 \includegraphics[width=0.8\textwidth]{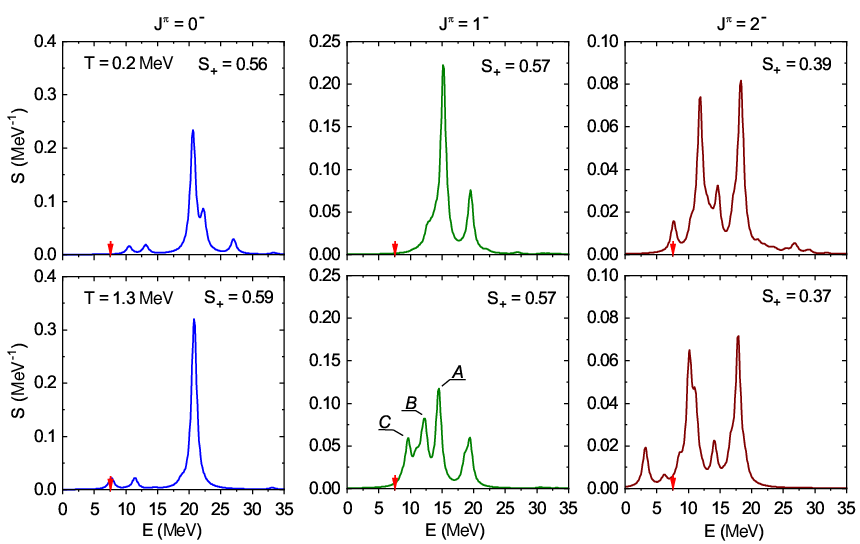}
\caption{Strength distributions for $0^-$, $1^-$, and $2^-$ transitions in $^{76}$Ge at $T=0.2$~MeV (upper panels) and $T=1.3$~MeV (lower panels) as functions of transition energy $E$. The distributions are folded as in Fig.~\ref{76Ge_GT_QPM} for the allowed transitions. The $2^-$ distribution is shown for an electron energy of $25$~MeV. $S_+$ denotes the total strength. The arrows mark the ground-state reaction threshold $Q=7.52$~MeV. The labels $A$--$C$ identify the $1^-$ transitions $A\equiv1f^p_{7/2}\to 2d^n_{5/2}$, $B\equiv 1f^p_{5/2}\to 1g^n_{7/2}$, and $C\equiv 1f^p_{7/2}\to 1g^n_{9/2}$.}
 \label{76Ge_forb_QPM}
 \end{centering}
\end{figure*}

First-forbidden $p \to n$ transitions ($J^\pi = 0^-$, $1^-$, and $2^-$) can also contribute substantially to stellar electron capture on neutron-rich nuclei~\cite{Cooperstein_NPA420,Langanke_PRC63}. We studied the temperature dependence of their strength distributions in $^{76,80}$Ge using QPM-TQRPA in Refs.~\cite{Dzhioev_PhAN72_ru,Dzhioev_PRC81}. The results for the two nuclei were similar, so we discuss the distributions in $^{76}$Ge.

Figure~\ref{76Ge_forb_QPM} shows the strength distributions for $0^-$, $1^-$, and $2^-$ transitions in $^{76}$Ge at $T=0.2$~MeV and $T=1.3$~MeV~\cite{Dzhioev_PRC81}, calculated with the nonrelativistic first-forbidden operators~\cite{Cooperstein_NPA420}. Heating changes the $0^-$ and $2^-$ resonance peaks only slightly. The particle–hole transitions that dominate these peaks have energies that depend less on temperature than those of particle–particle and hole–hole transitions. As pairing correlations vanish, the peaks shift slightly to lower energies. Thermal unblocking of $pp$ and $hh$ transitions adds strength near and below the ground-state reaction threshold.

Heating substantially broadens the $1^-$ strength distribution because the contributing transitions respond differently to temperature. At $T=0.2$\,MeV, the main $1^-$ peak at $E\approx 15$\,MeV comprises three single-particle transitions, $1f^p_{7/2}\to 2d^n_{5/2}$, $1f^p_{5/2}\to 1g^n_{7/2}$, and $1f^p_{7/2}\to 1g^n_{9/2}$. The first is a particle–hole transition with an energy that changes little with temperature. The second and third are particle–particle and hole–hole transitions, respectively. Their energies are substantially lower at $T>T_\text{cr}$ than at $T<T_\text{cr}$. At $T=1.3$\,MeV, the resulting splitting into three components spreads the resonance strength over a wider energy interval. The $1^-$ peak at $E\approx19$\,MeV arises from the particle–hole transition $1f^p_{7/2}\to 1g^n_{7/2}$. Its position and strength are nearly temperature independent. Heating redistributes the $1^-$ strength while the total strength $S_+$ remains constant.

Thus, heating also modifies the strength distributions for forbidden $p\to n$transitions in neutron-rich nuclei, but its main effect is to unblock GT$_+$
  transitions at and below the ground-state reaction threshold.

\subsection{Effect of unblocking GT$_+$ transitions on electron-capture cross sections and rates}

\begin{figure*}[t]
 \begin{centering}
 \includegraphics[width=0.7\textwidth]{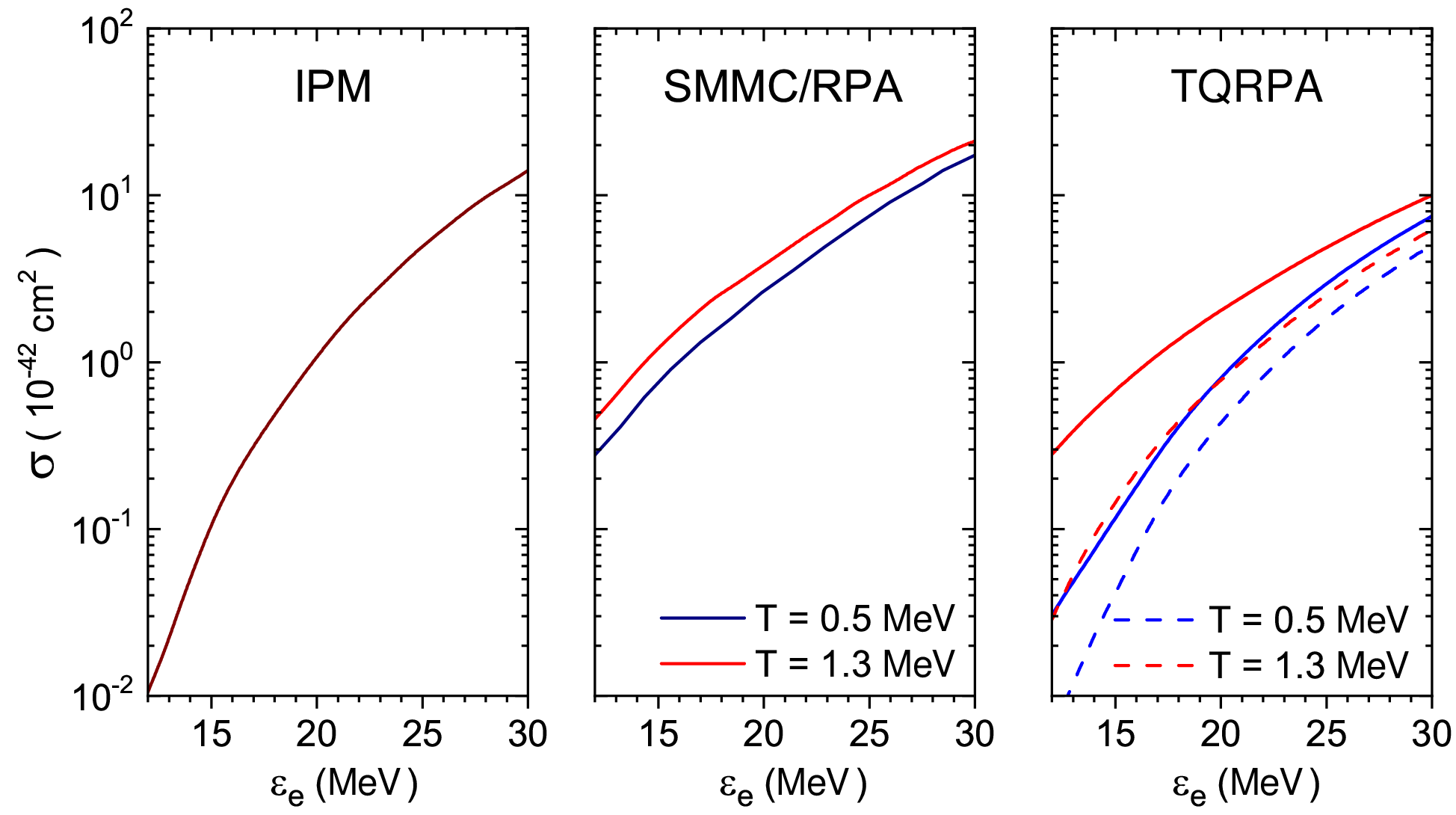}
\caption{Electron-capture cross sections for $^{76}$Ge calculated in different approximations. Dashed lines in the TQRPA panel show the contributions from forbidden transitions. The IPM and SMMC/RPA results are adapted from Ref.~\cite{Langanke_PRC63}.}
 \label{76Ge_CrSect_QPM}
 \end{centering}
\end{figure*}

Figure~\ref{76Ge_CrSect_QPM} illustrates the effect of GT$_+$ unblocking on the QPM-TQRPA electron-capture cross sections for $^{76}$Ge at $T=0.5$~MeV and $T=1.3$~MeV~\cite{Dzhioev_PRC81}. It also shows the independent-particle model (IPM) cross section at $T=0$ and the SMMC/RPA results~\cite{Langanke_PRC63}. Both TQRPA and SMMC/RPA include allowed and first-forbidden transitions.

In the IPM at $T=0$, capture on $^{76}$Ge proceeds only through forbidden transitions. The centroid of the forbidden strength lies in the range $15-20$~MeV [Fig.~\ref{76Ge_forb_QPM}], so the cross section is small at lower electron energies. Thermal excitations and configuration mixing unblock GT$_+$ transitions and substantially increase the low-energy cross section. In SMMC/RPA, configuration mixing increases the cross section by more than an order of magnitude relative to the IPM. Raising the temperature has a much smaller effect, indicating that configuration mixing dominates GT$_+$ unblocking in this model. In TQRPA, by contrast, raising the temperature from $T=0.5$~MeV to $T=1.3$~MeV increases the low-energy cross section by an order of magnitude. At $\varepsilon_e\approx 15$~MeV, forbidden transitions contribute little, so this enhancement arises from the temperature dependence of the GT$_+$ strength distribution --- specifically, from the shift of the resonant transitions to lower energies [Fig.~\ref{76Ge_GT_QPM}].
Thus, the more consistent treatment of configuration mixing and thermal excitations in TQRPA gives a stronger temperature dependence of the cross section at low and moderate electron energies than SMMC/RPA. At high electron energies, the temperature dependence weakens as forbidden transitions dominate the cross section. Their strengths and energies are less sensitive to temperature.

\begin{figure}[t]
 \begin{centering}
 \includegraphics[width=\columnwidth]{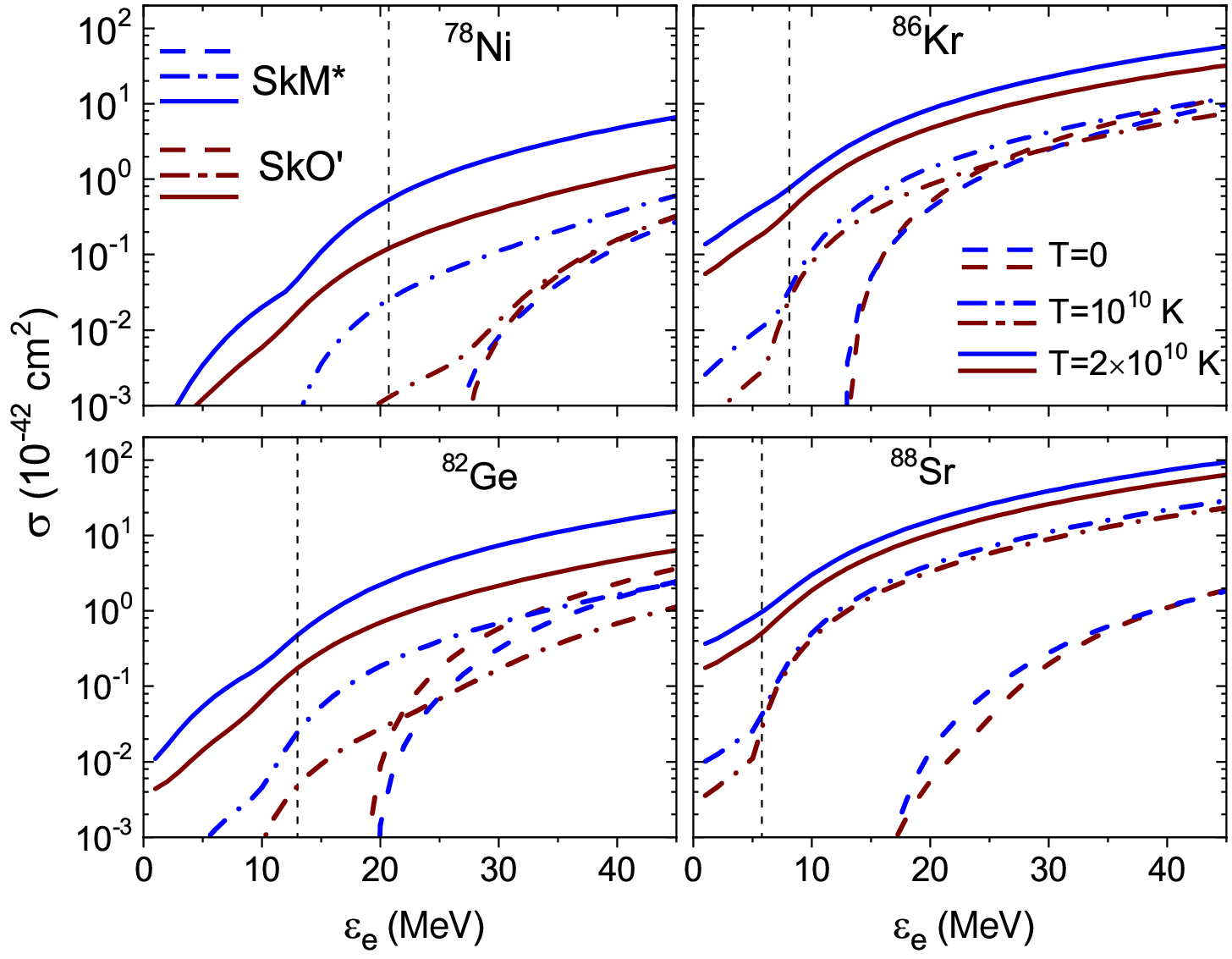}
 \caption{GT$_+$ contributions to the electron-capture cross sections for $^{78}$Ni, $^{82}$Ge, $^{86}$Kr, and $^{88}$Sr at $T=0,~10^{10},~2\times10^{10}$~K. As in Fig.~\ref{GT_strength_SkM&SkO}, the vertical dashed lines mark the ground-state reaction thresholds $Q=M_f-M_i$.}
 \label{CrSect_SkM&SkO}
 \end{centering}
\end{figure}

In neutron-rich nuclei with $N=50$, ground-state pairing affects the GT$_+$ strength distribution and its temperature evolution (see Fig.~\ref{GT_strength_SkM&SkO} and the accompanying discussion). These differences also affect the GT$_+$ contribution to the electron-capture cross section $\sigma(\varepsilon_e, T)$. Using the GT$_+$ distributions obtained with the SkM$^*$ and SkO$^\prime$ parameterizations, we calculated this contribution for $^{78}$Ni, $^{82}$Ge, $^{86}$Kr, and $^{88}$Sr at $T=0$, $10^{10}$, and $2\times10^{10}$~K~\cite{Dzhioev_PRC101}. Figure~\ref{CrSect_SkM&SkO} shows the results and marks the ground-state threshold $Q$ for each nucleus.

Proton pairing in $^{82}$Ge and $^{86}$Kr unblocks resonant GT$_+$ transitions in their ground states. Their $T=0$ cross sections from GT$_+$ transitions therefore exceed those for $^{78}$Ni and $^{88}$Sr, which have no pairing correlations. For $^{82}$Ge and $^{86}$Kr, raising the temperature to $T=10^{10}$\,K reduces the cross section relative to $T=0$ at $\varepsilon_e \gtrsim 25$\,MeV. This reduction reflects the decrease in total GT$_+$ strength at $T \approx T_\text{cr}$ in nuclei with pairing correlations (see Fig.~\ref{76Ge_GT_QPM} and the accompanying discussion). In $^{78}$Ni and $^{88}$Sr, the cross section increases monotonically with temperature.

Below the ground-state reaction threshold $Q$, nuclei with and without pairing show similar qualitative trends. For each nucleus and both Skyrme parameterizations, thermal unblocking of low-energy and negative-energy GT$_+$ transitions removes the electron-capture threshold and substantially enhances the cross section at low electron energies. The cross section increases more rapidly with temperature in nuclei with more protons in the $pf$ shell. In these nuclei, a larger $Z$ enhances the thermal population of the  $1g^p_{9/2}$ level.

Figure~\ref{CrSect_SkM&SkO} shows that variations among these nuclei in the magnitude and energy dependence of $\sigma(\varepsilon_e, T)$ diminish as the nuclear temperature and electron energy rise. QPM-TQRPA and Skyrme-TQRPA calculations for $^{76,78,80}$Ge show similar behavior~\cite{Dzhioev_PRC81,Vdovin_NuclTheor38}. The SkM$^*$ and SkO$^\prime$ predictions differ most for the more neutron-rich nuclei at low temperatures, reflecting differences in their GT$_+$ strength distributions.

\begin{figure}[t]
 \begin{centering}
 \includegraphics[width=\columnwidth]{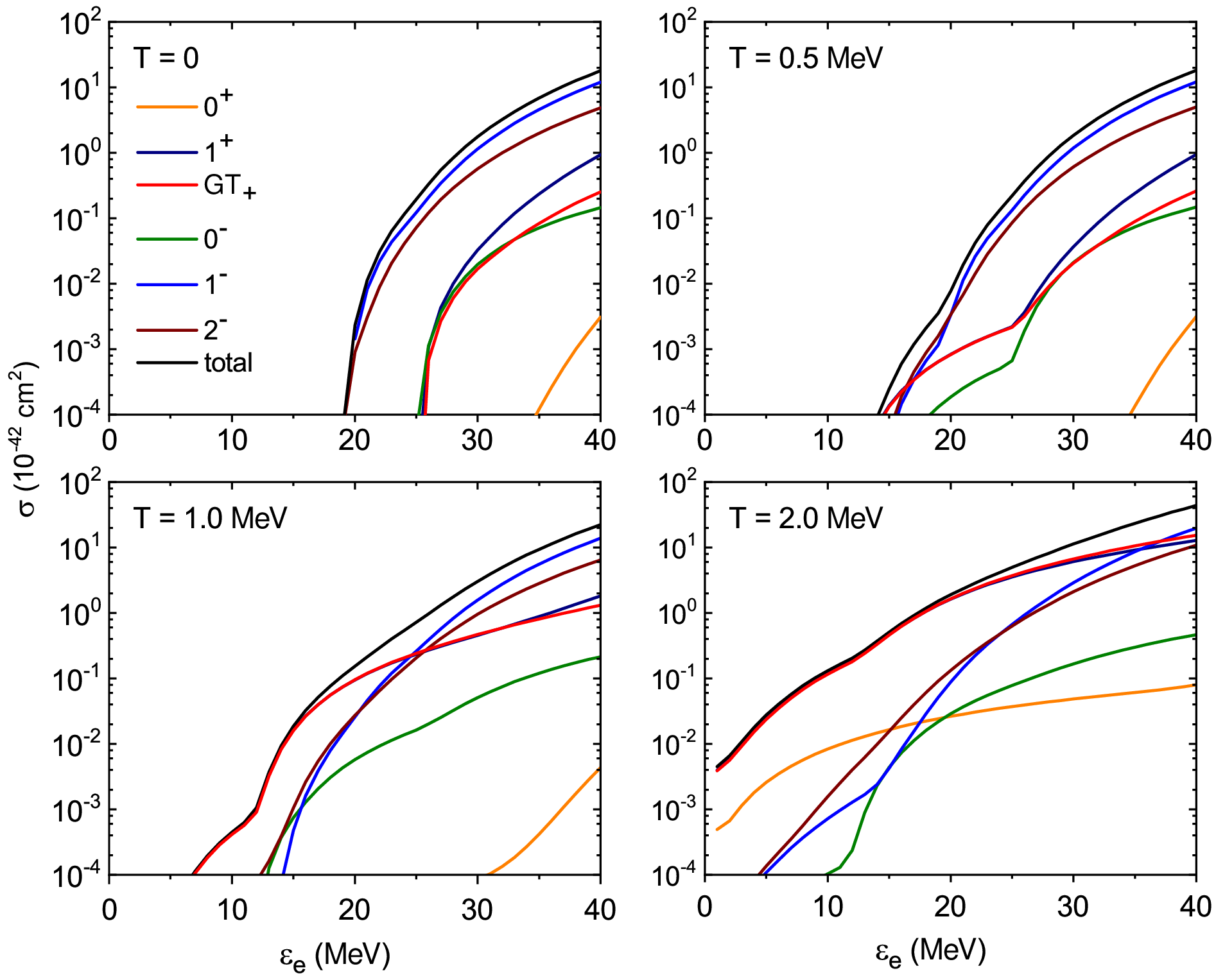}
\caption{Skyrme-TQRPA electron-capture cross sections for $^{78}$Ni at several temperatures, calculated with SkM$^*$. The colors identify the contributions from $J^\pi = 0^\pm$, $1^\pm$, and $2^-$ multipoles. The GT$_+$ contribution is shown separately.}
 \label{78Ni_CrSect_SkM}
 \end{centering}
\end{figure}

The preceding calculations use the long-wavelength approximation for allowed transitions and the nonrelativistic operators for forbidden transitions. Using the full momentum-dependent multipole operators of the weak nucleon current [Eq.~286, Part~I], we evaluate how nuclear temperature and electron energy affect the contributions of $p \to n$ transitions of different multipolarities to the electron-capture cross section [Eq.~309, Part~I].

Figure~\ref{78Ni_CrSect_SkM} shows the cross sections for $^{78}$Ni~\cite{Dzhioev_PRC100} calculated within Skyrme-TQRPA with SkM$^*$ parametrization. At $\varepsilon_e \lesssim 40$~MeV, we assume that transitions with $J^\pi = 0^\pm$, $1^\pm$, and $2^-$ give the dominant contributions. In the absence of pairing in $^{78}$Ni, $1^+$ transitions are almost completely blocked at $T=0$. The small remaining contribution comes from $2\hbar\omega$ transitions and finite-momentum-transfer effects. QRPA results with SkM$^*$, SLy4, and SGII~\cite{Dzhioev_PRC100} show that capture on ground-state $^{78}$Ni proceeds mainly through $1^-$ and $2^-$ transitions.

At $\varepsilon_e < 20$\,MeV, below the ground-state reaction threshold, the cross section rises steeply with temperature, mainly because the $1^+$ contribution grows. These transitions dominate over a wider electron-energy range as the temperature rises, up to $\varepsilon_e\approx 25$\,MeV at $T=1.0$\,MeV and up to $\varepsilon_e\approx 35$\,MeV at $T=2.0$\,MeV.

The figure also shows the GT$_+$ contribution obtained in the long-wavelength approximation from Eq.~\eqref{EC_CrSect_TQRPA}. Its agreement with the full $1^+$ contribution shows that the momentum-transfer dependence of the $1^+$ operators has little effect at $\varepsilon_e\lesssim 40$\,MeV. The multipole decomposition at zero and finite temperatures thus identifies thermal unblocking of GT$_+$ transitions as the main source of the cross section enhancement. The contribution from forbidden transitions also grows with temperature.

\begin{figure}[t]
 \begin{centering}
 \includegraphics[width=0.99\columnwidth]{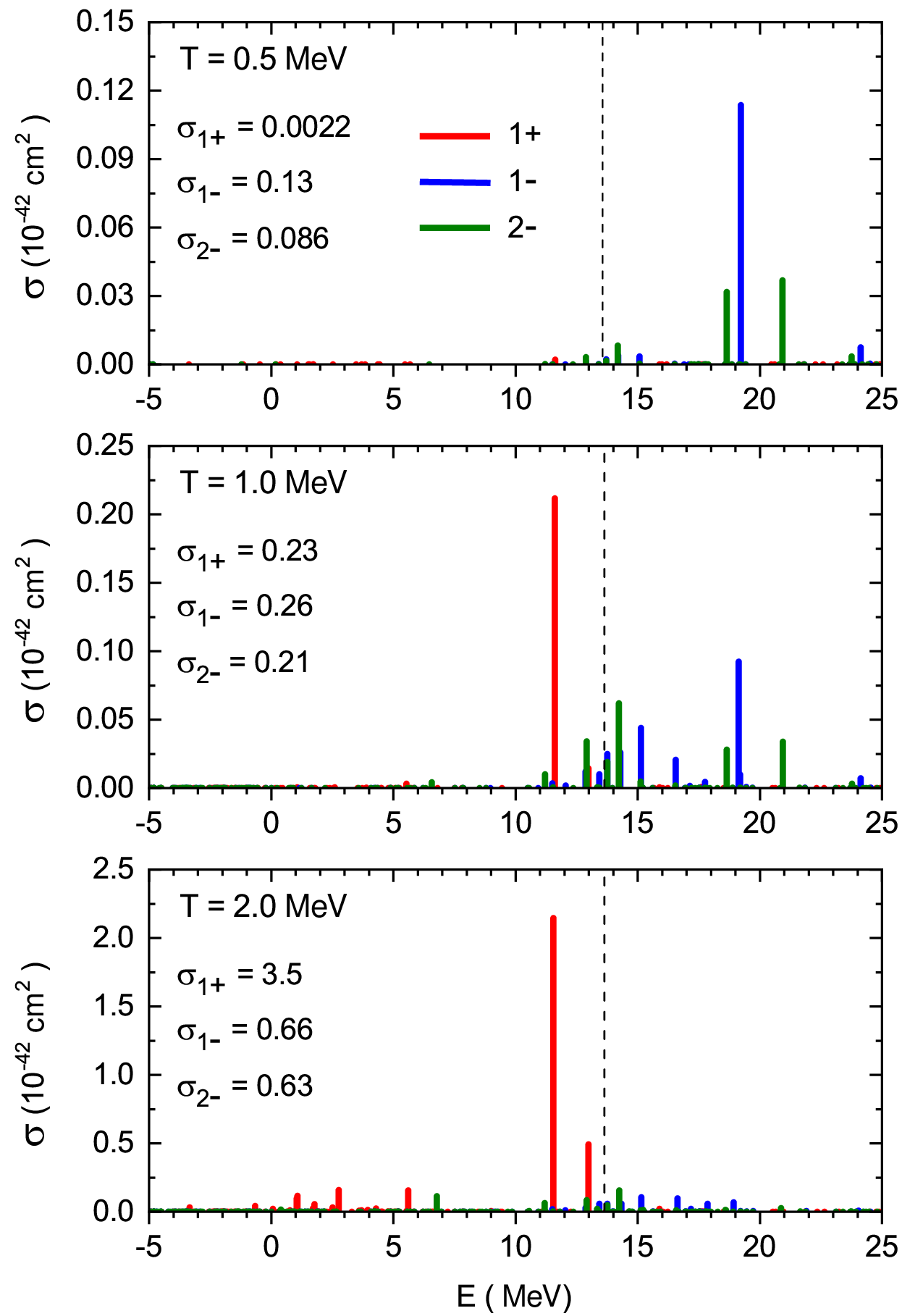}
\caption{Leading multipole contributions $J^\pi = 1^+,~1^-$, and $2^-$ to the differential electron-capture cross section for $^{78}$Ni at an electron energy of 25\,MeV. The calculations use SkM$^*$ at $T=0.5,~1.0$, and $2.0$~MeV. The total contribution $\sigma_{J^\pi}$ (in $10^{-42}~\mathrm{cm}^{2}$) is given for each multipole and temperature. The solid vertical line marks the effective threshold $\Delta_{np}=\Delta\mu_{np}+\Delta M_{np}$. At $E<\Delta_{np}$, the differential cross section arises from transitions to tilde one-phonon states.}
 \label{78Ni_CrSectPart_SkM}
 \end{centering}
\end{figure}

The leading $J^\pi =1^+,~1^-$, and $2^-$ components of the differential cross section are shown in Fig.~\ref{78Ni_CrSectPart_SkM} for $\varepsilon_e=25$~MeV. At $T=0.5$~MeV, the $1^+$ contribution is small and the forbidden $1^-$ and $2^-$ transitions dominate. At $T=1.0$~MeV, the allowed and forbidden contributions are of the same order of magnitude. At $T=2.0$~MeV, thermally unblocked $1^+$ transitions dominate.

In the calculations for doubly magic $^{78}$Ni, thermal effects are the only mechanism that unblocks the resonant GT$_+$ transitions. The $1^+$ contribution is therefore negligible at low temperatures [Fig.~\ref{78Ni_CrSectPart_SkM}]. As the temperature rises, the GT$_+$ transition $1f^p_{7/2}\to 1f^n_{5/2}$ at $E\approx 11.5$~MeV opens and dominates the $1^+$ differential cross section at $\varepsilon_e=25$~MeV. The thermally unblocked $1g^p_{9/2}\to 1g^n_{7/2}$ transition at $E\approx 13.1$~MeV gives a smaller contribution.
Both resonant transitions lie below the effective threshold $\Delta_{np}\approx 13.6$~MeV. In TQRPA, they correspond to tilde phonons with negative  energies. Omitting the tilde states would remove these transitions from the cross section. Heating also unblocks nonresonant low-energy and negative-energy $1^+$ transitions. Their contribution at $\varepsilon_e=25$~MeV is negligible. They remove the nuclear threshold and dominate capture at $\varepsilon_e<11$~MeV.

At zero and low temperatures, the forbidden $1^-$ and $2^-$ components are dominated by resonant particle–hole transitions from the filled proton $1f^p_{7/2}$ orbital. The transitions $1f^p_{7/2}\to 2d^n_{3/2}$ and $1f^p_{7/2}\to 1g^n_{7/2}$ dominate the $2^-$ component. The $1f^p_{7/2}\to 2d^n_{5/2}$ transition dominates the $1^-$ component.
Thermal excitations reduce the occupation of the proton $1f^p_{7/2}$ orbital, populate higher proton orbitals, and create vacancies in the neutron $1g_{9/2}$ subshell. Low-energy $p\to n$ transitions then open and further enhance the cross section. These include the $2^-$ transitions $1f^p_{7/2}\to 1g^n_{9/2}$ ($E\approx 14.2$~MeV) and $1f^p_{5/2}\to 1g^n_{9/2}$ ($E\approx 6.8$~MeV), as well as the $1^-$ transitions $2p^p_{3/2}\to 2d^n_{3/2}$ ($E\approx 15.2$~MeV) and $1f^p_{5/2}\to 1g^n_{7/2}$ ($E\approx 16.7$~MeV). Some of these transitions excite tilde phonons.

The multipole contributions $\sigma_{J^\pi}$ in Fig.~\ref{78Ni_CrSectPart_SkM} show that, at sufficiently high temperatures, thermally unblocked low-energy $1^-$ and $2^-$ $pp$ and $hh$ transitions can outweigh resonant $ph$ transitions because they leave more phase space for the emitted neutrinos. In particular, at $T=1.0$\,MeV, the combined $1^-$ and $2^-$ contribution exceeds the $1^+$ contribution at the electron energy shown, which lies above the ground-state threshold ($\varepsilon_e > Q$). Below $Q$, thermally unblocked $1^+$ transitions dominate at $T=1.0$\,MeV. A complete treatment of thermal effects on the electron-capture cross sections and rates for neutron-rich nuclei therefore also requires the temperature dependence of the $1^-$ and $2^-$ strength distributions.

\begin{figure*}[t]
 \begin{centering}
 \includegraphics[width=0.8\textwidth]{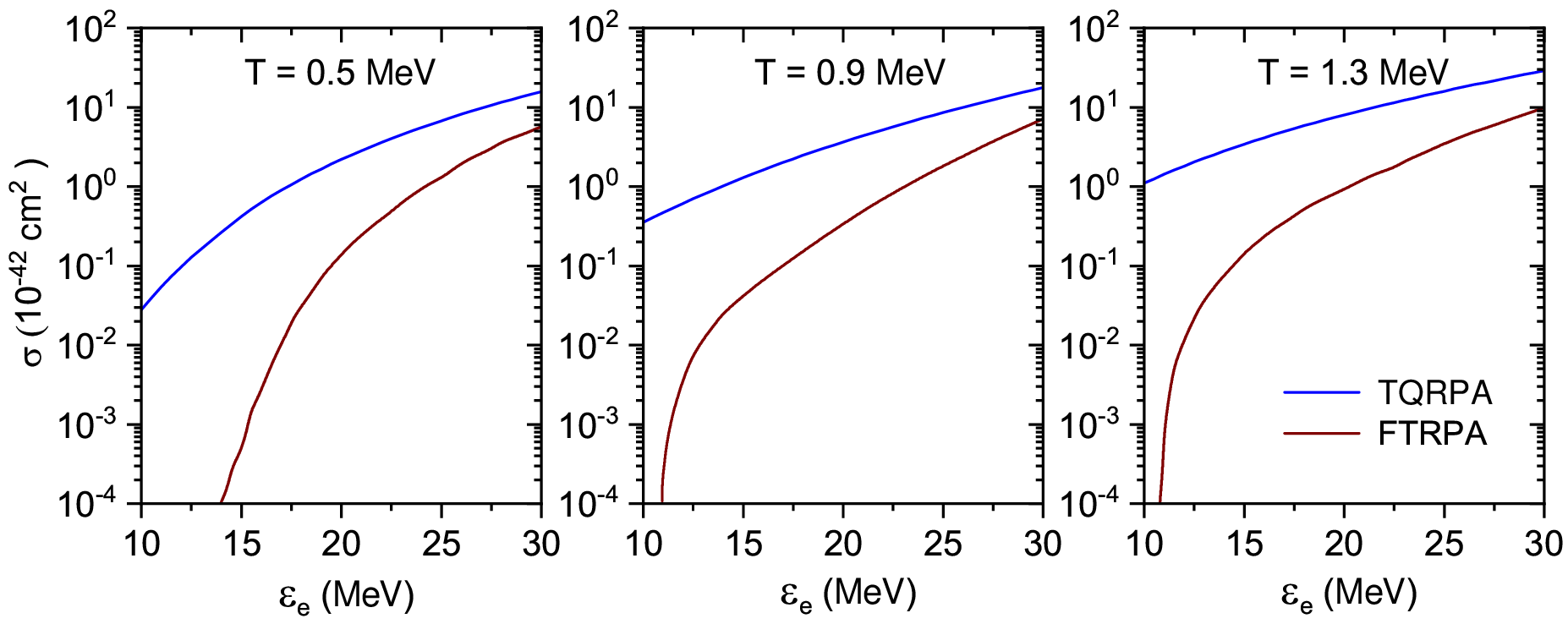}
\caption{TQRPA and FTRPA electron-capture cross sections for $^{76}$Ge calculated with the SLy4 Skyrme parameterization.}
 \label{76Ge_SLy4}
 \end{centering}
\end{figure*}

Reference~\cite{Vdovin_NuclTheor38} calculated Skyrme-TQRPA cross sections for $^{76,78,80}$Ge using SLy4, SkM$^*$, and SGII. They differ by no more than a factor of two. For $^{76}$Ge, the TQRPA cross sections were also compared with FTRPA results~\cite{Fantina_PRC86} obtained with the same Skyrme parameterizations. Figure~\ref{76Ge_SLy4} shows this comparison for SLy4. At $\varepsilon_e<20$\,MeV, the TQRPA cross sections exceed the FTRPA results by more than an order of magnitude. At $T<T_\text{cr}$, the difference arises because FTRPA omits the pairing correlations that play a decisive role in unblocking GT$_+$ transitions at low temperatures. At $T>T_\text{cr}$, it arises because FTRPA omits one-phonon states with negative  energies. As discussed in connection with Fig.~\ref{56Fe_EC_CrSect_comparison} (see also p.~\pageref{FTRPA_property}), omitting these states retains the reaction threshold and suppresses the cross section at low electron energies.\label{TQRPAvsFTRPA2}

\begin{figure*}[t]
 \begin{centering}
 \includegraphics[width=0.8\textwidth]{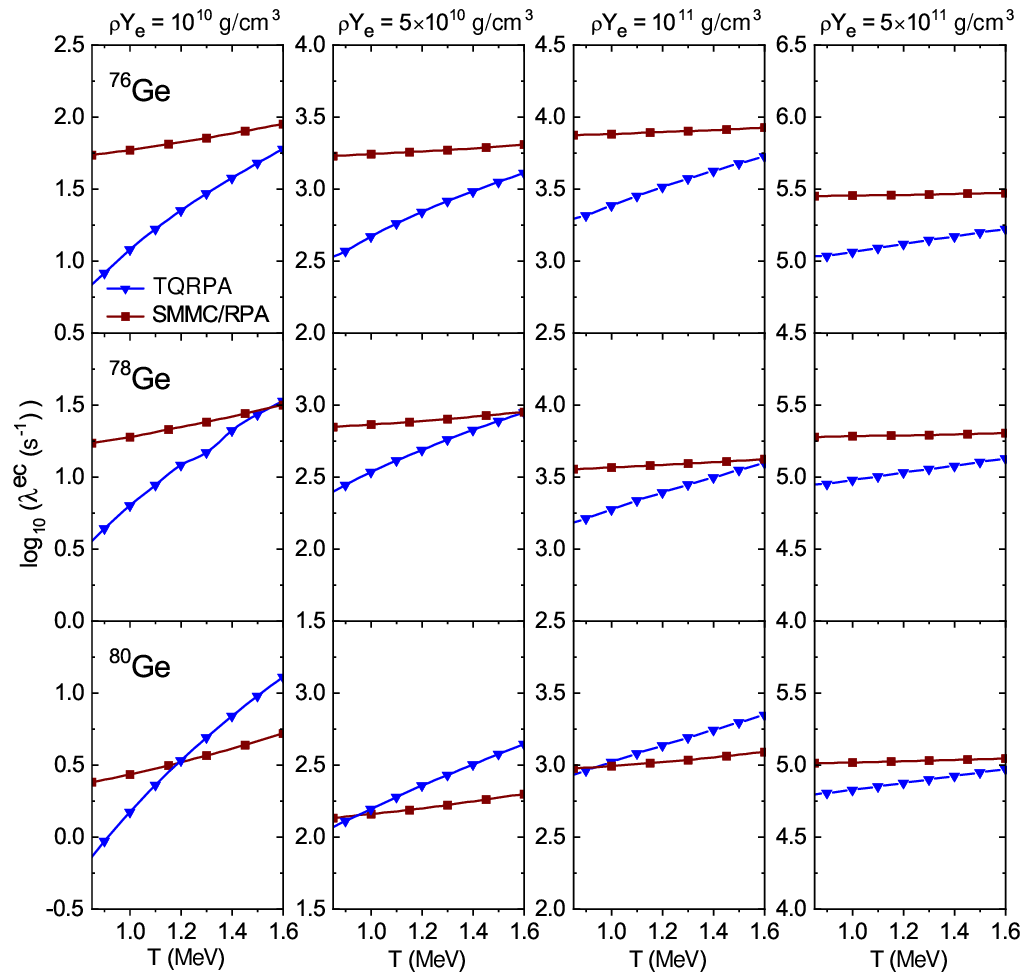}
 \caption{QPM-TQRPA electron-capture rates for $^{76,78,80}$Ge as functions of temperature at selected values of $\rho Y_e$ (in g\,cm$^{-3}$), compared with hybrid SMMC/RPA rates.}
 \label{Ge_rates}
 \end{centering}
\end{figure*}

We calculated electron-capture rates for $^{76,78,80}$Ge under several astrophysical conditions using QPM-TQRPA strength functions for allowed and first-forbidden transitions~\cite{Dzhioev_PRC81}. Figure~\ref{Ge_rates} compares these rates with the hybrid SMMC/RPA results. As for $^{54,56}$Fe, the capture rates rise with temperature and density, in part because more electrons have sufficient energy for capture. At a fixed temperature and density, the increase in neutron number from $^{76}$Ge to $^{80}$Ge raises the reaction threshold $Q = M_f - M_i$ and reduces the rate.

The rates in Fig.~\ref{Ge_rates} differ most at low and intermediate densities ($\rho Y_\mathrm{e} = 10^{10}$, $5\times10^{10}\,\text{g\,cm}^{-3}$). The SMMC/RPA rates increase only weakly with temperature. The TQRPA rates rise much faster. At $\rho Y_\mathrm{e}=10^{10}\,\text{g\,cm}^{-3}$, the electron Fermi energy is $\mu_\mathrm{e}\approx 11$~MeV [Fig.~\ref{chem_pot}], and GT$_+$ transitions dominate capture [Fig.~\ref{76Ge_CrSect_QPM}]. The strong temperature dependence of the TQRPA rates therefore comes from thermal changes in the GT$_+$ distribution. As the strength shifts to lower transition energies, the phase-space integral in Eq.~\eqref{EC_rate_TQRPA2} increases and enhances the rate.

In SMMC/RPA, many-body correlations unblock low-energy GT$_+$ transitions at zero temperature, and the transition energies change little with temperature. The SMMC/RPA rates therefore exceed the TQRPA rates at low temperatures and densities and depend weakly on temperature.

At high densities ($\rho Y_\mathrm{e} = 10^{11}$, $5\times10^{11}\,\text{g\,cm}^{-3}$), the TQRPA rates become less temperature dependent and approach the SMMC/RPA results. The higher electron energies reduce the sensitivity of both the rates and cross sections to the details of the GT$_+$ distribution. They also increase the contribution from forbidden transitions, whose strength distributions are less temperature dependent.

At $T \gtrsim 1$~MeV and $\rho \gtrsim 10^{10}\,\text{g\,cm}^{-3}$, neutron-rich nuclei dominate the composition of the collapsing core, and their TQRPA capture rates remain appreciable. Their high abundances and appreciable rates suggest that the total nuclear rate $\Lambda^\text{ec}$ [Eq.~\eqref{EC_Lambda_tot}] can exceed the contribution from free protons, consistent with Ref.~\cite{Langanke_PRC63}.

\begin{figure}[t]
 \begin{centering}
 \includegraphics[width=0.99\columnwidth]{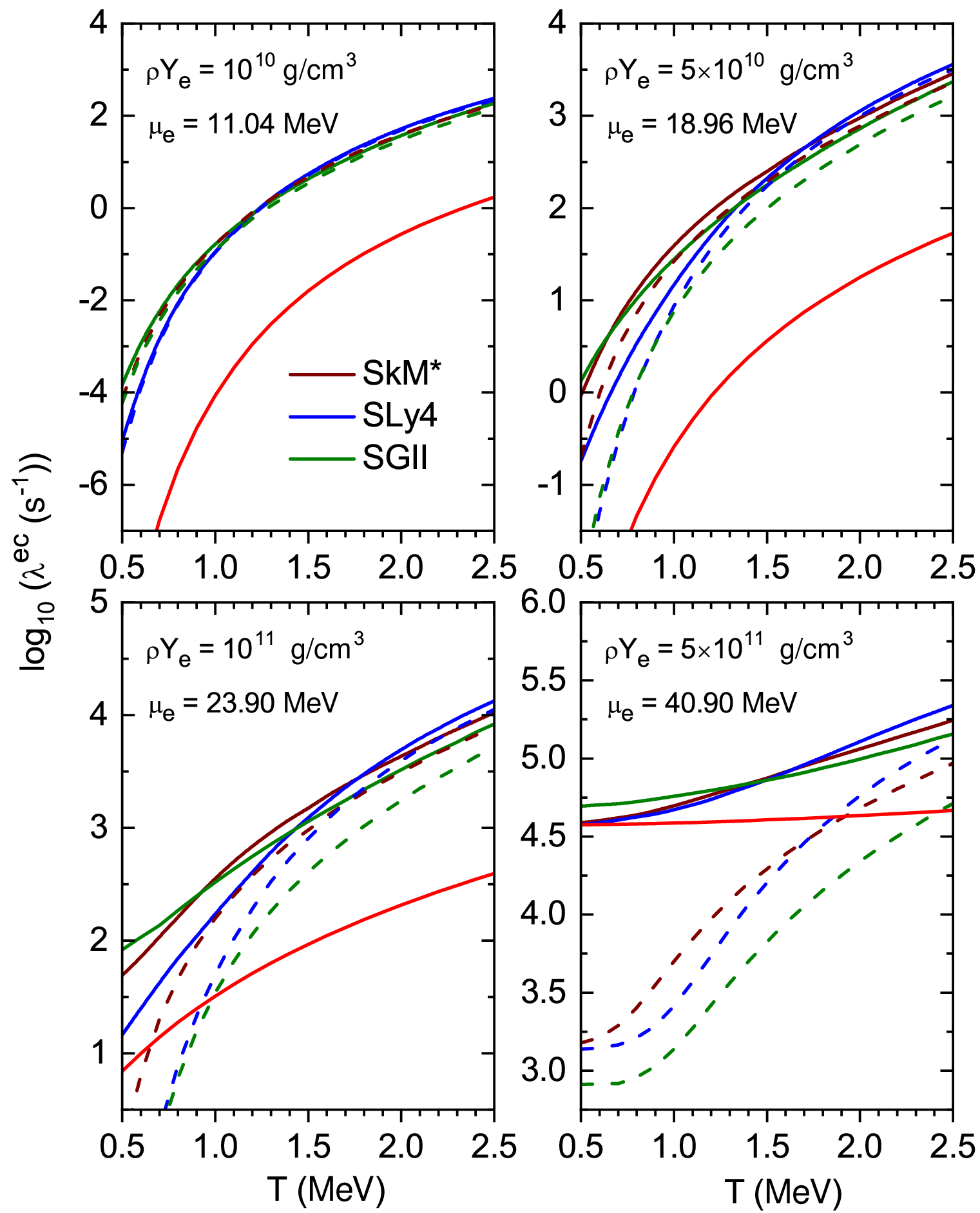}
\caption{Electron-capture rates for $^{78}$Ni as functions of temperature at selected values of $\rho Y_e$ (in g\,cm$^{-3}$). For each Skyrme parameterization, solid lines show the total rates and dashed lines show the $1^+$ contributions. The red solid line gives the rate from the parameterization in Eq.~\eqref{SSApr}. The electron chemical potential $\mu_e$ includes the electron rest energy and is given for each density at $T=0.5$~MeV.}
\label{78Ni_ECrates}
 \end{centering}
\end{figure}

We used $^{78}$Ni to study the contributions of allowed and forbidden transitions to electron-capture rates for neutron-rich nuclei within Skyrme-TQRPA~\cite{Dzhioev_PRC100}. Figure~\ref{78Ni_ECrates} shows the rates for three Skyrme parameterizations. We calculated the rates using Eq.~\eqref{rate_CrSect_T} and the cross section [Eq.~309, Part~I], including $J^\pi=0^\pm$, $1^\pm$, and $2^-$ transitions. Each panel also shows the $1^+$ contribution separately.

In the upper-left panel, $1^+$ transitions dominate at low densities. At $\rho Y_e = 10^{10}~\mathrm{g\,cm^{-3}}$, the electron chemical potential is $\mu_e\approx 11$~MeV. This leaves little phase space for higher-energy forbidden transitions, and thermally unblocked GT$_+$ transitions dominate the rate [Fig.~\ref{78Ni_CrSectPart_SkM}]. At higher densities, the larger chemical potential makes the strong resonant $1^-$ and $2^-$ transitions accessible. They dominate capture at low temperatures. The $1^+$ contribution grows with temperature and becomes comparable to or exceeds the combined forbidden contribution at $T>2.0$~MeV.

Rates from the different Skyrme parameterizations differ by less than an order of magnitude. As for $^{56}$Fe [Fig.~\ref{56Fe_EC_rates_Skyrme}], the spread is largest at low temperatures and densities, where capture is especially sensitive to the details of the strength distribution. The spread decreases as temperature and density rise.

Figure~\ref{78Ni_ECrates} also compares Skyrme-TQRPA with the electron-capture rates from the \emph{single-state approximation}~\cite{Langanke_PRL90},
\begin{equation}\label{SSApr}
  \lambda = \frac{B\ln 2}{K}\Bigl(\frac{T}{m_ec^2}\Bigr)^5\bigl[F_4(\eta)-2\chi F_3(\eta)+\chi^2F_2(\eta)\bigr],
\end{equation}
where $F_k(\eta)$ is the Fermi integral of order $k$, $\eta =\chi + \mu_e/T$ is the degeneracy parameter, and $\chi = -(Q+\Delta E)/T$.\,\footnote{We use $Q=M_f - M_i$. Reference~\cite{Langanke_PRL90} uses the opposite sign convention.} This approximation represents electron capture by one transition. The fit parameter $B$ incorporates Gamow–Teller and forbidden strengths, and $\Delta E$ is the difference between the final and initial nuclear excitation energies. The effective transition energy is $Q+\Delta E$. With $B=4.6$ and $\Delta E = 2.5$~MeV, Eq.~\eqref{SSApr} agrees well with microscopic calculations for a large number of nuclei~\cite{Langanke_PRL90}.

In the lower-right panel of Fig.~\ref{78Ni_ECrates}, the Skyrme-TQRPA rates agree well with Eq.~\eqref{SSApr} at high densities and low temperatures. Here, capture depends mainly on the total strength of the forbidden $1^-$ and $2^-$ transitions from the parent ground state. The agreement suggests that the total forbidden strength in the present Skyrme-RPA calculations at $T=0$ is close to that represented by Eq.~\eqref{SSApr}. In TQRPA, thermal effects unblock additional $p\to n$ strength. At $\rho Y_e = 5\times10^{11}~\mathrm{g\,cm^{-3}}$, the rates consequently rise faster with temperature than those from Eq.~\eqref{SSApr}.

At lower densities, the rates differ substantially when the electron chemical potential is comparable to or below the reaction $Q$ value ($\mu_e \lesssim 20$~MeV). Capture then depends strongly on the energy distribution of the $p\to n$ strength, particularly at low energies. Equation~\eqref{SSApr} places all the strength in a single transition at $Q+\Delta E$ and thus omits thermally unblocked strength below $Q$. The parameterized rates are consequently much lower than the TQRPA rates in this regime.

The discrepancies for $^{78}$Ni reveal a limitation of approximation~\eqref{SSApr} when applied to stellar electron-capture rates on neutron-rich nuclei. A parameterization that neglects thermal changes in the strength distribution can substantially underestimate the rates when low-energy transitions that are thermally unblocked make a significant contribution.

\begin{figure}[t!]
 \begin{centering}
 \includegraphics[width=0.99\columnwidth]{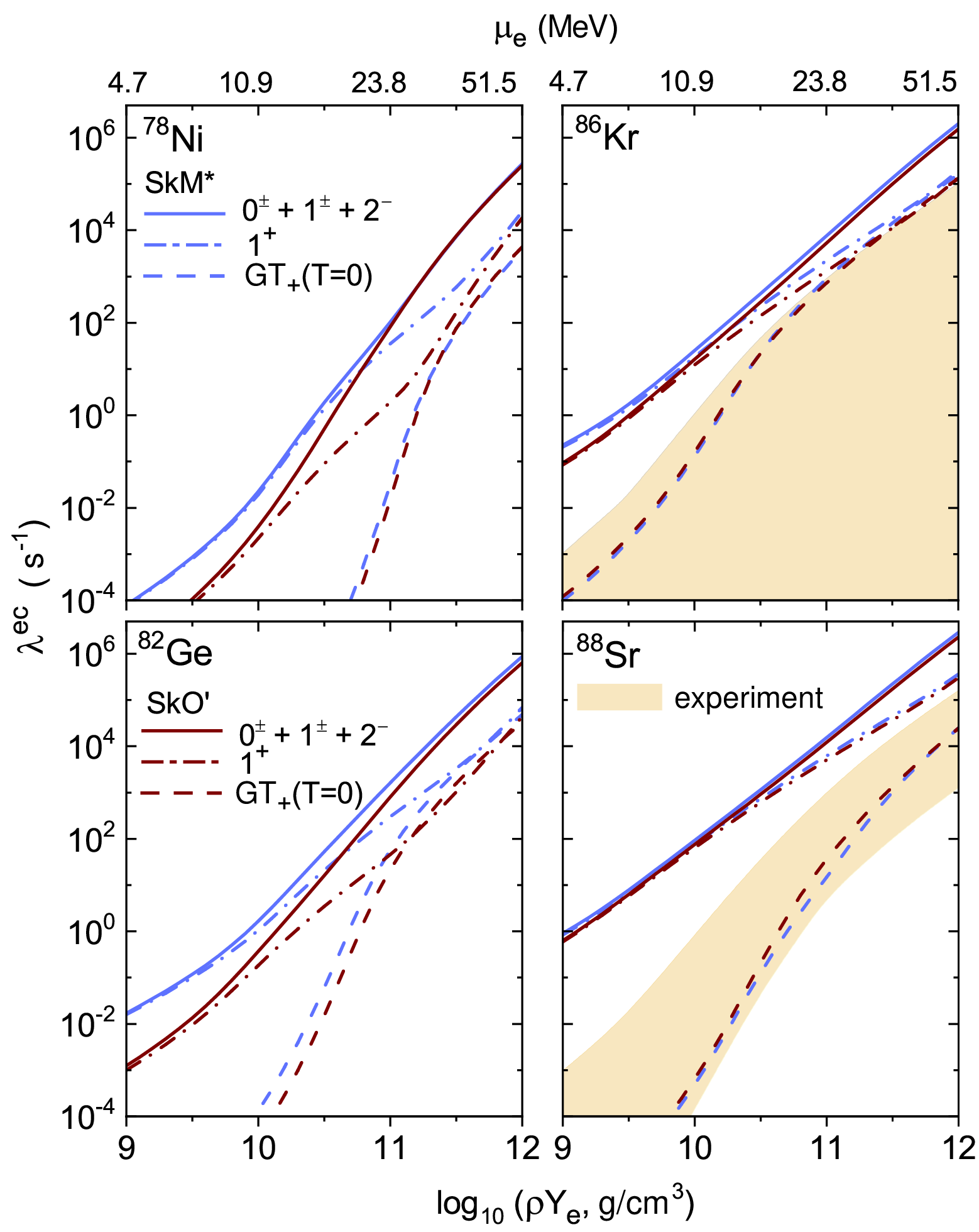}
\caption{Electron-capture rates for selected nuclei with $N=50$ as functions of density at $T=10^{10}$~K (0.86~MeV). The upper axis gives the electron chemical potential $\mu_e$. Blue and brown  lines show Skyrme-TQRPA results with SkM$^*$ and SkO$^\prime$, respectively. Solid lines give the total rates from allowed ($0^+,~1^+$) and first-forbidden ($0^-,~1^-,~2^-$) transitions. Dash-dotted lines labeled $1^+$ show the contributions from thermally unblocked GT$_+$ transitions. Dashed lines give rates calculated with ground-state GT$_+$ strength distributions. Shaded bands give rates based on experimental GT$_+$ data~\cite{Titus_PRC100,Zamora_PRC100}.}
 \label{ECrate_SkM&SkO}
 \end{centering}
\end{figure}

Figure~\ref{ECrate_SkM&SkO} shows electron-capture rates for selected neutron-rich nuclei with $N=50$ at $T=10^{10}$~K over the range of densities relevant to core collapse.\footnote{For example, the core temperature ranges from $1.0\times 10^{10}$ to $1.4\times 10^{10}$~K at densities $\rho Y_e$ between $2.4\times10^{10}$ g~cm$^{-3}$ and $2.3 \times 10^{11}$ g~cm$^{-3}$ for a $15 M_\odot$ star~(see Ref.\,\cite[Table~1]{Juodagalvis_NPA848}).}
We obtained the rates by integrating the thermally averaged cross sections using Eq.\,\eqref{rate_CrSect_T}. The calculations use spectral functions for the allowed ($0^+$,~$1^+$) and first-forbidden ($0^-$, $1^-$, $2^-$) momentum-dependent multipole operators [Eq.~309, Part~I]. The figure also shows rates from ground-state and finite-temperature GT$_+$ distributions to illustrate the effects of thermal unblocking and the contributions of other multipoles. For $^{86}$Kr and $^{88}$Sr, it includes rates derived from experimental Gamow–Teller data~\cite{Zamora_PRC100,Titus_PRC100}. The shaded bands reflect the experimental uncertainties in the GT$_+$ strength.

For $^{86}$Kr and $^{88}$Sr, rates from ground-state QRPA calculations agree with those derived from experimental data. At finite temperature ($T=10^{10}$~K), the rates are substantially higher than those computed with ground-state distributions. The enhancement from thermal unblocking occurs at all densities and is strongest at $\rho Y_e\lesssim10^{10}\,\text{g\,cm}^{-3}$, where lower-energy electrons contribute a larger fraction of the rate and GT$_+$ transitions dominate capture. The forbidden contribution grows with density and dominates above a few $10^{10}$ g~cm$^{-3}$. Forbidden transitions are relatively insensitive to the differences in single-particle energies between the two Skyrme parameterizations, so the high-density rates are similar for both.

Figure~\ref{ECrate_SkM&SkO} shows the importance of contributions beyond the ground-state GT$_+$ distributions for the neutron-rich $N=50$ nuclei considered here. These nuclei are abundant during collapse at densities of order $10^{11}\,\text{g\,cm}^{-3}$. Thermal unblocking and forbidden transitions enhance their capture rates by an order of magnitude or more. The TQRPA results thus suggest that electron capture on neutron-rich $N=50$ nuclei remains appreciable late in collapse under the conditions considered. This differs from the strong suppression predicted in Refs.~\cite{Sullivan_APJ816,Titus_JPhG45}.

The results of this section leads to the following conclusions:

1) Thermal effects change the strength distribution of allowed $p\to n$ transitions more strongly in neutron-rich nuclei than in iron-group nuclei.

2) The thermodynamically consistent TQRPA treatment of configuration mixing and thermal excitations, the two mechanisms for unblocking GT$_+$ transitions, gives a stronger temperature dependence of the capture rates than either hybrid SMMC/RPA or the parameterization in Eq.~\eqref{SSApr}.

3) For $^{76,78,80}$Ge [Fig.~\ref{Ge_rates}], TQRPA gives lower rates than SMMC/RPA at $T\approx 1.0$\,MeV and $\rho Y_e\sim 10^{10}\,\text{g\,cm}^{-3}$. If this trend holds for the nuclei that dominate capture, it would favor slower neutronization and a higher electron fraction $Y_e$. All else being equal, a higher $Y_e$ implies a more massive inner homologous core, which would tend to increase the shock energy and reduce the relative energy losses as the shock propagates outward.

4) Thermal unblocking of GT$_+$ transitions and substantial forbidden contributions make ground-state GT$_+$ strength distributions alone insufficient for calculating stellar capture rates for the neutron-rich $N=50$ nuclei under the conditions considered.

\section{Conclusion}

The TQRPA calculations presented here describe the temperature dependence of the GT$_+$ strength distributions in $^{54,56}$Fe and several neutron-rich nuclei with $N\approx 50$. The treatment preserves detailed balance without invoking the Brink–Axel hypothesis. It can yield substantially larger contributions from excited nuclear states to electron-capture rates and cross sections than those obtained in the shell-model calculations used in core-collapse supernova simulations.

For neutron-rich nuclei with pairing correlations, we identify and explain the strong temperature dependence of both the energies and strengths of unblocked Gamow–Teller $p\to n$ transitions. Thermal excitations are the dominant mechanism for unblocking low-energy transitions in the nuclei studied. Together with contributions from forbidden transitions, thermal unblocking allows electron capture on the neutron-rich $N=50$ nuclei considered here to proceed at appreciable rates under conditions characteristic of the later stages of core collapse.

This work was supported by the Ministry of Science and Higher Education of the Russian Federation under Grant No. 075-10-2020-117.


\begin{thebibliography}{229}%
\makeatletter
\providecommand \@ifxundefined [1]{%
 \@ifx{#1\undefined}
}%
\providecommand \@ifnum [1]{%
 \ifnum #1\expandafter \@firstoftwo
 \else \expandafter \@secondoftwo
 \fi
}%
\providecommand \@ifx [1]{%
 \ifx #1\expandafter \@firstoftwo
 \else \expandafter \@secondoftwo
 \fi
}%
\providecommand \natexlab [1]{#1}%
\providecommand \enquote  [1]{``#1''}%
\providecommand \bibnamefont  [1]{#1}%
\providecommand \bibfnamefont [1]{#1}%
\providecommand \citenamefont [1]{#1}%
\providecommand \href@noop [0]{\@secondoftwo}%
\providecommand \href [0]{\begingroup \@sanitize@url \@href}%
\providecommand \@href[1]{\@@startlink{#1}\@@href}%
\providecommand \@@href[1]{\endgroup#1\@@endlink}%
\providecommand \@sanitize@url [0]{\catcode `\\12\catcode `\$12\catcode
  `\&12\catcode `\#12\catcode `\^12\catcode `\_12\catcode `\%12\relax}%
\providecommand \@@startlink[1]{}%
\providecommand \@@endlink[0]{}%
\providecommand \url  [0]{\begingroup\@sanitize@url \@url }%
\providecommand \@url [1]{\endgroup\@href {#1}{\urlprefix }}%
\providecommand \urlprefix  [0]{URL }%
\providecommand \Eprint [0]{\href }%
\providecommand \doibase [0]{https://doi.org/}%
\providecommand \selectlanguage [0]{\@gobble}%
\providecommand \bibinfo  [0]{\@secondoftwo}%
\providecommand \bibfield  [0]{\@secondoftwo}%
\providecommand \translation [1]{[#1]}%
\providecommand \BibitemOpen [0]{}%
\providecommand \bibitemStop [0]{}%
\providecommand \bibitemNoStop [0]{.\EOS\space}%
\providecommand \EOS [0]{\spacefactor3000\relax}%
\providecommand \BibitemShut  [1]{\csname bibitem#1\endcsname}%
\let\auto@bib@innerbib\@empty
%</preamble>
\bibitem [{\citenamefont {Dzhioev}\ and\ \citenamefont
  {Vdovin}(2022)}]{Dzhioev_PEPAN53_1}%
  \BibitemOpen
  \bibfield  {author} {\bibinfo {author} {\bibfnamefont {A.~A.}\ \bibnamefont
  {Dzhioev}}\ and\ \bibinfo {author} {\bibfnamefont {A.~I.}\ \bibnamefont
  {Vdovin}},\ }\bibfield  {title} {\bibinfo {title} {Superoperator approach to
  the theory of hot nuclei and astrophysical applications: {I--Spectral}
  properties of hot nuclei},\ }\href {https://doi.org/10.1134/S106377962205003}
  {\bibfield  {journal} {\bibinfo  {journal} {Physics of Particles and Nuclei}\
  }\textbf {\bibinfo {volume} {53}},\ \bibinfo {pages} {885} (\bibinfo {year}
  {2022})}\BibitemShut {NoStop}%
\bibitem [{\citenamefont {Bethe}(1990)}]{Bethe_RevModPhys62}%
  \BibitemOpen
  \bibfield  {author} {\bibinfo {author} {\bibfnamefont {H.~A.}\ \bibnamefont
  {Bethe}},\ }\bibfield  {title} {\bibinfo {title} {{Supernova mechanisms}},\
  }\href {https://doi.org/10.1103/RevModPhys.62.801} {\bibfield  {journal}
  {\bibinfo  {journal} {Reviews of Modern Physics}\ }\textbf {\bibinfo {volume}
  {62}},\ \bibinfo {pages} {801} (\bibinfo {year} {1990})}\BibitemShut
  {NoStop}%
\bibitem [{\citenamefont {Langanke}\ and\ \citenamefont
  {Mart{\'{i}}nez-Pinedo}(2003)}]{Langanke_RevModPhys75}%
  \BibitemOpen
  \bibfield  {author} {\bibinfo {author} {\bibfnamefont {K.}~\bibnamefont
  {Langanke}}\ and\ \bibinfo {author} {\bibfnamefont {G.}~\bibnamefont
  {Mart{\'{i}}nez-Pinedo}},\ }\bibfield  {title} {\bibinfo {title} {{Nuclear
  weak-interaction processes in stars}},\ }\href
  {https://doi.org/10.1103/RevModPhys.75.819} {\bibfield  {journal} {\bibinfo
  {journal} {Reviews of Modern Physics}\ }\textbf {\bibinfo {volume} {75}},\
  \bibinfo {pages} {819} (\bibinfo {year} {2003})}\BibitemShut {NoStop}%
\bibitem [{\citenamefont {Janka}\ \emph {et~al.}(2007)\citenamefont {Janka},
  \citenamefont {Langanke}, \citenamefont {Marek}, \citenamefont
  {Mart\'{\i}nez-Pinedo},\ and\ \citenamefont
  {M{\"{u}}ller}}]{Janka_PhysRep442}%
  \BibitemOpen
  \bibfield  {author} {\bibinfo {author} {\bibfnamefont {H.-T.}\ \bibnamefont
  {Janka}}, \bibinfo {author} {\bibfnamefont {K.}~\bibnamefont {Langanke}},
  \bibinfo {author} {\bibfnamefont {A.}~\bibnamefont {Marek}}, \bibinfo
  {author} {\bibfnamefont {G.}~\bibnamefont {Mart\'{\i}nez-Pinedo}},\ and\
  \bibinfo {author} {\bibfnamefont {B.}~\bibnamefont {M{\"{u}}ller}},\
  }\bibfield  {title} {\bibinfo {title} {{Theory of core-collapse
  supernovae}},\ }\href
  {https://doi.org/http://dx.doi.org/10.1016/j.physrep.2007.02.002} {\bibfield
  {journal} {\bibinfo  {journal} {Physics Reports}\ }\textbf {\bibinfo {volume}
  {442}},\ \bibinfo {pages} {38} (\bibinfo {year} {2007})}\BibitemShut
  {NoStop}%
\bibitem [{\citenamefont {Mart{\'{i}}nez-Pinedo}\ \emph
  {et~al.}(2006)\citenamefont {Mart{\'{i}}nez-Pinedo}, \citenamefont
  {Liebend{\"{o}}rfer},\ and\ \citenamefont {Frekers}}]{MartinezPinedo_NPA777}%
  \BibitemOpen
  \bibfield  {author} {\bibinfo {author} {\bibfnamefont {G.}~\bibnamefont
  {Mart{\'{i}}nez-Pinedo}}, \bibinfo {author} {\bibfnamefont {M.}~\bibnamefont
  {Liebend{\"{o}}rfer}},\ and\ \bibinfo {author} {\bibfnamefont
  {D.}~\bibnamefont {Frekers}},\ }\bibfield  {title} {\bibinfo {title}
  {{Nuclear input for core-collapse models}},\ }\href
  {https://doi.org/10.1016/J.NUCLPHYSA.2006.02.014} {\bibfield  {journal}
  {\bibinfo  {journal} {Nuclear Physics A}\ }\textbf {\bibinfo {volume}
  {777}},\ \bibinfo {pages} {395} (\bibinfo {year} {2006})}\BibitemShut
  {NoStop}%
\bibitem [{\citenamefont {Alsabti}\ and\ \citenamefont
  {Murdin}(2017)}]{Alsabti2017}%
  \BibitemOpen
  \bibinfo {editor} {\bibfnamefont {A.~W.}\ \bibnamefont {Alsabti}}\ and\
  \bibinfo {editor} {\bibfnamefont {P.}~\bibnamefont {Murdin}},\ eds.,\ \href
  {https://doi.org/10.1007/978-3-319-21846-5} {\emph {\bibinfo {title}
  {{Handbook of Supernovae}}}}\ (\bibinfo  {publisher} {Springer},\ \bibinfo
  {year} {2017})\BibitemShut {NoStop}%
\bibitem [{\citenamefont {Raffelt}(1996)}]{Raffelt1996}%
  \BibitemOpen
  \bibfield  {author} {\bibinfo {author} {\bibfnamefont {G.~G.}\ \bibnamefont
  {Raffelt}},\ }\href@noop {} {\emph {\bibinfo {title} {{Stars as laboratories
  for fundamental physics: The astrophysics of neutrinos, axions, and other
  weakly interacting particles}}}}\ (\bibinfo {year} {1996})\BibitemShut
  {NoStop}%
\bibitem [{\citenamefont {Langanke}\ and\ \citenamefont
  {Martinez-Pinedo}(2019)}]{Langanke_EPJA55}%
  \BibitemOpen
  \bibfield  {author} {\bibinfo {author} {\bibfnamefont {K.}~\bibnamefont
  {Langanke}}\ and\ \bibinfo {author} {\bibfnamefont {G.}~\bibnamefont
  {Martinez-Pinedo}},\ }\bibfield  {title} {\bibinfo {title} {{The role of
  giant resonances in nuclear astrophysics: An overview}},\ }\href
  {https://doi.org/10.1140/epja/i2019-12760-0} {\bibfield  {journal} {\bibinfo
  {journal} {The European Physical Journal A}\ }\textbf {\bibinfo {volume}
  {55}},\ \bibinfo {pages} {226} (\bibinfo {year} {2019})}\BibitemShut
  {NoStop}%
\bibitem [{\citenamefont {Hillebrandt}\ and\ \citenamefont
  {Niemeyer}(2000)}]{Hillebrandt_ARAA38}%
  \BibitemOpen
  \bibfield  {author} {\bibinfo {author} {\bibfnamefont {W.}~\bibnamefont
  {Hillebrandt}}\ and\ \bibinfo {author} {\bibfnamefont {J.~C.}\ \bibnamefont
  {Niemeyer}},\ }\bibfield  {title} {\bibinfo {title} {{Type Ia supernova
  explosion models}},\ }\href {https://doi.org/10.1146/annurev.astro.38.1.191}
  {\bibfield  {journal} {\bibinfo  {journal} {Annual Review of Astronomy and
  Astrophysics}\ }\textbf {\bibinfo {volume} {38}},\ \bibinfo {pages} {191}
  (\bibinfo {year} {2000})}\BibitemShut {NoStop}%
\bibitem [{\citenamefont {Fryer}\ and\ \citenamefont
  {Warren}(2002)}]{Fryer_APJL574}%
  \BibitemOpen
  \bibfield  {author} {\bibinfo {author} {\bibfnamefont {C.~L.}\ \bibnamefont
  {Fryer}}\ and\ \bibinfo {author} {\bibfnamefont {M.~S.}\ \bibnamefont
  {Warren}},\ }\bibfield  {title} {\bibinfo {title} {{Modeling core-collapse
  supernovae in three dimensions}},\ }\href {https://doi.org/10.1086/342258}
  {\bibfield  {journal} {\bibinfo  {journal} {The Astrophysical Journal
  Letters}\ }\textbf {\bibinfo {volume} {574}},\ \bibinfo {pages} {L65}
  (\bibinfo {year} {2002})}\BibitemShut {NoStop}%
\bibitem [{\citenamefont {Janka}\ \emph {et~al.}(2016)\citenamefont {Janka},
  \citenamefont {Melson},\ and\ \citenamefont {Summa}}]{Janka_ARNPS66}%
  \BibitemOpen
  \bibfield  {author} {\bibinfo {author} {\bibfnamefont {H.-T.}\ \bibnamefont
  {Janka}}, \bibinfo {author} {\bibfnamefont {T.}~\bibnamefont {Melson}},\ and\
  \bibinfo {author} {\bibfnamefont {A.}~\bibnamefont {Summa}},\ }\bibfield
  {title} {\bibinfo {title} {{Physics of core-collapse supernovae in three
  dimensions: a sneak preview}},\ }\href
  {https://doi.org/10.1146/annurev-nucl-102115-044747} {\bibfield  {journal}
  {\bibinfo  {journal} {Annual Review of Nuclear and Particle Science}\
  }\textbf {\bibinfo {volume} {66}},\ \bibinfo {pages} {341} (\bibinfo {year}
  {2016})}\BibitemShut {NoStop}%
\bibitem [{\citenamefont {Langanke}(2001)}]{Langanke_NPA690}%
  \BibitemOpen
  \bibfield  {author} {\bibinfo {author} {\bibfnamefont {K.}~\bibnamefont
  {Langanke}},\ }\bibfield  {title} {\bibinfo {title} {{Nuclear physics and
  core collapse supernovae}},\ }\href
  {https://doi.org/https://doi.org/10.1016/S0375-9474(01)00928-9} {\bibfield
  {journal} {\bibinfo  {journal} {Nuclear Physics A}\ }\textbf {\bibinfo
  {volume} {690}},\ \bibinfo {pages} {29} (\bibinfo {year} {2001})}\BibitemShut
  {NoStop}%
\bibitem [{\citenamefont {Oertel}\ \emph {et~al.}(2017)\citenamefont {Oertel},
  \citenamefont {Hempel}, \citenamefont {Kl{\"{a}}hn},\ and\ \citenamefont
  {Typel}}]{Oertel_RMPh89}%
  \BibitemOpen
  \bibfield  {author} {\bibinfo {author} {\bibfnamefont {M.}~\bibnamefont
  {Oertel}}, \bibinfo {author} {\bibfnamefont {M.}~\bibnamefont {Hempel}},
  \bibinfo {author} {\bibfnamefont {T.}~\bibnamefont {Kl{\"{a}}hn}},\ and\
  \bibinfo {author} {\bibfnamefont {S.}~\bibnamefont {Typel}},\ }\bibfield
  {title} {\bibinfo {title} {{Equations of state for supernovae and compact
  stars}},\ }\href {https://doi.org/10.1103/RevModPhys.89.015007} {\bibfield
  {journal} {\bibinfo  {journal} {Rev. Mod. Phys.}\ }\textbf {\bibinfo {volume}
  {89}},\ \bibinfo {pages} {15007} (\bibinfo {year} {2017})}\BibitemShut
  {NoStop}%
\bibitem [{\citenamefont {Burgio}\ and\ \citenamefont
  {Fantina}(2018)}]{Burgio2018}%
  \BibitemOpen
  \bibfield  {author} {\bibinfo {author} {\bibfnamefont {G.~F.}\ \bibnamefont
  {Burgio}}\ and\ \bibinfo {author} {\bibfnamefont {A.~F.}\ \bibnamefont
  {Fantina}},\ }\bibinfo {title} {{Nuclear equation of state for compact stars
  and supernovae}},\ in\ \href {https://doi.org/10.1007/978-3-319-97616-7_6}
  {\emph {\bibinfo {booktitle} {The Physics and Astrophysics of Neutron
  Stars}}},\ \bibinfo {editor} {edited by\ \bibinfo {editor} {\bibfnamefont
  {L.}~\bibnamefont {Rezzolla}}, \bibinfo {editor} {\bibfnamefont
  {P.}~\bibnamefont {Pizzochero}}, \bibinfo {editor} {\bibfnamefont {D.~I.}\
  \bibnamefont {Jones}}, \bibinfo {editor} {\bibfnamefont {N.}~\bibnamefont
  {Rea}},\ and\ \bibinfo {editor} {\bibfnamefont {I.}~\bibnamefont
  {Vida{\~{n}}a}}}\ (\bibinfo  {publisher} {Springer},\ \bibinfo {year}
  {2018})\ pp.\ \bibinfo {pages} {255--335}\BibitemShut {NoStop}%
\bibitem [{\citenamefont {Roberts}\ and\ \citenamefont
  {Reddy}(2017)}]{Roberts_PRC95}%
  \BibitemOpen
  \bibfield  {author} {\bibinfo {author} {\bibfnamefont {L.~F.}\ \bibnamefont
  {Roberts}}\ and\ \bibinfo {author} {\bibfnamefont {S.}~\bibnamefont
  {Reddy}},\ }\bibfield  {title} {\bibinfo {title} {{Charged current neutrino
  interactions in hot and dense matter}},\ }\href
  {https://doi.org/10.1103/PhysRevC.95.045807} {\bibfield  {journal} {\bibinfo
  {journal} {Phys. Rev. C}\ }\textbf {\bibinfo {volume} {95}},\ \bibinfo
  {pages} {45807} (\bibinfo {year} {2017})}\BibitemShut {NoStop}%
\bibitem [{\citenamefont {Oertel}\ \emph {et~al.}(2020)\citenamefont {Oertel},
  \citenamefont {Pascal}, \citenamefont {Mancini},\ and\ \citenamefont
  {Novak}}]{Oertel_PRC102}%
  \BibitemOpen
  \bibfield  {author} {\bibinfo {author} {\bibfnamefont {M.}~\bibnamefont
  {Oertel}}, \bibinfo {author} {\bibfnamefont {A.}~\bibnamefont {Pascal}},
  \bibinfo {author} {\bibfnamefont {M.}~\bibnamefont {Mancini}},\ and\ \bibinfo
  {author} {\bibfnamefont {J.}~\bibnamefont {Novak}},\ }\bibfield  {title}
  {\bibinfo {title} {{Improved neutrino-nucleon interactions in dense and hot
  matter for numerical simulations}},\ }\href
  {https://doi.org/10.1103/PhysRevC.102.035802} {\bibfield  {journal} {\bibinfo
   {journal} {Phys. Rev. C}\ }\textbf {\bibinfo {volume} {102}},\ \bibinfo
  {pages} {35802} (\bibinfo {year} {2020})}\BibitemShut {NoStop}%
\bibitem [{\citenamefont {Mart\'{\i}nez-Pinedo}\ \emph
  {et~al.}(2012)\citenamefont {Mart\'{\i}nez-Pinedo}, \citenamefont {Fischer},
  \citenamefont {Lohs},\ and\ \citenamefont {Huther}}]{MartinezPinedo_PRL109}%
  \BibitemOpen
  \bibfield  {author} {\bibinfo {author} {\bibfnamefont {G.}~\bibnamefont
  {Mart\'{\i}nez-Pinedo}}, \bibinfo {author} {\bibfnamefont {T.}~\bibnamefont
  {Fischer}}, \bibinfo {author} {\bibfnamefont {A.}~\bibnamefont {Lohs}},\ and\
  \bibinfo {author} {\bibfnamefont {L.}~\bibnamefont {Huther}},\ }\bibfield
  {title} {\bibinfo {title} {{Charged-current weak interaction processes in hot
  and dense matter and its impact on the spectra of neutrinos emitted from
  protoneutron star cooling}},\ }\href
  {https://doi.org/10.1103/PhysRevLett.109.251104} {\bibfield  {journal}
  {\bibinfo  {journal} {Phys. Rev. Lett.}\ }\textbf {\bibinfo {volume} {109}},\
  \bibinfo {pages} {251104} (\bibinfo {year} {2012})}\BibitemShut {NoStop}%
\bibitem [{\citenamefont {Fischer}\ \emph {et~al.}(2020)\citenamefont
  {Fischer}, \citenamefont {Guo}, \citenamefont {Dzhioev}, \citenamefont
  {Mart{\'{i}}nez-Pinedo}, \citenamefont {Wu}, \citenamefont {Lohs},\ and\
  \citenamefont {Qian}}]{Fischer_PRC101}%
  \BibitemOpen
  \bibfield  {author} {\bibinfo {author} {\bibfnamefont {T.}~\bibnamefont
  {Fischer}}, \bibinfo {author} {\bibfnamefont {G.}~\bibnamefont {Guo}},
  \bibinfo {author} {\bibfnamefont {A.~A.}\ \bibnamefont {Dzhioev}}, \bibinfo
  {author} {\bibfnamefont {G.}~\bibnamefont {Mart{\'{i}}nez-Pinedo}}, \bibinfo
  {author} {\bibfnamefont {M.-R.}\ \bibnamefont {Wu}}, \bibinfo {author}
  {\bibfnamefont {A.}~\bibnamefont {Lohs}},\ and\ \bibinfo {author}
  {\bibfnamefont {Y.-Z.}\ \bibnamefont {Qian}},\ }\bibfield  {title} {\bibinfo
  {title} {{Neutrino signal from proto-neutron star evolution: Effects of
  opacities from charged-current--neutrino interactions and inverse neutron
  decay}},\ }\href {https://doi.org/10.1103/PhysRevC.101.025804} {\bibfield
  {journal} {\bibinfo  {journal} {Physical Review C}\ }\textbf {\bibinfo
  {volume} {101}},\ \bibinfo {pages} {025804} (\bibinfo {year}
  {2020})}\BibitemShut {NoStop}%
\bibitem [{\citenamefont {Bethe}\ \emph {et~al.}(1979)\citenamefont {Bethe},
  \citenamefont {Brown}, \citenamefont {Applegate},\ and\ \citenamefont
  {Lattimer}}]{Bethe_NPA324}%
  \BibitemOpen
  \bibfield  {author} {\bibinfo {author} {\bibfnamefont {H.~A.}\ \bibnamefont
  {Bethe}}, \bibinfo {author} {\bibfnamefont {G.~E.}\ \bibnamefont {Brown}},
  \bibinfo {author} {\bibfnamefont {J.}~\bibnamefont {Applegate}},\ and\
  \bibinfo {author} {\bibfnamefont {J.~M.}\ \bibnamefont {Lattimer}},\
  }\bibfield  {title} {\bibinfo {title} {{Equation of state in the
  gravitational collapse of stars}},\ }\href
  {https://doi.org/10.1016/0375-9474(79)90596-7} {\bibfield  {journal}
  {\bibinfo  {journal} {Nuclear Physics A}\ }\textbf {\bibinfo {volume}
  {324}},\ \bibinfo {pages} {487} (\bibinfo {year} {1979})}\BibitemShut
  {NoStop}%
\bibitem [{\citenamefont {Brown}\ \emph {et~al.}(1982)\citenamefont {Brown},
  \citenamefont {Bethe},\ and\ \citenamefont {Baym}}]{Brown_NPA375}%
  \BibitemOpen
  \bibfield  {author} {\bibinfo {author} {\bibfnamefont {G.~E.}\ \bibnamefont
  {Brown}}, \bibinfo {author} {\bibfnamefont {H.~A.}\ \bibnamefont {Bethe}},\
  and\ \bibinfo {author} {\bibfnamefont {G.}~\bibnamefont {Baym}},\ }\bibfield
  {title} {\bibinfo {title} {{Supernova theory}},\ }\href
  {https://doi.org/https://doi.org/10.1016/0375-9474(82)90025-2} {\bibfield
  {journal} {\bibinfo  {journal} {Nuclear Physics A}\ }\textbf {\bibinfo
  {volume} {375}},\ \bibinfo {pages} {481} (\bibinfo {year}
  {1982})}\BibitemShut {NoStop}%
\bibitem [{\citenamefont {Woosley}\ \emph {et~al.}(2002)\citenamefont
  {Woosley}, \citenamefont {Heger},\ and\ \citenamefont
  {Weaver}}]{Woosley_RMPh74}%
  \BibitemOpen
  \bibfield  {author} {\bibinfo {author} {\bibfnamefont {S.~E.}\ \bibnamefont
  {Woosley}}, \bibinfo {author} {\bibfnamefont {A.}~\bibnamefont {Heger}},\
  and\ \bibinfo {author} {\bibfnamefont {T.~A.}\ \bibnamefont {Weaver}},\
  }\bibfield  {title} {\bibinfo {title} {{The evolution and explosion of
  massive stars}},\ }\href {https://doi.org/10.1103/RevModPhys.74.1015}
  {\bibfield  {journal} {\bibinfo  {journal} {Rev. Mod. Phys.}\ }\textbf
  {\bibinfo {volume} {74}},\ \bibinfo {pages} {1015} (\bibinfo {year}
  {2002})}\BibitemShut {NoStop}%
\bibitem [{\citenamefont {Kotake}\ \emph {et~al.}(2006)\citenamefont {Kotake},
  \citenamefont {Sato},\ and\ \citenamefont {Takahashi}}]{Kotake_RPPh69}%
  \BibitemOpen
  \bibfield  {author} {\bibinfo {author} {\bibfnamefont {K.}~\bibnamefont
  {Kotake}}, \bibinfo {author} {\bibfnamefont {K.}~\bibnamefont {Sato}},\ and\
  \bibinfo {author} {\bibfnamefont {K.}~\bibnamefont {Takahashi}},\ }\bibfield
  {title} {\bibinfo {title} {{Explosion mechanism, neutrino burst and
  gravitational wave in core-collapse supernovae}},\ }\href
  {https://doi.org/10.1088/0034-4885/69/4/R03} {\bibfield  {journal} {\bibinfo
  {journal} {Reports on Progress in Physics}\ }\textbf {\bibinfo {volume}
  {69}},\ \bibinfo {pages} {971} (\bibinfo {year} {2006})}\BibitemShut
  {NoStop}%
\bibitem [{\citenamefont {Couch}(2017)}]{PhTrRSA375_Couch}%
  \BibitemOpen
  \bibfield  {author} {\bibinfo {author} {\bibfnamefont {S.~M.}\ \bibnamefont
  {Couch}},\ }\bibfield  {title} {\bibinfo {title} {{The mechanism(s) of
  core-collapse supernovae}},\ }\href {https://doi.org/10.1098/rsta.2016.0271}
  {\bibfield  {journal} {\bibinfo  {journal} {Philosophical Transactions of the
  Royal Society A}\ }\textbf {\bibinfo {volume} {375}},\ \bibinfo {pages}
  {20160271} (\bibinfo {year} {2017})}\BibitemShut {NoStop}%
\bibitem [{\citenamefont {{S. I. Blinnikov}}\ and\ \citenamefont {{D. Yu.
  Tsvetkov}}(2013)}]{Blinnikov2013_ru}%
  \BibitemOpen
  \bibfield  {author} {\bibinfo {author} {\bibnamefont {{S. I. Blinnikov}}}\
  and\ \bibinfo {author} {\bibnamefont {{D. Yu. Tsvetkov}}},\ }\bibinfo {title}
  {Supernovae},\ in\ \href@noop {} {\emph {\bibinfo {booktitle} {Stars}}},\
  \bibinfo {editor} {edited by\ \bibinfo {editor} {\bibnamefont {{Surdin V.
  G.}}}}\ (\bibinfo  {publisher} {Fizmatlit},\ \bibinfo {address} {Moscow},\
  \bibinfo {year} {2013})\ Chap.~\bibinfo {chapter} {10}, pp.\ \bibinfo {pages}
  {349--403},\ \bibinfo {edition} {3rd}\ ed.,\ \bibinfo {note} {[in
  Russian].}\BibitemShut {Stop}%
\bibitem [{\citenamefont {Woosley}\ and\ \citenamefont
  {Weaver}(1995)}]{Woosley_ApJS101}%
  \BibitemOpen
  \bibfield  {author} {\bibinfo {author} {\bibfnamefont {S.~E.}\ \bibnamefont
  {Woosley}}\ and\ \bibinfo {author} {\bibfnamefont {T.~A.}\ \bibnamefont
  {Weaver}},\ }\bibfield  {title} {\bibinfo {title} {{The evolution and
  explosion of massive stars. II. Explosive hydrodynamics and
  nucleosynthesis}},\ }\href {https://doi.org/10.1086/192237} {\bibfield
  {journal} {\bibinfo  {journal} {Astrophysical Journal Supplement Series}\
  }\textbf {\bibinfo {volume} {101}},\ \bibinfo {pages} {181} (\bibinfo {year}
  {1995})}\BibitemShut {NoStop}%
\bibitem [{\citenamefont {Heger}\ \emph
  {et~al.}(2001{\natexlab{a}})\citenamefont {Heger}, \citenamefont {Woosley},
  \citenamefont {Mart{\'{i}}nez-Pinedo},\ and\ \citenamefont
  {Langanke}}]{Heger_APJ560}%
  \BibitemOpen
  \bibfield  {author} {\bibinfo {author} {\bibfnamefont {A.}~\bibnamefont
  {Heger}}, \bibinfo {author} {\bibfnamefont {S.~E.}\ \bibnamefont {Woosley}},
  \bibinfo {author} {\bibfnamefont {G.}~\bibnamefont {Mart{\'{i}}nez-Pinedo}},\
  and\ \bibinfo {author} {\bibfnamefont {K.}~\bibnamefont {Langanke}},\
  }\bibfield  {title} {\bibinfo {title} {{Presupernova evolution with improved
  rates for weak interactions}},\ }\href {https://doi.org/10.1086/324092}
  {\bibfield  {journal} {\bibinfo  {journal} {The Astrophysical Journal}\
  }\textbf {\bibinfo {volume} {560}},\ \bibinfo {pages} {307} (\bibinfo {year}
  {2001}{\natexlab{a}})}\BibitemShut {NoStop}%
\bibitem [{\citenamefont {Imshennik}\ and\ \citenamefont
  {Nadezhin}(1966)}]{Imshennik_SovAst9}%
  \BibitemOpen
  \bibfield  {author} {\bibinfo {author} {\bibfnamefont {V.~S.}\ \bibnamefont
  {Imshennik}}\ and\ \bibinfo {author} {\bibfnamefont {D.~K.}\ \bibnamefont
  {Nadezhin}},\ }\bibfield  {title} {\bibinfo {title} {{Thermodynamic
  properties of matter at high densities and temperatures}},\ }\href
  {https://ui.adsabs.harvard.edu/abs/1966SvA.....9..896I} {\bibfield  {journal}
  {\bibinfo  {journal} {Soviet Astronomy}\ }\textbf {\bibinfo {volume} {9}},\
  \bibinfo {pages} {896} (\bibinfo {year} {1966})}\BibitemShut {NoStop}%
\bibitem [{\citenamefont {Epstein}\ and\ \citenamefont
  {Arnett}(1975)}]{Epstein_ApJ201}%
  \BibitemOpen
  \bibfield  {author} {\bibinfo {author} {\bibfnamefont {R.~I.}\ \bibnamefont
  {Epstein}}\ and\ \bibinfo {author} {\bibfnamefont {W.~D.}\ \bibnamefont
  {Arnett}},\ }\bibfield  {title} {\bibinfo {title} {{Neutronization and
  thermal disintegration of dense stellar matter.}},\ }\href
  {https://doi.org/10.1086/153875} {\bibfield  {journal} {\bibinfo  {journal}
  {The Astrophysical Journal}\ }\textbf {\bibinfo {volume} {201}},\ \bibinfo
  {pages} {202} (\bibinfo {year} {1975})}\BibitemShut {NoStop}%
\bibitem [{\citenamefont {Shapiro}\ and\ \citenamefont
  {Teukolsky}(1983)}]{Shapiro1985_ru}%
  \BibitemOpen
  \bibfield  {author} {\bibinfo {author} {\bibfnamefont {S.~L.}\ \bibnamefont
  {Shapiro}}\ and\ \bibinfo {author} {\bibfnamefont {S.~A.}\ \bibnamefont
  {Teukolsky}},\ }\href@noop {} {\emph {\bibinfo {title} {Black Holes, White
  Dwarfs, and Neutron Stars:The Physics of Compact Objects}}}\ (\bibinfo
  {publisher} {Wiley},\ \bibinfo {year} {1983})\BibitemShut {NoStop}%
\bibitem [{\citenamefont {Epstein}\ and\ \citenamefont
  {Pethick}(1981)}]{Epstein_ApJ243}%
  \BibitemOpen
  \bibfield  {author} {\bibinfo {author} {\bibfnamefont {R.~I.}\ \bibnamefont
  {Epstein}}\ and\ \bibinfo {author} {\bibfnamefont {C.~J.}\ \bibnamefont
  {Pethick}},\ }\bibfield  {title} {\bibinfo {title} {{Lepton loss and entropy
  generation in stellar collapse}},\ }\href {https://doi.org/10.1086/158665}
  {\bibfield  {journal} {\bibinfo  {journal} {The Astrophysical Journal}\
  }\textbf {\bibinfo {volume} {243}},\ \bibinfo {pages} {1003} (\bibinfo {year}
  {1981})}\BibitemShut {NoStop}%
\bibitem [{\citenamefont {Datta}\ and\ \citenamefont
  {Deo}(1983)}]{Datta_ApSS90}%
  \BibitemOpen
  \bibfield  {author} {\bibinfo {author} {\bibfnamefont {B.}~\bibnamefont
  {Datta}}\ and\ \bibinfo {author} {\bibfnamefont {P.~P.}\ \bibnamefont
  {Deo}},\ }\bibfield  {title} {\bibinfo {title} {{Lepton loss and entropy
  generation in stellar collapse}},\ }\href
  {https://doi.org/10.1007/BF00651551} {\bibfield  {journal} {\bibinfo
  {journal} {Astrophysics and Space Science}\ }\textbf {\bibinfo {volume}
  {90}},\ \bibinfo {pages} {109} (\bibinfo {year} {1983})}\BibitemShut
  {NoStop}%
\bibitem [{\citenamefont {Bonche}\ and\ \citenamefont
  {Vautherin}(1981)}]{Bonche_NPA372}%
  \BibitemOpen
  \bibfield  {author} {\bibinfo {author} {\bibfnamefont {P.}~\bibnamefont
  {Bonche}}\ and\ \bibinfo {author} {\bibfnamefont {D.}~\bibnamefont
  {Vautherin}},\ }\bibfield  {title} {\bibinfo {title} {{A mean-field
  calculation of the equation of state of supernova matter}},\ }\href
  {https://doi.org/10.1016/0375-9474(81)90049-X} {\bibfield  {journal}
  {\bibinfo  {journal} {Nuclear Physics A}\ }\textbf {\bibinfo {volume}
  {372}},\ \bibinfo {pages} {496} (\bibinfo {year} {1981})}\BibitemShut
  {NoStop}%
\bibitem [{\citenamefont {Freedman}(1974)}]{Freedman_PRD9}%
  \BibitemOpen
  \bibfield  {author} {\bibinfo {author} {\bibfnamefont {D.~Z.}\ \bibnamefont
  {Freedman}},\ }\bibfield  {title} {\bibinfo {title} {{Coherent effects of a
  weak neutral current}},\ }\href {https://doi.org/10.1103/PhysRevD.9.1389}
  {\bibfield  {journal} {\bibinfo  {journal} {Phys. Rev. D}\ }\textbf {\bibinfo
  {volume} {9}},\ \bibinfo {pages} {1389} (\bibinfo {year} {1974})}\BibitemShut
  {NoStop}%
\bibitem [{\citenamefont {Nadyozhin}(1977)}]{Nadyozhin_ASS51}%
  \BibitemOpen
  \bibfield  {author} {\bibinfo {author} {\bibfnamefont {D.~K.}\ \bibnamefont
  {Nadyozhin}},\ }\bibfield  {title} {\bibinfo {title} {{The gravitational
  collapse of iron-oxygen stars with masses of 2$M_\odot$ and 10$M_\odot$}},\
  }\href {https://doi.org/10.1007/BF00644153} {\bibfield  {journal} {\bibinfo
  {journal} {Astrophysics and Space Science}\ }\textbf {\bibinfo {volume}
  {51}},\ \bibinfo {pages} {283} (\bibinfo {year} {1977})}\BibitemShut
  {NoStop}%
\bibitem [{\citenamefont {Arnett}(1977)}]{Arnett_APJ218}%
  \BibitemOpen
  \bibfield  {author} {\bibinfo {author} {\bibfnamefont {W.~D.}\ \bibnamefont
  {Arnett}},\ }\bibfield  {title} {\bibinfo {title} {{Neutrino trapping during
  gravitational collapse of stars.}},\ }\href {https://doi.org/10.1086/155738}
  {\bibfield  {journal} {\bibinfo  {journal} {Astrophysical Journal}\ }\textbf
  {\bibinfo {volume} {218}},\ \bibinfo {pages} {815} (\bibinfo {year}
  {1977})}\BibitemShut {NoStop}%
\bibitem [{\citenamefont {Goldreich}\ and\ \citenamefont
  {Weber}(1980)}]{Goldreich_ApJ238}%
  \BibitemOpen
  \bibfield  {author} {\bibinfo {author} {\bibfnamefont {P.}~\bibnamefont
  {Goldreich}}\ and\ \bibinfo {author} {\bibfnamefont {S.}~\bibnamefont
  {Weber}},\ }\bibfield  {title} {\bibinfo {title} {{Homologously collapsing
  stellar cores}},\ }\href {https://doi.org/10.1086/158065} {\bibfield
  {journal} {\bibinfo  {journal} {Astrophysical Journal}\ }\textbf {\bibinfo
  {volume} {238}},\ \bibinfo {pages} {991} (\bibinfo {year}
  {1980})}\BibitemShut {NoStop}%
\bibitem [{\citenamefont {Yahil}(1983)}]{Yahil_ApJ265}%
  \BibitemOpen
  \bibfield  {author} {\bibinfo {author} {\bibfnamefont {A.}~\bibnamefont
  {Yahil}},\ }\bibfield  {title} {\bibinfo {title} {{Self-similar stellar
  collapse}},\ }\href {https://doi.org/10.1086/160746} {\bibfield  {journal}
  {\bibinfo  {journal} {Astrophysical Journal}\ }\textbf {\bibinfo {volume}
  {265}},\ \bibinfo {pages} {1047} (\bibinfo {year} {1983})}\BibitemShut
  {NoStop}%
\bibitem [{\citenamefont {van Riper}(1982)}]{vanRiper_APJ257}%
  \BibitemOpen
  \bibfield  {author} {\bibinfo {author} {\bibfnamefont {K.}~\bibnamefont {van
  Riper}},\ }\bibfield  {title} {\bibinfo {title} {{Stellar core collapse. II -
  Inner core bounce and shock propagation}},\ }\href
  {https://doi.org/10.1086/160032} {\bibfield  {journal} {\bibinfo  {journal}
  {Astrophysical Journal}\ }\textbf {\bibinfo {volume} {257}},\ \bibinfo
  {pages} {793} (\bibinfo {year} {1982})}\BibitemShut {NoStop}%
\bibitem [{\citenamefont {Colgate}\ and\ \citenamefont
  {Johnson}(1960)}]{Colgate_PRL5}%
  \BibitemOpen
  \bibfield  {author} {\bibinfo {author} {\bibfnamefont {S.~A.}\ \bibnamefont
  {Colgate}}\ and\ \bibinfo {author} {\bibfnamefont {M.~H.}\ \bibnamefont
  {Johnson}},\ }\bibfield  {title} {\bibinfo {title} {{Hydrodynamic origin of
  cosmic rays}},\ }\href {https://doi.org/10.1103/PhysRevLett.5.235} {\bibfield
   {journal} {\bibinfo  {journal} {Physical Review Letters}\ }\textbf {\bibinfo
  {volume} {5}},\ \bibinfo {pages} {235} (\bibinfo {year} {1960})}\BibitemShut
  {NoStop}%
\bibitem [{\citenamefont {Blinnikov}\ \emph {et~al.}(1986)\citenamefont
  {Blinnikov}, \citenamefont {Lozinskaya},\ and\ \citenamefont
  {Chugai}}]{Blinnikov1986_ru}%
  \BibitemOpen
  \bibfield  {author} {\bibinfo {author} {\bibfnamefont {S.~I.}\ \bibnamefont
  {Blinnikov}}, \bibinfo {author} {\bibfnamefont {T.~A.}\ \bibnamefont
  {Lozinskaya}},\ and\ \bibinfo {author} {\bibfnamefont {N.~N.}\ \bibnamefont
  {Chugai}},\ }\href@noop {} {\emph {\bibinfo {title} {Theory of Supernova
  Explosions}}}\ (\bibinfo  {publisher} {Inst. Teor. Eksp. Fiziki},\ \bibinfo
  {address} {Moscow},\ \bibinfo {year} {1986})\ \bibinfo {note} {[in
  Russian].}\BibitemShut {Stop}%
\bibitem [{\citenamefont {Foglizzo}(2017)}]{Foglizzo2017}%
  \BibitemOpen
  \bibfield  {author} {\bibinfo {author} {\bibfnamefont {T.}~\bibnamefont
  {Foglizzo}},\ }\bibfield  {title} {\bibinfo {title} {{Explosion physics of
  core-collapse supernovae}},\ }in\ \href
  {https://doi.org/10.1007/978-3-319-21846-5_52} {\emph {\bibinfo {booktitle}
  {Handbook of Supernovae}}},\ \bibinfo {editor} {edited by\ \bibinfo {editor}
  {\bibfnamefont {A.~W.}\ \bibnamefont {Alsabti}}\ and\ \bibinfo {editor}
  {\bibfnamefont {P.}~\bibnamefont {Murdin}}}\ (\bibinfo  {publisher}
  {Springer},\ \bibinfo {year} {2017})\ pp.\ \bibinfo {pages}
  {1053--1073}\BibitemShut {NoStop}%
\bibitem [{\citenamefont {Mezzacappa}(2005)}]{Mezzacappa_ARNPS55}%
  \BibitemOpen
  \bibfield  {author} {\bibinfo {author} {\bibfnamefont {A.}~\bibnamefont
  {Mezzacappa}},\ }\bibfield  {title} {\bibinfo {title} {{Ascertaining the core
  collapse supernova mechanism: the state of the art and the road ahead}},\
  }\href {https://doi.org/10.1146/annurev.nucl.55.090704.151608} {\bibfield
  {journal} {\bibinfo  {journal} {Annual Review of Nuclear and Particle
  Science}\ }\textbf {\bibinfo {volume} {55}},\ \bibinfo {pages} {467}
  (\bibinfo {year} {2005})}\BibitemShut {NoStop}%
\bibitem [{\citenamefont {Janka}(2012)}]{Janka_ARNPS62}%
  \BibitemOpen
  \bibfield  {author} {\bibinfo {author} {\bibfnamefont {H.-T.}\ \bibnamefont
  {Janka}},\ }\bibfield  {title} {\bibinfo {title} {{Explosion mechanisms of
  core-collapse cupernovae}},\ }\href
  {https://doi.org/10.1146/annurev-nucl-102711-094901} {\bibfield  {journal}
  {\bibinfo  {journal} {Annual Review of Nuclear and Particle Science}\
  }\textbf {\bibinfo {volume} {62}},\ \bibinfo {pages} {407} (\bibinfo {year}
  {2012})}\BibitemShut {NoStop}%
\bibitem [{\citenamefont {Janka}\ \emph {et~al.}(2012)\citenamefont {Janka},
  \citenamefont {Hanke}, \citenamefont {H{\"{u}}depohl}, \citenamefont {Marek},
  \citenamefont {M{\"{u}}ller},\ and\ \citenamefont
  {Obergaulinger}}]{Janka_PTEP2112}%
  \BibitemOpen
  \bibfield  {author} {\bibinfo {author} {\bibfnamefont {H.-T.}\ \bibnamefont
  {Janka}}, \bibinfo {author} {\bibfnamefont {F.}~\bibnamefont {Hanke}},
  \bibinfo {author} {\bibfnamefont {L.}~\bibnamefont {H{\"{u}}depohl}},
  \bibinfo {author} {\bibfnamefont {A.}~\bibnamefont {Marek}}, \bibinfo
  {author} {\bibfnamefont {B.}~\bibnamefont {M{\"{u}}ller}},\ and\ \bibinfo
  {author} {\bibfnamefont {M.}~\bibnamefont {Obergaulinger}},\ }\bibfield
  {title} {\bibinfo {title} {{Core-collapse supernovae: reflections and
  directions}},\ }\href {https://doi.org/10.1093/ptep/pts067} {\bibfield
  {journal} {\bibinfo  {journal} {Progress of Theoretical and Experimental
  Physics}\ }\textbf {\bibinfo {volume} {2012}},\ \bibinfo {pages} {01A309}
  (\bibinfo {year} {2012})}\BibitemShut {NoStop}%
\bibitem [{\citenamefont {Foglizzo}\ \emph {et~al.}(2015)\citenamefont
  {Foglizzo}, \citenamefont {Kazeroni}, \citenamefont {Guilet}, \citenamefont
  {Masset}, \citenamefont {Gonz{\'{a}}lez}, \citenamefont {Krueger},
  \citenamefont {Novak}, \citenamefont {Oertel}, \citenamefont {Margueron},
  \citenamefont {Faure}, \citenamefont {Martin}, \citenamefont {Blottiau},
  \citenamefont {Peres},\ and\ \citenamefont {Durand}}]{Foglizzo2015}%
  \BibitemOpen
  \bibfield  {author} {\bibinfo {author} {\bibfnamefont {T.}~\bibnamefont
  {Foglizzo}}, \bibinfo {author} {\bibfnamefont {R.}~\bibnamefont {Kazeroni}},
  \bibinfo {author} {\bibfnamefont {J.}~\bibnamefont {Guilet}}, \bibinfo
  {author} {\bibfnamefont {F.}~\bibnamefont {Masset}}, \bibinfo {author}
  {\bibfnamefont {M.}~\bibnamefont {Gonz{\'{a}}lez}}, \bibinfo {author}
  {\bibfnamefont {B.~K.}\ \bibnamefont {Krueger}}, \bibinfo {author}
  {\bibfnamefont {J.}~\bibnamefont {Novak}}, \bibinfo {author} {\bibfnamefont
  {M.}~\bibnamefont {Oertel}}, \bibinfo {author} {\bibfnamefont
  {J.}~\bibnamefont {Margueron}}, \bibinfo {author} {\bibfnamefont
  {J.}~\bibnamefont {Faure}}, \bibinfo {author} {\bibfnamefont
  {N.}~\bibnamefont {Martin}}, \bibinfo {author} {\bibfnamefont
  {P.}~\bibnamefont {Blottiau}}, \bibinfo {author} {\bibfnamefont
  {B.}~\bibnamefont {Peres}},\ and\ \bibinfo {author} {\bibfnamefont
  {G.}~\bibnamefont {Durand}},\ }\bibfield  {title} {\bibinfo {title} {{The
  explosion mechanism of core-collapse supernovae: progress in supernova theory
  and experiments}},\ }\href {https://doi.org/10.1017/pasa.2015.9} {\bibfield
  {journal} {\bibinfo  {journal} {Publications of the Astronomical Society of
  Australia}\ }\textbf {\bibinfo {volume} {32}},\ \bibinfo {pages} {e009}
  (\bibinfo {year} {2015})}\BibitemShut {NoStop}%
\bibitem [{\citenamefont {Wilson}(1985)}]{Wilson1985}%
  \BibitemOpen
  \bibfield  {author} {\bibinfo {author} {\bibfnamefont {J.~R.}\ \bibnamefont
  {Wilson}},\ }\bibfield  {title} {\bibinfo {title} {{Supernovae and
  post-collapse behaviour}},\ }in\ \href@noop {} {\emph {\bibinfo {booktitle}
  {Numerical Astrophysics}}},\ \bibinfo {editor} {edited by\ \bibinfo {editor}
  {\bibnamefont {{Centrella J. M.}}}, \bibinfo {editor} {\bibnamefont {{LeBlanc
  J. M.}}},\ and\ \bibinfo {editor} {\bibnamefont {{Bowers R. L.}}}}\ (\bibinfo
   {publisher} {Jones and Barltett},\ \bibinfo {address} {Boston},\ \bibinfo
  {year} {1985})\ pp.\ \bibinfo {pages} {442--434}\BibitemShut {NoStop}%
\bibitem [{\citenamefont {Bethe}\ and\ \citenamefont
  {Wilson}(1985)}]{Bethe_APJ295}%
  \BibitemOpen
  \bibfield  {author} {\bibinfo {author} {\bibfnamefont {H.~A.}\ \bibnamefont
  {Bethe}}\ and\ \bibinfo {author} {\bibfnamefont {J.~R.}\ \bibnamefont
  {Wilson}},\ }\bibfield  {title} {\bibinfo {title} {{Revival of a stalled
  supernova shock by neutrino heating}},\ }\href
  {https://doi.org/10.1086/163343} {\bibfield  {journal} {\bibinfo  {journal}
  {Astrophysical Journal}\ }\textbf {\bibinfo {volume} {295}},\ \bibinfo
  {pages} {14} (\bibinfo {year} {1985})}\BibitemShut {NoStop}%
\bibitem [{\citenamefont {Wilson}\ \emph {et~al.}(1986)\citenamefont {Wilson},
  \citenamefont {Mayle}, \citenamefont {Woosley},\ and\ \citenamefont
  {Weaver}}]{Wilson_AnnNY470}%
  \BibitemOpen
  \bibfield  {author} {\bibinfo {author} {\bibfnamefont {J.~R.}\ \bibnamefont
  {Wilson}}, \bibinfo {author} {\bibfnamefont {R.}~\bibnamefont {Mayle}},
  \bibinfo {author} {\bibfnamefont {S.~E.}\ \bibnamefont {Woosley}},\ and\
  \bibinfo {author} {\bibfnamefont {T.}~\bibnamefont {Weaver}},\ }\bibfield
  {title} {\bibinfo {title} {{Stellar core collapse and supernova}},\ }\href
  {https://doi.org/10.1111/j.1749-6632.1986.tb47980.x} {\bibfield  {journal}
  {\bibinfo  {journal} {Annals of the New York Academy of Sciences}\ }\textbf
  {\bibinfo {volume} {470}},\ \bibinfo {pages} {267} (\bibinfo {year}
  {1986})}\BibitemShut {NoStop}%
\bibitem [{\citenamefont {Rampp}\ \emph {et~al.}(2002)\citenamefont {Rampp},
  \citenamefont {Buras}, \citenamefont {Janka},\ and\ \citenamefont
  {Raffelt}}]{Rampp2002}%
  \BibitemOpen
  \bibfield  {author} {\bibinfo {author} {\bibfnamefont {M.}~\bibnamefont
  {Rampp}}, \bibinfo {author} {\bibfnamefont {R.}~\bibnamefont {Buras}},
  \bibinfo {author} {\bibfnamefont {H.-T.}\ \bibnamefont {Janka}},\ and\
  \bibinfo {author} {\bibfnamefont {G.}~\bibnamefont {Raffelt}},\ }\bibfield
  {title} {\bibinfo {title} {{Core-collapse supernova simulations: variations
  of the input physics}},\ }in\ \href {https://arxiv.org/abs/astro-ph/0203493}
  {\emph {\bibinfo {booktitle} {Nuclear Astrophysics}}},\ \bibinfo {editor}
  {edited by\ \bibinfo {editor} {\bibfnamefont {W.}~\bibnamefont
  {Hillebrandt}}\ and\ \bibinfo {editor} {\bibfnamefont {E.}~\bibnamefont
  {M{\"{u}}ller}}}\ (\bibinfo {year} {2002})\ pp.\ \bibinfo {pages}
  {119--125}\BibitemShut {NoStop}%
\bibitem [{\citenamefont {Chechetkin}\ \emph {et~al.}(1997)\citenamefont
  {Chechetkin}, \citenamefont {Ustyugov}, \citenamefont {Gorbunov},\ and\
  \citenamefont {Polezhaev}}]{Chechetkin1997_ru}%
  \BibitemOpen
  \bibfield  {author} {\bibinfo {author} {\bibfnamefont {B.~M.}\ \bibnamefont
  {Chechetkin}}, \bibinfo {author} {\bibfnamefont {S.~D.}\ \bibnamefont
  {Ustyugov}}, \bibinfo {author} {\bibfnamefont {A.~A.}\ \bibnamefont
  {Gorbunov}},\ and\ \bibinfo {author} {\bibfnamefont {V.~I.}\ \bibnamefont
  {Polezhaev}},\ }\bibfield  {title} {\bibinfo {title} {On the neutrino
  mechanism of supernovae explosion},\ }\href
  {https://ui.adsabs.harvard.edu/abs/1997AstL...23...30C} {\bibfield  {journal}
  {\bibinfo  {journal} {Sov. Astron. Lett.}\ }\textbf {\bibinfo {volume}
  {23}},\ \bibinfo {pages} {30} (\bibinfo {year} {1997})}\BibitemShut {NoStop}%
\bibitem [{\citenamefont {Buras}\ \emph {et~al.}(2003)\citenamefont {Buras},
  \citenamefont {Rampp}, \citenamefont {Janka},\ and\ \citenamefont
  {Kifonidis}}]{Buras_PRL90}%
  \BibitemOpen
  \bibfield  {author} {\bibinfo {author} {\bibfnamefont {R.}~\bibnamefont
  {Buras}}, \bibinfo {author} {\bibfnamefont {M.}~\bibnamefont {Rampp}},
  \bibinfo {author} {\bibfnamefont {H.-T.}\ \bibnamefont {Janka}},\ and\
  \bibinfo {author} {\bibfnamefont {K.}~\bibnamefont {Kifonidis}},\ }\bibfield
  {title} {\bibinfo {title} {{Improved models of stellar core collapse and
  still no explosions: what is missing?}},\ }\href
  {https://doi.org/10.1103/PhysRevLett.90.241101} {\bibfield  {journal}
  {\bibinfo  {journal} {Physical Review Letters}\ }\textbf {\bibinfo {volume}
  {90}},\ \bibinfo {pages} {241101} (\bibinfo {year} {2003})}\BibitemShut
  {NoStop}%
\bibitem [{\citenamefont {Bisnovatyi-Kogan}(197)}]{BesnKogan1970_ru}%
  \BibitemOpen
  \bibfield  {author} {\bibinfo {author} {\bibfnamefont {G.~S.}\ \bibnamefont
  {Bisnovatyi-Kogan}},\ }\bibfield  {title} {\bibinfo {title} {The explosion of
  a rotating star as a supernova mechanism},\ }\href
  {https://ui.adsabs.harvard.edu/abs/1971SvA....14..652B/abstract} {\bibfield
  {journal} {\bibinfo  {journal} {Sov. Astron.--AJ}\ }\textbf {\bibinfo
  {volume} {14}},\ \bibinfo {pages} {652} (\bibinfo {year} {197})}\BibitemShut
  {NoStop}%
\bibitem [{\citenamefont {Imshennik}(1992)}]{Imshennik1992_ru}%
  \BibitemOpen
  \bibfield  {author} {\bibinfo {author} {\bibfnamefont {V.~S.}\ \bibnamefont
  {Imshennik}},\ }\bibfield  {title} {\bibinfo {title} {A possible scenario of
  supernova explosion as a result of the gravitational collapse of a massive
  stellar core},\ }\href
  {https://ui.adsabs.harvard.edu/abs/1992SvAL...18..194I/abstract} {\bibfield
  {journal} {\bibinfo  {journal} {Sov. Astron. Lett.}\ }\textbf {\bibinfo
  {volume} {18}},\ \bibinfo {pages} {194} (\bibinfo {year} {1992})}\BibitemShut
  {NoStop}%
\bibitem [{\citenamefont {Imshennik}(1995)}]{Imshennik_SpScRev74}%
  \BibitemOpen
  \bibfield  {author} {\bibinfo {author} {\bibfnamefont {V.~S.}\ \bibnamefont
  {Imshennik}},\ }\bibfield  {title} {\bibinfo {title} {{Explosion mechanism in
  supernovae collapse}},\ }\href {https://doi.org/10.1007/BF00751418}
  {\bibfield  {journal} {\bibinfo  {journal} {Space Science Reviews}\ }\textbf
  {\bibinfo {volume} {74}},\ \bibinfo {pages} {325} (\bibinfo {year}
  {1995})}\BibitemShut {NoStop}%
\bibitem [{\citenamefont {Imshennik}\ and\ \citenamefont
  {Ryazhskaya}(2004)}]{Imshennik2004_ru}%
  \BibitemOpen
  \bibfield  {author} {\bibinfo {author} {\bibfnamefont {V.~S.}\ \bibnamefont
  {Imshennik}}\ and\ \bibinfo {author} {\bibfnamefont {O.~G.}\ \bibnamefont
  {Ryazhskaya}},\ }\bibfield  {title} {\bibinfo {title} {A rotating collapsar
  and possible interpretation of the lsd neutrino signal from sn1987a},\ }\href
  {https://ui.adsabs.harvard.edu/abs/2004AstL...30...14I/abstract} {\bibfield
  {journal} {\bibinfo  {journal} {Astron. Lett.}\ }\textbf {\bibinfo {volume}
  {30}},\ \bibinfo {pages} {14} (\bibinfo {year} {2004})}\BibitemShut {NoStop}%
\bibitem [{\citenamefont {Burrows}\ \emph {et~al.}(2006)\citenamefont
  {Burrows}, \citenamefont {Livne}, \citenamefont {Dessart}, \citenamefont
  {Ott},\ and\ \citenamefont {Murphy}}]{Burrows_APJ640}%
  \BibitemOpen
  \bibfield  {author} {\bibinfo {author} {\bibfnamefont {A.}~\bibnamefont
  {Burrows}}, \bibinfo {author} {\bibfnamefont {E.}~\bibnamefont {Livne}},
  \bibinfo {author} {\bibfnamefont {L.}~\bibnamefont {Dessart}}, \bibinfo
  {author} {\bibfnamefont {C.~D.}\ \bibnamefont {Ott}},\ and\ \bibinfo {author}
  {\bibfnamefont {J.}~\bibnamefont {Murphy}},\ }\bibfield  {title} {\bibinfo
  {title} {{A new mechanism for core-collapse supernova explosions}},\ }\href
  {https://doi.org/10.1086/500174} {\bibfield  {journal} {\bibinfo  {journal}
  {The Astrophysical Journal}\ }\textbf {\bibinfo {volume} {640}},\ \bibinfo
  {pages} {878} (\bibinfo {year} {2006})}\BibitemShut {NoStop}%
\bibitem [{\citenamefont {Sagert}\ \emph {et~al.}(2009)\citenamefont {Sagert},
  \citenamefont {Fischer}, \citenamefont {Hempel}, \citenamefont {Pagliara},
  \citenamefont {Schaffner-Bielich}, \citenamefont {Mezzacappa}, \citenamefont
  {Thielemann},\ and\ \citenamefont {Liebend{\"{o}}rfer}}]{Sagert_PRL102}%
  \BibitemOpen
  \bibfield  {author} {\bibinfo {author} {\bibfnamefont {I.}~\bibnamefont
  {Sagert}}, \bibinfo {author} {\bibfnamefont {T.}~\bibnamefont {Fischer}},
  \bibinfo {author} {\bibfnamefont {M.}~\bibnamefont {Hempel}}, \bibinfo
  {author} {\bibfnamefont {G.}~\bibnamefont {Pagliara}}, \bibinfo {author}
  {\bibfnamefont {J.}~\bibnamefont {Schaffner-Bielich}}, \bibinfo {author}
  {\bibfnamefont {A.}~\bibnamefont {Mezzacappa}}, \bibinfo {author}
  {\bibfnamefont {F.-K.}\ \bibnamefont {Thielemann}},\ and\ \bibinfo {author}
  {\bibfnamefont {M.}~\bibnamefont {Liebend{\"{o}}rfer}},\ }\bibfield  {title}
  {\bibinfo {title} {{Signals of the QCD phase transition in core-collapse
  supernovae}},\ }\href {https://doi.org/10.1103/PhysRevLett.102.081101}
  {\bibfield  {journal} {\bibinfo  {journal} {Physical Review Letters}\
  }\textbf {\bibinfo {volume} {102}},\ \bibinfo {pages} {081101} (\bibinfo
  {year} {2009})}\BibitemShut {NoStop}%
\bibitem [{\citenamefont {Blondin}\ \emph {et~al.}(2003)\citenamefont
  {Blondin}, \citenamefont {Mezzacappa},\ and\ \citenamefont
  {DeMarino}}]{Blondin_APJ584}%
  \BibitemOpen
  \bibfield  {author} {\bibinfo {author} {\bibfnamefont {J.~M.}\ \bibnamefont
  {Blondin}}, \bibinfo {author} {\bibfnamefont {A.}~\bibnamefont
  {Mezzacappa}},\ and\ \bibinfo {author} {\bibfnamefont {C.}~\bibnamefont
  {DeMarino}},\ }\bibfield  {title} {\bibinfo {title} {{Stability of standing
  accretion shocks, with an eye toward core-collapse supernovae}},\ }\href
  {https://doi.org/10.1086/345812} {\bibfield  {journal} {\bibinfo  {journal}
  {The Astrophysical Journal}\ }\textbf {\bibinfo {volume} {584}},\ \bibinfo
  {pages} {971} (\bibinfo {year} {2003})}\BibitemShut {NoStop}%
\bibitem [{\citenamefont {Thompson}\ \emph {et~al.}(2005)\citenamefont
  {Thompson}, \citenamefont {Quataert},\ and\ \citenamefont
  {Burrows}}]{Thompson_APJ620}%
  \BibitemOpen
  \bibfield  {author} {\bibinfo {author} {\bibfnamefont {T.~A.}\ \bibnamefont
  {Thompson}}, \bibinfo {author} {\bibfnamefont {E.}~\bibnamefont {Quataert}},\
  and\ \bibinfo {author} {\bibfnamefont {A.}~\bibnamefont {Burrows}},\
  }\bibfield  {title} {\bibinfo {title} {{Viscosity and rotation in
  core-collapse supernovae}},\ }\href {https://doi.org/10.1086/427177}
  {\bibfield  {journal} {\bibinfo  {journal} {The Astrophysical Journal}\
  }\textbf {\bibinfo {volume} {620}},\ \bibinfo {pages} {861} (\bibinfo {year}
  {2005})}\BibitemShut {NoStop}%
\bibitem [{\citenamefont {Mart\'{\i}nez-Pinedo}\ \emph
  {et~al.}(2000)\citenamefont {Mart\'{\i}nez-Pinedo}, \citenamefont
  {Langanke},\ and\ \citenamefont {Dean}}]{MartinezPinedo_ApJS126}%
  \BibitemOpen
  \bibfield  {author} {\bibinfo {author} {\bibfnamefont {G.}~\bibnamefont
  {Mart\'{\i}nez-Pinedo}}, \bibinfo {author} {\bibfnamefont {K.}~\bibnamefont
  {Langanke}},\ and\ \bibinfo {author} {\bibfnamefont {D.~J.}\ \bibnamefont
  {Dean}},\ }\bibfield  {title} {\bibinfo {title} {{Competition of electron
  capture and beta-decay rates in supernova collapse}},\ }\href
  {https://doi.org/10.1086/313297} {\bibfield  {journal} {\bibinfo  {journal}
  {The Astrophysical Journal Supplement Series}\ }\textbf {\bibinfo {volume}
  {126}},\ \bibinfo {pages} {493} (\bibinfo {year} {2000})}\BibitemShut
  {NoStop}%
\bibitem [{\citenamefont {Langanke}\ \emph {et~al.}(2021)\citenamefont
  {Langanke}, \citenamefont {Mart{\'{i}}nez-Pinedo},\ and\ \citenamefont
  {Zegers}}]{Langanke_RepPrPh84}%
  \BibitemOpen
  \bibfield  {author} {\bibinfo {author} {\bibfnamefont {K.}~\bibnamefont
  {Langanke}}, \bibinfo {author} {\bibfnamefont {G.}~\bibnamefont
  {Mart{\'{i}}nez-Pinedo}},\ and\ \bibinfo {author} {\bibfnamefont
  {R.}~\bibnamefont {Zegers}},\ }\bibfield  {title} {\bibinfo {title}
  {{Electron capture in stars}},\ }\href
  {https://doi.org/10.1088/1361-6633/abf207} {\bibfield  {journal} {\bibinfo
  {journal} {Reports on Progress in Physics}\ }\textbf {\bibinfo {volume}
  {84}},\ \bibinfo {pages} {066301} (\bibinfo {year} {2021})}\BibitemShut
  {NoStop}%
\bibitem [{\citenamefont {Bahcall}(1964)}]{Bahcal_APJ139}%
  \BibitemOpen
  \bibfield  {author} {\bibinfo {author} {\bibfnamefont {J.~N.}\ \bibnamefont
  {Bahcall}},\ }\bibfield  {title} {\bibinfo {title} {{Electron capture in
  stellar interiors}},\ }\href {https://doi.org/10.1086/147755} {\bibfield
  {journal} {\bibinfo  {journal} {The Astrophysical Journal}\ }\textbf
  {\bibinfo {volume} {139}},\ \bibinfo {pages} {318} (\bibinfo {year}
  {1964})}\BibitemShut {NoStop}%
\bibitem [{\citenamefont {Fuller}\ \emph {et~al.}(1980)\citenamefont {Fuller},
  \citenamefont {Fowler},\ and\ \citenamefont {Newman}}]{Fuller_APJS42}%
  \BibitemOpen
  \bibfield  {author} {\bibinfo {author} {\bibfnamefont {G.}~\bibnamefont
  {Fuller}}, \bibinfo {author} {\bibfnamefont {W.}~\bibnamefont {Fowler}},\
  and\ \bibinfo {author} {\bibfnamefont {M.}~\bibnamefont {Newman}},\
  }\bibfield  {title} {\bibinfo {title} {{Stellar weak-interaction rates for
  $sd$-shell nuclei. I. Nuclear matrix element systematics with application to
  $^{26}$Al and selected nuclei of importance to the supernova problem}},\
  }\href {https://doi.org/10.1086/190657} {\bibfield  {journal} {\bibinfo
  {journal} {Astrophysical Journal Supplement Series}\ }\textbf {\bibinfo
  {volume} {42}},\ \bibinfo {pages} {447} (\bibinfo {year} {1980})}\BibitemShut
  {NoStop}%
\bibitem [{\citenamefont {Langanke}\ and\ \citenamefont
  {Mart{\'{i}}nez-Pinedo}(2000)}]{Langanke_NPA673}%
  \BibitemOpen
  \bibfield  {author} {\bibinfo {author} {\bibfnamefont {K.}~\bibnamefont
  {Langanke}}\ and\ \bibinfo {author} {\bibfnamefont {G.}~\bibnamefont
  {Mart{\'{i}}nez-Pinedo}},\ }\bibfield  {title} {\bibinfo {title}
  {{Shell-model calculations of stellar weak interaction rates: II. Weak rates
  for nuclei in the mass range A=45--65 in supernovae environments}},\ }\href
  {https://doi.org/10.1016/S0375-9474(00)00131-7} {\bibfield  {journal}
  {\bibinfo  {journal} {Nuclear Physics A}\ }\textbf {\bibinfo {volume}
  {673}},\ \bibinfo {pages} {481} (\bibinfo {year} {2000})}\BibitemShut
  {NoStop}%
\bibitem [{\citenamefont {Cox}\ and\ \citenamefont {Giuli}(1968)}]{Cox1968}%
  \BibitemOpen
  \bibfield  {author} {\bibinfo {author} {\bibfnamefont {J.}~\bibnamefont
  {Cox}}\ and\ \bibinfo {author} {\bibfnamefont {R.}~\bibnamefont {Giuli}},\
  }\href@noop {} {\emph {\bibinfo {title} {{Principles of stellar
  structure}}}}\ (\bibinfo  {publisher} {Gordon and Breach},\ \bibinfo
  {address} {New York},\ \bibinfo {year} {1968})\BibitemShut {NoStop}%
\bibitem [{\citenamefont {Cameron}(1959)}]{Cameron_APJ1959}%
  \BibitemOpen
  \bibfield  {author} {\bibinfo {author} {\bibfnamefont {A.~G.~W.}\
  \bibnamefont {Cameron}},\ }\bibfield  {title} {\bibinfo {title} {{Photobeta
  reactions in stellar interiors}},\ }\href {https://doi.org/10.1086/146735}
  {\bibfield  {journal} {\bibinfo  {journal} {The Astrophysical Journal}\
  }\textbf {\bibinfo {volume} {130}},\ \bibinfo {pages} {452} (\bibinfo {year}
  {1959})}\BibitemShut {NoStop}%
\bibitem [{\citenamefont {Fowler}\ and\ \citenamefont
  {Hoyle}(1964)}]{Fowler_APJS9}%
  \BibitemOpen
  \bibfield  {author} {\bibinfo {author} {\bibfnamefont {W.~A.}\ \bibnamefont
  {Fowler}}\ and\ \bibinfo {author} {\bibfnamefont {F.}~\bibnamefont {Hoyle}},\
  }\bibfield  {title} {\bibinfo {title} {{Neutrino processes and pair formation
  in massive stars and supernovae}},\ }\href {https://doi.org/10.1086/190103}
  {\bibfield  {journal} {\bibinfo  {journal} {Astrophysical Journal Supplement
  Series}\ }\textbf {\bibinfo {volume} {9}},\ \bibinfo {pages} {201} (\bibinfo
  {year} {1964})}\BibitemShut {NoStop}%
\bibitem [{\citenamefont {Hansen}(1968)}]{Hansen_ApSS1}%
  \BibitemOpen
  \bibfield  {author} {\bibinfo {author} {\bibfnamefont {C.~J.}\ \bibnamefont
  {Hansen}},\ }\bibfield  {title} {\bibinfo {title} {{Some weak interaction
  processes in highly evolved stars}},\ }\href
  {https://doi.org/10.1007/BF00658771} {\bibfield  {journal} {\bibinfo
  {journal} {Astrophysics and Space Science}\ }\textbf {\bibinfo {volume}
  {1}},\ \bibinfo {pages} {499} (\bibinfo {year} {1968})}\BibitemShut {NoStop}%
\bibitem [{\citenamefont {Mazurek}\ \emph {et~al.}(1974)\citenamefont
  {Mazurek}, \citenamefont {Truran},\ and\ \citenamefont
  {Cameron}}]{Mazurek_ApSS27}%
  \BibitemOpen
  \bibfield  {author} {\bibinfo {author} {\bibfnamefont {T.~J.}\ \bibnamefont
  {Mazurek}}, \bibinfo {author} {\bibfnamefont {J.~W.}\ \bibnamefont
  {Truran}},\ and\ \bibinfo {author} {\bibfnamefont {A.~G. .~W.}\ \bibnamefont
  {Cameron}},\ }\bibfield  {title} {\bibinfo {title} {{Electron capture in
  carbon dwarf supernovae}},\ }\href {https://doi.org/10.1007/BF00643877}
  {\bibfield  {journal} {\bibinfo  {journal} {Astrophysics and Space Science}\
  }\textbf {\bibinfo {volume} {27}},\ \bibinfo {pages} {261} (\bibinfo {year}
  {1974})}\BibitemShut {NoStop}%
\bibitem [{\citenamefont {Takahashi}\ \emph {et~al.}(1978)\citenamefont
  {Takahashi}, \citenamefont {{El Eid}},\ and\ \citenamefont
  {Hillebrandt}}]{Takahashi_AAP67}%
  \BibitemOpen
  \bibfield  {author} {\bibinfo {author} {\bibfnamefont {K.}~\bibnamefont
  {Takahashi}}, \bibinfo {author} {\bibfnamefont {M.}~\bibnamefont {{El
  Eid}}},\ and\ \bibinfo {author} {\bibfnamefont {W.}~\bibnamefont
  {Hillebrandt}},\ }\bibfield  {title} {\bibinfo {title} {{Beta transition
  rates in hot and dense matter.}},\ }\href
  {https://ui.adsabs.harvard.edu/abs/1978A&A....67..185T} {\bibfield  {journal}
  {\bibinfo  {journal} {Astronomy and Astrophysics}\ }\textbf {\bibinfo
  {volume} {67}},\ \bibinfo {pages} {185} (\bibinfo {year} {1978})}\BibitemShut
  {NoStop}%
\bibitem [{\citenamefont {Fuller}\ \emph
  {et~al.}(1982{\natexlab{a}})\citenamefont {Fuller}, \citenamefont {Fowler},\
  and\ \citenamefont {Newman}}]{Fuller_APJ252}%
  \BibitemOpen
  \bibfield  {author} {\bibinfo {author} {\bibfnamefont {G.~M.}\ \bibnamefont
  {Fuller}}, \bibinfo {author} {\bibfnamefont {W.~A.}\ \bibnamefont {Fowler}},\
  and\ \bibinfo {author} {\bibfnamefont {M.~J.}\ \bibnamefont {Newman}},\
  }\bibfield  {title} {\bibinfo {title} {{Stellar weak interaction rates for
  intermediate-mass nuclei. II. $A = 21$ to $A = 60$}},\ }\href
  {https://doi.org/10.1086/159597} {\bibfield  {journal} {\bibinfo  {journal}
  {Astrophysical Journal}\ }\textbf {\bibinfo {volume} {252}},\ \bibinfo
  {pages} {715} (\bibinfo {year} {1982}{\natexlab{a}})}\BibitemShut {NoStop}%
\bibitem [{\citenamefont {Fuller}\ \emph
  {et~al.}(1982{\natexlab{b}})\citenamefont {Fuller}, \citenamefont {Fowler},\
  and\ \citenamefont {Newman}}]{Fuller_APJS48}%
  \BibitemOpen
  \bibfield  {author} {\bibinfo {author} {\bibfnamefont {G.~M.}\ \bibnamefont
  {Fuller}}, \bibinfo {author} {\bibfnamefont {W.~A.}\ \bibnamefont {Fowler}},\
  and\ \bibinfo {author} {\bibfnamefont {M.~J.}\ \bibnamefont {Newman}},\
  }\bibfield  {title} {\bibinfo {title} {{Stellar weak interaction rates for
  intermediate mass nuclei. III. Rate tables for the free nucleons and nuclei
  with $A = 21$ to $A = 60$}},\ }\href {https://doi.org/10.1086/190779}
  {\bibfield  {journal} {\bibinfo  {journal} {Astrophysical Journal Supplement
  Series}\ }\textbf {\bibinfo {volume} {48}},\ \bibinfo {pages} {279} (\bibinfo
  {year} {1982}{\natexlab{b}})}\BibitemShut {NoStop}%
\bibitem [{\citenamefont {Weaver}\ \emph {et~al.}(1985)\citenamefont {Weaver},
  \citenamefont {Woosley},\ and\ \citenamefont {Fuller}}]{Weaver1985}%
  \BibitemOpen
  \bibfield  {author} {\bibinfo {author} {\bibfnamefont {T.~A.}\ \bibnamefont
  {Weaver}}, \bibinfo {author} {\bibfnamefont {S.~E.}\ \bibnamefont
  {Woosley}},\ and\ \bibinfo {author} {\bibfnamefont {G.~M.}\ \bibnamefont
  {Fuller}},\ }\bibfield  {title} {\bibinfo {title} {{Electron capture and the
  final evolution of massive stars}},\ }in\ \href
  {https://ui.adsabs.harvard.edu/abs/1985nuas.conf.....C/abstract} {\emph
  {\bibinfo {booktitle} {Numerical Astrophysics}}},\ \bibinfo {editor} {edited
  by\ \bibinfo {editor} {\bibfnamefont {J.~M.}\ \bibnamefont {Centrall}},
  \bibinfo {editor} {\bibfnamefont {J.~M.}\ \bibnamefont {LeBlanc}},\ and\
  \bibinfo {editor} {\bibfnamefont {R.~L.}\ \bibnamefont {Bowers}}}\ (\bibinfo
  {publisher} {Jones and Bartlett},\ \bibinfo {address} {Boston},\ \bibinfo
  {year} {1985})\ p.\ \bibinfo {pages} {374}\BibitemShut {NoStop}%
\bibitem [{\citenamefont {Bohr}\ and\ \citenamefont
  {Mottelson}(2008)}]{Bohr1971_ru}%
  \BibitemOpen
  \bibfield  {author} {\bibinfo {author} {\bibfnamefont {A.}~\bibnamefont
  {Bohr}}\ and\ \bibinfo {author} {\bibfnamefont {B.}~\bibnamefont
  {Mottelson}},\ }\href@noop {} {\emph {\bibinfo {title} {Nuclear
  Structure}}},\ Vol.\ \bibinfo {volume} {1,2}\ (\bibinfo  {publisher} {World
  Scientific},\ \bibinfo {address} {Singapore},\ \bibinfo {year}
  {2008})\BibitemShut {NoStop}%
\bibitem [{\citenamefont {Bethe}(1937)}]{Bethe_RMPh69}%
  \BibitemOpen
  \bibfield  {author} {\bibinfo {author} {\bibfnamefont {H.~A.}\ \bibnamefont
  {Bethe}},\ }\bibfield  {title} {\bibinfo {title} {{Nuclear Physics B. Nuclear
  Dynamics, Theoretical}},\ }\href {https://doi.org/10.1103/RevModPhys.9.69}
  {\bibfield  {journal} {\bibinfo  {journal} {Rev. Mod. Phys.}\ }\textbf
  {\bibinfo {volume} {9}},\ \bibinfo {pages} {69} (\bibinfo {year}
  {1937})}\BibitemShut {NoStop}%
\bibitem [{\citenamefont {Gilbert}\ and\ \citenamefont
  {Cameron}(1965)}]{Gilbert_CJPh43}%
  \BibitemOpen
  \bibfield  {author} {\bibinfo {author} {\bibfnamefont {A.}~\bibnamefont
  {Gilbert}}\ and\ \bibinfo {author} {\bibfnamefont {A.}~\bibnamefont
  {Cameron}},\ }\bibfield  {title} {\bibinfo {title} {{A composite
  nuclear-level density formula with shell corrections}},\ }\href
  {https://doi.org/10.1139/p65-139} {\bibfield  {journal} {\bibinfo  {journal}
  {Canadian Journal of Physics}\ }\textbf {\bibinfo {volume} {43}},\ \bibinfo
  {pages} {1446} (\bibinfo {year} {1965})}\BibitemShut {NoStop}%
\bibitem [{\citenamefont {Brink}(1955)}]{Brink_PhD}%
  \BibitemOpen
  \bibfield  {author} {\bibinfo {author} {\bibfnamefont {D.~M.}\ \bibnamefont
  {Brink}},\ }\emph {\bibinfo {title} {{Some aspects of the interaction of
  light with matter}}},\ \href@noop {} {Ph.D. thesis} (\bibinfo {year}
  {1955})\BibitemShut {NoStop}%
\bibitem [{\citenamefont {Aufderheide}\ \emph {et~al.}(1994)\citenamefont
  {Aufderheide}, \citenamefont {Fushiki}, \citenamefont {Woosley},\ and\
  \citenamefont {Hartmann}}]{Aufder_APJS91}%
  \BibitemOpen
  \bibfield  {author} {\bibinfo {author} {\bibfnamefont {M.~B.}\ \bibnamefont
  {Aufderheide}}, \bibinfo {author} {\bibfnamefont {I.}~\bibnamefont
  {Fushiki}}, \bibinfo {author} {\bibfnamefont {S.~E.}\ \bibnamefont
  {Woosley}},\ and\ \bibinfo {author} {\bibfnamefont {D.~H.}\ \bibnamefont
  {Hartmann}},\ }\bibfield  {title} {\bibinfo {title} {{Search for important
  weak interaction nuclei in presupernova evolution}},\ }\href
  {https://doi.org/10.1086/191942} {\bibfield  {journal} {\bibinfo  {journal}
  {The Astrophysical Journal Supplement Series}\ }\textbf {\bibinfo {volume}
  {91}},\ \bibinfo {pages} {389} (\bibinfo {year} {1994})}\BibitemShut
  {NoStop}%
\bibitem [{\citenamefont {Lederer}\ and\ \citenamefont
  {Shirley}(1978)}]{Lederer1978}%
  \BibitemOpen
  \bibfield  {author} {\bibinfo {author} {\bibfnamefont {C.~M.}\ \bibnamefont
  {Lederer}}\ and\ \bibinfo {author} {\bibfnamefont {V.~S.}\ \bibnamefont
  {Shirley}},\ }\href@noop {} {\emph {\bibinfo {title} {{Table of
  isotopes}}}},\ \bibinfo {edition} {7th}\ ed.\ (\bibinfo  {publisher}
  {Wiley},\ \bibinfo {address} {New York},\ \bibinfo {year} {1978})\BibitemShut
  {NoStop}%
\bibitem [{\citenamefont {Bloom}\ and\ \citenamefont
  {Fuller}(1985)}]{Bloom_NPA440}%
  \BibitemOpen
  \bibfield  {author} {\bibinfo {author} {\bibfnamefont {S.~D.}\ \bibnamefont
  {Bloom}}\ and\ \bibinfo {author} {\bibfnamefont {G.~M.}\ \bibnamefont
  {Fuller}},\ }\bibfield  {title} {\bibinfo {title} {{Gamow-Teller electron
  capture strength distributions in stars: Unblocked iron and nickel
  isotopes}},\ }\href
  {https://doi.org/https://doi.org/10.1016/0375-9474(85)90243-X} {\bibfield
  {journal} {\bibinfo  {journal} {Nuclear Physics A}\ }\textbf {\bibinfo
  {volume} {440}},\ \bibinfo {pages} {511} (\bibinfo {year}
  {1985})}\BibitemShut {NoStop}%
\bibitem [{\citenamefont {Muto}(1986)}]{NPA451_Muto}%
  \BibitemOpen
  \bibfield  {author} {\bibinfo {author} {\bibfnamefont {K.}~\bibnamefont
  {Muto}},\ }\bibfield  {title} {\bibinfo {title} {{The $\Delta T_z = +1$
  Gamow-Teller excitation of N = 28 isotones}},\ }\href
  {https://doi.org/https://doi.org/10.1016/0375-9474(86)90072-2} {\bibfield
  {journal} {\bibinfo  {journal} {Nuclear Physics A}\ }\textbf {\bibinfo
  {volume} {451}},\ \bibinfo {pages} {481} (\bibinfo {year}
  {1986})}\BibitemShut {NoStop}%
\bibitem [{\citenamefont {Osterfeld}(1992)}]{Osterfeld_RevModPhys64}%
  \BibitemOpen
  \bibfield  {author} {\bibinfo {author} {\bibfnamefont {F.}~\bibnamefont
  {Osterfeld}},\ }\bibfield  {title} {\bibinfo {title} {{Nuclear spin and
  isospin excitations}},\ }\href {https://doi.org/10.1103/RevModPhys.64.491}
  {\bibfield  {journal} {\bibinfo  {journal} {Reviews of Modern Physics}\
  }\textbf {\bibinfo {volume} {64}},\ \bibinfo {pages} {491} (\bibinfo {year}
  {1992})}\BibitemShut {NoStop}%
\bibitem [{\citenamefont {Fujita}\ \emph {et~al.}(2011)\citenamefont {Fujita},
  \citenamefont {Rubio},\ and\ \citenamefont {Gelletly}}]{Fujita_PPNP66}%
  \BibitemOpen
  \bibfield  {author} {\bibinfo {author} {\bibfnamefont {Y.}~\bibnamefont
  {Fujita}}, \bibinfo {author} {\bibfnamefont {B.}~\bibnamefont {Rubio}},\ and\
  \bibinfo {author} {\bibfnamefont {W.}~\bibnamefont {Gelletly}},\ }\bibfield
  {title} {\bibinfo {title} {{Spin-isospin excitations probed by strong, weak
  and electro-magnetic interactions}},\ }\href
  {https://doi.org/10.1016/J.PPNP.2011.01.056} {\bibfield  {journal} {\bibinfo
  {journal} {Progress in Particle and Nuclear Physics}\ }\textbf {\bibinfo
  {volume} {66}},\ \bibinfo {pages} {549} (\bibinfo {year} {2011})}\BibitemShut
  {NoStop}%
\bibitem [{\citenamefont {Taddeucci}\ \emph {et~al.}(1987)\citenamefont
  {Taddeucci}, \citenamefont {Goulding}, \citenamefont {Carey}, \citenamefont
  {Byrd}, \citenamefont {Goodman}, \citenamefont {Gaarde}, \citenamefont
  {Larsen}, \citenamefont {Horen}, \citenamefont {Rapaport},\ and\
  \citenamefont {Sugarbaker}}]{Taddeucci_NPA69}%
  \BibitemOpen
  \bibfield  {author} {\bibinfo {author} {\bibfnamefont {T.~N.}\ \bibnamefont
  {Taddeucci}}, \bibinfo {author} {\bibfnamefont {C.~A.}\ \bibnamefont
  {Goulding}}, \bibinfo {author} {\bibfnamefont {T.~A.}\ \bibnamefont {Carey}},
  \bibinfo {author} {\bibfnamefont {R.~C.}\ \bibnamefont {Byrd}}, \bibinfo
  {author} {\bibfnamefont {C.~D.}\ \bibnamefont {Goodman}}, \bibinfo {author}
  {\bibfnamefont {C.}~\bibnamefont {Gaarde}}, \bibinfo {author} {\bibfnamefont
  {J.}~\bibnamefont {Larsen}}, \bibinfo {author} {\bibfnamefont
  {D.}~\bibnamefont {Horen}}, \bibinfo {author} {\bibfnamefont
  {J.}~\bibnamefont {Rapaport}},\ and\ \bibinfo {author} {\bibfnamefont
  {E.}~\bibnamefont {Sugarbaker}},\ }\bibfield  {title} {\bibinfo {title} {{The
  ($p,\,n$) reaction as a probe of beta decay strength}},\ }\href
  {https://doi.org/https://doi.org/10.1016/0375-9474(87)90089-3} {\bibfield
  {journal} {\bibinfo  {journal} {Nuclear Physics A}\ }\textbf {\bibinfo
  {volume} {469}},\ \bibinfo {pages} {125} (\bibinfo {year}
  {1987})}\BibitemShut {NoStop}%
\bibitem [{\citenamefont {Brady}\ \emph {et~al.}(1982)\citenamefont {Brady},
  \citenamefont {Castaneda}, \citenamefont {Needham}, \citenamefont {Ullmann},
  \citenamefont {Romero}, \citenamefont {Ford}, \citenamefont {Johnson},
  \citenamefont {King}, \citenamefont {Morris}, \citenamefont {Petrovich},\
  and\ \citenamefont {Howell}}]{Brady_PRL48}%
  \BibitemOpen
  \bibfield  {author} {\bibinfo {author} {\bibfnamefont {F.~P.}\ \bibnamefont
  {Brady}}, \bibinfo {author} {\bibfnamefont {C.~M.}\ \bibnamefont
  {Castaneda}}, \bibinfo {author} {\bibfnamefont {G.~A.}\ \bibnamefont
  {Needham}}, \bibinfo {author} {\bibfnamefont {J.~L.}\ \bibnamefont
  {Ullmann}}, \bibinfo {author} {\bibfnamefont {J.~L.}\ \bibnamefont {Romero}},
  \bibinfo {author} {\bibfnamefont {T.}~\bibnamefont {Ford}}, \bibinfo {author}
  {\bibfnamefont {M.~L.}\ \bibnamefont {Johnson}}, \bibinfo {author}
  {\bibfnamefont {N.~S.~P.}\ \bibnamefont {King}}, \bibinfo {author}
  {\bibfnamefont {C.~M.}\ \bibnamefont {Morris}}, \bibinfo {author}
  {\bibfnamefont {F.}~\bibnamefont {Petrovich}},\ and\ \bibinfo {author}
  {\bibfnamefont {R.~H.}\ \bibnamefont {Howell}},\ }\bibfield  {title}
  {\bibinfo {title} {{Isovector and Gamow-Teller strength from small-angle ($n,
  p$) reactions at 60 MeV}},\ }\href
  {https://doi.org/10.1103/PhysRevLett.48.860} {\bibfield  {journal} {\bibinfo
  {journal} {Phys. Rev. Lett.}\ }\textbf {\bibinfo {volume} {48}},\ \bibinfo
  {pages} {860} (\bibinfo {year} {1982})}\BibitemShut {NoStop}%
\bibitem [{\citenamefont {Caurier}\ \emph {et~al.}(1999)\citenamefont
  {Caurier}, \citenamefont {Langanke}, \citenamefont {Mart\'{\i}nez-Pinedo},\
  and\ \citenamefont {Nowacki}}]{Caurier_NPA653}%
  \BibitemOpen
  \bibfield  {author} {\bibinfo {author} {\bibfnamefont {E.}~\bibnamefont
  {Caurier}}, \bibinfo {author} {\bibfnamefont {K.}~\bibnamefont {Langanke}},
  \bibinfo {author} {\bibfnamefont {G.}~\bibnamefont {Mart\'{\i}nez-Pinedo}},\
  and\ \bibinfo {author} {\bibfnamefont {F.}~\bibnamefont {Nowacki}},\
  }\bibfield  {title} {\bibinfo {title} {{Shell-model calculations of stellar
  weak interaction rates. I. Gamow-Teller distributions and spectra of nuclei
  in the mass range A = 45-65}},\ }\href
  {https://doi.org/http://dx.doi.org/10.1016/S0375-9474(99)00240-7} {\bibfield
  {journal} {\bibinfo  {journal} {Nuclear Physics A}\ }\textbf {\bibinfo
  {volume} {653}},\ \bibinfo {pages} {439} (\bibinfo {year}
  {1999})}\BibitemShut {NoStop}%
\bibitem [{\citenamefont {Vetterli}\ \emph {et~al.}(1989)\citenamefont
  {Vetterli}, \citenamefont {H{\"{a}}usser}, \citenamefont {Abegg},
  \citenamefont {Alford}, \citenamefont {Celler}, \citenamefont {Frekers},
  \citenamefont {Helmer}, \citenamefont {Henderson}, \citenamefont {Hicks},
  \citenamefont {Jackson}, \citenamefont {Jeppesen}, \citenamefont {Miller},
  \citenamefont {Raywood},\ and\ \citenamefont {Yen}}]{Vetterli_PRC40}%
  \BibitemOpen
  \bibfield  {author} {\bibinfo {author} {\bibfnamefont {M.~C.}\ \bibnamefont
  {Vetterli}}, \bibinfo {author} {\bibfnamefont {O.}~\bibnamefont
  {H{\"{a}}usser}}, \bibinfo {author} {\bibfnamefont {R.}~\bibnamefont
  {Abegg}}, \bibinfo {author} {\bibfnamefont {W.~P.}\ \bibnamefont {Alford}},
  \bibinfo {author} {\bibfnamefont {A.}~\bibnamefont {Celler}}, \bibinfo
  {author} {\bibfnamefont {D.}~\bibnamefont {Frekers}}, \bibinfo {author}
  {\bibfnamefont {R.}~\bibnamefont {Helmer}}, \bibinfo {author} {\bibfnamefont
  {R.}~\bibnamefont {Henderson}}, \bibinfo {author} {\bibfnamefont {K.~H.}\
  \bibnamefont {Hicks}}, \bibinfo {author} {\bibfnamefont {K.~P.}\ \bibnamefont
  {Jackson}}, \bibinfo {author} {\bibfnamefont {R.~G.}\ \bibnamefont
  {Jeppesen}}, \bibinfo {author} {\bibfnamefont {C.~A.}\ \bibnamefont
  {Miller}}, \bibinfo {author} {\bibfnamefont {K.}~\bibnamefont {Raywood}},\
  and\ \bibinfo {author} {\bibfnamefont {S.}~\bibnamefont {Yen}},\ }\bibfield
  {title} {\bibinfo {title} {{Gamow-Teller strength deduced from charge
  exchange reactions on $^{54}$Fe at 300\,MeV}},\ }\href
  {https://doi.org/10.1103/PhysRevC.40.559} {\bibfield  {journal} {\bibinfo
  {journal} {Physical Review C}\ }\textbf {\bibinfo {volume} {40}},\ \bibinfo
  {pages} {559} (\bibinfo {year} {1989})}\BibitemShut {NoStop}%
\bibitem [{\citenamefont {Gaarde}(1983)}]{Gaarde_NPA396}%
  \BibitemOpen
  \bibfield  {author} {\bibinfo {author} {\bibfnamefont {C.}~\bibnamefont
  {Gaarde}},\ }\bibfield  {title} {\bibinfo {title} {{Gamow-Teller and M1
  resonances}},\ }\href {https://doi.org/10.1016/0375-9474(83)90014-3}
  {\bibfield  {journal} {\bibinfo  {journal} {Nuclear Physics A}\ }\textbf
  {\bibinfo {volume} {396}},\ \bibinfo {pages} {127} (\bibinfo {year}
  {1983})}\BibitemShut {NoStop}%
\bibitem [{\citenamefont {Bertsch}\ and\ \citenamefont
  {Esbensen}(1987)}]{Bertsch_RPPh50}%
  \BibitemOpen
  \bibfield  {author} {\bibinfo {author} {\bibfnamefont {G.~F.}\ \bibnamefont
  {Bertsch}}\ and\ \bibinfo {author} {\bibfnamefont {H.}~\bibnamefont
  {Esbensen}},\ }\bibfield  {title} {\bibinfo {title} {{The (p,n) reaction and
  the nucleon-nucleon force}},\ }\href
  {https://doi.org/10.1088/0034-4885/50/6/001} {\bibfield  {journal} {\bibinfo
  {journal} {Reports on Progress in Physics}\ }\textbf {\bibinfo {volume}
  {50}},\ \bibinfo {pages} {607} (\bibinfo {year} {1987})}\BibitemShut
  {NoStop}%
\bibitem [{\citenamefont {Fuller}\ \emph {et~al.}(1985)\citenamefont {Fuller},
  \citenamefont {Fowler},\ and\ \citenamefont {Newman}}]{Fuller_APJ293}%
  \BibitemOpen
  \bibfield  {author} {\bibinfo {author} {\bibfnamefont {G.}~\bibnamefont
  {Fuller}}, \bibinfo {author} {\bibfnamefont {W.}~\bibnamefont {Fowler}},\
  and\ \bibinfo {author} {\bibfnamefont {M.}~\bibnamefont {Newman}},\
  }\bibfield  {title} {\bibinfo {title} {{Stellar weak interaction rates for
  intermediate-mass nuclei. IV. Interpolation procedures for rapidly varying
  lepton capture rates using effective log$(ft)$-values}},\ }\href
  {https://doi.org/10.1086/163208} {\bibfield  {journal} {\bibinfo  {journal}
  {Astrophysical Journal}\ }\textbf {\bibinfo {volume} {293}},\ \bibinfo
  {pages} {1} (\bibinfo {year} {1985})}\BibitemShut {NoStop}%
\bibitem [{\citenamefont {Brown}\ and\ \citenamefont
  {Wildenthal}(1988)}]{Brown_ARNPS38}%
  \BibitemOpen
  \bibfield  {author} {\bibinfo {author} {\bibfnamefont {B.~A.}\ \bibnamefont
  {Brown}}\ and\ \bibinfo {author} {\bibfnamefont {B.~H.}\ \bibnamefont
  {Wildenthal}},\ }\bibfield  {title} {\bibinfo {title} {{Status of the nuclear
  shell model}},\ }\href {https://doi.org/10.1146/annurev.ns.38.120188.000333}
  {\bibfield  {journal} {\bibinfo  {journal} {Annual Review of Nuclear and
  Particle Science}\ }\textbf {\bibinfo {volume} {38}},\ \bibinfo {pages} {29}
  (\bibinfo {year} {1988})}\BibitemShut {NoStop}%
\bibitem [{\citenamefont {Oda}\ \emph {et~al.}(1994)\citenamefont {Oda},
  \citenamefont {Hino}, \citenamefont {Muto}, \citenamefont {Takahara},\ and\
  \citenamefont {Sato}}]{Oda_ADNDT56}%
  \BibitemOpen
  \bibfield  {author} {\bibinfo {author} {\bibfnamefont {T.}~\bibnamefont
  {Oda}}, \bibinfo {author} {\bibfnamefont {M.}~\bibnamefont {Hino}}, \bibinfo
  {author} {\bibfnamefont {K.}~\bibnamefont {Muto}}, \bibinfo {author}
  {\bibfnamefont {M.}~\bibnamefont {Takahara}},\ and\ \bibinfo {author}
  {\bibfnamefont {K.}~\bibnamefont {Sato}},\ }\bibfield  {title} {\bibinfo
  {title} {{Rate tables for the weak processes of $sd$-shell nuclei in stellar
  matter}},\ }\href {https://doi.org/https://doi.org/10.1006/adnd.1994.1007}
  {\bibfield  {journal} {\bibinfo  {journal} {Atomic Data and Nuclear Data
  Tables}\ }\textbf {\bibinfo {volume} {56}},\ \bibinfo {pages} {231} (\bibinfo
  {year} {1994})}\BibitemShut {NoStop}%
\bibitem [{\citenamefont {Aufderheide}\ \emph
  {et~al.}(1993{\natexlab{a}})\citenamefont {Aufderheide}, \citenamefont
  {Bloom}, \citenamefont {Resler},\ and\ \citenamefont
  {Mathews}}]{Aufderheide_PRC47}%
  \BibitemOpen
  \bibfield  {author} {\bibinfo {author} {\bibfnamefont {M.~B.}\ \bibnamefont
  {Aufderheide}}, \bibinfo {author} {\bibfnamefont {S.~D.}\ \bibnamefont
  {Bloom}}, \bibinfo {author} {\bibfnamefont {D.~A.}\ \bibnamefont {Resler}},\
  and\ \bibinfo {author} {\bibfnamefont {G.~J.}\ \bibnamefont {Mathews}},\
  }\bibfield  {title} {\bibinfo {title} {{Implications of the recent
  $^{59}\text{Co}(n,\, p)\,^{59}\text{Fe}$ experiment for stellar electron
  capture rates}},\ }\href {https://doi.org/10.1103/PhysRevC.47.2961}
  {\bibfield  {journal} {\bibinfo  {journal} {Physical Review C}\ }\textbf
  {\bibinfo {volume} {47}},\ \bibinfo {pages} {2961} (\bibinfo {year}
  {1993}{\natexlab{a}})}\BibitemShut {NoStop}%
\bibitem [{\citenamefont {Aufderheide}(1991)}]{Aufderheide_NPA526}%
  \BibitemOpen
  \bibfield  {author} {\bibinfo {author} {\bibfnamefont {M.~B.}\ \bibnamefont
  {Aufderheide}},\ }\bibfield  {title} {\bibinfo {title} {{Stellar electron
  capture rates and the $^{54}\text{Fe}(n,\,p)$ experiment}},\ }\href
  {https://doi.org/https://doi.org/10.1016/0375-9474(91)90304-O} {\bibfield
  {journal} {\bibinfo  {journal} {Nuclear Physics A}\ }\textbf {\bibinfo
  {volume} {526}},\ \bibinfo {pages} {161} (\bibinfo {year}
  {1991})}\BibitemShut {NoStop}%
\bibitem [{\citenamefont {Aufderheide}\ \emph
  {et~al.}(1993{\natexlab{b}})\citenamefont {Aufderheide}, \citenamefont
  {Bloom}, \citenamefont {Resler},\ and\ \citenamefont
  {Mathews}}]{Aufderheide_PRC48}%
  \BibitemOpen
  \bibfield  {author} {\bibinfo {author} {\bibfnamefont {M.~B.}\ \bibnamefont
  {Aufderheide}}, \bibinfo {author} {\bibfnamefont {S.~D.}\ \bibnamefont
  {Bloom}}, \bibinfo {author} {\bibfnamefont {D.~A.}\ \bibnamefont {Resler}},\
  and\ \bibinfo {author} {\bibfnamefont {G.~J.}\ \bibnamefont {Mathews}},\
  }\bibfield  {title} {\bibinfo {title} {{Shell-model calculations of
  Gamow-Teller strength in $^{51}$V, $^{54}$Fe , and $^{59}$Co}},\ }\href
  {https://doi.org/10.1103/PhysRevC.48.1677} {\bibfield  {journal} {\bibinfo
  {journal} {Physical Review C}\ }\textbf {\bibinfo {volume} {48}},\ \bibinfo
  {pages} {1677} (\bibinfo {year} {1993}{\natexlab{b}})}\BibitemShut {NoStop}%
\bibitem [{\citenamefont {Aufderheide}\ \emph {et~al.}(1996)\citenamefont
  {Aufderheide}, \citenamefont {Bloom}, \citenamefont {Mathews},\ and\
  \citenamefont {Resler}}]{Aufderheide_PRC53}%
  \BibitemOpen
  \bibfield  {author} {\bibinfo {author} {\bibfnamefont {M.~B.}\ \bibnamefont
  {Aufderheide}}, \bibinfo {author} {\bibfnamefont {S.~D.}\ \bibnamefont
  {Bloom}}, \bibinfo {author} {\bibfnamefont {G.~J.}\ \bibnamefont {Mathews}},\
  and\ \bibinfo {author} {\bibfnamefont {D.~A.}\ \bibnamefont {Resler}},\
  }\bibfield  {title} {\bibinfo {title} {{Importance of $(n ,\,p )$ reactions
  for stellar beta decay rates}},\ }\href
  {https://doi.org/10.1103/PhysRevC.53.3139} {\bibfield  {journal} {\bibinfo
  {journal} {Physical Review C}\ }\textbf {\bibinfo {volume} {53}},\ \bibinfo
  {pages} {3139} (\bibinfo {year} {1996})}\BibitemShut {NoStop}%
\bibitem [{\citenamefont {Koonin}\ \emph {et~al.}(1997)\citenamefont {Koonin},
  \citenamefont {Dean},\ and\ \citenamefont {Langanke}}]{Koonin_PhysRep278}%
  \BibitemOpen
  \bibfield  {author} {\bibinfo {author} {\bibfnamefont {S.~E.}\ \bibnamefont
  {Koonin}}, \bibinfo {author} {\bibfnamefont {D.~J.}\ \bibnamefont {Dean}},\
  and\ \bibinfo {author} {\bibfnamefont {K.}~\bibnamefont {Langanke}},\
  }\bibfield  {title} {\bibinfo {title} {{Shell model Monte Carlo methods}},\
  }\href {https://doi.org/https://doi.org/10.1016/S0370-1573(96)00017-8}
  {\bibfield  {journal} {\bibinfo  {journal} {Physics Reports}\ }\textbf
  {\bibinfo {volume} {278}},\ \bibinfo {pages} {1} (\bibinfo {year}
  {1997})}\BibitemShut {NoStop}%
\bibitem [{\citenamefont {Poves}\ and\ \citenamefont
  {Zuker}(1981)}]{Poves_PhysRep70}%
  \BibitemOpen
  \bibfield  {author} {\bibinfo {author} {\bibfnamefont {A.}~\bibnamefont
  {Poves}}\ and\ \bibinfo {author} {\bibfnamefont {A.}~\bibnamefont {Zuker}},\
  }\bibfield  {title} {\bibinfo {title} {{Theoretical spectroscopy and the fp
  shell}},\ }\href
  {https://doi.org/https://doi.org/10.1016/0370-1573(81)90153-8} {\bibfield
  {journal} {\bibinfo  {journal} {Physics Reports}\ }\textbf {\bibinfo {volume}
  {70}},\ \bibinfo {pages} {235} (\bibinfo {year} {1981})}\BibitemShut
  {NoStop}%
\bibitem [{\citenamefont {Radha}\ \emph {et~al.}(1997)\citenamefont {Radha},
  \citenamefont {Dean}, \citenamefont {Koonin}, \citenamefont {Langanke},\ and\
  \citenamefont {Vogel}}]{Radha_PRC56}%
  \BibitemOpen
  \bibfield  {author} {\bibinfo {author} {\bibfnamefont {P.~B.}\ \bibnamefont
  {Radha}}, \bibinfo {author} {\bibfnamefont {D.~J.}\ \bibnamefont {Dean}},
  \bibinfo {author} {\bibfnamefont {S.~E.}\ \bibnamefont {Koonin}}, \bibinfo
  {author} {\bibfnamefont {K.}~\bibnamefont {Langanke}},\ and\ \bibinfo
  {author} {\bibfnamefont {P.}~\bibnamefont {Vogel}},\ }\bibfield  {title}
  {\bibinfo {title} {{Gamow-Teller strength distributions in
  $\mathrm{fp}$-shell nuclei}},\ }\href
  {https://doi.org/10.1103/PhysRevC.56.3079} {\bibfield  {journal} {\bibinfo
  {journal} {Phys. Rev. C}\ }\textbf {\bibinfo {volume} {56}},\ \bibinfo
  {pages} {3079} (\bibinfo {year} {1997})}\BibitemShut {NoStop}%
\bibitem [{\citenamefont {Dean}\ \emph {et~al.}(1998)\citenamefont {Dean},
  \citenamefont {Langanke}, \citenamefont {Chatterjee}, \citenamefont {Radha},\
  and\ \citenamefont {Strayer}}]{Dean_PRC58}%
  \BibitemOpen
  \bibfield  {author} {\bibinfo {author} {\bibfnamefont {D.~J.}\ \bibnamefont
  {Dean}}, \bibinfo {author} {\bibfnamefont {K.}~\bibnamefont {Langanke}},
  \bibinfo {author} {\bibfnamefont {L.}~\bibnamefont {Chatterjee}}, \bibinfo
  {author} {\bibfnamefont {P.~B.}\ \bibnamefont {Radha}},\ and\ \bibinfo
  {author} {\bibfnamefont {M.~R.}\ \bibnamefont {Strayer}},\ }\bibfield
  {title} {\bibinfo {title} {{Electron capture on iron group nuclei}},\ }\href
  {https://doi.org/10.1103/PhysRevC.58.536} {\bibfield  {journal} {\bibinfo
  {journal} {Phys. Rev. C}\ }\textbf {\bibinfo {volume} {58}},\ \bibinfo
  {pages} {536} (\bibinfo {year} {1998})}\BibitemShut {NoStop}%
\bibitem [{\citenamefont {Caurier}\ and\ \citenamefont
  {Nowacki}(1999)}]{Caurier_AcPhPolB30}%
  \BibitemOpen
  \bibfield  {author} {\bibinfo {author} {\bibfnamefont {E.}~\bibnamefont
  {Caurier}}\ and\ \bibinfo {author} {\bibfnamefont {F.}~\bibnamefont
  {Nowacki}},\ }\bibfield  {title} {\bibinfo {title} {{Present status of shell
  model techniques}},\ }\href {https://www.actaphys.uj.edu.pl/R/30/3/705/pdf}
  {\bibfield  {journal} {\bibinfo  {journal} {Acta Physica Polonica B}\
  }\textbf {\bibinfo {volume} {30}},\ \bibinfo {pages} {705} (\bibinfo {year}
  {1999})}\BibitemShut {NoStop}%
\bibitem [{\citenamefont {Caurier}\ \emph {et~al.}(2005)\citenamefont
  {Caurier}, \citenamefont {Mart{\'{i}}nez-Pinedo}, \citenamefont {Nowacki},
  \citenamefont {Poves},\ and\ \citenamefont {Zuker}}]{Caurier_RMPh77}%
  \BibitemOpen
  \bibfield  {author} {\bibinfo {author} {\bibfnamefont {E.}~\bibnamefont
  {Caurier}}, \bibinfo {author} {\bibfnamefont {G.}~\bibnamefont
  {Mart{\'{i}}nez-Pinedo}}, \bibinfo {author} {\bibfnamefont {F.}~\bibnamefont
  {Nowacki}}, \bibinfo {author} {\bibfnamefont {A.}~\bibnamefont {Poves}},\
  and\ \bibinfo {author} {\bibfnamefont {A.~P.}\ \bibnamefont {Zuker}},\
  }\bibfield  {title} {\bibinfo {title} {{The shell model as a unified view of
  nuclear structure}},\ }\href {https://doi.org/10.1103/RevModPhys.77.427}
  {\bibfield  {journal} {\bibinfo  {journal} {Reviews of Modern Physics}\
  }\textbf {\bibinfo {volume} {77}},\ \bibinfo {pages} {427} (\bibinfo {year}
  {2005})}\BibitemShut {NoStop}%
\bibitem [{\citenamefont {Mart{\'{i}}nez-Pinedo}\ \emph
  {et~al.}(1996)\citenamefont {Mart{\'{i}}nez-Pinedo}, \citenamefont {Poves},
  \citenamefont {Caurier},\ and\ \citenamefont {Zuker}}]{MartinezPinedo_PRC53}%
  \BibitemOpen
  \bibfield  {author} {\bibinfo {author} {\bibfnamefont {G.}~\bibnamefont
  {Mart{\'{i}}nez-Pinedo}}, \bibinfo {author} {\bibfnamefont {A.}~\bibnamefont
  {Poves}}, \bibinfo {author} {\bibfnamefont {E.}~\bibnamefont {Caurier}},\
  and\ \bibinfo {author} {\bibfnamefont {A.~P.}\ \bibnamefont {Zuker}},\
  }\bibfield  {title} {\bibinfo {title} {{Effective $g_ A $ in the $pf$
  shell}},\ }\href {https://doi.org/10.1103/PhysRevC.53.R2602} {\bibfield
  {journal} {\bibinfo  {journal} {Physical Review C}\ }\textbf {\bibinfo
  {volume} {53}},\ \bibinfo {pages} {R2602} (\bibinfo {year}
  {1996})}\BibitemShut {NoStop}%
\bibitem [{\citenamefont {{Y. Fujita}}\ \emph {et~al.}(2002)\citenamefont {{Y.
  Fujita}}, \citenamefont {{H. Fujita}}, \citenamefont {{T. Adachi}},
  \citenamefont {{G.P.A. Berg}}, \citenamefont {{E. Caurier}}, \citenamefont
  {{H. Fujimura}}, \citenamefont {{K. Hara}}, \citenamefont {{K. Hatanaka}},
  \citenamefont {{Z. Janas}}, \citenamefont {{J. Kamiya}}, \citenamefont {{T.
  Kawabata}}, \citenamefont {{K. Langanke}}, \citenamefont {{G.
  Mart\'{\i}nez-Pinedo}}, \citenamefont {{T. Noro}}, \citenamefont {{E.
  Roeckl}}, \citenamefont {{Y. Shimbara}}, \citenamefont {{T. Shinada}},
  \citenamefont {{S.Y. van der Werf}}, \citenamefont {{M. Yoshifuku}},
  \citenamefont {{M. Yosoi}},\ and\ \citenamefont {{R.G.T.
  Zegers}}}]{Fujita_EPJA13}%
  \BibitemOpen
  \bibfield  {author} {\bibinfo {author} {\bibnamefont {{Y. Fujita}}}, \bibinfo
  {author} {\bibnamefont {{H. Fujita}}}, \bibinfo {author} {\bibnamefont {{T.
  Adachi}}}, \bibinfo {author} {\bibnamefont {{G.P.A. Berg}}}, \bibinfo
  {author} {\bibnamefont {{E. Caurier}}}, \bibinfo {author} {\bibnamefont {{H.
  Fujimura}}}, \bibinfo {author} {\bibnamefont {{K. Hara}}}, \bibinfo {author}
  {\bibnamefont {{K. Hatanaka}}}, \bibinfo {author} {\bibnamefont {{Z.
  Janas}}}, \bibinfo {author} {\bibnamefont {{J. Kamiya}}}, \bibinfo {author}
  {\bibnamefont {{T. Kawabata}}}, \bibinfo {author} {\bibnamefont {{K.
  Langanke}}}, \bibinfo {author} {\bibnamefont {{G. Mart\'{\i}nez-Pinedo}}},
  \bibinfo {author} {\bibnamefont {{T. Noro}}}, \bibinfo {author} {\bibnamefont
  {{E. Roeckl}}}, \bibinfo {author} {\bibnamefont {{Y. Shimbara}}}, \bibinfo
  {author} {\bibnamefont {{T. Shinada}}}, \bibinfo {author} {\bibnamefont
  {{S.Y. van der Werf}}}, \bibinfo {author} {\bibnamefont {{M. Yoshifuku}}},
  \bibinfo {author} {\bibnamefont {{M. Yosoi}}},\ and\ \bibinfo {author}
  {\bibnamefont {{R.G.T. Zegers}}},\ }\bibfield  {title} {\bibinfo {title}
  {{Gamow-Teller transitions from $^{58}$Ni to discrete states of $^{58}$Cu.
  The study of isospin symmetry in atomic nuclei}},\ }\href
  {https://doi.org/10.1140/epja/iepja1344} {\bibfield  {journal} {\bibinfo
  {journal} {Eur. Phys. J. A}\ }\textbf {\bibinfo {volume} {13}},\ \bibinfo
  {pages} {411} (\bibinfo {year} {2002})}\BibitemShut {NoStop}%
\bibitem [{\citenamefont {Frekers}(2006)}]{Frekers_PPNP57}%
  \BibitemOpen
  \bibfield  {author} {\bibinfo {author} {\bibfnamefont {D.}~\bibnamefont
  {Frekers}},\ }\bibfield  {title} {\bibinfo {title} {{Facets of
  charge-exchange reactions -- from astrophysics to double beta decay}},\
  }\href {https://doi.org/https://doi.org/10.1016/j.ppnp.2005.11.019}
  {\bibfield  {journal} {\bibinfo  {journal} {Progress in Particle and Nuclear
  Physics}\ }\textbf {\bibinfo {volume} {57}},\ \bibinfo {pages} {217}
  (\bibinfo {year} {2006})}\BibitemShut {NoStop}%
\bibitem [{\citenamefont {B{\"{a}}umer}\ \emph {et~al.}(2003)\citenamefont
  {B{\"{a}}umer}, \citenamefont {van~den Berg}, \citenamefont {Davids},
  \citenamefont {Frekers}, \citenamefont {{De Frenne}}, \citenamefont {Grewe},
  \citenamefont {Haefner}, \citenamefont {Harakeh}, \citenamefont {Hofmann},
  \citenamefont {Hunyadi}, \citenamefont {Jacobs}, \citenamefont {Junk},
  \citenamefont {Korff}, \citenamefont {Langanke}, \citenamefont
  {Mart\'{\i}nez-Pinedo}, \citenamefont {Negret}, \citenamefont {von
  Neumann-Cosel}, \citenamefont {Popescu}, \citenamefont {Rakers},
  \citenamefont {Richter},\ and\ \citenamefont {W{\"{o}}rtche}}]{Baumer_PRC68}%
  \BibitemOpen
  \bibfield  {author} {\bibinfo {author} {\bibfnamefont {C.}~\bibnamefont
  {B{\"{a}}umer}}, \bibinfo {author} {\bibfnamefont {A.~M.}\ \bibnamefont
  {van~den Berg}}, \bibinfo {author} {\bibfnamefont {B.}~\bibnamefont
  {Davids}}, \bibinfo {author} {\bibfnamefont {D.}~\bibnamefont {Frekers}},
  \bibinfo {author} {\bibfnamefont {D.}~\bibnamefont {{De Frenne}}}, \bibinfo
  {author} {\bibfnamefont {E.-W.}\ \bibnamefont {Grewe}}, \bibinfo {author}
  {\bibfnamefont {P.}~\bibnamefont {Haefner}}, \bibinfo {author} {\bibfnamefont
  {M.~N.}\ \bibnamefont {Harakeh}}, \bibinfo {author} {\bibfnamefont
  {F.}~\bibnamefont {Hofmann}}, \bibinfo {author} {\bibfnamefont
  {M.}~\bibnamefont {Hunyadi}}, \bibinfo {author} {\bibfnamefont
  {E.}~\bibnamefont {Jacobs}}, \bibinfo {author} {\bibfnamefont {B.~C.}\
  \bibnamefont {Junk}}, \bibinfo {author} {\bibfnamefont {A.}~\bibnamefont
  {Korff}}, \bibinfo {author} {\bibfnamefont {K.}~\bibnamefont {Langanke}},
  \bibinfo {author} {\bibfnamefont {G.}~\bibnamefont {Mart\'{\i}nez-Pinedo}},
  \bibinfo {author} {\bibfnamefont {A.}~\bibnamefont {Negret}}, \bibinfo
  {author} {\bibfnamefont {P.}~\bibnamefont {von Neumann-Cosel}}, \bibinfo
  {author} {\bibfnamefont {L.}~\bibnamefont {Popescu}}, \bibinfo {author}
  {\bibfnamefont {S.}~\bibnamefont {Rakers}}, \bibinfo {author} {\bibfnamefont
  {A.}~\bibnamefont {Richter}},\ and\ \bibinfo {author} {\bibfnamefont {H.~J.}\
  \bibnamefont {W{\"{o}}rtche}},\ }\bibfield  {title} {\bibinfo {title}
  {{High-resolution study of the Gamow-Teller strength distribution in
  ${}^{51}\mathrm{Ti}$ measured through
  ${}^{51}\mathrm{V}{(d,}^{2}\mathrm{He}{)}^{51}\mathrm{Ti}$}},\ }\href
  {https://doi.org/10.1103/PhysRevC.68.031303} {\bibfield  {journal} {\bibinfo
  {journal} {Phys. Rev. C}\ }\textbf {\bibinfo {volume} {68}},\ \bibinfo
  {pages} {31303} (\bibinfo {year} {2003})}\BibitemShut {NoStop}%
\bibitem [{\citenamefont {Langanke}\ and\ \citenamefont
  {Mart\'{\i}nez-Pinedo}(1999)}]{Langanke_PLB453}%
  \BibitemOpen
  \bibfield  {author} {\bibinfo {author} {\bibfnamefont {K.}~\bibnamefont
  {Langanke}}\ and\ \bibinfo {author} {\bibfnamefont {G.}~\bibnamefont
  {Mart\'{\i}nez-Pinedo}},\ }\bibfield  {title} {\bibinfo {title} {{Supernova
  electron capture rates on odd-odd nuclei}},\ }\href
  {https://doi.org/http://dx.doi.org/10.1016/S0370-2693(99)00363-9} {\bibfield
  {journal} {\bibinfo  {journal} {Physics Letters B}\ }\textbf {\bibinfo
  {volume} {453}},\ \bibinfo {pages} {187} (\bibinfo {year}
  {1999})}\BibitemShut {NoStop}%
\bibitem [{\citenamefont {Langanke}\ and\ \citenamefont
  {Mart\'{\i}nez-Pinedo}(1998)}]{Langanke_PLB436}%
  \BibitemOpen
  \bibfield  {author} {\bibinfo {author} {\bibfnamefont {K.}~\bibnamefont
  {Langanke}}\ and\ \bibinfo {author} {\bibfnamefont {G.}~\bibnamefont
  {Mart\'{\i}nez-Pinedo}},\ }\bibfield  {title} {\bibinfo {title} {{Supernova
  electron capture rates for $^{55}$Co and $^{56}$Ni}},\ }\href@noop {}
  {\bibfield  {journal} {\bibinfo  {journal} {Physics Letters B}\ }\textbf
  {\bibinfo {volume} {436}},\ \bibinfo {pages} {19} (\bibinfo {year}
  {1998})}\BibitemShut {NoStop}%
\bibitem [{\citenamefont {Langanke}\ and\ \citenamefont
  {Mart{\'{i}}nez-Pinedo}(2001)}]{Langanke_ADNDT79}%
  \BibitemOpen
  \bibfield  {author} {\bibinfo {author} {\bibfnamefont {K.}~\bibnamefont
  {Langanke}}\ and\ \bibinfo {author} {\bibfnamefont {G.}~\bibnamefont
  {Mart{\'{i}}nez-Pinedo}},\ }\bibfield  {title} {\bibinfo {title} {{Rate
  tables for the weak processes of $pf$-shell nuclei in stellar
  environments}},\ }\href {https://doi.org/10.1006/ADND.2001.0865} {\bibfield
  {journal} {\bibinfo  {journal} {Atomic Data and Nuclear Data Tables}\
  }\textbf {\bibinfo {volume} {79}},\ \bibinfo {pages} {1} (\bibinfo {year}
  {2001})}\BibitemShut {NoStop}%
\bibitem [{\citenamefont {Heger}\ \emph
  {et~al.}(2001{\natexlab{b}})\citenamefont {Heger}, \citenamefont {Langanke},
  \citenamefont {Mart{\'{i}}nez-Pinedo},\ and\ \citenamefont
  {Woosley}}]{Heger_PRL86}%
  \BibitemOpen
  \bibfield  {author} {\bibinfo {author} {\bibfnamefont {A.}~\bibnamefont
  {Heger}}, \bibinfo {author} {\bibfnamefont {K.}~\bibnamefont {Langanke}},
  \bibinfo {author} {\bibfnamefont {G.}~\bibnamefont {Mart{\'{i}}nez-Pinedo}},\
  and\ \bibinfo {author} {\bibfnamefont {S.~E.}\ \bibnamefont {Woosley}},\
  }\bibfield  {title} {\bibinfo {title} {{Presupernova collapse models with
  improved weak-interaction rates}},\ }\href
  {https://doi.org/10.1103/PhysRevLett.86.1678} {\bibfield  {journal} {\bibinfo
   {journal} {Physical Review Letters}\ }\textbf {\bibinfo {volume} {86}},\
  \bibinfo {pages} {1678} (\bibinfo {year} {2001}{\natexlab{b}})}\BibitemShut
  {NoStop}%
\bibitem [{\citenamefont {Santonocito}\ and\ \citenamefont
  {Blumenfeld}(2006)}]{Santonocito_EPJA30}%
  \BibitemOpen
  \bibfield  {author} {\bibinfo {author} {\bibfnamefont {D.}~\bibnamefont
  {Santonocito}}\ and\ \bibinfo {author} {\bibfnamefont {Y.}~\bibnamefont
  {Blumenfeld}},\ }\bibfield  {title} {\bibinfo {title} {{Evolution of the
  giant dipole resonance properties with excitation energy}},\ }\href
  {https://doi.org/10.1140/epja/i2006-10116-7} {\bibfield  {journal} {\bibinfo
  {journal} {The European Physical Journal A}\ }\textbf {\bibinfo {volume}
  {30}},\ \bibinfo {pages} {183} (\bibinfo {year} {2006})}\BibitemShut
  {NoStop}%
\bibitem [{\citenamefont {Angell}\ \emph {et~al.}(2012)\citenamefont {Angell},
  \citenamefont {Hammond}, \citenamefont {Karwowski}, \citenamefont {Kelley},
  \citenamefont {Krti\v{c}fika}, \citenamefont {Kwan}, \citenamefont
  {Makinaga},\ and\ \citenamefont {Rusev}}]{Angell_PRC86}%
  \BibitemOpen
  \bibfield  {author} {\bibinfo {author} {\bibfnamefont {C.~T.}\ \bibnamefont
  {Angell}}, \bibinfo {author} {\bibfnamefont {S.~L.}\ \bibnamefont {Hammond}},
  \bibinfo {author} {\bibfnamefont {H.~J.}\ \bibnamefont {Karwowski}}, \bibinfo
  {author} {\bibfnamefont {J.~H.}\ \bibnamefont {Kelley}}, \bibinfo {author}
  {\bibfnamefont {M.}~\bibnamefont {Krti\v{c}fika}}, \bibinfo {author}
  {\bibfnamefont {E.}~\bibnamefont {Kwan}}, \bibinfo {author} {\bibfnamefont
  {A.}~\bibnamefont {Makinaga}},\ and\ \bibinfo {author} {\bibfnamefont
  {G.}~\bibnamefont {Rusev}},\ }\bibfield  {title} {\bibinfo {title} {{Evidence
  for radiative coupling of the pygmy dipole resonance to excited states}},\
  }\href {https://doi.org/10.1103/PhysRevC.86.051302} {\bibfield  {journal}
  {\bibinfo  {journal} {Phys. Rev. C}\ }\textbf {\bibinfo {volume} {86}},\
  \bibinfo {pages} {51302} (\bibinfo {year} {2012})}\BibitemShut {NoStop}%
\bibitem [{\citenamefont {Misch}\ \emph {et~al.}(2014)\citenamefont {Misch},
  \citenamefont {Fuller},\ and\ \citenamefont {Brown}}]{Misch_PRC90}%
  \BibitemOpen
  \bibfield  {author} {\bibinfo {author} {\bibfnamefont {G.~W.}\ \bibnamefont
  {Misch}}, \bibinfo {author} {\bibfnamefont {G.~M.}\ \bibnamefont {Fuller}},\
  and\ \bibinfo {author} {\bibfnamefont {B.~A.}\ \bibnamefont {Brown}},\
  }\bibfield  {title} {\bibinfo {title} {{Modification of the Brink-Axel
  hypothesis for high-temperature nuclear weak interactions}},\ }\href
  {https://doi.org/10.1103/PhysRevC.90.065808} {\bibfield  {journal} {\bibinfo
  {journal} {Phys. Rev. C}\ }\textbf {\bibinfo {volume} {90}},\ \bibinfo
  {pages} {65808} (\bibinfo {year} {2014})}\BibitemShut {NoStop}%
\bibitem [{\citenamefont {Paar}\ \emph {et~al.}(2009)\citenamefont {Paar},
  \citenamefont {Col{\`{o}}}, \citenamefont {Khan},\ and\ \citenamefont
  {Vretenar}}]{Paar_PRC80}%
  \BibitemOpen
  \bibfield  {author} {\bibinfo {author} {\bibfnamefont {N.}~\bibnamefont
  {Paar}}, \bibinfo {author} {\bibfnamefont {G.}~\bibnamefont {Col{\`{o}}}},
  \bibinfo {author} {\bibfnamefont {E.}~\bibnamefont {Khan}},\ and\ \bibinfo
  {author} {\bibfnamefont {D.}~\bibnamefont {Vretenar}},\ }\bibfield  {title}
  {\bibinfo {title} {{Calculation of stellar electron-capture cross sections on
  nuclei based on microscopic Skyrme functionals}},\ }\href
  {https://doi.org/10.1103/PhysRevC.80.055801} {\bibfield  {journal} {\bibinfo
  {journal} {Physical Review C}\ }\textbf {\bibinfo {volume} {80}},\ \bibinfo
  {pages} {055801} (\bibinfo {year} {2009})}\BibitemShut {NoStop}%
\bibitem [{\citenamefont {Fantina}\ \emph {et~al.}(2012)\citenamefont
  {Fantina}, \citenamefont {Khan}, \citenamefont {Col{\`{o}}}, \citenamefont
  {Paar},\ and\ \citenamefont {Vretenar}}]{Fantina_PRC86}%
  \BibitemOpen
  \bibfield  {author} {\bibinfo {author} {\bibfnamefont {A.~F.}\ \bibnamefont
  {Fantina}}, \bibinfo {author} {\bibfnamefont {E.}~\bibnamefont {Khan}},
  \bibinfo {author} {\bibfnamefont {G.}~\bibnamefont {Col{\`{o}}}}, \bibinfo
  {author} {\bibfnamefont {N.}~\bibnamefont {Paar}},\ and\ \bibinfo {author}
  {\bibfnamefont {D.}~\bibnamefont {Vretenar}},\ }\bibfield  {title} {\bibinfo
  {title} {{Stellar electron-capture rates on nuclei based on a microscopic
  Skyrme functional}},\ }\href {https://doi.org/10.1103/PhysRevC.86.035805}
  {\bibfield  {journal} {\bibinfo  {journal} {Physical Review C}\ }\textbf
  {\bibinfo {volume} {86}},\ \bibinfo {pages} {035805} (\bibinfo {year}
  {2012})}\BibitemShut {NoStop}%
\bibitem [{\citenamefont {Niu}\ \emph {et~al.}(2011)\citenamefont {Niu},
  \citenamefont {Paar}, \citenamefont {Vretenar},\ and\ \citenamefont
  {Meng}}]{Niu_PRC83}%
  \BibitemOpen
  \bibfield  {author} {\bibinfo {author} {\bibfnamefont {Y.~F.}\ \bibnamefont
  {Niu}}, \bibinfo {author} {\bibfnamefont {N.}~\bibnamefont {Paar}}, \bibinfo
  {author} {\bibfnamefont {D.}~\bibnamefont {Vretenar}},\ and\ \bibinfo
  {author} {\bibfnamefont {J.}~\bibnamefont {Meng}},\ }\bibfield  {title}
  {\bibinfo {title} {{Stellar electron-capture rates calculated with the
  finite-temperature relativistic random-phase approximation}},\ }\href
  {https://doi.org/10.1103/PhysRevC.83.045807} {\bibfield  {journal} {\bibinfo
  {journal} {Phys. Rev. C}\ }\textbf {\bibinfo {volume} {83}},\ \bibinfo
  {pages} {45807} (\bibinfo {year} {2011})}\BibitemShut {NoStop}%
\bibitem [{\citenamefont {Balasi}\ \emph {et~al.}(2015)\citenamefont {Balasi},
  \citenamefont {Langanke},\ and\ \citenamefont
  {Mart\'{\i}nez-Pinedo}}]{Balasi_PPNP85}%
  \BibitemOpen
  \bibfield  {author} {\bibinfo {author} {\bibfnamefont {K.~G.}\ \bibnamefont
  {Balasi}}, \bibinfo {author} {\bibfnamefont {K.}~\bibnamefont {Langanke}},\
  and\ \bibinfo {author} {\bibfnamefont {G.}~\bibnamefont
  {Mart\'{\i}nez-Pinedo}},\ }\bibfield  {title} {\bibinfo {title}
  {{Neutrino-nucleus reactions and their role for supernova dynamics and
  nucleosynthesis}},\ }\href
  {https://doi.org/http://dx.doi.org/10.1016/j.ppnp.2015.08.001} {\bibfield
  {journal} {\bibinfo  {journal} {Progress in Particle and Nuclear Physics}\
  }\textbf {\bibinfo {volume} {85}},\ \bibinfo {pages} {33} (\bibinfo {year}
  {2015})}\BibitemShut {NoStop}%
\bibitem [{\citenamefont {Soloviev}(1992)}]{Soloviev1989_ru}%
  \BibitemOpen
  \bibfield  {author} {\bibinfo {author} {\bibfnamefont {V.~G.}\ \bibnamefont
  {Soloviev}},\ }\href@noop {} {\emph {\bibinfo {title} {Theory of atomic
  nuclei: quasiparticles and phonons}}}\ (\bibinfo  {publisher} {Institute of
  Physics Publishing},\ \bibinfo {address} {Bristol and Philadelphia},\
  \bibinfo {year} {1992})\BibitemShut {NoStop}%
\bibitem [{\citenamefont {Voronov}\ and\ \citenamefont
  {Soloviev}(1983)}]{Voronov_PEPAN14}%
  \BibitemOpen
  \bibfield  {author} {\bibinfo {author} {\bibfnamefont {V.~V.}\ \bibnamefont
  {Voronov}}\ and\ \bibinfo {author} {\bibfnamefont {V.~G.}\ \bibnamefont
  {Soloviev}},\ }\bibfield  {title} {\bibinfo {title} {Quasiparticle-phonon
  nuclear model. iv. fragmentation of one- and two-quasiparticle states in
  spherical nuclei},\ }\href
  {https://www1.jinr.ru/Archive/Pepan/1983-v14/v-14-6/pdf_obzory/v14p6_3.pdf}
  {\bibfield  {journal} {\bibinfo  {journal} {Fiz. Elem. Chastits At. Yadra}\
  }\textbf {\bibinfo {volume} {14}},\ \bibinfo {pages} {1380} (\bibinfo {year}
  {1983})},\ \bibinfo {note} {[in Russian].}\BibitemShut {Stop}%
\bibitem [{\citenamefont {Vdovin}\ \emph {et~al.}(1985)\citenamefont {Vdovin},
  \citenamefont {Voronov}, \citenamefont {Soloviev},\ and\ \citenamefont {{Ch.
  Stoyanov}}}]{Vdovin_PEPAN16}%
  \BibitemOpen
  \bibfield  {author} {\bibinfo {author} {\bibfnamefont {A.~I.}\ \bibnamefont
  {Vdovin}}, \bibinfo {author} {\bibfnamefont {V.~V.}\ \bibnamefont {Voronov}},
  \bibinfo {author} {\bibfnamefont {V.~G.}\ \bibnamefont {Soloviev}},\ and\
  \bibinfo {author} {\bibnamefont {{Ch. Stoyanov}}},\ }\bibfield  {title}
  {\bibinfo {title} {Quasiparticle-phonon nuclear model. {V. Odd} spherical
  nuclei},\ }\href
  {https://www1.jinr.ru/Archive/Pepan/1985-v16/v-16-2/pdf_obzory/v16p2_1.pdf}
  {\bibfield  {journal} {\bibinfo  {journal} {Fiz. Elem. Chastits At. Yadra}\
  }\textbf {\bibinfo {volume} {16}},\ \bibinfo {pages} {245} (\bibinfo {year}
  {1985})},\ \bibinfo {note} {[in Russian].}\BibitemShut {Stop}%
\bibitem [{\citenamefont {Vdovin}\ and\ \citenamefont
  {Soloviev}(1983)}]{Vdovin_PEPAN14}%
  \BibitemOpen
  \bibfield  {author} {\bibinfo {author} {\bibfnamefont {A.~I.}\ \bibnamefont
  {Vdovin}}\ and\ \bibinfo {author} {\bibfnamefont {V.~G.}\ \bibnamefont
  {Soloviev}},\ }\bibfield  {title} {\bibinfo {title} {Quasiparticle-phonon
  nuclear model. iii. one-phonon states in spherical nuclei},\ }\href
  {https://www1.jinr.ru/Archive/Pepan/1983-v14/v-14-2/pdf_obzory/v14p2_1.pdf}
  {\bibfield  {journal} {\bibinfo  {journal} {Fiz. Elem. Chastits At. Yadra}\
  }\textbf {\bibinfo {volume} {14}},\ \bibinfo {pages} {237} (\bibinfo {year}
  {1983})},\ \bibinfo {note} {[in Russian].}\BibitemShut {Stop}%
\bibitem [{\citenamefont {Kuzmin}\ and\ \citenamefont
  {Soloviev}(1982)}]{Kuzmin_YAF35_ru}%
  \BibitemOpen
  \bibfield  {author} {\bibinfo {author} {\bibfnamefont {V.~A.}\ \bibnamefont
  {Kuzmin}}\ and\ \bibinfo {author} {\bibfnamefont {V.~G.}\ \bibnamefont
  {Soloviev}},\ }\bibfield  {title} {\bibinfo {title} {Description of ${T}_>$
  giant resonances in spherical nuclei},\ }\href
  {https://www.osti.gov/biblio/6863237} {\bibfield  {journal} {\bibinfo
  {journal} {Sov. J. Nucl. Phys.}\ }\textbf {\bibinfo {volume} {35}},\ \bibinfo
  {pages} {620} (\bibinfo {year} {1982})}\BibitemShut {NoStop}%
\bibitem [{\citenamefont {Kuzmin}(1995)}]{Kuzmin_YAF58_ru}%
  \BibitemOpen
  \bibfield  {author} {\bibinfo {author} {\bibfnamefont {V.~A.}\ \bibnamefont
  {Kuzmin}},\ }\bibfield  {title} {\bibinfo {title} {High-lying {Gamow-Teller}
  states in spherical nuclei},\ }\href {https://www.osti.gov/biblio/146032}
  {\bibfield  {journal} {\bibinfo  {journal} {Sov. J. Nucl. Phys.}\ }\textbf
  {\bibinfo {volume} {58}},\ \bibinfo {pages} {418} (\bibinfo {year}
  {1995})}\BibitemShut {NoStop}%
\bibitem [{\citenamefont {Chepurnov}(1967)}]{Chepurnov_YadPhys6}%
  \BibitemOpen
  \bibfield  {author} {\bibinfo {author} {\bibfnamefont {V.~A.}\ \bibnamefont
  {Chepurnov}},\ }\bibfield  {title} {\bibinfo {title} {Average field of
  neutron and proton shells with ${N}>126$ and ${Z}>82$},\ }\href
  {https://www.osti.gov/biblio/4559877} {\bibfield  {journal} {\bibinfo
  {journal} {Yad. Fiz.}\ }\textbf {\bibinfo {volume} {6}},\ \bibinfo {pages}
  {955} (\bibinfo {year} {1967})},\ \bibinfo {note} {[in Russian].}\BibitemShut
  {Stop}%
\bibitem [{\citenamefont {Pomorski}\ \emph {et~al.}(1997)\citenamefont
  {Pomorski}, \citenamefont {Ring}, \citenamefont {Lalazissis}, \citenamefont
  {Baran}, \citenamefont {{\L}ojewski}, \citenamefont {Nerlo-Pomorska},\ and\
  \citenamefont {Warda}}]{Pomorski_NPA624}%
  \BibitemOpen
  \bibfield  {author} {\bibinfo {author} {\bibfnamefont {K.}~\bibnamefont
  {Pomorski}}, \bibinfo {author} {\bibfnamefont {P.}~\bibnamefont {Ring}},
  \bibinfo {author} {\bibfnamefont {G.}~\bibnamefont {Lalazissis}}, \bibinfo
  {author} {\bibfnamefont {A.}~\bibnamefont {Baran}}, \bibinfo {author}
  {\bibfnamefont {Z.}~\bibnamefont {{\L}ojewski}}, \bibinfo {author}
  {\bibfnamefont {B.}~\bibnamefont {Nerlo-Pomorska}},\ and\ \bibinfo {author}
  {\bibfnamefont {M.}~\bibnamefont {Warda}},\ }\bibfield  {title} {\bibinfo
  {title} {{Ground state properties of the $\beta$ stable nuclei in various
  mean field theories}},\ }\href
  {https://doi.org/10.1016/S0375-9474(97)81512-6} {\bibfield  {journal}
  {\bibinfo  {journal} {Nuclear Physics A}\ }\textbf {\bibinfo {volume}
  {624}},\ \bibinfo {pages} {349} (\bibinfo {year} {1997})}\BibitemShut
  {NoStop}%
\bibitem [{\citenamefont {Audi}\ \emph {et~al.}(2003)\citenamefont {Audi},
  \citenamefont {Wapstra},\ and\ \citenamefont {Thibault}}]{Audi_NPA729}%
  \BibitemOpen
  \bibfield  {author} {\bibinfo {author} {\bibfnamefont {G.}~\bibnamefont
  {Audi}}, \bibinfo {author} {\bibfnamefont {A.}~\bibnamefont {Wapstra}},\ and\
  \bibinfo {author} {\bibfnamefont {C.}~\bibnamefont {Thibault}},\ }\bibfield
  {title} {\bibinfo {title} {{The Ame2003 atomic mass evaluation: (II). Tables,
  graphs and references}},\ }\href
  {https://doi.org/10.1016/J.NUCLPHYSA.2003.11.003} {\bibfield  {journal}
  {\bibinfo  {journal} {Nuclear Physics A}\ }\textbf {\bibinfo {volume}
  {729}},\ \bibinfo {pages} {337} (\bibinfo {year} {2003})}\BibitemShut
  {NoStop}%
\bibitem [{\citenamefont {{M. Kh. Gizatkulov}}\ \emph
  {et~al.}(1976)\citenamefont {{M. Kh. Gizatkulov}}, \citenamefont {Puzynin},\
  and\ \citenamefont {Yamaleev}}]{Gizzatkulov_1976}%
  \BibitemOpen
  \bibfield  {author} {\bibinfo {author} {\bibnamefont {{M. Kh. Gizatkulov}}},
  \bibinfo {author} {\bibfnamefont {I.~V.}\ \bibnamefont {Puzynin}},\ and\
  \bibinfo {author} {\bibfnamefont {R.~M.}\ \bibnamefont {Yamaleev}},\
  }\bibfield  {title} {\bibinfo {title} {Program and method of solution of the
  radial schr\"{o}dinger equation with a spherically symmetric potential},\
  }\href {http://inis.jinr.ru/sl/NTBLIB/JINR-P11-10029.pdf} {\bibfield
  {journal} {\bibinfo  {journal} {JINR preprinr P11-10029}\ } (\bibinfo {year}
  {1976})},\ \bibinfo {note} {[in Russian]}\BibitemShut {NoStop}%
\bibitem [{\citenamefont {Bespalova}\ \emph
  {et~al.}(2005{\natexlab{a}})\citenamefont {Bespalova}, \citenamefont
  {Boboshin}, \citenamefont {Varlamov}, \citenamefont {Izotova}, \citenamefont
  {Ishkhanov}, \citenamefont {Romanovsky},\ and\ \citenamefont
  {Spasskaya}}]{Bespalova_IZV69_1}%
  \BibitemOpen
  \bibfield  {author} {\bibinfo {author} {\bibfnamefont {O.~V.}\ \bibnamefont
  {Bespalova}}, \bibinfo {author} {\bibfnamefont {I.~N.}\ \bibnamefont
  {Boboshin}}, \bibinfo {author} {\bibfnamefont {V.~V.}\ \bibnamefont
  {Varlamov}}, \bibinfo {author} {\bibfnamefont {A.}~\bibnamefont {Izotova}},
  \bibinfo {author} {\bibfnamefont {B.~S.}\ \bibnamefont {Ishkhanov}}, \bibinfo
  {author} {\bibfnamefont {E.~A.}\ \bibnamefont {Romanovsky}},\ and\ \bibinfo
  {author} {\bibfnamefont {T.~I.}\ \bibnamefont {Spasskaya}},\ }\bibfield
  {title} {\bibinfo {title} {Neutron subshells of even-even {Fe} nuclei},\
  }\href
  {https://www.researchgate.net/publication/286393516_Neutron_subshells_of_even-even_Fe_nuclei}
  {\bibfield  {journal} {\bibinfo  {journal} {Bull. Russ. Acad. Sci.: Phys.}\
  }\textbf {\bibinfo {volume} {69}},\ \bibinfo {pages} {137} (\bibinfo {year}
  {2005}{\natexlab{a}})}\BibitemShut {NoStop}%
\bibitem [{\citenamefont {Bespalova}\ \emph
  {et~al.}(2005{\natexlab{b}})\citenamefont {Bespalova}, \citenamefont
  {Boboshin}, \citenamefont {Varlamov}, \citenamefont {Izotova}, \citenamefont
  {Ishkhanov}, \citenamefont {Romanovsky}, \citenamefont {Spasskaya},\ and\
  \citenamefont {Timokhina}}]{Bespalova_IZV69_5}%
  \BibitemOpen
  \bibfield  {author} {\bibinfo {author} {\bibfnamefont {O.~V.}\ \bibnamefont
  {Bespalova}}, \bibinfo {author} {\bibfnamefont {I.~N.}\ \bibnamefont
  {Boboshin}}, \bibinfo {author} {\bibfnamefont {V.~V.}\ \bibnamefont
  {Varlamov}}, \bibinfo {author} {\bibfnamefont {A.}~\bibnamefont {Izotova}},
  \bibinfo {author} {\bibfnamefont {B.~S.}\ \bibnamefont {Ishkhanov}}, \bibinfo
  {author} {\bibfnamefont {E.~A.}\ \bibnamefont {Romanovsky}}, \bibinfo
  {author} {\bibfnamefont {T.~I.}\ \bibnamefont {Spasskaya}},\ and\ \bibinfo
  {author} {\bibfnamefont {T.~P.}\ \bibnamefont {Timokhina}},\ }\bibfield
  {title} {\bibinfo {title} {Proton subshells of even-even iron isotopes},\
  }\href
  {https://www.researchgate.net/publication/287635667_Proton_subshells_of_even-even_iron_isotopes}
  {\bibfield  {journal} {\bibinfo  {journal} {Bull. Russ. Acad. Sci.: Phys.}\
  }\textbf {\bibinfo {volume} {69}},\ \bibinfo {pages} {763} (\bibinfo {year}
  {2005}{\natexlab{b}})}\BibitemShut {NoStop}%
\bibitem [{\citenamefont {Castel}\ and\ \citenamefont
  {Hamamoto}(1976)}]{Castel_PLB65}%
  \BibitemOpen
  \bibfield  {author} {\bibinfo {author} {\bibfnamefont {B.}~\bibnamefont
  {Castel}}\ and\ \bibinfo {author} {\bibfnamefont {I.}~\bibnamefont
  {Hamamoto}},\ }\bibfield  {title} {\bibinfo {title} {{Giant spin resonances
  and effective M$\lambda$ $g$-factors}},\ }\href
  {https://doi.org/http://dx.doi.org/10.1016/0370-2693(76)90526-8} {\bibfield
  {journal} {\bibinfo  {journal} {Physics Letters B}\ }\textbf {\bibinfo
  {volume} {65}},\ \bibinfo {pages} {27} (\bibinfo {year} {1976})}\BibitemShut
  {NoStop}%
\bibitem [{\citenamefont {Bes}\ \emph {et~al.}(1975)\citenamefont {Bes},
  \citenamefont {Broglia},\ and\ \citenamefont {Nilsson}}]{Bes_PhRep16}%
  \BibitemOpen
  \bibfield  {author} {\bibinfo {author} {\bibfnamefont {D.~R.}\ \bibnamefont
  {Bes}}, \bibinfo {author} {\bibfnamefont {R.~A.}\ \bibnamefont {Broglia}},\
  and\ \bibinfo {author} {\bibfnamefont {B.~S.}\ \bibnamefont {Nilsson}},\
  }\bibfield  {title} {\bibinfo {title} {{Microscopic description of isoscalar
  and isovector giant quadrupole resonances}},\ }\href
  {https://doi.org/http://dx.doi.org/10.1016/0370-1573(75)90056-3} {\bibfield
  {journal} {\bibinfo  {journal} {Physics Reports}\ }\textbf {\bibinfo {volume}
  {16}},\ \bibinfo {pages} {1} (\bibinfo {year} {1975})}\BibitemShut {NoStop}%
\bibitem [{\citenamefont {R{\"{o}}nnqvist}\ \emph {et~al.}(1993)\citenamefont
  {R{\"{o}}nnqvist}, \citenamefont {Cond{\'{e}}}, \citenamefont {Olsson},
  \citenamefont {Ramstr{\"{o}}m}, \citenamefont {Zorro}, \citenamefont
  {Blomgren}, \citenamefont {H{\aa}kansson}, \citenamefont {Ringbom},
  \citenamefont {Tibell}, \citenamefont {Jonsson}, \citenamefont {Nilsson},
  \citenamefont {Renberg}, \citenamefont {van~der Werf}, \citenamefont
  {Unkelbach},\ and\ \citenamefont {Brady}}]{Ronnqvist_NPA563}%
  \BibitemOpen
  \bibfield  {author} {\bibinfo {author} {\bibfnamefont {T.}~\bibnamefont
  {R{\"{o}}nnqvist}}, \bibinfo {author} {\bibfnamefont {H.}~\bibnamefont
  {Cond{\'{e}}}}, \bibinfo {author} {\bibfnamefont {N.}~\bibnamefont {Olsson}},
  \bibinfo {author} {\bibfnamefont {E.}~\bibnamefont {Ramstr{\"{o}}m}},
  \bibinfo {author} {\bibfnamefont {R.}~\bibnamefont {Zorro}}, \bibinfo
  {author} {\bibfnamefont {J.}~\bibnamefont {Blomgren}}, \bibinfo {author}
  {\bibfnamefont {A.}~\bibnamefont {H{\aa}kansson}}, \bibinfo {author}
  {\bibfnamefont {A.}~\bibnamefont {Ringbom}}, \bibinfo {author} {\bibfnamefont
  {G.}~\bibnamefont {Tibell}}, \bibinfo {author} {\bibfnamefont
  {O.}~\bibnamefont {Jonsson}}, \bibinfo {author} {\bibfnamefont
  {L.}~\bibnamefont {Nilsson}}, \bibinfo {author} {\bibfnamefont {P.-U.}\
  \bibnamefont {Renberg}}, \bibinfo {author} {\bibfnamefont {S.~Y.}\
  \bibnamefont {van~der Werf}}, \bibinfo {author} {\bibfnamefont
  {W.}~\bibnamefont {Unkelbach}},\ and\ \bibinfo {author} {\bibfnamefont
  {F.~P.}\ \bibnamefont {Brady}},\ }\bibfield  {title} {\bibinfo {title} {{The
  $^{54,56}$Fe(n,p)$^{54,56}$Mn reactions at $E_n = 97\,$MeV}},\ }\href
  {https://doi.org/http://dx.doi.org/10.1016/0375-9474(93)90603-U} {\bibfield
  {journal} {\bibinfo  {journal} {Nuclear Physics A}\ }\textbf {\bibinfo
  {volume} {563}},\ \bibinfo {pages} {225} (\bibinfo {year}
  {1993})}\BibitemShut {NoStop}%
\bibitem [{\citenamefont {El-Kateb}\ \emph {et~al.}(1994)\citenamefont
  {El-Kateb}, \citenamefont {Jackson}, \citenamefont {Alford}, \citenamefont
  {Abegg}, \citenamefont {Azuma}, \citenamefont {Brown}, \citenamefont
  {Celler}, \citenamefont {Frekers}, \citenamefont {H{\"{a}}usser},
  \citenamefont {Helmer}, \citenamefont {Henderson}, \citenamefont {Hicks},
  \citenamefont {Jeppesen}, \citenamefont {King}, \citenamefont {Shute},
  \citenamefont {Spicer}, \citenamefont {Trudel}, \citenamefont {Raywood},
  \citenamefont {Vetterli},\ and\ \citenamefont {Yen}}]{ElKateb_PRC49}%
  \BibitemOpen
  \bibfield  {author} {\bibinfo {author} {\bibfnamefont {S.}~\bibnamefont
  {El-Kateb}}, \bibinfo {author} {\bibfnamefont {K.~P.}\ \bibnamefont
  {Jackson}}, \bibinfo {author} {\bibfnamefont {W.~P.}\ \bibnamefont {Alford}},
  \bibinfo {author} {\bibfnamefont {R.}~\bibnamefont {Abegg}}, \bibinfo
  {author} {\bibfnamefont {R.~E.}\ \bibnamefont {Azuma}}, \bibinfo {author}
  {\bibfnamefont {B.~A.}\ \bibnamefont {Brown}}, \bibinfo {author}
  {\bibfnamefont {A.}~\bibnamefont {Celler}}, \bibinfo {author} {\bibfnamefont
  {D.}~\bibnamefont {Frekers}}, \bibinfo {author} {\bibfnamefont
  {O.}~\bibnamefont {H{\"{a}}usser}}, \bibinfo {author} {\bibfnamefont
  {R.}~\bibnamefont {Helmer}}, \bibinfo {author} {\bibfnamefont {R.~S.}\
  \bibnamefont {Henderson}}, \bibinfo {author} {\bibfnamefont {K.~H.}\
  \bibnamefont {Hicks}}, \bibinfo {author} {\bibfnamefont {R.}~\bibnamefont
  {Jeppesen}}, \bibinfo {author} {\bibfnamefont {J.~D.}\ \bibnamefont {King}},
  \bibinfo {author} {\bibfnamefont {G.~G.}\ \bibnamefont {Shute}}, \bibinfo
  {author} {\bibfnamefont {B.~M.}\ \bibnamefont {Spicer}}, \bibinfo {author}
  {\bibfnamefont {A.}~\bibnamefont {Trudel}}, \bibinfo {author} {\bibfnamefont
  {K.}~\bibnamefont {Raywood}}, \bibinfo {author} {\bibfnamefont
  {M.}~\bibnamefont {Vetterli}},\ and\ \bibinfo {author} {\bibfnamefont
  {S.}~\bibnamefont {Yen}},\ }\bibfield  {title} {\bibinfo {title}
  {{Spin-isospin strength distributions for fp shell nuclei: Results for the
  $^{55}$Mn(n,p), $^{56}$Fe(n,p), and $^{58}$Ni(n,p) reactions at 198 MeV}},\
  }\href {https://doi.org/10.1103/PhysRevC.49.3128} {\bibfield  {journal}
  {\bibinfo  {journal} {Physical Review C}\ }\textbf {\bibinfo {volume} {49}},\
  \bibinfo {pages} {3128} (\bibinfo {year} {1994})}\BibitemShut {NoStop}%
\bibitem [{\citenamefont {Rapaport}\ \emph {et~al.}(1983)\citenamefont
  {Rapaport}, \citenamefont {Taddeucci}, \citenamefont {Welch}, \citenamefont
  {Gaarde}, \citenamefont {Larsen}, \citenamefont {Horen}, \citenamefont
  {Sugarbaker}, \citenamefont {Koncz}, \citenamefont {Foster}, \citenamefont
  {Goodman}, \citenamefont {Goulding},\ and\ \citenamefont
  {Masterson}}]{Rapaport_NPA410}%
  \BibitemOpen
  \bibfield  {author} {\bibinfo {author} {\bibfnamefont {J.}~\bibnamefont
  {Rapaport}}, \bibinfo {author} {\bibfnamefont {T.}~\bibnamefont {Taddeucci}},
  \bibinfo {author} {\bibfnamefont {T.~P.}\ \bibnamefont {Welch}}, \bibinfo
  {author} {\bibfnamefont {C.}~\bibnamefont {Gaarde}}, \bibinfo {author}
  {\bibfnamefont {J.}~\bibnamefont {Larsen}}, \bibinfo {author} {\bibfnamefont
  {D.~J.}\ \bibnamefont {Horen}}, \bibinfo {author} {\bibfnamefont
  {E.}~\bibnamefont {Sugarbaker}}, \bibinfo {author} {\bibfnamefont
  {P.}~\bibnamefont {Koncz}}, \bibinfo {author} {\bibfnamefont {C.~C.}\
  \bibnamefont {Foster}}, \bibinfo {author} {\bibfnamefont {C.~D.}\
  \bibnamefont {Goodman}}, \bibinfo {author} {\bibfnamefont {C.~A.}\
  \bibnamefont {Goulding}},\ and\ \bibinfo {author} {\bibfnamefont
  {T.}~\bibnamefont {Masterson}},\ }\bibfield  {title} {\bibinfo {title}
  {{Excitation of giant spin-isospin multipole vibrations in $^{54,56}$Fe and
  $^{58,60}$Ni}},\ }\href
  {https://doi.org/http://dx.doi.org/10.1016/0375-9474(83)90632-2} {\bibfield
  {journal} {\bibinfo  {journal} {Nuclear Physics A}\ }\textbf {\bibinfo
  {volume} {410}},\ \bibinfo {pages} {371} (\bibinfo {year}
  {1983})}\BibitemShut {NoStop}%
\bibitem [{\citenamefont {Norbury}\ \emph {et~al.}(1978)\citenamefont
  {Norbury}, \citenamefont {Thompson}, \citenamefont {Shoda},\ and\
  \citenamefont {Tsubota}}]{Norbury_AJPh31}%
  \BibitemOpen
  \bibfield  {author} {\bibinfo {author} {\bibfnamefont {J.~W.}\ \bibnamefont
  {Norbury}}, \bibinfo {author} {\bibfnamefont {M.~N.}\ \bibnamefont
  {Thompson}}, \bibinfo {author} {\bibfnamefont {K.}~\bibnamefont {Shoda}},\
  and\ \bibinfo {author} {\bibfnamefont {H.}~\bibnamefont {Tsubota}},\
  }\bibfield  {title} {\bibinfo {title} {{Photoneutron cross cection of
  $^{54}$Fe}},\ }\href {https://doi.org/10.1071/PH780471} {\bibfield  {journal}
  {\bibinfo  {journal} {Australian Journal of Physics}\ }\textbf {\bibinfo
  {volume} {31}},\ \bibinfo {pages} {471} (\bibinfo {year} {1978})}\BibitemShut
  {NoStop}%
\bibitem [{\citenamefont {Bowles}\ \emph {et~al.}(1981)\citenamefont {Bowles},
  \citenamefont {Holt}, \citenamefont {Jackson}, \citenamefont {Laszewski},
  \citenamefont {McKeown}, \citenamefont {Nathan},\ and\ \citenamefont
  {Specht}}]{Bowles_PRC24}%
  \BibitemOpen
  \bibfield  {author} {\bibinfo {author} {\bibfnamefont {T.~J.}\ \bibnamefont
  {Bowles}}, \bibinfo {author} {\bibfnamefont {R.~J.}\ \bibnamefont {Holt}},
  \bibinfo {author} {\bibfnamefont {H.~E.}\ \bibnamefont {Jackson}}, \bibinfo
  {author} {\bibfnamefont {R.~M.}\ \bibnamefont {Laszewski}}, \bibinfo {author}
  {\bibfnamefont {R.~D.}\ \bibnamefont {McKeown}}, \bibinfo {author}
  {\bibfnamefont {A.~M.}\ \bibnamefont {Nathan}},\ and\ \bibinfo {author}
  {\bibfnamefont {J.~R.}\ \bibnamefont {Specht}},\ }\bibfield  {title}
  {\bibinfo {title} {{Photon scattering studies of the giant dipole resonance
  in medium weight nuclei}},\ }\href {https://doi.org/10.1103/PhysRevC.24.1940}
  {\bibfield  {journal} {\bibinfo  {journal} {Phys. Rev. C}\ }\textbf {\bibinfo
  {volume} {24}},\ \bibinfo {pages} {1940} (\bibinfo {year}
  {1981})}\BibitemShut {NoStop}%
\bibitem [{\citenamefont {Petersen}\ and\ \citenamefont
  {Veje}(1967)}]{Petersen_PLB24}%
  \BibitemOpen
  \bibfield  {author} {\bibinfo {author} {\bibfnamefont {D.~F.}\ \bibnamefont
  {Petersen}}\ and\ \bibinfo {author} {\bibfnamefont {C.~J.}\ \bibnamefont
  {Veje}},\ }\bibfield  {title} {\bibinfo {title} {{Collective $1^-$
  excitations involving a charge exchange}},\ }\href
  {https://doi.org/10.1016/0370-2693(67)90268-7} {\bibfield  {journal}
  {\bibinfo  {journal} {Physics Letters B}\ }\textbf {\bibinfo {volume} {24}},\
  \bibinfo {pages} {449} (\bibinfo {year} {1967})}\BibitemShut {NoStop}%
\bibitem [{\citenamefont {Dzhioev}\ \emph {et~al.}(2008)\citenamefont
  {Dzhioev}, \citenamefont {Vdovin}, \citenamefont {{V. Yu. Ponomarev}},\ and\
  \citenamefont {Wambach}}]{Dzhioev_BRAS72_ru}%
  \BibitemOpen
  \bibfield  {author} {\bibinfo {author} {\bibfnamefont {A.~A.}\ \bibnamefont
  {Dzhioev}}, \bibinfo {author} {\bibfnamefont {A.~I.}\ \bibnamefont {Vdovin}},
  \bibinfo {author} {\bibnamefont {{V. Yu. Ponomarev}}},\ and\ \bibinfo
  {author} {\bibfnamefont {J.}~\bibnamefont {Wambach}},\ }\bibfield  {title}
  {\bibinfo {title} {Gamow-{Teller} resonance in hot nuclei and astrophysical
  applications},\ }\href
  {https://link.springer.com/article/10.3103/S1062873808030015} {\bibfield
  {journal} {\bibinfo  {journal} {Bull. Russ. Acad. Sci.: Phys.}\ }\textbf
  {\bibinfo {volume} {72}},\ \bibinfo {pages} {269} (\bibinfo {year}
  {2008})}\BibitemShut {NoStop}%
\bibitem [{\citenamefont {Dzhioev}\ \emph {et~al.}(2010)\citenamefont
  {Dzhioev}, \citenamefont {Vdovin}, \citenamefont {Ponomarev}, \citenamefont
  {Wambach}, \citenamefont {Langanke},\ and\ \citenamefont
  {Mart{\'{i}}nez-Pinedo}}]{Dzhioev_PRC81}%
  \BibitemOpen
  \bibfield  {author} {\bibinfo {author} {\bibfnamefont {A.~A.}\ \bibnamefont
  {Dzhioev}}, \bibinfo {author} {\bibfnamefont {A.~I.}\ \bibnamefont {Vdovin}},
  \bibinfo {author} {\bibfnamefont {V.~Y.}\ \bibnamefont {Ponomarev}}, \bibinfo
  {author} {\bibfnamefont {J.}~\bibnamefont {Wambach}}, \bibinfo {author}
  {\bibfnamefont {K.}~\bibnamefont {Langanke}},\ and\ \bibinfo {author}
  {\bibfnamefont {G.}~\bibnamefont {Mart{\'{i}}nez-Pinedo}},\ }\bibfield
  {title} {\bibinfo {title} {{Gamow-Teller strength distributions at finite
  temperatures and electron capture in stellar environments}},\ }\href
  {https://doi.org/10.1103/PhysRevC.81.015804} {\bibfield  {journal} {\bibinfo
  {journal} {Physical Review C}\ }\textbf {\bibinfo {volume} {81}},\ \bibinfo
  {pages} {015804} (\bibinfo {year} {2010})}\BibitemShut {NoStop}%
\bibitem [{\citenamefont {Anderson}\ \emph {et~al.}(1990)\citenamefont
  {Anderson}, \citenamefont {Lebo}, \citenamefont {Baldwin}, \citenamefont
  {Chittrakarn}, \citenamefont {Madey}, \citenamefont {Watson},\ and\
  \citenamefont {Foster}}]{Anderson_PRC41}%
  \BibitemOpen
  \bibfield  {author} {\bibinfo {author} {\bibfnamefont {B.~D.}\ \bibnamefont
  {Anderson}}, \bibinfo {author} {\bibfnamefont {C.}~\bibnamefont {Lebo}},
  \bibinfo {author} {\bibfnamefont {A.~R.}\ \bibnamefont {Baldwin}}, \bibinfo
  {author} {\bibfnamefont {T.}~\bibnamefont {Chittrakarn}}, \bibinfo {author}
  {\bibfnamefont {R.}~\bibnamefont {Madey}}, \bibinfo {author} {\bibfnamefont
  {J.~W.}\ \bibnamefont {Watson}},\ and\ \bibinfo {author} {\bibfnamefont
  {C.~C.}\ \bibnamefont {Foster}},\ }\bibfield  {title} {\bibinfo {title}
  {{Gamow-Teller strength in the $^{54}$Fe$(p,n )^{54}$Co reaction at 135
  MeV}},\ }\href {https://doi.org/10.1103/PhysRevC.41.1474} {\bibfield
  {journal} {\bibinfo  {journal} {Physical Review C}\ }\textbf {\bibinfo
  {volume} {41}},\ \bibinfo {pages} {1474} (\bibinfo {year}
  {1990})}\BibitemShut {NoStop}%
\bibitem [{\citenamefont {Kuzmin}\ and\ \citenamefont
  {Soloviev}(1988)}]{Kuzmin_NPA486}%
  \BibitemOpen
  \bibfield  {author} {\bibinfo {author} {\bibfnamefont {V.~A.}\ \bibnamefont
  {Kuzmin}}\ and\ \bibinfo {author} {\bibfnamefont {V.~G.}\ \bibnamefont
  {Soloviev}},\ }\bibfield  {title} {\bibinfo {title} {{Gamow-Teller $\beta^+$
  decays and strength functions of $(n,p)$ transitions in spherical nuclei}},\
  }\href {https://doi.org/10.1016/0375-9474(88)90042-5} {\bibfield  {journal}
  {\bibinfo  {journal} {Nuclear Physics A}\ }\textbf {\bibinfo {volume}
  {486}},\ \bibinfo {pages} {118} (\bibinfo {year} {1988})}\BibitemShut
  {NoStop}%
\bibitem [{\citenamefont {Sarriguren}\ \emph {et~al.}(2003)\citenamefont
  {Sarriguren}, \citenamefont {{Moya de Guerra}},\ and\ \citenamefont
  {{\'{A}}lvarez-Rodr{\'{i}}guez}}]{Sarriguren_NPA716}%
  \BibitemOpen
  \bibfield  {author} {\bibinfo {author} {\bibfnamefont {P.}~\bibnamefont
  {Sarriguren}}, \bibinfo {author} {\bibfnamefont {E.}~\bibnamefont {{Moya de
  Guerra}}},\ and\ \bibinfo {author} {\bibfnamefont {R.}~\bibnamefont
  {{\'{A}}lvarez-Rodr{\'{i}}guez}},\ }\bibfield  {title} {\bibinfo {title}
  {{Gamow-Teller strength distributions in Fe and Ni stable isotopes}},\ }\href
  {https://doi.org/10.1016/S0375-9474(02)01571-3} {\bibfield  {journal}
  {\bibinfo  {journal} {Nuclear Physics A}\ }\textbf {\bibinfo {volume}
  {716}},\ \bibinfo {pages} {230} (\bibinfo {year} {2003})}\BibitemShut
  {NoStop}%
\bibitem [{\citenamefont {Niu}\ \emph {et~al.}(2012)\citenamefont {Niu},
  \citenamefont {Col{\`{o}}}, \citenamefont {Brenna}, \citenamefont
  {Bortignon},\ and\ \citenamefont {Meng}}]{Niu_PRC85}%
  \BibitemOpen
  \bibfield  {author} {\bibinfo {author} {\bibfnamefont {Y.~F.}\ \bibnamefont
  {Niu}}, \bibinfo {author} {\bibfnamefont {G.}~\bibnamefont {Col{\`{o}}}},
  \bibinfo {author} {\bibfnamefont {M.}~\bibnamefont {Brenna}}, \bibinfo
  {author} {\bibfnamefont {P.~F.}\ \bibnamefont {Bortignon}},\ and\ \bibinfo
  {author} {\bibfnamefont {J.}~\bibnamefont {Meng}},\ }\bibfield  {title}
  {\bibinfo {title} {{Gamow-Teller response within Skyrme random-phase
  approximation plus particle-vibration coupling}},\ }\href
  {https://doi.org/10.1103/PhysRevC.85.034314} {\bibfield  {journal} {\bibinfo
  {journal} {Physical Review C}\ }\textbf {\bibinfo {volume} {85}},\ \bibinfo
  {pages} {034314} (\bibinfo {year} {2012})}\BibitemShut {NoStop}%
\bibitem [{\citenamefont {Bender}\ \emph {et~al.}(2002)\citenamefont {Bender},
  \citenamefont {Dobaczewski}, \citenamefont {Engel},\ and\ \citenamefont
  {Nazarewicz}}]{Bender_PRC65}%
  \BibitemOpen
  \bibfield  {author} {\bibinfo {author} {\bibfnamefont {M.}~\bibnamefont
  {Bender}}, \bibinfo {author} {\bibfnamefont {J.}~\bibnamefont {Dobaczewski}},
  \bibinfo {author} {\bibfnamefont {J.}~\bibnamefont {Engel}},\ and\ \bibinfo
  {author} {\bibfnamefont {W.}~\bibnamefont {Nazarewicz}},\ }\bibfield  {title}
  {\bibinfo {title} {{Gamow-Teller strength and the spin-isospin coupling
  constants of the Skyrme energy functional}},\ }\href
  {https://doi.org/10.1103/PhysRevC.65.054322} {\bibfield  {journal} {\bibinfo
  {journal} {Physical Review C}\ }\textbf {\bibinfo {volume} {65}},\ \bibinfo
  {pages} {054322} (\bibinfo {year} {2002})}\BibitemShut {NoStop}%
\bibitem [{\citenamefont {Paar}\ \emph {et~al.}(2004)\citenamefont {Paar},
  \citenamefont {Nik{\v{s}}i{\'{c}}}, \citenamefont {Vretenar},\ and\
  \citenamefont {Ring}}]{Paar_PRC69}%
  \BibitemOpen
  \bibfield  {author} {\bibinfo {author} {\bibfnamefont {N.}~\bibnamefont
  {Paar}}, \bibinfo {author} {\bibfnamefont {T.}~\bibnamefont
  {Nik{\v{s}}i{\'{c}}}}, \bibinfo {author} {\bibfnamefont {D.}~\bibnamefont
  {Vretenar}},\ and\ \bibinfo {author} {\bibfnamefont {P.}~\bibnamefont
  {Ring}},\ }\bibfield  {title} {\bibinfo {title} {{Quasiparticle random phase
  approximation based on the relativistic Hartree-Bogoliubov model. II. Nuclear
  spin and isospin excitations}},\ }\href
  {https://doi.org/10.1103/PhysRevC.69.054303} {\bibfield  {journal} {\bibinfo
  {journal} {Physical Review C}\ }\textbf {\bibinfo {volume} {69}},\ \bibinfo
  {pages} {054303} (\bibinfo {year} {2004})}\BibitemShut {NoStop}%
\bibitem [{\citenamefont {Auerbach}\ \emph {et~al.}(1993)\citenamefont
  {Auerbach}, \citenamefont {Bertsch}, \citenamefont {Brown},\ and\
  \citenamefont {Zhao}}]{Auerbach_NPA556}%
  \BibitemOpen
  \bibfield  {author} {\bibinfo {author} {\bibfnamefont {N.}~\bibnamefont
  {Auerbach}}, \bibinfo {author} {\bibfnamefont {G.~F.}\ \bibnamefont
  {Bertsch}}, \bibinfo {author} {\bibfnamefont {B.~A.}\ \bibnamefont {Brown}},\
  and\ \bibinfo {author} {\bibfnamefont {L.}~\bibnamefont {Zhao}},\ }\bibfield
  {title} {\bibinfo {title} {{$\beta^+$ Gamow-Teller strength in nuclei}},\
  }\href {https://doi.org/10.1016/0375-9474(93)90347-Z} {\bibfield  {journal}
  {\bibinfo  {journal} {Nuclear Physics A}\ }\textbf {\bibinfo {volume}
  {556}},\ \bibinfo {pages} {190} (\bibinfo {year} {1993})}\BibitemShut
  {NoStop}%
\bibitem [{\citenamefont {Caurier}\ \emph {et~al.}(1994)\citenamefont
  {Caurier}, \citenamefont {Zuker}, \citenamefont {Poves},\ and\ \citenamefont
  {Mart{\'{i}}nez-Pinedo}}]{Caurier&Zuker_PRC50}%
  \BibitemOpen
  \bibfield  {author} {\bibinfo {author} {\bibfnamefont {E.}~\bibnamefont
  {Caurier}}, \bibinfo {author} {\bibfnamefont {A.~P.}\ \bibnamefont {Zuker}},
  \bibinfo {author} {\bibfnamefont {A.}~\bibnamefont {Poves}},\ and\ \bibinfo
  {author} {\bibfnamefont {G.}~\bibnamefont {Mart{\'{i}}nez-Pinedo}},\
  }\bibfield  {title} {\bibinfo {title} {{Full $pf$ shell model study of $A=48$
  nuclei}},\ }\href {https://doi.org/10.1103/PhysRevC.50.225} {\bibfield
  {journal} {\bibinfo  {journal} {Physical Review C}\ }\textbf {\bibinfo
  {volume} {50}},\ \bibinfo {pages} {225} (\bibinfo {year} {1994})}\BibitemShut
  {NoStop}%
\bibitem [{\citenamefont {Langanke}\ \emph {et~al.}(1995)\citenamefont
  {Langanke}, \citenamefont {Dean}, \citenamefont {Radha}, \citenamefont
  {Alhassid},\ and\ \citenamefont {Koonin}}]{Langanke&Dean_PRC52}%
  \BibitemOpen
  \bibfield  {author} {\bibinfo {author} {\bibfnamefont {K.}~\bibnamefont
  {Langanke}}, \bibinfo {author} {\bibfnamefont {D.~J.}\ \bibnamefont {Dean}},
  \bibinfo {author} {\bibfnamefont {P.~B.}\ \bibnamefont {Radha}}, \bibinfo
  {author} {\bibfnamefont {Y.}~\bibnamefont {Alhassid}},\ and\ \bibinfo
  {author} {\bibfnamefont {S.~E.}\ \bibnamefont {Koonin}},\ }\bibfield  {title}
  {\bibinfo {title} {{Shell-model Monte Carlo studies of $fp$-shell nuclei}},\
  }\href {https://doi.org/10.1103/PhysRevC.52.718} {\bibfield  {journal}
  {\bibinfo  {journal} {Physical Review C}\ }\textbf {\bibinfo {volume} {52}},\
  \bibinfo {pages} {718} (\bibinfo {year} {1995})}\BibitemShut {NoStop}%
\bibitem [{\citenamefont {Suhonen}(2017)}]{Suhonen_FrPh5}%
  \BibitemOpen
  \bibfield  {author} {\bibinfo {author} {\bibfnamefont {J.~T.}\ \bibnamefont
  {Suhonen}},\ }\bibfield  {title} {\bibinfo {title} {{Value of the
  axial-vector coupling strength in $\beta$ and $\beta\beta$ decays: a
  review}},\ }\href {https://doi.org/10.3389/fphy.2017.00055} {\bibfield
  {journal} {\bibinfo  {journal} {Frontiers in Physics}\ }\textbf {\bibinfo
  {volume} {5}},\ \bibinfo {pages} {55} (\bibinfo {year} {2017})}\BibitemShut
  {NoStop}%
\bibitem [{\citenamefont {Bertsch}\ and\ \citenamefont
  {Hamamoto}(1982)}]{Bertch_PRC26}%
  \BibitemOpen
  \bibfield  {author} {\bibinfo {author} {\bibfnamefont {G.~F.}\ \bibnamefont
  {Bertsch}}\ and\ \bibinfo {author} {\bibfnamefont {I.}~\bibnamefont
  {Hamamoto}},\ }\bibfield  {title} {\bibinfo {title} {{Gamow-Teller strength
  at high excitations}},\ }\href {https://doi.org/10.1103/PhysRevC.26.1323}
  {\bibfield  {journal} {\bibinfo  {journal} {Physical Review C}\ }\textbf
  {\bibinfo {volume} {26}},\ \bibinfo {pages} {1323} (\bibinfo {year}
  {1982})}\BibitemShut {NoStop}%
\bibitem [{\citenamefont {Grotz}\ \emph {et~al.}(1983)\citenamefont {Grotz},
  \citenamefont {Klapdor},\ and\ \citenamefont {Metzinger}}]{Grotz_PLB132}%
  \BibitemOpen
  \bibfield  {author} {\bibinfo {author} {\bibfnamefont {K.}~\bibnamefont
  {Grotz}}, \bibinfo {author} {\bibfnamefont {H.~V.}\ \bibnamefont {Klapdor}},\
  and\ \bibinfo {author} {\bibfnamefont {J.}~\bibnamefont {Metzinger}},\
  }\bibfield  {title} {\bibinfo {title} {{The quenching of low-energetic
  nuclear Gamow-Teller strength by $\Delta$-excitations}},\ }\href
  {https://doi.org/10.1016/0370-2693(83)90214-9} {\bibfield  {journal}
  {\bibinfo  {journal} {Physics Letters B}\ }\textbf {\bibinfo {volume}
  {132}},\ \bibinfo {pages} {22} (\bibinfo {year} {1983})}\BibitemShut
  {NoStop}%
\bibitem [{\citenamefont {Rho}(1984)}]{Rho_AnRNPPh34}%
  \BibitemOpen
  \bibfield  {author} {\bibinfo {author} {\bibfnamefont {M.}~\bibnamefont
  {Rho}},\ }\bibfield  {title} {\bibinfo {title} {{Pion interactions within
  nuclei}},\ }\href {https://doi.org/10.1146/annurev.ns.34.120184.002531}
  {\bibfield  {journal} {\bibinfo  {journal} {Annual Review of Nuclear and
  Particle Science}\ }\textbf {\bibinfo {volume} {34}},\ \bibinfo {pages} {531}
  (\bibinfo {year} {1984})}\BibitemShut {NoStop}%
\bibitem [{\citenamefont {Wakasa}\ \emph {et~al.}(1997)\citenamefont {Wakasa},
  \citenamefont {Sakai}, \citenamefont {Okamura}, \citenamefont {Otsu},
  \citenamefont {Fujita}, \citenamefont {Ishida}, \citenamefont {Sakamoto},
  \citenamefont {Uesaka}, \citenamefont {Satou}, \citenamefont {Greenfield},\
  and\ \citenamefont {Hatanaka}}]{Wakasa_PRC55}%
  \BibitemOpen
  \bibfield  {author} {\bibinfo {author} {\bibfnamefont {T.}~\bibnamefont
  {Wakasa}}, \bibinfo {author} {\bibfnamefont {H.}~\bibnamefont {Sakai}},
  \bibinfo {author} {\bibfnamefont {H.}~\bibnamefont {Okamura}}, \bibinfo
  {author} {\bibfnamefont {H.}~\bibnamefont {Otsu}}, \bibinfo {author}
  {\bibfnamefont {S.}~\bibnamefont {Fujita}}, \bibinfo {author} {\bibfnamefont
  {S.}~\bibnamefont {Ishida}}, \bibinfo {author} {\bibfnamefont
  {N.}~\bibnamefont {Sakamoto}}, \bibinfo {author} {\bibfnamefont
  {T.}~\bibnamefont {Uesaka}}, \bibinfo {author} {\bibfnamefont
  {Y.}~\bibnamefont {Satou}}, \bibinfo {author} {\bibfnamefont {M.~B.}\
  \bibnamefont {Greenfield}},\ and\ \bibinfo {author} {\bibfnamefont
  {K.}~\bibnamefont {Hatanaka}},\ }\bibfield  {title} {\bibinfo {title}
  {{Gamow-Teller strength of $^{90}$Nb in the continuum studied via multipole
  decomposition analysis of the $^{90}$Zr(p,n) reaction at 295 MeV}},\ }\href
  {https://doi.org/10.1103/PhysRevC.55.2909} {\bibfield  {journal} {\bibinfo
  {journal} {Physical Review C}\ }\textbf {\bibinfo {volume} {55}},\ \bibinfo
  {pages} {2909} (\bibinfo {year} {1997})}\BibitemShut {NoStop}%
\bibitem [{\citenamefont {Yako}\ \emph {et~al.}(2005)\citenamefont {Yako},
  \citenamefont {Sakai}, \citenamefont {Greenfield}, \citenamefont {Hatanaka},
  \citenamefont {Hatano}, \citenamefont {Kamiya}, \citenamefont {Kato},
  \citenamefont {Kitamura}, \citenamefont {Maeda}, \citenamefont {Morris},
  \citenamefont {Okamura}, \citenamefont {Rapaport}, \citenamefont {Saito},
  \citenamefont {Sakemi}, \citenamefont {Sekiguchi}, \citenamefont {Shimizu},
  \citenamefont {Suda}, \citenamefont {Tamii}, \citenamefont {Uchigashima},\
  and\ \citenamefont {Wakasa}}]{Yako_PLB615}%
  \BibitemOpen
  \bibfield  {author} {\bibinfo {author} {\bibfnamefont {K.}~\bibnamefont
  {Yako}}, \bibinfo {author} {\bibfnamefont {H.}~\bibnamefont {Sakai}},
  \bibinfo {author} {\bibfnamefont {M.}~\bibnamefont {Greenfield}}, \bibinfo
  {author} {\bibfnamefont {K.}~\bibnamefont {Hatanaka}}, \bibinfo {author}
  {\bibfnamefont {M.}~\bibnamefont {Hatano}}, \bibinfo {author} {\bibfnamefont
  {J.}~\bibnamefont {Kamiya}}, \bibinfo {author} {\bibfnamefont
  {H.}~\bibnamefont {Kato}}, \bibinfo {author} {\bibfnamefont {Y.}~\bibnamefont
  {Kitamura}}, \bibinfo {author} {\bibfnamefont {Y.}~\bibnamefont {Maeda}},
  \bibinfo {author} {\bibfnamefont {C.}~\bibnamefont {Morris}}, \bibinfo
  {author} {\bibfnamefont {H.}~\bibnamefont {Okamura}}, \bibinfo {author}
  {\bibfnamefont {J.}~\bibnamefont {Rapaport}}, \bibinfo {author}
  {\bibfnamefont {T.}~\bibnamefont {Saito}}, \bibinfo {author} {\bibfnamefont
  {Y.}~\bibnamefont {Sakemi}}, \bibinfo {author} {\bibfnamefont
  {K.}~\bibnamefont {Sekiguchi}}, \bibinfo {author} {\bibfnamefont
  {Y.}~\bibnamefont {Shimizu}}, \bibinfo {author} {\bibfnamefont
  {K.}~\bibnamefont {Suda}}, \bibinfo {author} {\bibfnamefont {A.}~\bibnamefont
  {Tamii}}, \bibinfo {author} {\bibfnamefont {N.}~\bibnamefont {Uchigashima}},\
  and\ \bibinfo {author} {\bibfnamefont {T.}~\bibnamefont {Wakasa}},\
  }\bibfield  {title} {\bibinfo {title} {{Determination of the Gamow-Teller
  quenching factor from charge exchange reactions on $^{90}$Zr}},\ }\href
  {https://doi.org/10.1016/J.PHYSLETB.2005.04.032} {\bibfield  {journal}
  {\bibinfo  {journal} {Physics Letters B}\ }\textbf {\bibinfo {volume}
  {615}},\ \bibinfo {pages} {193} (\bibinfo {year} {2005})}\BibitemShut
  {NoStop}%
\bibitem [{\citenamefont {Drozdz}\ \emph {et~al.}(1986)\citenamefont {Drozdz},
  \citenamefont {Klemt}, \citenamefont {Speth},\ and\ \citenamefont
  {Wambach}}]{Drozdz_PLB166}%
  \BibitemOpen
  \bibfield  {author} {\bibinfo {author} {\bibfnamefont {S.}~\bibnamefont
  {Drozdz}}, \bibinfo {author} {\bibfnamefont {V.}~\bibnamefont {Klemt}},
  \bibinfo {author} {\bibfnamefont {J.}~\bibnamefont {Speth}},\ and\ \bibinfo
  {author} {\bibfnamefont {J.}~\bibnamefont {Wambach}},\ }\bibfield  {title}
  {\bibinfo {title} {{Giant Gamow-Teller resonances in nuclei described with
  realistic two-body interactions}},\ }\href
  {https://doi.org/10.1016/0370-2693(86)91146-9} {\bibfield  {journal}
  {\bibinfo  {journal} {Physics Letters B}\ }\textbf {\bibinfo {volume}
  {166}},\ \bibinfo {pages} {18} (\bibinfo {year} {1986})}\BibitemShut
  {NoStop}%
\bibitem [{\citenamefont {Kuzmin}\ and\ \citenamefont
  {Soloviev}(1984)}]{Kuzmin_JPhG10}%
  \BibitemOpen
  \bibfield  {author} {\bibinfo {author} {\bibfnamefont {V.~A.}\ \bibnamefont
  {Kuzmin}}\ and\ \bibinfo {author} {\bibfnamefont {V.~G.}\ \bibnamefont
  {Soloviev}},\ }\bibfield  {title} {\bibinfo {title} {{Fragmentation of the
  Gamow-Teller resonance in spherical nuclei}},\ }\href
  {https://doi.org/10.1088/0305-4616/10/11/007} {\bibfield  {journal} {\bibinfo
   {journal} {Journal of Physics G: Nuclear Physics}\ }\textbf {\bibinfo
  {volume} {10}},\ \bibinfo {pages} {1507} (\bibinfo {year}
  {1984})}\BibitemShut {NoStop}%
\bibitem [{\citenamefont {Sagawa}\ and\ \citenamefont
  {Col{\`{o}}}(2014)}]{Sagawa_PPNP76}%
  \BibitemOpen
  \bibfield  {author} {\bibinfo {author} {\bibfnamefont {H.}~\bibnamefont
  {Sagawa}}\ and\ \bibinfo {author} {\bibfnamefont {G.}~\bibnamefont
  {Col{\`{o}}}},\ }\bibfield  {title} {\bibinfo {title} {{Tensor interaction in
  mean-field and density functional theory approaches to nuclear structure}},\
  }\href {https://doi.org/10.1016/J.PPNP.2014.01.006} {\bibfield  {journal}
  {\bibinfo  {journal} {Progress in Particle and Nuclear Physics}\ }\textbf
  {\bibinfo {volume} {76}},\ \bibinfo {pages} {76} (\bibinfo {year}
  {2014})}\BibitemShut {NoStop}%
\bibitem [{\citenamefont {Cao}\ \emph {et~al.}(2019)\citenamefont {Cao},
  \citenamefont {Zhang},\ and\ \citenamefont {Sagawa}}]{Cao_PRC100}%
  \BibitemOpen
  \bibfield  {author} {\bibinfo {author} {\bibfnamefont {L.-G.}\ \bibnamefont
  {Cao}}, \bibinfo {author} {\bibfnamefont {S.-S.}\ \bibnamefont {Zhang}},\
  and\ \bibinfo {author} {\bibfnamefont {H.}~\bibnamefont {Sagawa}},\
  }\bibfield  {title} {\bibinfo {title} {{Quenching factor of Gamow-Teller and
  spin dipole giant resonances}},\ }\href
  {https://doi.org/10.1103/PhysRevC.100.054324} {\bibfield  {journal} {\bibinfo
   {journal} {Physical Review C}\ }\textbf {\bibinfo {volume} {100}},\ \bibinfo
  {pages} {054324} (\bibinfo {year} {2019})}\BibitemShut {NoStop}%
\bibitem [{\citenamefont {Lesinski}\ \emph {et~al.}(2007)\citenamefont
  {Lesinski}, \citenamefont {Bender}, \citenamefont {Bennaceur}, \citenamefont
  {Duguet},\ and\ \citenamefont {Meyer}}]{Lesinski_PRC76}%
  \BibitemOpen
  \bibfield  {author} {\bibinfo {author} {\bibfnamefont {T.}~\bibnamefont
  {Lesinski}}, \bibinfo {author} {\bibfnamefont {M.}~\bibnamefont {Bender}},
  \bibinfo {author} {\bibfnamefont {K.}~\bibnamefont {Bennaceur}}, \bibinfo
  {author} {\bibfnamefont {T.}~\bibnamefont {Duguet}},\ and\ \bibinfo {author}
  {\bibfnamefont {J.}~\bibnamefont {Meyer}},\ }\bibfield  {title} {\bibinfo
  {title} {{Tensor part of the Skyrme energy density functional: Spherical
  nuclei}},\ }\href {https://doi.org/10.1103/PhysRevC.76.014312} {\bibfield
  {journal} {\bibinfo  {journal} {Physical Review C}\ }\textbf {\bibinfo
  {volume} {76}},\ \bibinfo {pages} {014312} (\bibinfo {year}
  {2007})}\BibitemShut {NoStop}%
\bibitem [{\citenamefont {Juodagalvis}\ \emph {et~al.}(2005)\citenamefont
  {Juodagalvis}, \citenamefont {Langanke}, \citenamefont
  {Mart\'{\i}nez-Pinedo}, \citenamefont {Hix}, \citenamefont {Dean},\ and\
  \citenamefont {Sampaio}}]{Juodagalvis_NPA747}%
  \BibitemOpen
  \bibfield  {author} {\bibinfo {author} {\bibfnamefont {A.}~\bibnamefont
  {Juodagalvis}}, \bibinfo {author} {\bibfnamefont {K.}~\bibnamefont
  {Langanke}}, \bibinfo {author} {\bibfnamefont {G.}~\bibnamefont
  {Mart\'{\i}nez-Pinedo}}, \bibinfo {author} {\bibfnamefont {W.~R.}\
  \bibnamefont {Hix}}, \bibinfo {author} {\bibfnamefont {D.~J.}\ \bibnamefont
  {Dean}},\ and\ \bibinfo {author} {\bibfnamefont {J.~M.}\ \bibnamefont
  {Sampaio}},\ }\bibfield  {title} {\bibinfo {title} {{Neutral-current
  neutrino-nucleus cross sections for $A\sim50-65$ nuclei}},\ }\href
  {https://doi.org/http://dx.doi.org/10.1016/j.nuclphysa.2004.09.005}
  {\bibfield  {journal} {\bibinfo  {journal} {Nuclear Physics A}\ }\textbf
  {\bibinfo {volume} {747}},\ \bibinfo {pages} {87} (\bibinfo {year}
  {2005})}\BibitemShut {NoStop}%
\bibitem [{\citenamefont {Sampaio}\ \emph {et~al.}(2001)\citenamefont
  {Sampaio}, \citenamefont {Langanke},\ and\ \citenamefont
  {Mart\'{\i}nez-Pinedo}}]{Sampaio_PLB511}%
  \BibitemOpen
  \bibfield  {author} {\bibinfo {author} {\bibfnamefont {J.~M.}\ \bibnamefont
  {Sampaio}}, \bibinfo {author} {\bibfnamefont {K.}~\bibnamefont {Langanke}},\
  and\ \bibinfo {author} {\bibfnamefont {G.}~\bibnamefont
  {Mart\'{\i}nez-Pinedo}},\ }\bibfield  {title} {\bibinfo {title} {{Neutrino
  absorption cross sections in the supernova environment}},\ }\href
  {https://doi.org/http://dx.doi.org/10.1016/S0370-2693(01)00620-7} {\bibfield
  {journal} {\bibinfo  {journal} {Physics Letters B}\ }\textbf {\bibinfo
  {volume} {511}},\ \bibinfo {pages} {11} (\bibinfo {year} {2001})}\BibitemShut
  {NoStop}%
\bibitem [{\citenamefont {Dzhioev}\ \emph
  {et~al.}(2016{\natexlab{a}})\citenamefont {Dzhioev}, \citenamefont {Vdovin},
  \citenamefont {Mart{\'{i}}nez-Pinedo}, \citenamefont {Wambach},\ and\
  \citenamefont {{Stoyanov Ch.}}}]{Dzhioev_PRC94}%
  \BibitemOpen
  \bibfield  {author} {\bibinfo {author} {\bibfnamefont {A.~A.}\ \bibnamefont
  {Dzhioev}}, \bibinfo {author} {\bibfnamefont {A.~I.}\ \bibnamefont {Vdovin}},
  \bibinfo {author} {\bibfnamefont {G.}~\bibnamefont {Mart{\'{i}}nez-Pinedo}},
  \bibinfo {author} {\bibfnamefont {J.}~\bibnamefont {Wambach}},\ and\ \bibinfo
  {author} {\bibnamefont {{Stoyanov Ch.}}},\ }\bibfield  {title} {\bibinfo
  {title} {{Thermal quasiparticle random-phase approximation with Skyrme
  interactions and supernova neutral-current neutrino-nucleus reactions}},\
  }\href {https://doi.org/10.1103/PhysRevC.94.015805} {\bibfield  {journal}
  {\bibinfo  {journal} {Physical Review C}\ }\textbf {\bibinfo {volume} {94}},\
  \bibinfo {pages} {015805} (\bibinfo {year} {2016}{\natexlab{a}})}\BibitemShut
  {NoStop}%
\bibitem [{\citenamefont {Dzhioev}\ \emph
  {et~al.}(2016{\natexlab{b}})\citenamefont {Dzhioev}, \citenamefont {Vdovin},\
  and\ \citenamefont {{Stoyanov Ch.}}}]{Dzhioev_PhAN79}%
  \BibitemOpen
  \bibfield  {author} {\bibinfo {author} {\bibfnamefont {A.~A.}\ \bibnamefont
  {Dzhioev}}, \bibinfo {author} {\bibfnamefont {A.~I.}\ \bibnamefont
  {Vdovin}},\ and\ \bibinfo {author} {\bibnamefont {{Stoyanov Ch.}}},\
  }\bibfield  {title} {\bibinfo {title} {{The Skyrme-TQRPA calculations of
  electron capture on hot nuclei in pre-supernova environment}},\ }\href
  {https://doi.org/10.1134/S1063778816060077} {\bibfield  {journal} {\bibinfo
  {journal} {Physics of Atomic Nuclei}\ }\textbf {\bibinfo {volume} {79}},\
  \bibinfo {pages} {1019} (\bibinfo {year} {2016}{\natexlab{b}})}\BibitemShut
  {NoStop}%
\bibitem [{\citenamefont {Dzhioev}\ \emph {et~al.}(2019)\citenamefont
  {Dzhioev}, \citenamefont {Vdovin},\ and\ \citenamefont {{Stoyanov
  Ch}}}]{Dzhioev_PRC100}%
  \BibitemOpen
  \bibfield  {author} {\bibinfo {author} {\bibfnamefont {A.~A.}\ \bibnamefont
  {Dzhioev}}, \bibinfo {author} {\bibfnamefont {A.~I.}\ \bibnamefont
  {Vdovin}},\ and\ \bibinfo {author} {\bibnamefont {{Stoyanov Ch}}},\
  }\bibfield  {title} {\bibinfo {title} {{Thermal quasiparticle random-phase
  approximation calculations of stellar electron capture rates with the Skyrme
  effective interaction}},\ }\href
  {https://doi.org/10.1103/PhysRevC.100.025801} {\bibfield  {journal} {\bibinfo
   {journal} {Physical Review C}\ }\textbf {\bibinfo {volume} {100}},\ \bibinfo
  {pages} {025801} (\bibinfo {year} {2019})}\BibitemShut {NoStop}%
\bibitem [{\citenamefont {Goriely}\ \emph {et~al.}(2013)\citenamefont
  {Goriely}, \citenamefont {Chamel},\ and\ \citenamefont
  {Pearson}}]{Goriely_PRC88}%
  \BibitemOpen
  \bibfield  {author} {\bibinfo {author} {\bibfnamefont {S.}~\bibnamefont
  {Goriely}}, \bibinfo {author} {\bibfnamefont {N.}~\bibnamefont {Chamel}},\
  and\ \bibinfo {author} {\bibfnamefont {J.~M.}\ \bibnamefont {Pearson}},\
  }\bibfield  {title} {\bibinfo {title} {{Hartree-Fock-Bogoliubov nuclear mass
  model with 0.50 MeV accuracy based on standard forms of Skyrme and pairing
  functionals}},\ }\href {https://doi.org/10.1103/PhysRevC.88.061302}
  {\bibfield  {journal} {\bibinfo  {journal} {Phys. Rev. C}\ }\textbf {\bibinfo
  {volume} {88}},\ \bibinfo {pages} {61302} (\bibinfo {year}
  {2013})}\BibitemShut {NoStop}%
\bibitem [{\citenamefont {Mustonen}\ and\ \citenamefont
  {Engel}(2016)}]{Mustonen_PRC93}%
  \BibitemOpen
  \bibfield  {author} {\bibinfo {author} {\bibfnamefont {M.~T.}\ \bibnamefont
  {Mustonen}}\ and\ \bibinfo {author} {\bibfnamefont {J.}~\bibnamefont
  {Engel}},\ }\bibfield  {title} {\bibinfo {title} {{Global description of
  $\beta^-$ decay in even-even nuclei with the axially-deformed Skyrme
  finite-amplitude method}},\ }\href
  {https://doi.org/10.1103/PhysRevC.93.014304} {\bibfield  {journal} {\bibinfo
  {journal} {Phys. Rev. C}\ }\textbf {\bibinfo {volume} {93}},\ \bibinfo
  {pages} {14304} (\bibinfo {year} {2016})}\BibitemShut {NoStop}%
\bibitem [{\citenamefont {Ney}\ \emph {et~al.}(2020)\citenamefont {Ney},
  \citenamefont {Engel}, \citenamefont {Li},\ and\ \citenamefont
  {Schunck}}]{Ney_PRC102}%
  \BibitemOpen
  \bibfield  {author} {\bibinfo {author} {\bibfnamefont {E.~M.}\ \bibnamefont
  {Ney}}, \bibinfo {author} {\bibfnamefont {J.}~\bibnamefont {Engel}}, \bibinfo
  {author} {\bibfnamefont {T.}~\bibnamefont {Li}},\ and\ \bibinfo {author}
  {\bibfnamefont {N.}~\bibnamefont {Schunck}},\ }\bibfield  {title} {\bibinfo
  {title} {{Global description of $\beta^-$ decay with the axially deformed
  Skyrme finite-amplitude method: Extension to odd-mass and odd-odd nuclei}},\
  }\href {https://doi.org/10.1103/PhysRevC.102.034326} {\bibfield  {journal}
  {\bibinfo  {journal} {Phys. Rev. C}\ }\textbf {\bibinfo {volume} {102}},\
  \bibinfo {pages} {34326} (\bibinfo {year} {2020})}\BibitemShut {NoStop}%
\bibitem [{\citenamefont {Vesely}\ \emph {et~al.}(2009)\citenamefont {Vesely},
  \citenamefont {Kvasil}, \citenamefont {Nesterenko}, \citenamefont {Kleinig},
  \citenamefont {Reinhard},\ and\ \citenamefont {Ponomarev}}]{Vesely_PRC80}%
  \BibitemOpen
  \bibfield  {author} {\bibinfo {author} {\bibfnamefont {P.}~\bibnamefont
  {Vesely}}, \bibinfo {author} {\bibfnamefont {J.}~\bibnamefont {Kvasil}},
  \bibinfo {author} {\bibfnamefont {V.~O.}\ \bibnamefont {Nesterenko}},
  \bibinfo {author} {\bibfnamefont {W.}~\bibnamefont {Kleinig}}, \bibinfo
  {author} {\bibfnamefont {P.-G.}\ \bibnamefont {Reinhard}},\ and\ \bibinfo
  {author} {\bibfnamefont {V.~Y.}\ \bibnamefont {Ponomarev}},\ }\bibfield
  {title} {\bibinfo {title} {{Skyrme random-phase-approximation description of
  spin-flip $M1$ giant resonance}},\ }\href
  {https://doi.org/10.1103/PhysRevC.80.031302} {\bibfield  {journal} {\bibinfo
  {journal} {Phys. Rev. C}\ }\textbf {\bibinfo {volume} {80}},\ \bibinfo
  {pages} {31302} (\bibinfo {year} {2009})}\BibitemShut {NoStop}%
\bibitem [{\citenamefont {Gambacurta}\ and\ \citenamefont
  {Grasso}(2016)}]{Gambacurta_EPJA52}%
  \BibitemOpen
  \bibfield  {author} {\bibinfo {author} {\bibfnamefont {D.}~\bibnamefont
  {Gambacurta}}\ and\ \bibinfo {author} {\bibfnamefont {M.}~\bibnamefont
  {Grasso}},\ }\bibfield  {title} {\bibinfo {title} {{Second RPA calculations
  with the Skyrme and Gogny interactions}},\ }\href
  {https://doi.org/10.1140/epja/i2016-16198-6} {\bibfield  {journal} {\bibinfo
  {journal} {Eur. Phys. J. A}\ }\textbf {\bibinfo {volume} {52}},\ \bibinfo
  {pages} {198} (\bibinfo {year} {2016})}\BibitemShut {NoStop}%
\bibitem [{\citenamefont {Tselyaev}\ \emph {et~al.}(2016)\citenamefont
  {Tselyaev}, \citenamefont {Lyutorovich}, \citenamefont {Speth}, \citenamefont
  {Krewald},\ and\ \citenamefont {Reinhard}}]{Tselyaev_PRC94}%
  \BibitemOpen
  \bibfield  {author} {\bibinfo {author} {\bibfnamefont {V.}~\bibnamefont
  {Tselyaev}}, \bibinfo {author} {\bibfnamefont {N.}~\bibnamefont
  {Lyutorovich}}, \bibinfo {author} {\bibfnamefont {J.}~\bibnamefont {Speth}},
  \bibinfo {author} {\bibfnamefont {S.}~\bibnamefont {Krewald}},\ and\ \bibinfo
  {author} {\bibfnamefont {P.-G.}\ \bibnamefont {Reinhard}},\ }\bibfield
  {title} {\bibinfo {title} {{Application of an extended random-phase
  approximation to giant resonances in light-, medium-, and heavy-mass
  nuclei}},\ }\href {https://doi.org/10.1103/PhysRevC.94.034306} {\bibfield
  {journal} {\bibinfo  {journal} {Phys. Rev. C}\ }\textbf {\bibinfo {volume}
  {94}},\ \bibinfo {pages} {34306} (\bibinfo {year} {2016})}\BibitemShut
  {NoStop}%
\bibitem [{\citenamefont {Roca-Maza}\ \emph {et~al.}(2012)\citenamefont
  {Roca-Maza}, \citenamefont {Col{\`{o}}},\ and\ \citenamefont
  {Sagawa}}]{RocaMaza_PRC86}%
  \BibitemOpen
  \bibfield  {author} {\bibinfo {author} {\bibfnamefont {X.}~\bibnamefont
  {Roca-Maza}}, \bibinfo {author} {\bibfnamefont {G.}~\bibnamefont
  {Col{\`{o}}}},\ and\ \bibinfo {author} {\bibfnamefont {H.}~\bibnamefont
  {Sagawa}},\ }\bibfield  {title} {\bibinfo {title} {{New Skyrme interaction
  with improved spin-isospin properties}},\ }\href
  {https://doi.org/10.1103/PhysRevC.86.031306} {\bibfield  {journal} {\bibinfo
  {journal} {Physical Review C}\ }\textbf {\bibinfo {volume} {86}},\ \bibinfo
  {pages} {031306} (\bibinfo {year} {2012})}\BibitemShut {NoStop}%
\bibitem [{\citenamefont {Wen}\ \emph {et~al.}(2014)\citenamefont {Wen},
  \citenamefont {Cao}, \citenamefont {Margueron},\ and\ \citenamefont
  {Sagawa}}]{Wen_PRC89}%
  \BibitemOpen
  \bibfield  {author} {\bibinfo {author} {\bibfnamefont {P.}~\bibnamefont
  {Wen}}, \bibinfo {author} {\bibfnamefont {L.-G.}\ \bibnamefont {Cao}},
  \bibinfo {author} {\bibfnamefont {J.}~\bibnamefont {Margueron}},\ and\
  \bibinfo {author} {\bibfnamefont {H.}~\bibnamefont {Sagawa}},\ }\bibfield
  {title} {\bibinfo {title} {{Spin-isospin response in finite nuclei from an
  extended Skyrme interaction}},\ }\href
  {https://doi.org/10.1103/PhysRevC.89.044311} {\bibfield  {journal} {\bibinfo
  {journal} {Phys. Rev. C}\ }\textbf {\bibinfo {volume} {89}},\ \bibinfo
  {pages} {44311} (\bibinfo {year} {2014})}\BibitemShut {NoStop}%
\bibitem [{\citenamefont {Sagawa}\ and\ \citenamefont
  {Bertsch}(1984)}]{Sagawa_PLB146}%
  \BibitemOpen
  \bibfield  {author} {\bibinfo {author} {\bibfnamefont {H.}~\bibnamefont
  {Sagawa}}\ and\ \bibinfo {author} {\bibfnamefont {G.~F.}\ \bibnamefont
  {Bertsch}},\ }\bibfield  {title} {\bibinfo {title} {{Self-consistent
  calculations of finite temperature nuclear response function}},\ }\href
  {https://doi.org/https://doi.org/10.1016/0370-2693(84)91004-9} {\bibfield
  {journal} {\bibinfo  {journal} {Physics Letters B}\ }\textbf {\bibinfo
  {volume} {146}},\ \bibinfo {pages} {138} (\bibinfo {year}
  {1984})}\BibitemShut {NoStop}%
\bibitem [{\citenamefont {Khan}\ \emph {et~al.}(2004)\citenamefont {Khan},
  \citenamefont {{Van Giai}},\ and\ \citenamefont {Grasso}}]{Khan_NPA2004}%
  \BibitemOpen
  \bibfield  {author} {\bibinfo {author} {\bibfnamefont {E.}~\bibnamefont
  {Khan}}, \bibinfo {author} {\bibfnamefont {N.}~\bibnamefont {{Van Giai}}},\
  and\ \bibinfo {author} {\bibfnamefont {M.}~\bibnamefont {Grasso}},\
  }\bibfield  {title} {\bibinfo {title} {{Collective motions in hot exotic
  nuclei: the finite temperature continuum QRPA}},\ }\href
  {https://doi.org/https://doi.org/10.1016/j.nuclphysa.2003.11.042} {\bibfield
  {journal} {\bibinfo  {journal} {Nuclear Physics A}\ }\textbf {\bibinfo
  {volume} {731}},\ \bibinfo {pages} {311} (\bibinfo {year}
  {2004})}\BibitemShut {NoStop}%
\bibitem [{\citenamefont {Y{\"{u}}ksel}\ \emph {et~al.}(2017)\citenamefont
  {Y{\"{u}}ksel}, \citenamefont {Col{\`{o}}}, \citenamefont {Khan},
  \citenamefont {Niu},\ and\ \citenamefont {Bozkurt}}]{Yuksel_PRC96}%
  \BibitemOpen
  \bibfield  {author} {\bibinfo {author} {\bibfnamefont {E.}~\bibnamefont
  {Y{\"{u}}ksel}}, \bibinfo {author} {\bibfnamefont {G.}~\bibnamefont
  {Col{\`{o}}}}, \bibinfo {author} {\bibfnamefont {E.}~\bibnamefont {Khan}},
  \bibinfo {author} {\bibfnamefont {Y.~F.}\ \bibnamefont {Niu}},\ and\ \bibinfo
  {author} {\bibfnamefont {K.}~\bibnamefont {Bozkurt}},\ }\bibfield  {title}
  {\bibinfo {title} {{Multipole excitations in hot nuclei within the finite
  temperature quasiparticle random phase approximation framework}},\ }\href
  {https://doi.org/10.1103/PhysRevC.96.024303} {\bibfield  {journal} {\bibinfo
  {journal} {Physical Review C}\ }\textbf {\bibinfo {volume} {96}},\ \bibinfo
  {pages} {024303} (\bibinfo {year} {2017})}\BibitemShut {NoStop}%
\bibitem [{\citenamefont {Y{\"{u}}ksel}\ \emph {et~al.}(2019)\citenamefont
  {Y{\"{u}}ksel}, \citenamefont {Col{\`{o}}}, \citenamefont {Khan},\ and\
  \citenamefont {Niu}}]{Yuksel_EPJA55}%
  \BibitemOpen
  \bibfield  {author} {\bibinfo {author} {\bibfnamefont {E.}~\bibnamefont
  {Y{\"{u}}ksel}}, \bibinfo {author} {\bibfnamefont {G.}~\bibnamefont
  {Col{\`{o}}}}, \bibinfo {author} {\bibfnamefont {E.}~\bibnamefont {Khan}},\
  and\ \bibinfo {author} {\bibfnamefont {Y.~F.}\ \bibnamefont {Niu}},\
  }\bibfield  {title} {\bibinfo {title} {{Nuclear excitations within
  microscopic EDF approaches: pairing and temperature effects on the dipole
  response}},\ }\href {https://doi.org/10.1140/epja/i2019-12918-8} {\bibfield
  {journal} {\bibinfo  {journal} {The European Physical Journal A}\ }\textbf
  {\bibinfo {volume} {55}},\ \bibinfo {pages} {230} (\bibinfo {year}
  {2019})}\BibitemShut {NoStop}%
\bibitem [{\citenamefont {Skyrme}(1956)}]{Skyrme_PhylMag1}%
  \BibitemOpen
  \bibfield  {author} {\bibinfo {author} {\bibfnamefont {T.~H.~R.}\
  \bibnamefont {Skyrme}},\ }\bibfield  {title} {\bibinfo {title} {{CVII. The
  nuclear surface}},\ }\href {https://doi.org/10.1080/14786435608238186}
  {\bibfield  {journal} {\bibinfo  {journal} {Philosophical Magazine}\ }\textbf
  {\bibinfo {volume} {1}},\ \bibinfo {pages} {1043} (\bibinfo {year}
  {1956})}\BibitemShut {NoStop}%
\bibitem [{\citenamefont {Skyrme}(1958)}]{Skyrme_NuclPhys9}%
  \BibitemOpen
  \bibfield  {author} {\bibinfo {author} {\bibfnamefont {T.~H.~R.}\
  \bibnamefont {Skyrme}},\ }\bibfield  {title} {\bibinfo {title} {{The
  effective nuclear potential}},\ }\href
  {https://doi.org/10.1016/0029-5582(58)90345-6} {\bibfield  {journal}
  {\bibinfo  {journal} {Nuclear Physics}\ }\textbf {\bibinfo {volume} {9}},\
  \bibinfo {pages} {615} (\bibinfo {year} {1958})}\BibitemShut {NoStop}%
\bibitem [{\citenamefont {Vautherin}\ and\ \citenamefont
  {Brink}(1970)}]{Vautherin_PLB32}%
  \BibitemOpen
  \bibfield  {author} {\bibinfo {author} {\bibfnamefont {D.}~\bibnamefont
  {Vautherin}}\ and\ \bibinfo {author} {\bibfnamefont {D.~M.}\ \bibnamefont
  {Brink}},\ }\bibfield  {title} {\bibinfo {title} {{Hartree-Fock calculations
  with Skyrme's interaction}},\ }\href
  {https://doi.org/https://doi.org/10.1016/0370-2693(70)90458-2} {\bibfield
  {journal} {\bibinfo  {journal} {Physics Letters B}\ }\textbf {\bibinfo
  {volume} {32}},\ \bibinfo {pages} {149} (\bibinfo {year} {1970})}\BibitemShut
  {NoStop}%
\bibitem [{\citenamefont {Vautherin}\ and\ \citenamefont
  {Brink}(1972)}]{Vautherin_PRC5}%
  \BibitemOpen
  \bibfield  {author} {\bibinfo {author} {\bibfnamefont {D.}~\bibnamefont
  {Vautherin}}\ and\ \bibinfo {author} {\bibfnamefont {D.~M.}\ \bibnamefont
  {Brink}},\ }\bibfield  {title} {\bibinfo {title} {{Hartree-Fock calculations
  with Skyrme's interaction. I. Spherical muclei}},\ }\href@noop {} {\bibfield
  {journal} {\bibinfo  {journal} {Phys. Rev. C}\ }\textbf {\bibinfo {volume}
  {5}},\ \bibinfo {pages} {626} (\bibinfo {year} {1972})}\BibitemShut {NoStop}%
\bibitem [{\citenamefont {Bender}\ \emph {et~al.}(2003)\citenamefont {Bender},
  \citenamefont {Heenen},\ and\ \citenamefont
  {Reinhard}}]{Bender_RevModPhys75}%
  \BibitemOpen
  \bibfield  {author} {\bibinfo {author} {\bibfnamefont {M.}~\bibnamefont
  {Bender}}, \bibinfo {author} {\bibfnamefont {P.-H.}\ \bibnamefont {Heenen}},\
  and\ \bibinfo {author} {\bibfnamefont {P.-G.}\ \bibnamefont {Reinhard}},\
  }\bibfield  {title} {\bibinfo {title} {{Self-consistent mean-field models for
  nuclear structure}},\ }\href {https://doi.org/10.1103/RevModPhys.75.121}
  {\bibfield  {journal} {\bibinfo  {journal} {Rev. Mod. Phys.}\ }\textbf
  {\bibinfo {volume} {75}},\ \bibinfo {pages} {121} (\bibinfo {year}
  {2003})}\BibitemShut {NoStop}%
\bibitem [{\citenamefont {Stone}\ and\ \citenamefont
  {Reinhard}(2007)}]{Stone_PPNP58}%
  \BibitemOpen
  \bibfield  {author} {\bibinfo {author} {\bibfnamefont {J.~R.}\ \bibnamefont
  {Stone}}\ and\ \bibinfo {author} {\bibfnamefont {P.-G.}\ \bibnamefont
  {Reinhard}},\ }\bibfield  {title} {\bibinfo {title} {{The Skyrme interaction
  in finite nuclei and nuclear matter}},\ }\href
  {https://doi.org/10.1016/J.PPNP.2006.07.001} {\bibfield  {journal} {\bibinfo
  {journal} {Progress in Particle and Nuclear Physics}\ }\textbf {\bibinfo
  {volume} {58}},\ \bibinfo {pages} {587} (\bibinfo {year} {2007})}\BibitemShut
  {NoStop}%
\bibitem [{\citenamefont {Dutra}\ \emph {et~al.}(2012)\citenamefont {Dutra},
  \citenamefont {Louren{\c{c}}o}, \citenamefont {{S{\'{a}} Martins}},
  \citenamefont {Delfino}, \citenamefont {Stone},\ and\ \citenamefont
  {Stevenson}}]{Dutra_PRC85}%
  \BibitemOpen
  \bibfield  {author} {\bibinfo {author} {\bibfnamefont {M.}~\bibnamefont
  {Dutra}}, \bibinfo {author} {\bibfnamefont {O.}~\bibnamefont
  {Louren{\c{c}}o}}, \bibinfo {author} {\bibfnamefont {J.~S.}\ \bibnamefont
  {{S{\'{a}} Martins}}}, \bibinfo {author} {\bibfnamefont {A.}~\bibnamefont
  {Delfino}}, \bibinfo {author} {\bibfnamefont {J.~R.}\ \bibnamefont {Stone}},\
  and\ \bibinfo {author} {\bibfnamefont {P.~D.}\ \bibnamefont {Stevenson}},\
  }\bibfield  {title} {\bibinfo {title} {{Skyrme interaction and nuclear matter
  constraints}},\ }\href {https://doi.org/10.1103/PhysRevC.85.035201}
  {\bibfield  {journal} {\bibinfo  {journal} {Physical Review C}\ }\textbf
  {\bibinfo {volume} {85}},\ \bibinfo {pages} {035201} (\bibinfo {year}
  {2012})}\BibitemShut {NoStop}%
\bibitem [{\citenamefont {Chabanat}\ \emph {et~al.}(1998)\citenamefont
  {Chabanat}, \citenamefont {Bonche}, \citenamefont {Haensel}, \citenamefont
  {Meyer},\ and\ \citenamefont {Schaeffer}}]{Chabanat_NPA635}%
  \BibitemOpen
  \bibfield  {author} {\bibinfo {author} {\bibfnamefont {E.}~\bibnamefont
  {Chabanat}}, \bibinfo {author} {\bibfnamefont {P.}~\bibnamefont {Bonche}},
  \bibinfo {author} {\bibfnamefont {P.}~\bibnamefont {Haensel}}, \bibinfo
  {author} {\bibfnamefont {J.}~\bibnamefont {Meyer}},\ and\ \bibinfo {author}
  {\bibfnamefont {R.}~\bibnamefont {Schaeffer}},\ }\bibfield  {title} {\bibinfo
  {title} {{A Skyrme parametrization from subnuclear to neutron star densities
  Part II. Nuclei far from stabilities}},\ }\href
  {https://doi.org/http://dx.doi.org/10.1016/S0375-9474(98)00180-8} {\bibfield
  {journal} {\bibinfo  {journal} {Nuclear Physics A}\ }\textbf {\bibinfo
  {volume} {635}},\ \bibinfo {pages} {231} (\bibinfo {year}
  {1998})}\BibitemShut {NoStop}%
\bibitem [{\citenamefont {Giai}\ and\ \citenamefont
  {Sagawa}(1981)}]{Giai_PLB379}%
  \BibitemOpen
  \bibfield  {author} {\bibinfo {author} {\bibfnamefont {N.~V.}\ \bibnamefont
  {Giai}}\ and\ \bibinfo {author} {\bibfnamefont {H.}~\bibnamefont {Sagawa}},\
  }\bibfield  {title} {\bibinfo {title} {{Spin-isospin and pairing properties
  of modified Skyrme interactions}},\ }\href
  {https://doi.org/http://dx.doi.org/10.1016/0370-2693(81)90646-8} {\bibfield
  {journal} {\bibinfo  {journal} {Physics Letters B}\ }\textbf {\bibinfo
  {volume} {106}},\ \bibinfo {pages} {379} (\bibinfo {year}
  {1981})}\BibitemShut {NoStop}%
\bibitem [{\citenamefont {Bartel}\ \emph {et~al.}(1982)\citenamefont {Bartel},
  \citenamefont {Quentin}, \citenamefont {Brack}, \citenamefont {Guet},\ and\
  \citenamefont {H{\aa}kansson}}]{Bartel_NPA386}%
  \BibitemOpen
  \bibfield  {author} {\bibinfo {author} {\bibfnamefont {J.}~\bibnamefont
  {Bartel}}, \bibinfo {author} {\bibfnamefont {P.}~\bibnamefont {Quentin}},
  \bibinfo {author} {\bibfnamefont {M.}~\bibnamefont {Brack}}, \bibinfo
  {author} {\bibfnamefont {C.}~\bibnamefont {Guet}},\ and\ \bibinfo {author}
  {\bibfnamefont {H.-B.}\ \bibnamefont {H{\aa}kansson}},\ }\bibfield  {title}
  {\bibinfo {title} {{Towards a better parametrisation of Skyrme-like effective
  forces: A critical study of the SkM force}},\ }\href
  {https://doi.org/http://dx.doi.org/10.1016/0375-9474(82)90403-1} {\bibfield
  {journal} {\bibinfo  {journal} {Nuclear Physics A}\ }\textbf {\bibinfo
  {volume} {386}},\ \bibinfo {pages} {79} (\bibinfo {year} {1982})}\BibitemShut
  {NoStop}%
\bibitem [{\citenamefont {Reinhard}\ \emph {et~al.}(1999)\citenamefont
  {Reinhard}, \citenamefont {Dean}, \citenamefont {Nazarewicz}, \citenamefont
  {Dobaczewski}, \citenamefont {Maruhn},\ and\ \citenamefont
  {Strayer}}]{Reinhard_PRC60}%
  \BibitemOpen
  \bibfield  {author} {\bibinfo {author} {\bibfnamefont {P.-G.}\ \bibnamefont
  {Reinhard}}, \bibinfo {author} {\bibfnamefont {D.~J.}\ \bibnamefont {Dean}},
  \bibinfo {author} {\bibfnamefont {W.}~\bibnamefont {Nazarewicz}}, \bibinfo
  {author} {\bibfnamefont {J.}~\bibnamefont {Dobaczewski}}, \bibinfo {author}
  {\bibfnamefont {J.~A.}\ \bibnamefont {Maruhn}},\ and\ \bibinfo {author}
  {\bibfnamefont {M.~R.}\ \bibnamefont {Strayer}},\ }\bibfield  {title}
  {\bibinfo {title} {{Shape coexistence and the effective nucleon-nucleon
  interaction}},\ }\href {https://doi.org/10.1103/PhysRevC.60.014316}
  {\bibfield  {journal} {\bibinfo  {journal} {Physical Review C}\ }\textbf
  {\bibinfo {volume} {60}},\ \bibinfo {pages} {014316} (\bibinfo {year}
  {1999})}\BibitemShut {NoStop}%
\bibitem [{\citenamefont {Col{\`{o}}}\ \emph {et~al.}(2013)\citenamefont
  {Col{\`{o}}}, \citenamefont {Cao}, \citenamefont {{Van Giai}},\ and\
  \citenamefont {Capelli}}]{Colo_CPhC184}%
  \BibitemOpen
  \bibfield  {author} {\bibinfo {author} {\bibfnamefont {G.}~\bibnamefont
  {Col{\`{o}}}}, \bibinfo {author} {\bibfnamefont {L.}~\bibnamefont {Cao}},
  \bibinfo {author} {\bibfnamefont {N.}~\bibnamefont {{Van Giai}}},\ and\
  \bibinfo {author} {\bibfnamefont {L.}~\bibnamefont {Capelli}},\ }\bibfield
  {title} {\bibinfo {title} {{Self-consistent RPA calculations with Skyrme-type
  interactions: The skyrme\_rpa program}},\ }\href
  {https://doi.org/10.1016/J.CPC.2012.07.016} {\bibfield  {journal} {\bibinfo
  {journal} {Computer Physics Communications}\ }\textbf {\bibinfo {volume}
  {184}},\ \bibinfo {pages} {142} (\bibinfo {year} {2013})}\BibitemShut
  {NoStop}%
\bibitem [{\citenamefont {Giai}\ \emph {et~al.}(1998)\citenamefont {Giai},
  \citenamefont {{Stoyanov Ch.}},\ and\ \citenamefont {Voronov}}]{Giai_PRC57}%
  \BibitemOpen
  \bibfield  {author} {\bibinfo {author} {\bibfnamefont {N.~V.}\ \bibnamefont
  {Giai}}, \bibinfo {author} {\bibnamefont {{Stoyanov Ch.}}},\ and\ \bibinfo
  {author} {\bibfnamefont {V.~V.}\ \bibnamefont {Voronov}},\ }\bibfield
  {title} {\bibinfo {title} {{Finite rank approximation for random phase
  approximation calculations with Skyrme interactions: An application to Ar
  isotopes}},\ }\href {https://doi.org/10.1103/PhysRevC.57.1204} {\bibfield
  {journal} {\bibinfo  {journal} {Phys. Rev. C}\ }\textbf {\bibinfo {volume}
  {57}},\ \bibinfo {pages} {1204} (\bibinfo {year} {1998})}\BibitemShut
  {NoStop}%
\bibitem [{\citenamefont {Severyukhin}\ \emph {et~al.}(2002)\citenamefont
  {Severyukhin}, \citenamefont {{Stoyanov Ch.}}, \citenamefont {Voronov},\ and\
  \citenamefont {Giai}}]{Sever_PRC66}%
  \BibitemOpen
  \bibfield  {author} {\bibinfo {author} {\bibfnamefont {A.~P.}\ \bibnamefont
  {Severyukhin}}, \bibinfo {author} {\bibnamefont {{Stoyanov Ch.}}}, \bibinfo
  {author} {\bibfnamefont {V.~V.}\ \bibnamefont {Voronov}},\ and\ \bibinfo
  {author} {\bibfnamefont {N.~V.}\ \bibnamefont {Giai}},\ }\bibfield  {title}
  {\bibinfo {title} {{Quasiparticle random phase approximation with finite rank
  approximation for Skyrme interactions}},\ }\href
  {https://doi.org/10.1103/PhysRevC.66.034304} {\bibfield  {journal} {\bibinfo
  {journal} {Phys. Rev. C}\ }\textbf {\bibinfo {volume} {66}},\ \bibinfo
  {pages} {34304} (\bibinfo {year} {2002})}\BibitemShut {NoStop}%
\bibitem [{\citenamefont {Bertsch}\ and\ \citenamefont
  {Tsai}(1975)}]{Bertsch_PhRep18}%
  \BibitemOpen
  \bibfield  {author} {\bibinfo {author} {\bibfnamefont {G.~F.}\ \bibnamefont
  {Bertsch}}\ and\ \bibinfo {author} {\bibfnamefont {S.~F.}\ \bibnamefont
  {Tsai}},\ }\bibfield  {title} {\bibinfo {title} {{A study of the nuclear
  response function}},\ }\href
  {https://doi.org/http://dx.doi.org/10.1016/0370-1573(75)90003-4} {\bibfield
  {journal} {\bibinfo  {journal} {Physics Reports}\ }\textbf {\bibinfo {volume}
  {18}},\ \bibinfo {pages} {125} (\bibinfo {year} {1975})}\BibitemShut
  {NoStop}%
\bibitem [{\citenamefont {Krewald}\ \emph {et~al.}(1977)\citenamefont
  {Krewald}, \citenamefont {Klemt}, \citenamefont {Speth},\ and\ \citenamefont
  {Faessler}}]{Krewald_NPA281}%
  \BibitemOpen
  \bibfield  {author} {\bibinfo {author} {\bibfnamefont {S.}~\bibnamefont
  {Krewald}}, \bibinfo {author} {\bibfnamefont {V.}~\bibnamefont {Klemt}},
  \bibinfo {author} {\bibfnamefont {J.}~\bibnamefont {Speth}},\ and\ \bibinfo
  {author} {\bibfnamefont {A.}~\bibnamefont {Faessler}},\ }\bibfield  {title}
  {\bibinfo {title} {{On the use of Skyrme forces in self-consistent RPA
  calculations}},\ }\href
  {https://doi.org/https://doi.org/10.1016/0375-9474(77)90019-7} {\bibfield
  {journal} {\bibinfo  {journal} {Nuclear Physics A}\ }\textbf {\bibinfo
  {volume} {281}},\ \bibinfo {pages} {166} (\bibinfo {year}
  {1977})}\BibitemShut {NoStop}%
\bibitem [{\citenamefont {Severyukhin}\ \emph {et~al.}(2011)\citenamefont
  {Severyukhin}, \citenamefont {Voronov},\ and\ \citenamefont
  {Giai}}]{Sever_JPhConf267}%
  \BibitemOpen
  \bibfield  {author} {\bibinfo {author} {\bibfnamefont {A.~P.}\ \bibnamefont
  {Severyukhin}}, \bibinfo {author} {\bibfnamefont {V.~V.}\ \bibnamefont
  {Voronov}},\ and\ \bibinfo {author} {\bibfnamefont {N.~V.}\ \bibnamefont
  {Giai}},\ }\bibfield  {title} {\bibinfo {title} {{A separable approximation
  for Skyrme interactions and charge-exchange excitations}},\ }\href
  {https://doi.org/10.1088/1742-6596/267/1/012025} {\bibfield  {journal}
  {\bibinfo  {journal} {Journal of Physics: Conference Series}\ }\textbf
  {\bibinfo {volume} {267}},\ \bibinfo {pages} {012025} (\bibinfo {year}
  {2011})}\BibitemShut {NoStop}%
\bibitem [{\citenamefont {Sampaio}\ \emph {et~al.}(2002)\citenamefont
  {Sampaio}, \citenamefont {Langanke}, \citenamefont {Mart\'{\i}nez-Pinedo},\
  and\ \citenamefont {Dean}}]{Sampaio_PLB529}%
  \BibitemOpen
  \bibfield  {author} {\bibinfo {author} {\bibfnamefont {J.~M.}\ \bibnamefont
  {Sampaio}}, \bibinfo {author} {\bibfnamefont {K.}~\bibnamefont {Langanke}},
  \bibinfo {author} {\bibfnamefont {G.}~\bibnamefont {Mart\'{\i}nez-Pinedo}},\
  and\ \bibinfo {author} {\bibfnamefont {D.~J.}\ \bibnamefont {Dean}},\
  }\bibfield  {title} {\bibinfo {title} {{Neutral-current neutrino reactions in
  the supernova environment}},\ }\href
  {https://doi.org/http://dx.doi.org/10.1016/S0370-2693(01)01502-7} {\bibfield
  {journal} {\bibinfo  {journal} {Physics Letters B}\ }\textbf {\bibinfo
  {volume} {529}},\ \bibinfo {pages} {19} (\bibinfo {year} {2002})}\BibitemShut
  {NoStop}%
\bibitem [{\citenamefont {Junde}\ \emph {et~al.}(2011)\citenamefont {Junde},
  \citenamefont {Su},\ and\ \citenamefont {Dong}}]{Junde_NDSh112}%
  \BibitemOpen
  \bibfield  {author} {\bibinfo {author} {\bibfnamefont {H.}~\bibnamefont
  {Junde}}, \bibinfo {author} {\bibfnamefont {H.}~\bibnamefont {Su}},\ and\
  \bibinfo {author} {\bibfnamefont {Y.}~\bibnamefont {Dong}},\ }\bibfield
  {title} {\bibinfo {title} {{Nuclear Data Sheets for $A=56$}},\ }\href
  {https://doi.org/10.1016/J.NDS.2011.04.004} {\bibfield  {journal} {\bibinfo
  {journal} {Nuclear Data Sheets}\ }\textbf {\bibinfo {volume} {112}},\
  \bibinfo {pages} {1513} (\bibinfo {year} {2011})}\BibitemShut {NoStop}%
\bibitem [{\citenamefont {Dzhioev}\ \emph
  {et~al.}(2011{\natexlab{a}})\citenamefont {Dzhioev}, \citenamefont {Vdovin},
  \citenamefont {{V. Yu. Ponomarev}},\ and\ \citenamefont
  {Wambach}}]{Dzhioev_PhAN74_ru}%
  \BibitemOpen
  \bibfield  {author} {\bibinfo {author} {\bibfnamefont {A.~A.}\ \bibnamefont
  {Dzhioev}}, \bibinfo {author} {\bibfnamefont {A.~I.}\ \bibnamefont {Vdovin}},
  \bibinfo {author} {\bibnamefont {{V. Yu. Ponomarev}}},\ and\ \bibinfo
  {author} {\bibfnamefont {J.}~\bibnamefont {Wambach}},\ }\bibfield  {title}
  {\bibinfo {title} {Thermal effects on neutrino-nucleus inelastic scattering
  in stellar environments},\ }\href
  {https://link.springer.com/article/10.1134/S1063778811080059} {\bibfield
  {journal} {\bibinfo  {journal} {Phys. Atom. Nuclei}\ }\textbf {\bibinfo
  {volume} {74}},\ \bibinfo {pages} {1162} (\bibinfo {year}
  {2011}{\natexlab{a}})}\BibitemShut {NoStop}%
\bibitem [{\citenamefont {Dzhioev}(2008)}]{Dzhioev_AYSS2008}%
  \BibitemOpen
  \bibfield  {author} {\bibinfo {author} {\bibfnamefont {A.~A.}\ \bibnamefont
  {Dzhioev}},\ }\bibfield  {title} {\bibinfo {title} {Gamow-{T}eller
  transitions in hot nuclei and astrophysical applications},\ }in\ \href@noop
  {} {\emph {\bibinfo {booktitle} {Proceedings of the Twelfth Scientific
  Conference of JINR's Young Scientists and Specialists}}}\ (\bibinfo
  {publisher} {Dubna},\ \bibinfo {year} {2008})\ pp.\ \bibinfo {pages}
  {114--117},\ \bibinfo {note} {[in Rusian].}\BibitemShut {Stop}%
\bibitem [{\citenamefont {Dzhioev}\ \emph
  {et~al.}(2011{\natexlab{b}})\citenamefont {Dzhioev}, \citenamefont {Vdovin},
  \citenamefont {Ponomarev}, \citenamefont {Wambach}, \citenamefont
  {Langanke},\ and\ \citenamefont {Martinez-Pinedo}}]{Dzhioev_PrSc100}%
  \BibitemOpen
  \bibfield  {author} {\bibinfo {author} {\bibfnamefont {A.~A.}\ \bibnamefont
  {Dzhioev}}, \bibinfo {author} {\bibfnamefont {A.~I.}\ \bibnamefont {Vdovin}},
  \bibinfo {author} {\bibfnamefont {V.~Y.}\ \bibnamefont {Ponomarev}}, \bibinfo
  {author} {\bibfnamefont {J.}~\bibnamefont {Wambach}}, \bibinfo {author}
  {\bibfnamefont {K.}~\bibnamefont {Langanke}},\ and\ \bibinfo {author}
  {\bibfnamefont {G.}~\bibnamefont {Martinez-Pinedo}},\ }\bibfield  {title}
  {\bibinfo {title} {{Gamow-Teller strength distributions at finite temperature
  and electron capture in stellar environments}},\ }in\ \href
  {https://doi.org/10.22323/1.100.0028} {\emph {\bibinfo {booktitle}
  {Proceedings of 11th Symposium on Nuclei in the Cosmos {\textemdash} PoS(NIC
  XI)}}},\ Vol.\ \bibinfo {volume} {100}\ (\bibinfo {year} {2011})\ p.~\bibinfo
  {pages} {28}\BibitemShut {NoStop}%
\bibitem [{\citenamefont {Vdovin}\ \emph {et~al.}(2007)\citenamefont {Vdovin},
  \citenamefont {Dzhioev}, \citenamefont {Ponomarev},\ and\ \citenamefont
  {Wambach}}]{Vdovin_NuclTheor26}%
  \BibitemOpen
  \bibfield  {author} {\bibinfo {author} {\bibfnamefont {A.~I.}\ \bibnamefont
  {Vdovin}}, \bibinfo {author} {\bibfnamefont {A.~A.}\ \bibnamefont {Dzhioev}},
  \bibinfo {author} {\bibfnamefont {V.~Y.}\ \bibnamefont {Ponomarev}},\ and\
  \bibinfo {author} {\bibfnamefont {J.}~\bibnamefont {Wambach}},\ }\bibfield
  {title} {\bibinfo {title} {{Gamow-Teller Transitions in hot nuclei}},\ }\href
  {http://inis.iaea.org/search/search.aspx?orig_q=RN:48029039} {\bibfield
  {journal} {\bibinfo  {journal} {Nuclear Theory}\ }\textbf {\bibinfo {volume}
  {26}},\ \bibinfo {pages} {23} (\bibinfo {year} {2007})}\BibitemShut {NoStop}%
\bibitem [{\citenamefont {Vdovin}\ \emph {et~al.}(2009)\citenamefont {Vdovin},
  \citenamefont {Dzhioev}, \citenamefont {Ponomarev},\ and\ \citenamefont
  {Wambach}}]{Vdovin2009}%
  \BibitemOpen
  \bibfield  {author} {\bibinfo {author} {\bibfnamefont {A.~I.}\ \bibnamefont
  {Vdovin}}, \bibinfo {author} {\bibfnamefont {A.~A.}\ \bibnamefont {Dzhioev}},
  \bibinfo {author} {\bibfnamefont {V.~Y.}\ \bibnamefont {Ponomarev}},\ and\
  \bibinfo {author} {\bibfnamefont {J.}~\bibnamefont {Wambach}},\ }\bibfield
  {title} {\bibinfo {title} {{Beta-decay and electron capture rates for hot
  nuclei}},\ }in\ \href@noop {} {\emph {\bibinfo {booktitle} {The 2nd
  International Conference on Current Problems in Nuclear Physics and Atomic
  Energy (NPAE-Kyiv 2008)}}}\ (\bibinfo {year} {2009})\ pp.\ \bibinfo {pages}
  {87--95}\BibitemShut {NoStop}%
\bibitem [{\citenamefont {Dzhioev}\ \emph
  {et~al.}(2009{\natexlab{a}})\citenamefont {Dzhioev}, \citenamefont {Vdovin},
  \citenamefont {Ponomarev},\ and\ \citenamefont {Wambach}}]{Dzhioev_BgNSTr13}%
  \BibitemOpen
  \bibfield  {author} {\bibinfo {author} {\bibfnamefont {A.~A.}\ \bibnamefont
  {Dzhioev}}, \bibinfo {author} {\bibfnamefont {A.~I.}\ \bibnamefont {Vdovin}},
  \bibinfo {author} {\bibfnamefont {V.~Y.}\ \bibnamefont {Ponomarev}},\ and\
  \bibinfo {author} {\bibfnamefont {J.}~\bibnamefont {Wambach}},\ }\bibfield
  {title} {\bibinfo {title} {{Gamow-Teller transitions in hot nuclei and
  astrophysical applications}},\ }\href
  {https://bgns-transactions.org/journals/volume-13-1/} {\bibfield  {journal}
  {\bibinfo  {journal} {BgNS Transactions}\ }\textbf {\bibinfo {volume} {13}},\
  \bibinfo {pages} {47} (\bibinfo {year} {2009}{\natexlab{a}})}\BibitemShut
  {NoStop}%
\bibitem [{\citenamefont {Severyukhin}\ \emph {et~al.}(2003)\citenamefont
  {Severyukhin}, \citenamefont {Voronov}, \citenamefont {{Stoyanov Ch.}},\ and\
  \citenamefont {Giai}}]{Severyukhin_NPA722}%
  \BibitemOpen
  \bibfield  {author} {\bibinfo {author} {\bibfnamefont {A.~P.}\ \bibnamefont
  {Severyukhin}}, \bibinfo {author} {\bibfnamefont {V.~V.}\ \bibnamefont
  {Voronov}}, \bibinfo {author} {\bibnamefont {{Stoyanov Ch.}}},\ and\ \bibinfo
  {author} {\bibfnamefont {N.~V.}\ \bibnamefont {Giai}},\ }\bibfield  {title}
  {\bibinfo {title} {{Nuclear structure calculations with a separable
  approximation for Skyrme interactions}},\ }\href
  {https://doi.org/https://doi.org/10.1016/S0375-9474(03)01347-2} {\bibfield
  {journal} {\bibinfo  {journal} {Nuclear Physics A}\ }\textbf {\bibinfo
  {volume} {722}},\ \bibinfo {pages} {C123} (\bibinfo {year}
  {2003})}\BibitemShut {NoStop}%
\bibitem [{\citenamefont {Fuller}(1982)}]{Fuller_APJ252_2}%
  \BibitemOpen
  \bibfield  {author} {\bibinfo {author} {\bibfnamefont {G.}~\bibnamefont
  {Fuller}},\ }\bibfield  {title} {\bibinfo {title} {{Neutron shell blocking of
  electron capture during gravitational collapse}},\ }\href
  {https://doi.org/10.1086/159598} {\bibfield  {journal} {\bibinfo  {journal}
  {Astrophysical Journal}\ }\textbf {\bibinfo {volume} {252}},\ \bibinfo
  {pages} {741} (\bibinfo {year} {1982})}\BibitemShut {NoStop}%
\bibitem [{\citenamefont {Bruenn}(1985)}]{Bruenn_ApJS58}%
  \BibitemOpen
  \bibfield  {author} {\bibinfo {author} {\bibfnamefont {S.~W.}\ \bibnamefont
  {Bruenn}},\ }\bibfield  {title} {\bibinfo {title} {{Stellar core collapse -
  Numerical model and infall epoch}},\ }\href {https://doi.org/10.1086/191056}
  {\bibfield  {journal} {\bibinfo  {journal} {Astrophysical Journal Supplement
  Series}\ }\textbf {\bibinfo {volume} {58}},\ \bibinfo {pages} {771} (\bibinfo
  {year} {1985})}\BibitemShut {NoStop}%
\bibitem [{\citenamefont
  {Mart{\'{i}}nez-Pinedo}(2008)}]{MartinezPinedo_EPJST156}%
  \BibitemOpen
  \bibfield  {author} {\bibinfo {author} {\bibfnamefont {G.}~\bibnamefont
  {Mart{\'{i}}nez-Pinedo}},\ }\bibfield  {title} {\bibinfo {title} {{Selected
  topics in nuclear astrophysics}},\ }\href
  {https://doi.org/10.1140/epjst/e2008-00611-5} {\bibfield  {journal} {\bibinfo
   {journal} {The European Physical Journal Special Topics}\ }\textbf {\bibinfo
  {volume} {156}},\ \bibinfo {pages} {123} (\bibinfo {year}
  {2008})}\BibitemShut {NoStop}%
\bibitem [{\citenamefont {Cooperstein}\ and\ \citenamefont
  {Wambach}(1984)}]{Cooperstein_NPA420}%
  \BibitemOpen
  \bibfield  {author} {\bibinfo {author} {\bibfnamefont {J.}~\bibnamefont
  {Cooperstein}}\ and\ \bibinfo {author} {\bibfnamefont {J.}~\bibnamefont
  {Wambach}},\ }\bibfield  {title} {\bibinfo {title} {{Electron capture in
  stellar collapse}},\ }\href
  {https://doi.org/http://dx.doi.org/10.1016/0375-9474(84)90673-0} {\bibfield
  {journal} {\bibinfo  {journal} {Nuclear Physics A}\ }\textbf {\bibinfo
  {volume} {420}},\ \bibinfo {pages} {591} (\bibinfo {year}
  {1984})}\BibitemShut {NoStop}%
\bibitem [{\citenamefont {Grewe}\ \emph {et~al.}(2008)\citenamefont {Grewe},
  \citenamefont {B{\"{a}}umer}, \citenamefont {Dohmann}, \citenamefont
  {Frekers}, \citenamefont {Harakeh}, \citenamefont {Hollstein}, \citenamefont
  {Johansson}, \citenamefont {Popescu}, \citenamefont {Rakers}, \citenamefont
  {Savran}, \citenamefont {Simon}, \citenamefont {Thies}, \citenamefont
  {van~den Berg}, \citenamefont {W{\"{o}}rtche},\ and\ \citenamefont
  {Zilges}}]{Grewe_PRC78}%
  \BibitemOpen
  \bibfield  {author} {\bibinfo {author} {\bibfnamefont {E.-W.}\ \bibnamefont
  {Grewe}}, \bibinfo {author} {\bibfnamefont {C.}~\bibnamefont {B{\"{a}}umer}},
  \bibinfo {author} {\bibfnamefont {H.}~\bibnamefont {Dohmann}}, \bibinfo
  {author} {\bibfnamefont {D.}~\bibnamefont {Frekers}}, \bibinfo {author}
  {\bibfnamefont {M.~N.}\ \bibnamefont {Harakeh}}, \bibinfo {author}
  {\bibfnamefont {S.}~\bibnamefont {Hollstein}}, \bibinfo {author}
  {\bibfnamefont {H.}~\bibnamefont {Johansson}}, \bibinfo {author}
  {\bibfnamefont {L.}~\bibnamefont {Popescu}}, \bibinfo {author} {\bibfnamefont
  {S.}~\bibnamefont {Rakers}}, \bibinfo {author} {\bibfnamefont
  {D.}~\bibnamefont {Savran}}, \bibinfo {author} {\bibfnamefont
  {H.}~\bibnamefont {Simon}}, \bibinfo {author} {\bibfnamefont {J.~H.}\
  \bibnamefont {Thies}}, \bibinfo {author} {\bibfnamefont {A.~M.}\ \bibnamefont
  {van~den Berg}}, \bibinfo {author} {\bibfnamefont {H.~J.}\ \bibnamefont
  {W{\"{o}}rtche}},\ and\ \bibinfo {author} {\bibfnamefont {A.}~\bibnamefont
  {Zilges}},\ }\bibfield  {title} {\bibinfo {title} {{The ( d , 2 He ) reaction
  on Se 76 and the double-$\beta$-decay matrix elements for A = 76}},\ }\href
  {https://doi.org/10.1103/PhysRevC.78.044301} {\bibfield  {journal} {\bibinfo
  {journal} {Physical Review C}\ }\textbf {\bibinfo {volume} {78}},\ \bibinfo
  {pages} {044301} (\bibinfo {year} {2008})}\BibitemShut {NoStop}%
\bibitem [{\citenamefont {Zhi}\ \emph {et~al.}(2011)\citenamefont {Zhi},
  \citenamefont {Langanke}, \citenamefont {Mart{\'{i}}nez-Pinedo},
  \citenamefont {Nowacki},\ and\ \citenamefont {Sieja}}]{Zhi_NPA859}%
  \BibitemOpen
  \bibfield  {author} {\bibinfo {author} {\bibfnamefont {Q.}~\bibnamefont
  {Zhi}}, \bibinfo {author} {\bibfnamefont {K.}~\bibnamefont {Langanke}},
  \bibinfo {author} {\bibfnamefont {G.}~\bibnamefont {Mart{\'{i}}nez-Pinedo}},
  \bibinfo {author} {\bibfnamefont {F.}~\bibnamefont {Nowacki}},\ and\ \bibinfo
  {author} {\bibfnamefont {K.}~\bibnamefont {Sieja}},\ }\bibfield  {title}
  {\bibinfo {title} {{The $^{76}$Se Gamow-Teller strength distribution and its
  importance for stellar electron capture rates}},\ }\href
  {https://doi.org/10.1016/j.nuclphysa.2011.04.010} {\bibfield  {journal}
  {\bibinfo  {journal} {Nuclear Physics A}\ }\textbf {\bibinfo {volume}
  {859}},\ \bibinfo {pages} {172} (\bibinfo {year} {2011})}\BibitemShut
  {NoStop}%
\bibitem [{\citenamefont {Langanke}\ \emph {et~al.}(2001)\citenamefont
  {Langanke}, \citenamefont {Kolbe},\ and\ \citenamefont
  {Dean}}]{Langanke_PRC63}%
  \BibitemOpen
  \bibfield  {author} {\bibinfo {author} {\bibfnamefont {K.}~\bibnamefont
  {Langanke}}, \bibinfo {author} {\bibfnamefont {E.}~\bibnamefont {Kolbe}},\
  and\ \bibinfo {author} {\bibfnamefont {D.~J.}\ \bibnamefont {Dean}},\
  }\bibfield  {title} {\bibinfo {title} {{Unblocking of the Gamow-Teller
  strength in stellar electron capture on neutron-rich germanium isotopes}},\
  }\href {https://doi.org/10.1103/PhysRevC.63.032801} {\bibfield  {journal}
  {\bibinfo  {journal} {Physical Review C}\ }\textbf {\bibinfo {volume} {63}},\
  \bibinfo {pages} {032801} (\bibinfo {year} {2001})}\BibitemShut {NoStop}%
\bibitem [{\citenamefont {Kolbe}\ \emph {et~al.}(1999)\citenamefont {Kolbe},
  \citenamefont {Langanke},\ and\ \citenamefont {Vogel}}]{Kolbe_NPA652}%
  \BibitemOpen
  \bibfield  {author} {\bibinfo {author} {\bibfnamefont {E.}~\bibnamefont
  {Kolbe}}, \bibinfo {author} {\bibfnamefont {K.}~\bibnamefont {Langanke}},\
  and\ \bibinfo {author} {\bibfnamefont {P.}~\bibnamefont {Vogel}},\ }\bibfield
   {title} {\bibinfo {title} {{Weak reactions on $^{12}$C within the continuum
  random phase approximation with partial occupancies}},\ }\href
  {https://doi.org/https://doi.org/10.1016/S0375-9474(99)00152-9} {\bibfield
  {journal} {\bibinfo  {journal} {Nuclear Physics A}\ }\textbf {\bibinfo
  {volume} {652}},\ \bibinfo {pages} {91} (\bibinfo {year} {1999})}\BibitemShut
  {NoStop}%
\bibitem [{\citenamefont {Langanke}\ \emph {et~al.}(2003)\citenamefont
  {Langanke}, \citenamefont {Mart{\'{i}}nez-Pinedo}, \citenamefont {Sampaio},
  \citenamefont {Dean}, \citenamefont {Hix}, \citenamefont {Messer},
  \citenamefont {Mezzacappa}, \citenamefont {Liebend{\"{o}}rfer}, \citenamefont
  {Janka},\ and\ \citenamefont {Rampp}}]{Langanke_PRL90}%
  \BibitemOpen
  \bibfield  {author} {\bibinfo {author} {\bibfnamefont {K.}~\bibnamefont
  {Langanke}}, \bibinfo {author} {\bibfnamefont {G.}~\bibnamefont
  {Mart{\'{i}}nez-Pinedo}}, \bibinfo {author} {\bibfnamefont {J.~M.}\
  \bibnamefont {Sampaio}}, \bibinfo {author} {\bibfnamefont {D.~J.}\
  \bibnamefont {Dean}}, \bibinfo {author} {\bibfnamefont {W.~R.}\ \bibnamefont
  {Hix}}, \bibinfo {author} {\bibfnamefont {O.~E.}\ \bibnamefont {Messer}},
  \bibinfo {author} {\bibfnamefont {A.}~\bibnamefont {Mezzacappa}}, \bibinfo
  {author} {\bibfnamefont {M.}~\bibnamefont {Liebend{\"{o}}rfer}}, \bibinfo
  {author} {\bibfnamefont {H.-T.}\ \bibnamefont {Janka}},\ and\ \bibinfo
  {author} {\bibfnamefont {M.}~\bibnamefont {Rampp}},\ }\bibfield  {title}
  {\bibinfo {title} {{Electron capture rates on nuclei and implications for
  stellar core collapse}},\ }\href
  {https://doi.org/10.1103/PhysRevLett.90.241102} {\bibfield  {journal}
  {\bibinfo  {journal} {Physical Review Letters}\ }\textbf {\bibinfo {volume}
  {90}},\ \bibinfo {pages} {241102} (\bibinfo {year} {2003})}\BibitemShut
  {NoStop}%
\bibitem [{\citenamefont {Juodagalvis}\ \emph {et~al.}(2008)\citenamefont
  {Juodagalvis}, \citenamefont {Sampaio}, \citenamefont {Langanke},\ and\
  \citenamefont {Hix}}]{Juodagalvis_JPG35}%
  \BibitemOpen
  \bibfield  {author} {\bibinfo {author} {\bibfnamefont {A.}~\bibnamefont
  {Juodagalvis}}, \bibinfo {author} {\bibfnamefont {J.~M.}\ \bibnamefont
  {Sampaio}}, \bibinfo {author} {\bibfnamefont {K.}~\bibnamefont {Langanke}},\
  and\ \bibinfo {author} {\bibfnamefont {W.~R.}\ \bibnamefont {Hix}},\
  }\bibfield  {title} {\bibinfo {title} {{Extended pool of electron-capture
  rates for core-collapse supernovae simulations}},\ }\href
  {https://doi.org/10.1088/0954-3899/35/1/014031} {\bibfield  {journal}
  {\bibinfo  {journal} {Journal of Physics G}\ }\textbf {\bibinfo {volume}
  {35}},\ \bibinfo {pages} {014031} (\bibinfo {year} {2008})}\BibitemShut
  {NoStop}%
\bibitem [{\citenamefont {Hix}\ \emph {et~al.}(2003)\citenamefont {Hix},
  \citenamefont {Messer}, \citenamefont {Mezzacappa}, \citenamefont
  {Liebend{\"{o}}rfer}, \citenamefont {Sampaio}, \citenamefont {Langanke},
  \citenamefont {Dean},\ and\ \citenamefont
  {Mart{\'{i}}nez-Pinedo}}]{Hix_PRL91}%
  \BibitemOpen
  \bibfield  {author} {\bibinfo {author} {\bibfnamefont {W.~R.}\ \bibnamefont
  {Hix}}, \bibinfo {author} {\bibfnamefont {O.~E.~B.}\ \bibnamefont {Messer}},
  \bibinfo {author} {\bibfnamefont {A.}~\bibnamefont {Mezzacappa}}, \bibinfo
  {author} {\bibfnamefont {M.}~\bibnamefont {Liebend{\"{o}}rfer}}, \bibinfo
  {author} {\bibfnamefont {J.~M.}\ \bibnamefont {Sampaio}}, \bibinfo {author}
  {\bibfnamefont {K.}~\bibnamefont {Langanke}}, \bibinfo {author}
  {\bibfnamefont {D.~J.}\ \bibnamefont {Dean}},\ and\ \bibinfo {author}
  {\bibfnamefont {G.}~\bibnamefont {Mart{\'{i}}nez-Pinedo}},\ }\bibfield
  {title} {\bibinfo {title} {{Consequences of nuclear electron capture in core
  collapse cupernovae}},\ }\href
  {https://doi.org/10.1103/PhysRevLett.91.201102} {\bibfield  {journal}
  {\bibinfo  {journal} {Physical Review Letters}\ }\textbf {\bibinfo {volume}
  {91}},\ \bibinfo {pages} {201102} (\bibinfo {year} {2003})}\BibitemShut
  {NoStop}%
\bibitem [{\citenamefont {Sullivan}\ \emph {et~al.}(2016)\citenamefont
  {Sullivan}, \citenamefont {O'Connor}, \citenamefont {Zegers}, \citenamefont
  {Grubb},\ and\ \citenamefont {Austin}}]{Sullivan_APJ816}%
  \BibitemOpen
  \bibfield  {author} {\bibinfo {author} {\bibfnamefont {C.}~\bibnamefont
  {Sullivan}}, \bibinfo {author} {\bibfnamefont {E.}~\bibnamefont {O'Connor}},
  \bibinfo {author} {\bibfnamefont {R.~G.~T.}\ \bibnamefont {Zegers}}, \bibinfo
  {author} {\bibfnamefont {T.}~\bibnamefont {Grubb}},\ and\ \bibinfo {author}
  {\bibfnamefont {S.~M.}\ \bibnamefont {Austin}},\ }\bibfield  {title}
  {\bibinfo {title} {{The sensitivity of core-collapse supernovae to nuclear
  electron capture}},\ }\href {https://doi.org/10.3847/0004-637X/816/1/44}
  {\bibfield  {journal} {\bibinfo  {journal} {The Astrophysical Journal}\
  }\textbf {\bibinfo {volume} {816}},\ \bibinfo {pages} {44} (\bibinfo {year}
  {2016})}\BibitemShut {NoStop}%
\bibitem [{\citenamefont {Raduta}\ \emph {et~al.}(2016)\citenamefont {Raduta},
  \citenamefont {Gulminelli},\ and\ \citenamefont {Oertel}}]{Raduta_PRC93}%
  \BibitemOpen
  \bibfield  {author} {\bibinfo {author} {\bibfnamefont {A.}~\bibnamefont
  {Raduta}}, \bibinfo {author} {\bibfnamefont {F.}~\bibnamefont {Gulminelli}},\
  and\ \bibinfo {author} {\bibfnamefont {M.}~\bibnamefont {Oertel}},\
  }\bibfield  {title} {\bibinfo {title} {{Modification of magicity toward the
  dripline and its impact on electron-capture rates for stellar core
  collapse}},\ }\href {https://doi.org/10.1103/PhysRevC.93.025803} {\bibfield
  {journal} {\bibinfo  {journal} {Physical Review C}\ }\textbf {\bibinfo
  {volume} {93}},\ \bibinfo {pages} {025803} (\bibinfo {year}
  {2016})}\BibitemShut {NoStop}%
\bibitem [{\citenamefont {Furusawa}\ \emph {et~al.}(2017)\citenamefont
  {Furusawa}, \citenamefont {Nagakura}, \citenamefont {Sumiyoshi},
  \citenamefont {Kato},\ and\ \citenamefont {Yamada}}]{Furasawa_PRC95}%
  \BibitemOpen
  \bibfield  {author} {\bibinfo {author} {\bibfnamefont {S.}~\bibnamefont
  {Furusawa}}, \bibinfo {author} {\bibfnamefont {H.}~\bibnamefont {Nagakura}},
  \bibinfo {author} {\bibfnamefont {K.}~\bibnamefont {Sumiyoshi}}, \bibinfo
  {author} {\bibfnamefont {C.}~\bibnamefont {Kato}},\ and\ \bibinfo {author}
  {\bibfnamefont {S.}~\bibnamefont {Yamada}},\ }\bibfield  {title} {\bibinfo
  {title} {{Dependence of weak interaction rates on the nuclear composition
  during stellar core collapse}},\ }\href
  {https://doi.org/10.1103/PhysRevC.95.025809} {\bibfield  {journal} {\bibinfo
  {journal} {Physical Review C}\ }\textbf {\bibinfo {volume} {95}},\ \bibinfo
  {pages} {025809} (\bibinfo {year} {2017})}\BibitemShut {NoStop}%
\bibitem [{\citenamefont {Raduta}\ \emph {et~al.}(2017)\citenamefont {Raduta},
  \citenamefont {Gulminelli},\ and\ \citenamefont {Oertel}}]{Raduta_PRC95}%
  \BibitemOpen
  \bibfield  {author} {\bibinfo {author} {\bibfnamefont {A.~R.}\ \bibnamefont
  {Raduta}}, \bibinfo {author} {\bibfnamefont {F.}~\bibnamefont {Gulminelli}},\
  and\ \bibinfo {author} {\bibfnamefont {M.}~\bibnamefont {Oertel}},\
  }\bibfield  {title} {\bibinfo {title} {{Stellar electron capture rates on
  neutron-rich nuclei and their impact on stellar core collapse}},\ }\href
  {https://doi.org/10.1103/PhysRevC.95.025805} {\bibfield  {journal} {\bibinfo
  {journal} {Physical Review C}\ }\textbf {\bibinfo {volume} {95}},\ \bibinfo
  {pages} {025805} (\bibinfo {year} {2017})}\BibitemShut {NoStop}%
\bibitem [{\citenamefont {Yudin}\ \emph {et~al.}(2019)\citenamefont {Yudin},
  \citenamefont {Hempel}, \citenamefont {Blinnikov}, \citenamefont
  {Nadyozhin},\ and\ \citenamefont {Panov}}]{Yudin_MNRAS483}%
  \BibitemOpen
  \bibfield  {author} {\bibinfo {author} {\bibfnamefont {A.~V.}\ \bibnamefont
  {Yudin}}, \bibinfo {author} {\bibfnamefont {M.}~\bibnamefont {Hempel}},
  \bibinfo {author} {\bibfnamefont {S.~I.}\ \bibnamefont {Blinnikov}}, \bibinfo
  {author} {\bibfnamefont {D.~K.}\ \bibnamefont {Nadyozhin}},\ and\ \bibinfo
  {author} {\bibfnamefont {I.~V.}\ \bibnamefont {Panov}},\ }\bibfield  {title}
  {\bibinfo {title} {{Asymmetric nuclear light clusters in supernova matter}},\
  }\href {https://doi.org/10.1093/mnras/sty3468} {\bibfield  {journal}
  {\bibinfo  {journal} {Monthly Notices of the Royal Astronomical Society}\
  }\textbf {\bibinfo {volume} {483}},\ \bibinfo {pages} {5426} (\bibinfo {year}
  {2019})}\BibitemShut {NoStop}%
\bibitem [{\citenamefont {Nagakura}\ \emph {et~al.}(2019)\citenamefont
  {Nagakura}, \citenamefont {Furusawa}, \citenamefont {Togashi}, \citenamefont
  {Richers}, \citenamefont {Sumiyoshi},\ and\ \citenamefont
  {Yamada}}]{Nagakura_APJS240}%
  \BibitemOpen
  \bibfield  {author} {\bibinfo {author} {\bibfnamefont {H.}~\bibnamefont
  {Nagakura}}, \bibinfo {author} {\bibfnamefont {S.}~\bibnamefont {Furusawa}},
  \bibinfo {author} {\bibfnamefont {H.}~\bibnamefont {Togashi}}, \bibinfo
  {author} {\bibfnamefont {S.}~\bibnamefont {Richers}}, \bibinfo {author}
  {\bibfnamefont {K.}~\bibnamefont {Sumiyoshi}},\ and\ \bibinfo {author}
  {\bibfnamefont {S.}~\bibnamefont {Yamada}},\ }\bibfield  {title} {\bibinfo
  {title} {{Comparing treatments of weak reactions with nuclei in simulations
  of core-collapse supernovae}},\ }\href
  {https://doi.org/10.3847/1538-4365/aafac9} {\bibfield  {journal} {\bibinfo
  {journal} {The Astrophysical Journal Supplement Series}\ }\textbf {\bibinfo
  {volume} {240}},\ \bibinfo {pages} {38} (\bibinfo {year} {2019})}\BibitemShut
  {NoStop}%
\bibitem [{\citenamefont {Pascal}\ \emph {et~al.}(2020)\citenamefont {Pascal},
  \citenamefont {Giraud}, \citenamefont {Fantina}, \citenamefont {Gulminelli},
  \citenamefont {Novak}, \citenamefont {Oertel},\ and\ \citenamefont
  {Raduta}}]{Pascal_PRC101}%
  \BibitemOpen
  \bibfield  {author} {\bibinfo {author} {\bibfnamefont {A.}~\bibnamefont
  {Pascal}}, \bibinfo {author} {\bibfnamefont {S.}~\bibnamefont {Giraud}},
  \bibinfo {author} {\bibfnamefont {A.~F.}\ \bibnamefont {Fantina}}, \bibinfo
  {author} {\bibfnamefont {F.}~\bibnamefont {Gulminelli}}, \bibinfo {author}
  {\bibfnamefont {J.}~\bibnamefont {Novak}}, \bibinfo {author} {\bibfnamefont
  {M.}~\bibnamefont {Oertel}},\ and\ \bibinfo {author} {\bibfnamefont {A.~R.}\
  \bibnamefont {Raduta}},\ }\bibfield  {title} {\bibinfo {title} {{Impact of
  electron capture rates for nuclei far from stability on core-collapse
  supernovae}},\ }\href {https://doi.org/10.1103/PhysRevC.101.015803}
  {\bibfield  {journal} {\bibinfo  {journal} {Physical Review C}\ }\textbf
  {\bibinfo {volume} {101}},\ \bibinfo {pages} {015803} (\bibinfo {year}
  {2020})}\BibitemShut {NoStop}%
\bibitem [{\citenamefont {Titus}\ \emph {et~al.}(2018)\citenamefont {Titus},
  \citenamefont {Sullivan}, \citenamefont {Zegers}, \citenamefont {Brown},\
  and\ \citenamefont {Gao}}]{Titus_JPhG45}%
  \BibitemOpen
  \bibfield  {author} {\bibinfo {author} {\bibfnamefont {R.}~\bibnamefont
  {Titus}}, \bibinfo {author} {\bibfnamefont {C.}~\bibnamefont {Sullivan}},
  \bibinfo {author} {\bibfnamefont {R.~G.~T.}\ \bibnamefont {Zegers}}, \bibinfo
  {author} {\bibfnamefont {B.~A.}\ \bibnamefont {Brown}},\ and\ \bibinfo
  {author} {\bibfnamefont {B.}~\bibnamefont {Gao}},\ }\bibfield  {title}
  {\bibinfo {title} {{Impact of electron-captures on nuclei near N = 50 on
  core-collapse supernovae}},\ }\href
  {https://doi.org/10.1088/1361-6471/aa98c1} {\bibfield  {journal} {\bibinfo
  {journal} {Journal of Physics G: Nuclear and Particle Physics}\ }\textbf
  {\bibinfo {volume} {45}},\ \bibinfo {pages} {014004} (\bibinfo {year}
  {2018})}\BibitemShut {NoStop}%
\bibitem [{\citenamefont {Titus}\ \emph {et~al.}(2019)\citenamefont {Titus},
  \citenamefont {Ney}, \citenamefont {Zegers}, \citenamefont {Bazin},
  \citenamefont {Belarge}, \citenamefont {Bender}, \citenamefont {Brown},
  \citenamefont {Campbell}, \citenamefont {Elman}, \citenamefont {Engel},
  \citenamefont {Gade}, \citenamefont {Gao}, \citenamefont {Kwan},
  \citenamefont {Lipschutz}, \citenamefont {Longfellow}, \citenamefont
  {Lunderberg}, \citenamefont {Mijatovi{\'{c}}}, \citenamefont {Noji},
  \citenamefont {Pereira}, \citenamefont {Schmitt}, \citenamefont {Sullivan},
  \citenamefont {Weisshaar},\ and\ \citenamefont {Zamora}}]{Titus_PRC100}%
  \BibitemOpen
  \bibfield  {author} {\bibinfo {author} {\bibfnamefont {R.}~\bibnamefont
  {Titus}}, \bibinfo {author} {\bibfnamefont {E.~M.}\ \bibnamefont {Ney}},
  \bibinfo {author} {\bibfnamefont {R.~G.~T.}\ \bibnamefont {Zegers}}, \bibinfo
  {author} {\bibfnamefont {D.}~\bibnamefont {Bazin}}, \bibinfo {author}
  {\bibfnamefont {J.}~\bibnamefont {Belarge}}, \bibinfo {author} {\bibfnamefont
  {P.~C.}\ \bibnamefont {Bender}}, \bibinfo {author} {\bibfnamefont {B.~A.}\
  \bibnamefont {Brown}}, \bibinfo {author} {\bibfnamefont {C.~M.}\ \bibnamefont
  {Campbell}}, \bibinfo {author} {\bibfnamefont {B.}~\bibnamefont {Elman}},
  \bibinfo {author} {\bibfnamefont {J.}~\bibnamefont {Engel}}, \bibinfo
  {author} {\bibfnamefont {A.}~\bibnamefont {Gade}}, \bibinfo {author}
  {\bibfnamefont {B.}~\bibnamefont {Gao}}, \bibinfo {author} {\bibfnamefont
  {E.}~\bibnamefont {Kwan}}, \bibinfo {author} {\bibfnamefont {S.}~\bibnamefont
  {Lipschutz}}, \bibinfo {author} {\bibfnamefont {B.}~\bibnamefont
  {Longfellow}}, \bibinfo {author} {\bibfnamefont {E.}~\bibnamefont
  {Lunderberg}}, \bibinfo {author} {\bibfnamefont {T.}~\bibnamefont
  {Mijatovi{\'{c}}}}, \bibinfo {author} {\bibfnamefont {S.}~\bibnamefont
  {Noji}}, \bibinfo {author} {\bibfnamefont {J.}~\bibnamefont {Pereira}},
  \bibinfo {author} {\bibfnamefont {J.}~\bibnamefont {Schmitt}}, \bibinfo
  {author} {\bibfnamefont {C.}~\bibnamefont {Sullivan}}, \bibinfo {author}
  {\bibfnamefont {D.}~\bibnamefont {Weisshaar}},\ and\ \bibinfo {author}
  {\bibfnamefont {J.~C.}\ \bibnamefont {Zamora}},\ }\bibfield  {title}
  {\bibinfo {title} {{Constraints for stellar electron-capture rates on
  $^{86}$Kr via the \mbox{$^{86}$Kr($t,$$^{3}$He+$\gamma$)$^{86}$Br} reaction
  and the implications for core-collapse supernovae}},\ }\href
  {https://doi.org/10.1103/PhysRevC.100.045805} {\bibfield  {journal} {\bibinfo
   {journal} {Physical Review C}\ }\textbf {\bibinfo {volume} {100}},\ \bibinfo
  {pages} {045805} (\bibinfo {year} {2019})}\BibitemShut {NoStop}%
\bibitem [{\citenamefont {Zamora}\ \emph {et~al.}(2019)\citenamefont {Zamora},
  \citenamefont {Zegers}, \citenamefont {Austin}, \citenamefont {Bazin},
  \citenamefont {Brown}, \citenamefont {Bender}, \citenamefont {Crawford},
  \citenamefont {Engel}, \citenamefont {Falduto}, \citenamefont {Gade},
  \citenamefont {Gastis}, \citenamefont {Gao}, \citenamefont {Ginter},
  \citenamefont {Guess}, \citenamefont {Lipschutz}, \citenamefont {Longfellow},
  \citenamefont {Macchiavelli}, \citenamefont {Miki}, \citenamefont {Ney},
  \citenamefont {Noji}, \citenamefont {Pereira}, \citenamefont {Schmitt},
  \citenamefont {Sullivan}, \citenamefont {Titus},\ and\ \citenamefont
  {Weisshaar}}]{Zamora_PRC100}%
  \BibitemOpen
  \bibfield  {author} {\bibinfo {author} {\bibfnamefont {J.~C.}\ \bibnamefont
  {Zamora}}, \bibinfo {author} {\bibfnamefont {R.~G.~T.}\ \bibnamefont
  {Zegers}}, \bibinfo {author} {\bibfnamefont {S.~M.}\ \bibnamefont {Austin}},
  \bibinfo {author} {\bibfnamefont {D.}~\bibnamefont {Bazin}}, \bibinfo
  {author} {\bibfnamefont {B.~A.}\ \bibnamefont {Brown}}, \bibinfo {author}
  {\bibfnamefont {P.~C.}\ \bibnamefont {Bender}}, \bibinfo {author}
  {\bibfnamefont {H.~L.}\ \bibnamefont {Crawford}}, \bibinfo {author}
  {\bibfnamefont {J.}~\bibnamefont {Engel}}, \bibinfo {author} {\bibfnamefont
  {A.}~\bibnamefont {Falduto}}, \bibinfo {author} {\bibfnamefont
  {A.}~\bibnamefont {Gade}}, \bibinfo {author} {\bibfnamefont {P.}~\bibnamefont
  {Gastis}}, \bibinfo {author} {\bibfnamefont {B.}~\bibnamefont {Gao}},
  \bibinfo {author} {\bibfnamefont {T.}~\bibnamefont {Ginter}}, \bibinfo
  {author} {\bibfnamefont {C.~J.}\ \bibnamefont {Guess}}, \bibinfo {author}
  {\bibfnamefont {S.}~\bibnamefont {Lipschutz}}, \bibinfo {author}
  {\bibfnamefont {B.}~\bibnamefont {Longfellow}}, \bibinfo {author}
  {\bibfnamefont {A.~O.}\ \bibnamefont {Macchiavelli}}, \bibinfo {author}
  {\bibfnamefont {K.}~\bibnamefont {Miki}}, \bibinfo {author} {\bibfnamefont
  {E.}~\bibnamefont {Ney}}, \bibinfo {author} {\bibfnamefont {S.}~\bibnamefont
  {Noji}}, \bibinfo {author} {\bibfnamefont {J.}~\bibnamefont {Pereira}},
  \bibinfo {author} {\bibfnamefont {J.}~\bibnamefont {Schmitt}}, \bibinfo
  {author} {\bibfnamefont {C.}~\bibnamefont {Sullivan}}, \bibinfo {author}
  {\bibfnamefont {R.}~\bibnamefont {Titus}},\ and\ \bibinfo {author}
  {\bibfnamefont {D.}~\bibnamefont {Weisshaar}},\ }\bibfield  {title} {\bibinfo
  {title} {{Experimental constraint on stellar electron-capture rates from the
  \mbox{$^{88}$Sr(t,$^3$He$+\gamma$ )$^{88}$Rb} reaction at 115 MeV/u}},\
  }\href {https://doi.org/10.1103/PhysRevC.100.032801} {\bibfield  {journal}
  {\bibinfo  {journal} {Physical Review C}\ }\textbf {\bibinfo {volume}
  {100}},\ \bibinfo {pages} {032801(R)} (\bibinfo {year} {2019})}\BibitemShut
  {NoStop}%
\bibitem [{\citenamefont {Dzhioev}\ \emph
  {et~al.}(2009{\natexlab{b}})\citenamefont {Dzhioev}, \citenamefont {Vdovin},
  \citenamefont {{V. Yu. Ponomarev}},\ and\ \citenamefont
  {Wambach}}]{Dzhioev_BRAS73_ru}%
  \BibitemOpen
  \bibfield  {author} {\bibinfo {author} {\bibfnamefont {A.~A.}\ \bibnamefont
  {Dzhioev}}, \bibinfo {author} {\bibfnamefont {A.~I.}\ \bibnamefont {Vdovin}},
  \bibinfo {author} {\bibnamefont {{V. Yu. Ponomarev}}},\ and\ \bibinfo
  {author} {\bibfnamefont {J.}~\bibnamefont {Wambach}},\ }\bibfield  {title}
  {\bibinfo {title} {Thermal effects on electron capture for neutron-rich
  nuclei},\ }\href
  {https://link.springer.com/article/10.3103/S106287380902021X} {\bibfield
  {journal} {\bibinfo  {journal} {Bull. Russ. Acad. Sci.: Physics}\ }\textbf
  {\bibinfo {volume} {73}},\ \bibinfo {pages} {225} (\bibinfo {year}
  {2009}{\natexlab{b}})}\BibitemShut {NoStop}%
\bibitem [{\citenamefont {Dzhioev}\ \emph
  {et~al.}(2009{\natexlab{c}})\citenamefont {Dzhioev}, \citenamefont {Vdovin},
  \citenamefont {{V. Yu. Ponomarev}},\ and\ \citenamefont
  {Wambach}}]{Dzhioev_PhAN72_ru}%
  \BibitemOpen
  \bibfield  {author} {\bibinfo {author} {\bibfnamefont {A.~A.}\ \bibnamefont
  {Dzhioev}}, \bibinfo {author} {\bibfnamefont {A.~I.}\ \bibnamefont {Vdovin}},
  \bibinfo {author} {\bibnamefont {{V. Yu. Ponomarev}}},\ and\ \bibinfo
  {author} {\bibfnamefont {J.}~\bibnamefont {Wambach}},\ }\bibfield  {title}
  {\bibinfo {title} {Charge-exchange transitions in hot nuclei},\ }\href
  {https://link.springer.com/article/10.1134/S1063778809080079} {\bibfield
  {journal} {\bibinfo  {journal} {Phys. Atom. Nuclei}\ }\textbf {\bibinfo
  {volume} {72}},\ \bibinfo {pages} {1320} (\bibinfo {year}
  {2009}{\natexlab{c}})}\BibitemShut {NoStop}%
\bibitem [{\citenamefont {M{\"{o}}ller}\ \emph {et~al.}(2016)\citenamefont
  {M{\"{o}}ller}, \citenamefont {Sierk}, \citenamefont {Ichikawa},\ and\
  \citenamefont {Sagawa}}]{Moller_ADNDT109}%
  \BibitemOpen
  \bibfield  {author} {\bibinfo {author} {\bibfnamefont {P.}~\bibnamefont
  {M{\"{o}}ller}}, \bibinfo {author} {\bibfnamefont {A.}~\bibnamefont {Sierk}},
  \bibinfo {author} {\bibfnamefont {T.}~\bibnamefont {Ichikawa}},\ and\
  \bibinfo {author} {\bibfnamefont {H.}~\bibnamefont {Sagawa}},\ }\bibfield
  {title} {\bibinfo {title} {{Nuclear ground-state masses and deformations:
  FRDM(2012)}},\ }\href {https://doi.org/10.1016/J.ADT.2015.10.002} {\bibfield
  {journal} {\bibinfo  {journal} {Atomic Data and Nuclear Data Tables}\
  }\textbf {\bibinfo {volume} {109-110}},\ \bibinfo {pages} {1} (\bibinfo
  {year} {2016})}\BibitemShut {NoStop}%
\bibitem [{\citenamefont {Dzhioev}\ \emph {et~al.}(2020)\citenamefont
  {Dzhioev}, \citenamefont {Langanke}, \citenamefont {Mart{\'{i}}nez-Pinedo},
  \citenamefont {Vdovin},\ and\ \citenamefont {{Stoyanov
  Ch.}}}]{Dzhioev_PRC101}%
  \BibitemOpen
  \bibfield  {author} {\bibinfo {author} {\bibfnamefont {A.~A.}\ \bibnamefont
  {Dzhioev}}, \bibinfo {author} {\bibfnamefont {K.}~\bibnamefont {Langanke}},
  \bibinfo {author} {\bibfnamefont {G.}~\bibnamefont {Mart{\'{i}}nez-Pinedo}},
  \bibinfo {author} {\bibfnamefont {A.~I.}\ \bibnamefont {Vdovin}},\ and\
  \bibinfo {author} {\bibnamefont {{Stoyanov Ch.}}},\ }\bibfield  {title}
  {\bibinfo {title} {{Unblocking of stellar electron capture for neutron-rich
  $N=50$ nuclei at finite temperature}},\ }\href
  {https://doi.org/10.1103/PhysRevC.101.025805} {\bibfield  {journal} {\bibinfo
   {journal} {Physical Review C}\ }\textbf {\bibinfo {volume} {101}},\ \bibinfo
  {pages} {025805} (\bibinfo {year} {2020})}\BibitemShut {NoStop}%
\bibitem [{\citenamefont {Vdovin}\ \emph {et~al.}(2019)\citenamefont {Vdovin},
  \citenamefont {Dzhioev},\ and\ \citenamefont {{Stoyanov
  Ch.}}}]{Vdovin_NuclTheor38}%
  \BibitemOpen
  \bibfield  {author} {\bibinfo {author} {\bibfnamefont {A.~I.}\ \bibnamefont
  {Vdovin}}, \bibinfo {author} {\bibfnamefont {A.~A.}\ \bibnamefont
  {Dzhioev}},\ and\ \bibinfo {author} {\bibnamefont {{Stoyanov Ch.}}},\
  }\bibfield  {title} {\bibinfo {title} {{Thermal quasiparticle random-phase
  approximation calculations of electron capture on neutron-rich nuclei in
  pre-supernova environment with the Skyrme effective interaction}},\ }\href
  {http://ntl.inrne.bas.bg/workshop/2019/contributions/p19_Vdovin_2019.pdf}
  {\bibfield  {journal} {\bibinfo  {journal} {Nuclear Theory}\ }\textbf
  {\bibinfo {volume} {38}},\ \bibinfo {pages} {162} (\bibinfo {year}
  {2019})}\BibitemShut {NoStop}%
\bibitem [{\citenamefont {Juodagalvis}\ \emph {et~al.}(2010)\citenamefont
  {Juodagalvis}, \citenamefont {Langanke}, \citenamefont {Hix}, \citenamefont
  {Mart{\'{i}}nez-Pinedo},\ and\ \citenamefont {Sampaio}}]{Juodagalvis_NPA848}%
  \BibitemOpen
  \bibfield  {author} {\bibinfo {author} {\bibfnamefont {A.}~\bibnamefont
  {Juodagalvis}}, \bibinfo {author} {\bibfnamefont {K.}~\bibnamefont
  {Langanke}}, \bibinfo {author} {\bibfnamefont {W.~R.}\ \bibnamefont {Hix}},
  \bibinfo {author} {\bibfnamefont {G.}~\bibnamefont {Mart{\'{i}}nez-Pinedo}},\
  and\ \bibinfo {author} {\bibfnamefont {J.~M.}\ \bibnamefont {Sampaio}},\
  }\bibfield  {title} {\bibinfo {title} {{Improved estimate of electron capture
  rates on nuclei during stellar core collapse}},\ }\href
  {https://doi.org/10.1016/j.nuclphysa.2010.09.012} {\bibfield  {journal}
  {\bibinfo  {journal} {Nuclear Physics A}\ }\textbf {\bibinfo {volume}
  {848}},\ \bibinfo {pages} {454} (\bibinfo {year} {2010})}\BibitemShut
  {NoStop}%
\end{thebibliography}
\end{document}